%% file: main.tex
\documentclass[11pt]{report}

\usepackage[T1]{fontenc}
\usepackage{lmodern}
\AtBeginDocument{\sbox0{$x$}\DeclareFontShape{OT1}{lmr}{bx}{n}{<-> rm-lmbx10}{}}
\usepackage{amsmath,amssymb,amsthm,mathtools}
\usepackage[margin=1.1in]{geometry}
\usepackage{graphicx}
\usepackage{tikz}
\usetikzlibrary{arrows.meta}
\usepackage{array}
\usepackage{booktabs}
\usepackage{tabularx}
\usepackage{xltabular}
\usepackage{xcolor}
\definecolor{linkblue}{RGB}{20,60,150}
\usepackage[colorlinks=true,linkcolor=linkblue,citecolor=linkblue,urlcolor=linkblue]{hyperref}
\usepackage{bookmark}

\theoremstyle{plain}
\newtheorem{theorem}{Theorem}[chapter]
\newtheorem{proposition}[theorem]{Proposition}
\newtheorem{lemma}[theorem]{Lemma}
\newtheorem{corollary}[theorem]{Corollary}
\theoremstyle{definition}
\newtheorem{definition}[theorem]{Definition}
\newtheorem{setting}[theorem]{Setting}

\newcommand{\lettersections}[1]{%
  \setcounter{section}{0}%
  \renewcommand{\thesection}{#1.\arabic{section}}%
  \renewcommand{\theHsection}{#1.\arabic{section}}}
\newcommand{\chaptersections}{%
  \renewcommand{\thesection}{\thechapter.\arabic{section}}%
  \renewcommand{\theHsection}{\theHchapter.\arabic{section}}}

\newcolumntype{L}{>{\raggedright\arraybackslash}X}

\let\keybibitem\bibitem
\renewcommand{\bibitem}[1]{\keybibitem[#1]{#1}}
\let\keythebibliography\thebibliography
\renewcommand{\thebibliography}[1]{%
  \keythebibliography{Jedrzejewski13}\addcontentsline{toc}{chapter}{\bibname}}
\renewcommand{\bibname}{References}

\title{\textbf{SHIGURE}\\[0.6em]
\large\itshape Connecting Software Architecture Analysis and Evolution in One Geometry}
\author{Hiroyuki Nakahata\\
\normalsize Independent Researcher\\
\normalsize ORCID: \href{https://orcid.org/0009-0008-5928-0234}{0009-0008-5928-0234}}
\date{\normalsize December 2026}

\begin{document}

% The order of the list of references follows that of the Japanese manuscript.
\nocite{RisingSea,SAGA,ArchSig060,EIP4895,GethPre,GethIntro,Hive,Appuswamy13,Bates19,Borrelli03,Breese96,Golovin10,Huang05,Javdani14,Khovanova14,Kretschmer21,Lev11,Lindstrom65,Marchezan23,Mechtaev18,Narodytska18,Nica10,OShea10,Pucel08,Reiter87,Rothermel97,Vidacs14,Wermelinger02,Aldridge19,Cleve04,Conrad,Hatcher02,Jedrzejewski13,Kozen,Leanos11,Mandereau11,OBryant04,Quattoni17,Ramanujan19,Stacks}

\maketitle

\begin{abstract}
\input{00-abstract}
\end{abstract}

\tableofcontents

\input{00-introduction}

\lettersections{P}
\input{00-notation}
\chaptersections

% The three parts group Chapters 1--10 as stated in the introduction; the divider
% pages show each part title and chapter range; the contents use the titles.
% Preliminaries stay before Part I, and Related Work onward stays outside
% the parts (startatroot keeps the PDF bookmarks at the root level as well).
\part[One Geometry]{One Geometry\\[0.8em]{\large Chapters 1--2}}
\input{01-foundations}
\input{02-archsig}

\part[One Subject, Diverse Questions]{One Subject, Diverse Questions\\[0.8em]{\large Chapters 3--7}}
\input{03-diagnosis}
\input{04-ariadne}
\input{05-composition}
\input{06-test-design}
\input{07-evaluation}

\part[Beyond Subject and Question]{Beyond Subject and Question\\[0.8em]{\large Chapters 8--10}}
\input{08-observation}
\input{09-repair}
\input{10-deformation}

\bookmarksetup{startatroot}
\lettersections{R}
\input{11-related-work}

\input{12-conclusions-and-further-directions}

\bibliographystyle{unsrturl}
\bibliography{references}

\appendix
\chaptersections
\input{appendix-a-lean-correspondence}
\input{appendix-b-reproduction}
\input{appendix-c-additional-examples}
\input{appendix-d-ai-disclosure}

\end{document}

%% file: 00-abstract.tex
In software development, design, test design, verification and repair, and
specification change are often treated in separate frameworks, so analysis from
an earlier stage fails to carry over to the next decision. In this paper we use
\textbf{SHIGURE}, the edition of Algebraic Architecture Theory (AAT) that
introduces schemes and stacks, to formulate structures, quantities, and
permitted changes from a family of required rules (Laws) as a single geometric
space. Contrasting observations with permitted edit operations on this same
space determines when a repair can be chosen without uniquely identifying the
implementation candidate, and conversely enables both the search for test inputs
sufficient to prescribe a repair and the decision of whether an existing design
can be retained under a specification change.

Using \textbf{ArchSig}, a Rust command-line tool implementing part of the
theory, we trace the withdrawal processing (EIP-4895) of the Ethereum client
Geth from diagnosis through re-verification. In a model where three credit sites
spanning the block-generation and replay paths are toggled independently per
withdrawal item, when only the total balance increment on each path for a single
recipient account is read once, we prove that the amount sequences that always
identify the number of anomalies coincide with those that prescribe a
minimum-cost edit (with minimum total amount $(3^n-1)/2$ Gwei for $n$ items).
On a fault-injectable test implementation of Geth, we select minimum edits using
ArchSig candidates and auxiliary procedures, and verify that the post-edit
outputs agree with the EIP-4895 introduction version. We further extend the
conditions for observation, division of labor, composition, and higher-order
deformation to rhythms, clocks, audio mixers, and linkages, clarifying the
separation between fixed and adaptive tests and the conditions under which a
first-order deformation encounters an obstruction at second order.

\medskip
\noindent\textbf{Keywords:} software architecture, software evolution,
algebraic geometry, observation, repair, test design.

%% file: 00-introduction.tex
\chapter*{Introduction}
\addcontentsline{toc}{chapter}{Introduction}

\section*{A development cycle driven by one geometry}

A test detects an anomaly, yet it does not determine where or how to fix the
code. Changes that each passed their own tests lose consistency as soon as they
are integrated. A small specification change forces teams to discard earlier
analysis and investigate from scratch.

These recurring breaks occur because design, test design, verification and
repair, and specification change are handled in separate frameworks. The thesis
of this paper is straightforward: by defining the space of comparable
realizations (\emph{one geometry}) from mandatory rules expressing structure
and processing order (\textbf{Laws}), and carving out the conforming subset
with additional requirements, all four stages of the development cycle can run
on the same stage.

\begin{figure}[tbp]
\centering
\input{figures/00-development-cycle}
\caption{Development cycle driven by a common family of Laws and one geometry.
In the left column, humans and AI agents handle Laws, change scopes, assumed
faults, implementation and observation, and adoption decisions; in the right
column, the SHIGURE geometry (via ArchSig) handles design search, test
selection, Law verification, repair search, and impact checks for specification
changes. Post-verification branching (repair on violation, adoption when
satisfied) spans both columns, with additional observations taken whenever
verdicts split or remain undecided. When requirements change, the cycle returns
to 01 (Design) or 02 (Test Design) depending on whether the existing design
satisfies the new Laws.}
\label{fig:0.1}
\end{figure}
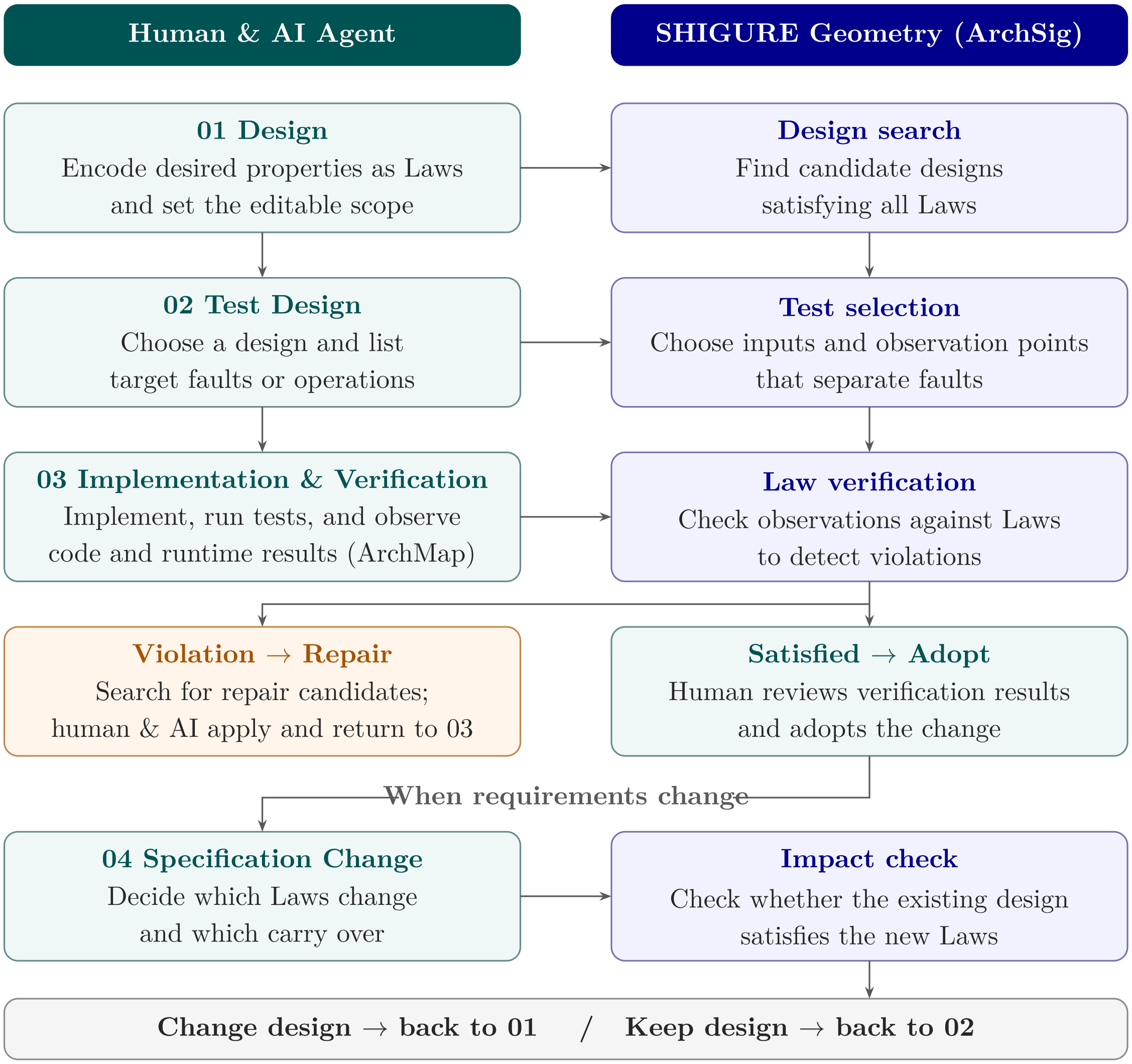

\begin{itemize}
\item \textbf{01 Design (Design search).} State the properties to preserve as
  Laws and specify the permitted change scope. Search for design candidates and
  change scopes that satisfy all Laws.
\item \textbf{02 Test Design (Test selection).} For the chosen design candidate,
  list assumed faults and operations. Select inputs and observation timings so
  that decisions do not split among candidates returning the same observed
  values.
\item \textbf{03 Implementation, Verification, and Repair (Law verification).}
  Implement and execute tests, recording observed facts from code and execution
  results together with their provenance (\textbf{ArchMap}). Check observed
  values against the Laws to detect violations; if a violation occurs, search
  for repair candidates and return to implementation. If satisfied, a human
  reviews and adopts the change.
\item \textbf{04 Specification Change (Impact check).} When the specification
  changes, separate modified Laws from inherited Laws and check whether the
  existing design satisfies the new Laws. Return to 01 if the design must
  change, or to 02 if the existing design can be kept.
\end{itemize}

What is shared across stages is not a single fixed rule, but a family of Laws
and a space of realizations; each stage switches mandatory Laws, requirements,
permitted scopes, and observations (\S\ref{sec:2.3}). In the experiments of
this paper, stages 01, 03, 04, and part of 02 are computed by \textbf{ArchSig
v0.6.0}~\cite{ArchSig060}, while input search, decoding, and minimum-edit
selection in 02 are combined with auxiliary programs (\S\ref{sec:7.4},
\S\ref{sec:8.6}). Measuring the practical productivity of humans and AI agents
is outside our scope; Figure~\ref{fig:0.1} depicts the conceptual structure of
the development cycle supported by the theory and tooling.

\section*{The vision of SHIGURE: why one geometry connects them}

Algebraic Architecture Theory (AAT)~\cite{RisingSea} is a theory that treats
not a single point of current code, but the totality of structures permitted by
a vocabulary of facts (\textbf{Atoms}) and Laws, together with their degrees of
freedom under change. \textbf{SHIGURE} is the latest edition of AAT,
introducing schemes and stacks to assemble the totality of pairs of structures
and quantities satisfying the Laws (\textbf{realizations}) as a geometric
space.

\begin{itemize}
\item \textbf{Schemes (geometry of quantities and deformation).} When the
  structure is fixed, quantities and polynomial equations are represented as a
  space. Even two devices whose solution sets look like a single point can be
  distinguished in their first-order deformation freedom or higher-order
  obstructions by retaining the ideal generated by residual polynomials
  (\S\ref{sec:10.1}).
\item \textbf{Stacks (geometry of structures and isomorphisms).} When the
  structure itself changes, superficial relabelings (isomorphisms) are
  distinguished from substantive design differences. For two implementation
  candidates returning the same output (such as centralizing a computation in a
  shared function versus distributing it across caller paths), the choice of
  permitted isomorphisms makes explicit how far two repairs are considered the
  same (\S\ref{sec:4.2}).
\end{itemize}

On this space, an \textbf{observation} narrows candidates to the set returning
the same observed value (the observation fiber), while \textbf{permitted
operations} determine the range of repairs reachable from each candidate. If
all candidates in the fiber violate the requirement, a violation can be
diagnosed without identifying which candidate is present; prescribing a repair,
however, requires an \textbf{operation that works simultaneously for all
candidates}.

\textbf{Under what conditions is information gathered for one decision also
sufficient for the next?} This is the central question of the paper. Once these
conditions are known, we can reverse the arrow and search for test inputs under
which every observed value determines a common repair. Depending on the
question, we use sets and maps for observational sufficiency, images and
kernels for linear repairs and requirement changes, and isomorphisms and
relations for structural replacement and composition (\S\ref{sec:1.9},
\S\ref{sec:10.9}).

Relative to prior work \emph{Rising Sea}~\cite{RisingSea} (design comparison)
and \emph{SAGA}~\cite{SAGA} (consistency of local repairs), this paper extends
in two directions: \textbf{generality of questions} (solving the entire
development cycle coherently along one specification change) and
\textbf{generality of subjects} (broadening to clocks, rhythms, and linkages to
test where the conditions hold and where they break).

\section*{The SHIGURE engine and experimental design}

The \textbf{SHIGURE engine} is a computational engine in Rust implementing part
of the mathematical constructions of SHIGURE, and \textbf{ArchSig} is the
command-line tool powered by this engine. Given three basic inputs---Atom
definitions, Laws, and an ArchMap---ArchSig distinguishes known observed values
from unknown quantities, and computes violation sites, change scopes required
for repair, and additional observations that separate candidates. Throughout
this paper we do not conflate model validity with implementation correctness:
candidates transferred to implementation are checked against execution results
of actual code.

\subsection*{Nine developer questions}

To trace the four-stage development cycle end-to-end along one specification
change, we organize developer decisions into nine questions (Q1--Q9).

\begin{xltabular}{\linewidth}{@{}>{\raggedright\arraybackslash}p{0.21\linewidth}>{\raggedright\arraybackslash}p{0.27\linewidth}L@{}}
\toprule
Phase & Cycle stages & Developer questions \\
\midrule
\endhead
Understanding and diagnosis & 01 Design, 02 Test Design, 03 Implementation \& Verification & \textbf{Q1} What to preserve / \textbf{Q2} Where requirements are violated / \textbf{Q3} What to observe \\
\addlinespace[3pt]
Repair and extension & 01 Design, 03 Repair, 04 Specification Change & \textbf{Q4} Where to change to repair / \textbf{Q5} Whether the next requirement can also be met \\
\addlinespace[3pt]
Division of labor and evolution & 01 Design, 03 Adoption, 04 Specification Change & \textbf{Q6} What teams must share / \textbf{Q7} How to combine changes / \textbf{Q8} In what order to migrate \\
\addlinespace[3pt]
Verification & 03 Implementation \& Verification & \textbf{Q9} Whether the post-change implementation behaves as intended \\
\bottomrule
\end{xltabular}

\clearpage
\section*{Summary of main results}

We organize the main results into three groups: \textbf{foundations and repair geometry}, \textbf{test design and Geth evaluation}, and \textbf{cross-domain observation, composition, and deformation}. Each entry states the core takeaway first, followed by its conditions and evidence kind (paper proof, Lean, or empirical measurement).

\begingroup
\renewcommand{\arraystretch}{1.12}
\begin{xltabular}{\linewidth}{@{}>{\raggedright\arraybackslash}p{0.23\linewidth}L>{\raggedright\arraybackslash}p{0.13\linewidth}@{}}
\toprule
\textbf{Topic \& Kind} & \textbf{Main result and conditions} & \textbf{Ref.} \\
\midrule
\endfirsthead
\toprule
\textbf{Topic \& Kind} & \textbf{Main result and conditions} (continued) & \textbf{Ref.} \\
\midrule
\endhead
\midrule
\multicolumn{3}{r@{}}{\small\color{black!62}Continued on next page} \\
\endfoot
\bottomrule
\endlastfoot
\multicolumn{3}{@{}l}{\textbf{\color{linkblue}I.\enspace Foundations and repair geometry (Parts~I--II, Chapters~1--5)}} \\*
\addlinespace[4pt]
\textbf{Diagnosis and repair} \newline {\small\color{black!62}Math (known framework)} &
\textbf{Repair without full identification.} A repair can be prescribed without uniquely identifying the implementation if and only if a single edit is valid for every candidate compatible with the observed value. &
Prop.~\ref{prop:1.15} \\
\addlinespace[5pt]
\textbf{Repair scopes} \newline {\small\color{black!62}Math (this paper; partly Lean)} &
\textbf{All minimal repair scopes from impossibility certificates.} In a finite linear model, the inclusion-minimal sets hitting every tuple whose simultaneous freezing prevents repair coincide exactly with the inclusion-minimal repair scopes. &
Thm.~\ref{thm:4.7} \\
\addlinespace[5pt]
\textbf{Requirement change} \newline {\small\color{black!62}Math (this paper; Lean)} &
\textbf{Re-deciding feasibility without re-solving.} When only the right-hand side of a linear system changes, saving the output subspace movable by each edit candidate suffices to re-decide repair feasibility for any new requirement and permitted scope. &
Prop.~\ref{prop:4.9} \\
\addlinespace[5pt]
\textbf{Frozen degrees of freedom} \newline {\small\color{black!62}Math (this paper; partly Lean)} &
\textbf{Exact three-way conservation law.} In a finite linear repair model over all globally repairable requirements, restricting the scope splits the frozen freedom $\dim(C^1/C_M^1)$ exactly into lost re-identifications $\dim(C^0/C_M^0)$, lost repair classes $\dim H^1-\dim H_M^1$, and the minimum number of scalar linear measurements $m_{\mathrm{dec}}(M)$ (one arbitrary linear functional per step) newly required to decide feasibility. &
Thm.~\ref{thm:4.11} \\
\addlinespace[8pt]
\multicolumn{3}{@{}l}{\textbf{\color{linkblue}II.\enspace Test design and Geth evaluation (Part~II, Chapters~6--7)}} \\*
\addlinespace[4pt]
\textbf{Test design (inverse problem)} \newline {\small\color{black!62}Math / SE (Thm.~\ref{thm:6.2} in Lean)} &
\textbf{Anomaly counting coincides with minimum-edit repair; entry observation drops ternary to binary.} Toggling three credit sites independently per withdrawal item to one account and reading each path's final increment once, amount sequences deciding the anomaly count coincide with those prescribing a minimum-count signed edit, with ternary minimum total $(3^n-1)/2$~Gwei. Adding one entry-balance readout drops the minimum total to binary $2^n-1$~Gwei and recovers the exact configuration. &
Thm.~\ref{thm:6.2}, \newline Prop.~\ref{prop:6.7} \\
\addlinespace[5pt]
\textbf{Reuse of structure} \newline {\small\color{black!62}Measurement (Geth Q1--Q9)} &
\textbf{Structure, not answers, carries across stages.} Excluding check-only lookups, direct reuse of prior solver outputs was 1/3,870 and reusing prior verdicts failed in 70/336 trials; saving impossibility certificates (8 solves covering all 64 scope queries) or movable-direction images (496/496 matches) reproduced verdicts under changed scopes or requirements. &
\S\S\ref{sec:7.2}--\ref{sec:7.3} \\
\addlinespace[5pt]
\textbf{Geth repair evaluation} \newline {\small\color{black!62}Measurement (finite sample)} &
\textbf{Minimum edits restored full agreement across all 544 checks.} On a fault-injectable Geth test harness across 136 configurations and 4 inputs each, output agreement with the EIP-4895 introduction version rose from 54/544 before editing to 544/544 after editing (also confirmed on 2 direct Go source edits). &
\S\ref{sec:7.4} \\
\addlinespace[5pt]
\textbf{Batching vs.\ local elimination} \newline {\small\color{black!62}Measurement (finite comparison)} &
\textbf{Batching sped up testing sharply, while local elimination cost more runtime despite fewer rows.} Packing 16 items into 1 block sped up Geth test execution by $7.56\times$ (initial median). Conversely, on a 64-part linear system, local elimination cut re-eliminated rows from 128 to 2, yet total runtime including splitting and composition exceeded global elimination (2639.49\,ms vs.\ 547.87\,ms). &
\S\ref{sec:7.5}, \newline Tables~\ref{tab:7.3}, \ref{tab:7.5} \\
\addlinespace[8pt]
\multicolumn{3}{@{}l}{\textbf{\color{linkblue}III.\enspace Cross-domain observation, composition, and deformation (Part~III \& App.)}} \\*
\addlinespace[4pt]
\textbf{Minimal cyclic clocks} \newline {\small\color{black!62}Math / cross-domain (paper \& comp.)} &
\textbf{Even clocks compress the ternary bound by a third via the half-turn.} Under a fixed single cyclic readout on $n$ buttons (all ternary states), deciding the fault count needs at least $3^n$ ticks if odd, but only $2\cdot 3^{n-1}$ if even. Even minimal designs are completely classified, numbering $n!\,4^{n-1}\,3^{(n-1)(n-2)/2}$ (labeled buttons, modulo the dial); with $r$ even clocks ($0\le r\le n$), the minimum display count is $2^r 3^{n-r}$. &
Thm.~\ref{thm:8.3}, \newline Cor.~\ref{cor:8.4}, \newline Thm.~\ref{thm:8.5} \\
\addlinespace[5pt]
\textbf{Adaptive testing and order} \newline {\small\color{black!62}Math / cross-domain (paper \& comp.)} &
\textbf{Choosing the second round from the first beats every fixed schedule---in one order only.} On the 3-button cyclic model (27 states) using a 7-tick and a 3-tick clock once each, no fixed schedule always decides the fault count, whereas an adaptive schedule choosing the 3-tick presses from the 7-tick reading succeeds (the reverse order fails). &
\S\ref{sec:8.4}, \newline Thm.~\ref{thm:8.7} \\
\addlinespace[5pt]
\textbf{Staged migration} \newline {\small\color{black!62}Math / cross-domain (paper)} &
\textbf{Step width determines both reachable solution islands and measurement cost.} When linear constraints must hold after each step, the per-step change width $w$ determines the reachable displacement subspace $K_w$, and the worst-case minimum number of single linear measurements to decide reachability to any specified target equals $\dim K-\dim K_w$. &
Thm.~\ref{thm:9.3} \\
\addlinespace[5pt]
\textbf{Composition and $\mathrm{Tor}_1$} \newline {\small\color{black!62}Math / cross-domain (degree-1 $\mathrm{Tor}_1$)} &
\textbf{Minimum cross-team checks equal the independent shared relations.} For locally solvable linear constraints across teams, the worst-case minimum number of single linear-combination measurements of team requirements needed to decide joint satisfiability equals the number of independent cross-team relations. &
Thm.~\ref{thm:9.8} \\
\addlinespace[5pt]
\textbf{Higher-order deformation} \newline {\small\color{black!62}Math / cross-domain (paper)} &
\textbf{Extending a deformation to the next order splits into two exact checks.} For polynomial constraints, extending a chosen low-order deformation to the next order is decided in two stages: canceling the residual within each team, and agreeing on corrections across teams. &
Thm.~\ref{thm:10.2} \\
\addlinespace[5pt]
\textbf{Symmetry (carousel)} \newline {\small\color{black!62}Math / cross-domain (perm.\ roots)} &
\textbf{Commuting periodic shows exist if and only if the label permutation has an $n$th root.} In a state-transition symmetry model, a reversible one-station-per-step show commuting with normal operation and returning after $n$ stations exists if and only if the full-turn label permutation has an $n$th root. &
Prop.~\ref{prop:10.5} \\
\addlinespace[5pt]
\textbf{Post-hoc sign record} \newline {\small\color{black!62}Math / cross-domain (paper)} &
\textbf{Minimum fixed memory for post-hoc edge signs equals the independent cycle count.} On a connected graph with $v$ vertices and $e$ edges, the minimum fixed-length record of a closed walk deciding sign flips for any edge-sign assignment given afterward is $e-v+1$ bits (non-tree edges), updatable online. &
Thm.~\ref{thm:10.8} \\
\addlinespace[5pt]
\textbf{Change history (withdrawals)} \newline {\small\color{black!62}Math / SE / meas.\ (modified Sidon)} &
\textbf{Test cost jumps from quadratic to cubic to exponential as step width grows.} Starting from a version that credits all items in the shared function and reusing one positive-integer amount sequence across inspected versions for one account, the per-version minimum total to track double-credit history via final increment pairs grows as $\Theta(n^2)$, $\Theta(n^3)$, and exponentially for per-step switch-flip widths 1, 2, and unrestricted (width~1 also recovers all changes; unrestricted gives a lower bound for double-credit history detection). &
\S\ref{sec:10.8}, \newline Thm.~\ref{thm:10.9}-- \newline Cor.~\ref{cor:10.11} \\
\addlinespace[5pt]
\textbf{Light-panel trick} \newline {\small\color{black!62}Cross-domain app.\ (ArchSig \& check)} &
\textbf{Two press-invariant readouts distinguish all four suits.} From toggles preserving the all-off state of a $5\times 5$ light panel, two readouts invariant under arbitrary spectator presses distinguish all four suits. &
App.~\ref{sec:C.1} \\
\end{xltabular}
\endgroup

\section*{Roadmap of the paper}

The paper consists of three parts and ten chapters; notation and key
terminology are collected in the Preliminaries and Notation
(Sections~\ref{sec:P.1}--\ref{sec:P.4}). Depending on interest, readers may
follow any of three reading paths:

\begin{itemize}
\item \textbf{Start from implementation and case study.} Check Geth withdrawals
  and ArchSig computations in Chapter~\ref{chap:2}, then read Part~II from
  Chapter~\ref{chap:3} onward. A summary of results is available in Table~\ref{tab:7.1} of
  Chapter~\ref{chap:7}.
\item \textbf{Follow the inverse problem of test design.} Read the ternary
  lower bound for withdrawal amounts in Chapter~\ref{chap:6}, then proceed
  directly to Chapter~\ref{chap:8} (rhythms and clocks), Chapter~\ref{chap:9}
  (migration procedures), and \S\ref{sec:10.8} (test design for change
  histories).
\item \textbf{Read systematically from the mathematical framework.} Cover the
  foundations and observation/repair conditions in
  \S\S\ref{sec:1.1}--\ref{sec:1.5} and \S\ref{sec:1.9}, continue through the
  stack construction in \S\S\ref{sec:1.6}--\ref{sec:1.8}, and move to
  Chapter~\ref{chap:4} (Ariadne), Chapter~\ref{chap:5} (gluing and
  composition), and Part~III.
\end{itemize}

\subsection*{Part I: One Geometry}
\begin{itemize}
\item \textbf{Chapter~\ref{chap:1}: Mathematical Foundations of SHIGURE.}
  Constructs schemes and stacks from Atoms and Laws, and formulates
  observational sufficiency and common-repair conditions (set-and-map
  conditions that also appear in prior work~\cite{Pucel08,Javdani14}).
\item \textbf{Chapter~\ref{chap:2}: Computable Geometry --- ArchSig.}
  Applies ArchSig to Geth withdrawal processing (EIP-4895) to compute violation
  diagnosis, change scopes, and separating observations from the three basic
  inputs, and verifies them against measurements.
\end{itemize}

\subsection*{Part II: One Subject, Diverse Questions}
\begin{itemize}
\item \textbf{Chapter~\ref{chap:3}: Diagnosis and Observation.}
  Determines how far recording only violating paths suffices for repair
  feasibility, and contrasts the observations required for signed edits versus
  overwrites.
\item \textbf{Chapter~\ref{chap:4}: Ariadne --- Repair and Design.}
  Develops \textbf{Ariadne}, a construction that computes inclusion-minimal
  change scopes while keeping fixed parts intact, and derives the image
  preservation needed for requirement changes (\S\ref{sec:4.5}).
\item \textbf{Chapter~\ref{chap:5}: Division of Labor, Composition, and
  Evolution.}
  Explains through shared variables why individually valid changes can break
  upon integration, and investigates composition of concurrent changes and
  staged migration.
\item \textbf{Chapter~\ref{chap:6}: Designing Tests from Observation and
  Repair.}
  Works backward from minimum-edit prescriptions to test inputs, establishing
  the coincidence of anomaly counting and minimum editing, the ternary minimum
  total, and the effect of entry observations.
\item \textbf{Chapter~\ref{chap:7}: Empirical Evaluation.}
  Evaluates information reuse, errors under requirement changes, post-repair
  output agreement, and runtime of partial re-checks and local elimination on
  the Geth test implementation.
\end{itemize}

\subsection*{Part III: Beyond Subject and Question}
\begin{itemize}
\item \textbf{Chapter~\ref{chap:8}: Geometry of Observation and
  Identification.}
  Relaxes the assumptions of Chapter~\ref{chap:6} one by one using rhythms,
  five cards, and clocks to examine the separation of decision from recovery
  and the advantage of adaptive tests, then returns to second-round testing in
  Geth.
\item \textbf{Chapter~\ref{chap:9}: Geometry of Repair and Composition.}
  Connects cross-team agreement conditions to first $\mathrm{Tor}$, investigates
  differences in step width between repair and staged migration via cubes,
  flags, and audio mixers, and applies the results back to Geth.
\item \textbf{Chapter~\ref{chap:10}: Geometry of Deformation and Possibility.}
  Studies higher-order and global obstructions through two rods, twins, and a
  carousel, and in \S\ref{sec:10.8} derives test totals and minimum memory for
  Geth change histories.
\end{itemize}

%% file: figures/00-development-cycle.tex
% Development cycle on a single geometry.
% Redrawn in TikZ from ../../figures/00-development-cycle.svg.
\begin{tikzpicture}[
    x=1mm, y=1mm,
    arr/.style={-{Stealth[length=4.5pt]}, semithick, draw=black!65},
    line/.style={semithick, draw=black!65},
    hdrleft/.style={rounded corners=1.8mm, fill=teal!65!black, draw=teal!65!black},
    hdrright/.style={rounded corners=1.8mm, fill=blue!55!black, draw=blue!55!black},
    leftbox/.style={rounded corners=1.8mm, fill=teal!6, draw=teal!50!black!60, semithick},
    rightbox/.style={rounded corners=1.8mm, fill=blue!5, draw=blue!45!black!55, semithick},
    repairbox/.style={rounded corners=1.8mm, fill=orange!8, draw=orange!65!black!70, semithick},
    adoptbox/.style={rounded corners=1.8mm, fill=teal!6, draw=teal!50!black!60, semithick},
    bannerbox/.style={rounded corners=1.8mm, fill=black!4, draw=black!45, semithick},
    hdrtxt/.style={font=\small\bfseries, text=white},
    lstage/.style={font=\small\bfseries, text=teal!65!black},
    rstage/.style={font=\small\bfseries, text=blue!55!black},
    wstage/.style={font=\small\bfseries, text=orange!65!black},
    body/.style={font=\small, text=black!85, align=center}
  ]
  % Column headers
  \draw[hdrleft]  (0,118)  rectangle (68,126);
  \node[hdrtxt] at (34,122) {Human \& AI Agent};
  \draw[hdrright] (80,118) rectangle (148,126);
  \node[hdrtxt] at (114,122) {SHIGURE Geometry (ArchSig)};

  % Row 1: 01 Design
  \draw[leftbox]  (0,96)  rectangle (68,113);
  \node[lstage] at (34,109.2) {01 Design};
  \node[body]   at (34,101.8) {Encode desired properties as Laws\\and set the editable scope};
  \draw[rightbox] (80,96) rectangle (148,113);
  \node[rstage] at (114,109.2) {Design search};
  \node[body]   at (114,101.8) {Find candidate designs\\satisfying all Laws};

  % Row 2: 02 Test Design
  \draw[leftbox]  (0,73)  rectangle (68,90);
  \node[lstage] at (34,86.2) {02 Test Design};
  \node[body]   at (34,78.8) {Choose a design and list\\target faults or operations};
  \draw[rightbox] (80,73) rectangle (148,90);
  \node[rstage] at (114,86.2) {Test selection};
  \node[body]   at (114,78.8) {Choose inputs and observation points\\that separate faults};

  % Row 3: 03 Implementation & Verification
  \draw[leftbox]  (0,50)  rectangle (68,67);
  \node[lstage] at (34,63.2) {03 Implementation \& Verification};
  \node[body]   at (34,55.8) {Implement, run tests, and observe\\code and runtime results (ArchMap)};
  \draw[rightbox] (80,50) rectangle (148,67);
  \node[rstage] at (114,63.2) {Law verification};
  \node[body]   at (114,55.8) {Check observations against Laws\\to detect violations};

  % Row 4: Branching
  \draw[repairbox] (0,27)  rectangle (68,44);
  \node[wstage] at (34,40.2) {Violation $\to$ Repair};
  \node[body]   at (34,32.8) {Search for repair candidates;\\human \& AI apply and return to 03};
  \draw[adoptbox]  (80,27) rectangle (148,44);
  \node[lstage] at (114,40.2) {Satisfied $\to$ Adopt};
  \node[body]   at (114,32.8) {Human reviews verification results\\and adopts the change};

  % Transition label
  \node[font=\small\bfseries, text=black!65, fill=white, inner xsep=3pt] at (74,21.5) {When requirements change};

  % Row 5: 04 Specification Change
  \draw[leftbox]  (0,0)  rectangle (68,17);
  \node[lstage] at (34,13.2) {04 Specification Change};
  \node[body]   at (34,5.8)  {Decide which Laws change\\and which carry over};
  \draw[rightbox] (80,0) rectangle (148,17);
  \node[rstage] at (114,13.2) {Impact check};
  \node[body]   at (114,5.8)  {Check whether the existing design\\satisfies the new Laws};

  % Bottom return banner
  \draw[bannerbox] (0,-13) rectangle (148,-5);
  \node[font=\small\bfseries, text=black!85] at (74,-9)
    {Change design $\to$ back to 01 \quad/\quad Keep design $\to$ back to 02};

  % Horizontal arrows
  \draw[arr] (68,104.5) -- (80,104.5);
  \draw[arr] (68,81.5)  -- (80,81.5);
  \draw[arr] (68,58.5)  -- (80,58.5);
  \draw[arr] (68,8.5)   -- (80,8.5);

  % Vertical arrows between rows 1--3
  \draw[arr] (34,96)  -- (34,90);
  \draw[arr] (114,96) -- (114,90);
  \draw[arr] (34,73)  -- (34,67);
  \draw[arr] (114,73) -- (114,67);

  % Branch from Law verification
  \draw[line] (114,50) -- (114,47);
  \draw[arr]  (114,47) -| (34,44);
  \draw[arr]  (114,47) -- (114,44);

  % Transition from Satisfied -> Adopt to 04 Specification Change
  \draw[line] (114,27) |- (96,21.5);
  \draw[arr]  (52,21.5) -| (34,17);

  % Impact check to bottom banner
  \draw[arr] (114,0) -- (114,-5);
\end{tikzpicture}

%% file: 00-notation.tex
\chapter*{Preliminaries and Notation}
\addcontentsline{toc}{chapter}{Preliminaries and Notation}

This paper assumes familiarity with software implementation and testing, and
introduces concepts from algebraic geometry in the order in which they are
needed. We use basic facts from sets, maps, elementary linear algebra, and
commutative rings. Below we summarize the notation and core terminology used
throughout the paper, inheriting the conventions of \emph{Rising
Sea}~\cite{RisingSea} while making explicit the symbols and evidence categories
specific to this work.

\section{Sets, maps, and observation fibers}\label{sec:P.1}

We write $\mathbb{Z}$ for the ring of integers, $\mathbb{Q}$ for the field of
rational numbers, $\mathbb{F}_2$ for the two-element field, and
$\mathbb{Z}/m\mathbb{Z}$ for the residue ring modulo a positive integer $m$.
For a finite set $S$, we denote its cardinality by $\#S$. The symmetric
difference of two sets $A,B$ (the set of elements belonging to exactly one of
them) is written $A\mathbin{\triangle}B$. A family indexed by a set $I$ is
written $(X_i)_{i\in I}$.

The composition of maps $f:X\to Y$ and $g:Y\to Z$ is written
\[
g\circ f:X\longrightarrow Z,\qquad (g\circ f)(x)=g(f(x)),
\]
with the map on the right acting first. We write $\mathrm{id}_X$ for the
identity map or identity morphism on an object $X$, and $\mathrm{Id}$ for the
identity functor of a category. For $S\subseteq X$ and $T\subseteq Y$, we write
$f|_S$ for the restriction of $f$ to $S$, $f(S)$ for its image, and $f^{-1}(T)$
for the preimage of $T$.

For an observation map $q:U\to Y$ and an observed value $b\in Y$, the
\textbf{observation fiber} over $b$ is written
\[
U_b=q^{-1}(\{b\})=\{u\in U\mid q(u)=b\}
\]
(\S\ref{sec:1.9}); this is the set of all candidates compatible with the
observed value $b$. We write $\xrightarrow{\sim}$ or $\cong$ for bijections and
isomorphisms, and $\simeq$ for equivalences of categories or stacks.

\section{Rings, modules, linear algebra, and dual numbers}\label{sec:P.2}

Unless stated otherwise, rings are commutative with unity, and ring
homomorphisms preserve unity. Over a base ring $k$, a $k$-algebra is a ring $R$
equipped with a ring homomorphism $k\to R$. We write $A/I$ for the quotient of
a ring $A$ by an ideal $I$, and $M/N$ for the quotient of a module $M$ by a
submodule $N$.

For a linear map $L:X\to V$, we write its kernel, image, cokernel, and rank as
\[
\ker L,\qquad \mathrm{im}\,L,\qquad \mathrm{coker}\,L=V/\mathrm{im}\,L,\qquad \mathrm{rank}\,L.
\]
We write $V^*$ for the dual space of linear functionals on a finite-dimensional
vector space $V$, and $M\otimes_R N$ for the tensor product of modules over a
base ring $R$. The first $\mathrm{Tor}$ measuring relations shared by two
ideals $I,J\subseteq R$ is given by $\mathrm{Tor}_1^R(R/I,R/J)\cong (I\cap
J)/IJ$ (\S\ref{sec:9.6}).

To describe first-order deformations of solutions over a field $k$, we use the
\textbf{ring of dual numbers} $k[\varepsilon]/(\varepsilon^2)$ with
$\varepsilon^2=0$ (\S\ref{sec:1.5}, \S\ref{sec:4.5}). In Chapter~\ref{chap:10},
which treats higher-order deformations, we use the truncated polynomial ring
$\mathbb{Q}[t]/(t^m)$ with $t^m=0$, and write $[t^m]F$ for the coefficient of
$t^m$ in a polynomial or power series $F$ (\S\ref{sec:10.2}).

\section{Recurring terminology and main symbols}\label{sec:P.3}

The table below summarizes SHIGURE-specific terms and main symbols that recur
across chapters, together with the sections where they are first introduced.

\begin{xltabular}{\linewidth}{@{}p{0.24\linewidth}Lp{0.18\linewidth}@{}}
\toprule
Term / symbol & Meaning & First introduced \\
\midrule
\endhead
\textbf{Atom} & A single fact distinguished as a unit of description or comparison (separating declarations from evaluations) & \S\ref{sec:1.1} \\
\addlinespace[3pt]
\textbf{Law} & A design rule $\iota_\ell\vdash_{\Gamma_\ell}\chi_\ell$ consisting of a variable context, input condition, and satisfaction condition & \S\ref{sec:1.2} \\
\addlinespace[3pt]
\textbf{ArchMap} & A finite artifact recording facts read from an implementation together with provenance from source code or execution results & Intro., \S\ref{sec:2.3} \\
\addlinespace[3pt]
\textbf{Realization} & A candidate structure (and quantities) satisfying the mandatory Laws & Intro., \S\ref{sec:1.4} \\
\addlinespace[3pt]
\textbf{Observation fiber} $U_b$ & The set $q^{-1}(\{b\})$ of candidates in a realization set $U$ returning the same observed value $b$ & \S\ref{sec:1.9} \\
\addlinespace[3pt]
$S$ / $R(u)$ & The requirement-satisfying subset $S\subseteq U$, and the set $R(u)$ of permitted edits moving $u$ into $S$ & \S\ref{sec:1.9}, \S\ref{sec:2.2} \\
\addlinespace[3pt]
\textbf{Ariadne} & The construction classifying existence, isomorphism classes, and symmetries of repairs per permitted change scope while preserving fixed parts & \S\S\ref{sec:4.1}--\ref{sec:4.4} \\
\addlinespace[3pt]
\textbf{Inclusion-minimal} & Satisfying a condition while no proper subset does (for upward-closed conditions such as permitted scopes, verifiable by single-element deletions; distinct from minimum cardinality) & \S\ref{sec:2.4}, \S\ref{sec:3.3}, \S\ref{sec:4.4} \\
\addlinespace[3pt]
$C, G, V$ / $(c,g,v)$ & The three credit sites in Geth withdrawal processing (shared function, generation path, replay path) and their credit counts & \S\S\ref{sec:2.1}--\ref{sec:2.2} \\
\addlinespace[3pt]
$B, D$ & Post-transaction balance and total withdrawal amount to the target recipient (in wei) & \S\ref{sec:2.2} \\
\addlinespace[3pt]
$x, y$ / $F_G, F_V$ & Entry balances and final balances on the generation and replay paths & \S\S\ref{sec:2.1}--\ref{sec:2.2} \\
\addlinespace[3pt]
$T, \Delta_G, \Delta_V, \Delta_{\mathrm{in}}$ & Single-block total amount (Gwei) in itemwise testing, final balance increments on generation and replay, and generation entry increment & \S\ref{sec:6.3}, \S\ref{sec:6.7} \\
\addlinespace[3pt]
$A(c,g,v)$ & Linear map sending the three-site coefficients to the pair of path credit counts $(c+g,c+v)$ & \S\ref{sec:4.1} \\
\addlinespace[3pt]
$H_M^0, H_M^1, H_M^2$ & Automorphism group of repairs, freedom of isomorphism classes, and obstruction space to repairability for change scope $M$ & \S\ref{sec:4.2} \\
\addlinespace[3pt]
$m_{\mathrm{dec}}, m_{\mathrm{fix}}$ & Minimum number of linear measurements required to decide feasibility and to determine a concrete correction & \S\ref{sec:4.6} \\
\addlinespace[3pt]
$K_w$ & Space of solution differences reachable by changing at most $w$ sites per step while maintaining consistency & \S\ref{sec:9.3} \\
\bottomrule
\end{xltabular}

\section{Numbering, categories of evidence, and references}\label{sec:P.4}

The main text consists of three parts and ten chapters. Definitions, settings,
lemmas, propositions, theorems, and corollaries share a single counter per
chapter, written e.g.\ Theorem~\ref{thm:4.7} or Proposition~\ref{prop:6.1}.
Sections of the preliminaries use the prefix \texttt{P}, Related Work uses
\texttt{R}, and Appendices use \texttt{A}--\texttt{D}.

Throughout this paper, we strictly distinguish five categories of evidence for
claims:

\begin{enumerate}
\item \textbf{Paper proof:} a mathematical proof given in the text.
\item \textbf{Lean mechanical verification:} a proposition formalized and
  verified in Lean~4 (correspondence table and verification commands in
  Appendix~\ref{app:A}).
\item \textbf{ArchSig output:} diagnosis, solving, and identification results
  computed by the released ArchSig~v0.6.0 (SHIGURE engine) from Atom
  definitions, Laws, and ArchMaps.
\item \textbf{Auxiliary program computation:} exhaustive search, decoding,
  verification, and strategy comparison in Python.
\item \textbf{Empirical measurement on implementation:} balances, state roots,
  upstream tests (tests native to Geth), and runtimes obtained by executing
  fixed versions and test implementations of Geth (reproduction procedures in
  Appendix~\ref{app:B}).
\end{enumerate}

The ``Sources and Reproduction Materials'' subsection at the end of each
chapter points to the corresponding primary records, scripts, and data
(archived in the companion Zenodo deposit,
\href{https://doi.org/10.5281/zenodo.25205222}{DOI:~10.5281/zenodo.25205222},
and mirrored under
\texttt{outreach/\allowbreak{}paper/\allowbreak{}shigure/} in the
\href{https://github.com/iroha1203/AlgebraicArchitectureTheoryV2}{AlgebraicArchitectureTheoryV2 repository};
see Appendix~\ref{app:B}), and all cited literature is collected in the
References.

%% file: 01-foundations.tex
\chapter*{Overview of Part I}

What must we observe to decide whether a piece of software satisfies its
requirements? Moreover, once we know that the requirements are violated, does
that observation alone determine where and how to fix the code?

In Part~I, we use SHIGURE to assemble the candidate implementations obeying
design rules (Laws) into a single geometric space, and formulate the foundations
of the development cycle---design-candidate search, verification, repair, and
selection of observation conditions---on that same space. If every candidate
yielding the same observed value violates the requirement, we can diagnose the
violation without identifying which candidate is present. Even when each
candidate can be repaired individually, however, a single repair working
simultaneously for all candidates need not exist.

In an experiment that intentionally removed part of the processing from real
software (Geth), we used the analysis tool ArchSig to derive two repair
candidates. Both returned the required final result, yet an intermediate value
observed during execution distinguished the two designs.

\chapter{Mathematical Foundations of SHIGURE}\label{chap:1}

\section*{Overview of the Chapter}

Algebraic Architecture Theory (AAT) is a pure mathematical theory that studies,
starting from individual facts (Atoms) and rules (Laws), which structures can be
realized and what can be changed while preserving required properties. SHIGURE
is the latest edition of AAT, introducing schemes and stacks. When the structure
and inputs are fixed, the totality of quantities satisfying polynomial equations
is represented by an affine scheme. When the structure itself also varies,
structures and their isomorphisms are assembled into a stack, over which the
space of quantities is constructed. In either setting, fixing an observed value
determines the range of compatible realizations. This space serves as the
mathematical foundation for treating the entire development cycle---design
search, verification by tests and observations, selection of repairs, and
adaptation to specification changes---on a single stage.

\begin{figure}[tbp]
\centering
\input{figures/01-foundations}
\caption{Overview map of Chapter~\ref{chap:1}. The left branch fixing the
structure (\S\ref{sec:1.5}) leads to the computations in Chapter~\ref{chap:2},
and joins the right branch allowing the structure to vary
(\S\S\ref{sec:1.6}--\ref{sec:1.8}) at the questions of observation and repair in
\S\ref{sec:1.9}.}
\label{fig:1.1}
\end{figure}
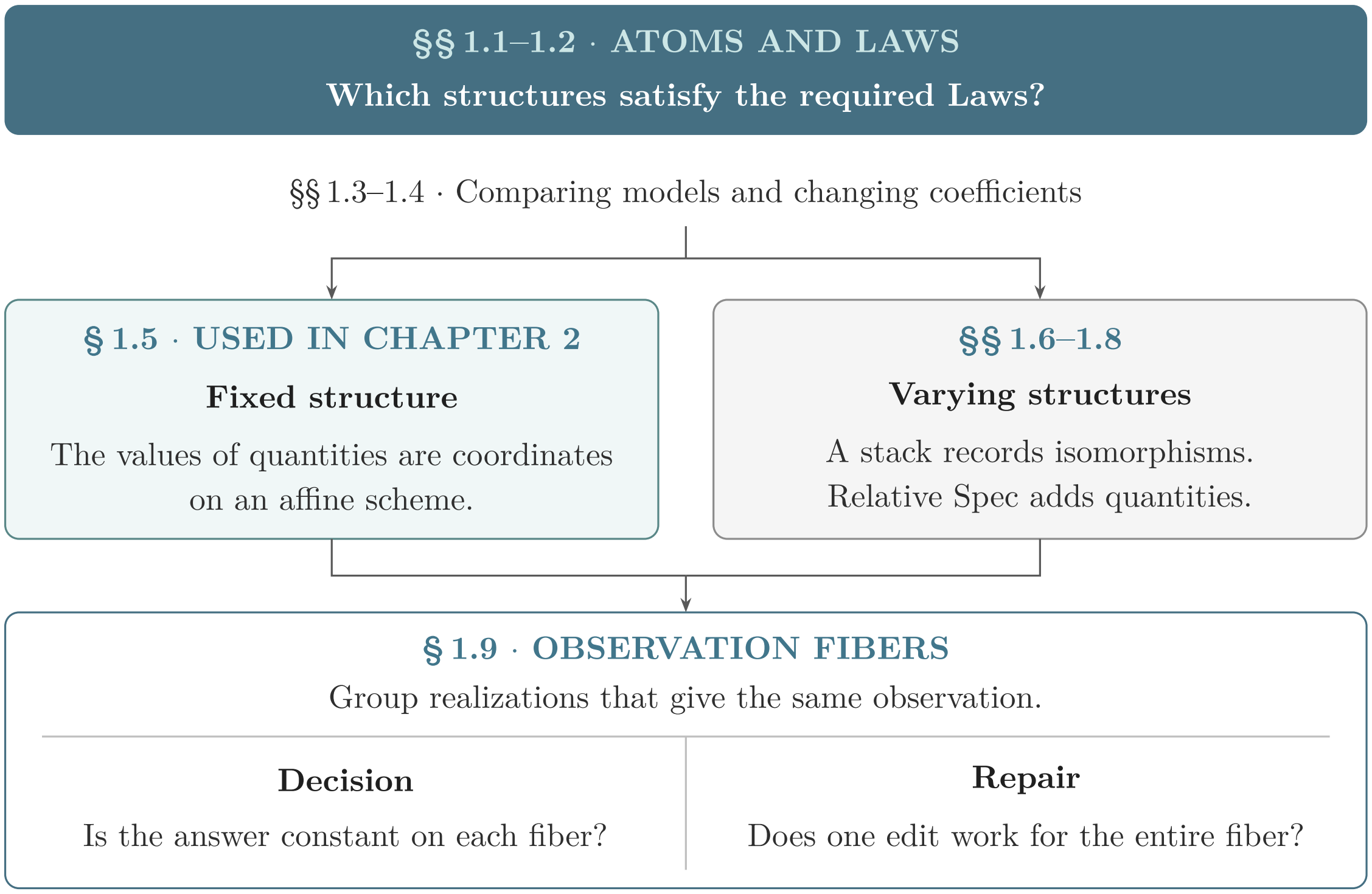

\textbf{How to read this chapter.} To follow the relationship between diagnosis
and repair introduced in the Introduction by the shortest route, read
\S\S\ref{sec:1.1}--\ref{sec:1.5} for the meaning of symbols and the equations
for quantities, and then \S\ref{sec:1.9} for the conditions under which an
observation decides requirement satisfaction and selects a repair.
Chapter~\ref{chap:2} examines these two conditions on a concrete implementation.
On the other hand, when the structure itself is allowed to vary, one must
distinguish whether a difference in coordinates reflects an actual difference in
design. Sections~\ref{sec:1.6}--\ref{sec:1.8} build the framework that records
isomorphisms for this purpose; they may be read straight through, or revisited
when examining the condition for identifying two repairs in \S\ref{sec:4.2}.

\section{Vocabulary of facts and rules --- Signatures, structures, and Atoms}\label{sec:1.1}

When a single rule is applied to different subjects, the symbols appearing in
the rule are shared, yet what those symbols refer to may differ from one subject
to another. We therefore distinguish the declaration of symbols from their
interpretation. Declarations specify which operations apply to values of which
sorts, whereas interpretations specify the set of values each sort can take and
the value each operation returns on each input.

\begin{definition}[Signature and structure]\label{def:1.1}
A \textbf{signature} $\Sigma$ consists of a set of sorts together with four sets
of symbols listed in the table below. Each symbol is assigned a finite tuple
$\mathbf{s}=(s_1,\ldots,s_n)$ of input sorts, and each operation and
quantity is also assigned an output sort.

An interpretation of every sort and symbol in $\Sigma$ is called a
\textbf{structure} $A$. To distinguish the name of a sort from its actual set of
values, we call the set of values of sort $s$ its \textbf{carrier} $X_s(A)$, and
write $X_{\mathbf{s}}(A)=\prod_i X_{s_i}(A)$ for the Cartesian product
corresponding to a tuple of input sorts. An operation defined on all inputs is
called a \emph{total operation}, and one defined on a specified domain is called
a \emph{partial operation}.

\begin{xltabular}{\linewidth}{@{}p{0.34\linewidth}L@{}}
\toprule
Kind of symbol & Data assigned in a structure $A$ \\
\midrule
\endhead
Total operation $f:\mathbf{s}\to t$ & A map $f_A:X_{\mathbf{s}}(A)\to X_t(A)$ \\
\addlinespace[3pt]
Relation $r$ & A subset $r_A\subseteq X_{\mathbf{s}}(A)$ \\
\addlinespace[3pt]
Partial operation $d:\mathbf{s}\rightharpoonup t$ & A domain $D_d^A\subseteq X_{\mathbf{s}}(A)$ and a map $d_A:D_d^A\to X_t(A)$ \\
\addlinespace[3pt]
Quantity $p:\mathbf{s}\to v$ & A total operation $p_A:X_{\mathbf{s}}(A)\to X_v(A)$ designated for reading values \\
\bottomrule
\end{xltabular}

When there are no arguments, the input product is a singleton set; hence a
nullary total operation specifies a constant. A quantity that can be read only
in certain states is described as a partial operation.
\end{definition}

\subsection*{Facts distinguished by declaration and by evaluation}

An \textbf{Atom} is a single fact distinguished as a unit of description or
comparison. A specification of the kinds of facts together with the names,
sorts, and references used for each kind is called an \textbf{Atom vocabulary}.
To avoid conflating facts at the level of specifications and declarations with
facts determined only after interpreting a structure, we separate declaration
facts from evaluation facts.

A \textbf{primitive presentation} $\mathcal{P}$ assigns names to declarations
and records the formula and role of each Law (defined in \S\ref{sec:1.2}), along
with its derivation when one is provided. We write
$\mathrm{At}_{\mathrm{dec}}(\mathcal{P})$ for the set of all sort, operation,
relation, quantity, and Law declarations together with every occurrence of a
formula within a declaration; even when the same formula occurs multiple times,
occurrences are distinguished by declaration name and position in the syntax
tree.

By contrast, we write $\mathrm{At}_{\mathrm{val}}(A)$ for the set of facts about
values that hold under a structure $A$. It is the disjoint union of the
following sets, tagged by kind and declaration name:
\begin{itemize}
\item the carrier $X_s(A)$ of each sort;
\item the graph $\{(x,f_A(x))\mid x\in X_{\mathbf{s}}(A)\}$ of each total
  operation and quantity (writing $f$ collectively for both), and the graph
  $\{(x,d_A(x))\mid x\in D_d^A\}$ of each partial operation;
\item the set $r_A$ of inputs satisfying each relation, and the domain $D_d^A$
  of each partial operation.
\end{itemize}
The graph of an operation contains both input and output: even if two outputs
are equal, different inputs yield distinct Atoms. In \S\ref{sec:1.9}, we study
what can be decided when only part of these distinctions is observed.

\section{Writing specifications as formulas --- Typed terms, positive formulas, and Laws}\label{sec:1.2}

We combine the symbols declared in \S\ref{sec:1.1} to write rules (Laws). When
partial operations are present, an operation need not produce a value on every
input to which a rule is meant to apply. We therefore first specify on which
inputs a term built from symbols has a value, and then state what is required on
which inputs.

\subsection*{Values and domains of terms}

A finite sequence of typed variables is called a \textbf{variable context}
$\Gamma=(x_1:s_1,\ldots,x_n:s_n)$. Assigning a value to each variable in a
structure $A$ gives an input $\gamma\in X_\Gamma(A)=\prod_i X_{s_i}(A)$.
Variables and constants are \textbf{terms}. Applying an operation or quantity to
terms matching its input sorts, and binding the value of a term to a variable
via \texttt{let} to evaluate another term, also produce terms. Terms are formed
by finitely many applications of these rules.

To apply an operation or quantity, all arguments are evaluated first; if any
argument is undefined, the result is undefined. For a partial operation, even if
all arguments have values, the result is undefined unless the tuple lies in its
domain. For \texttt{let}, the bound term is evaluated before the body, even if
the bound variable does not occur in the body.

The graph $G_f(\mathbf{x},y)$ of an operation $f$ expresses that $f$ is
defined at input $\mathbf{x}$ with output $y$. The set of inputs for which
an output exists (the projection of the graph onto the input side) equals the
entire input space for total operations and quantities, and the specified domain
for partial operations. In all cases, each input has at most one output. When
treating graphs as relation symbols, we adopt these two conditions as structural
axioms.

\subsection*{Formulas expressing term evaluation}

To express equations involving partial operations as logical formulas, we define
a formula $E_t(\mathbf{x},y)$ stating that term $t$ takes value $y$ at input
$\mathbf{x}$, by structural induction on $t$. For a variable $x_i$,
$E_{x_i}(\mathbf{x},y)$ is $x_i=y$. For operation application and binding,
we set
\[
\begin{aligned}
E_{f(t_1,\dots,t_m)}(\mathbf{x},y)
&\iff \exists \mathbf{z}\,
 \left(\bigwedge_{i=1}^m E_{t_i}(\mathbf{x},z_i)
 \land G_f(\mathbf{z},y)\right),\\
E_{\mathrm{let}\ z=t\ \mathrm{in}\ u}(\mathbf{x},y)
&\iff \exists z\,\bigl(E_t(\mathbf{x},z)\land
 E_u(\mathbf{x},z,y)\bigr).
\end{aligned}
\]
At each input, at most one value satisfies $E_t$: for a variable the value is
determined by the input; for an application, the induction hypothesis gives
uniqueness of each argument value when it exists and the graph assigns at most
one output per input; for binding, we apply the induction hypothesis first to the
bound term and then to the body. By the same induction, the set of inputs at
which a value exists coincides with the domain $\mathrm{Dom}_A(t)$ of $t$.

\subsection*{Input conditions and satisfaction conditions}

\begin{definition}[Positive formulas and Laws]\label{def:1.2}
An \textbf{atomic formula} is either an equality between variables of the same
sort or an assertion that a tuple of variables belongs to a declared relation,
an operation graph, or a domain. A \textbf{positive formula} is built from
atomic formulas and the truth constants $\top,\bot$ using finite conjunction
(and), finite disjunction (or), and existential quantification (having neither
negation nor universal quantification, its truth is preserved by the
structure-preserving morphisms of \S\ref{sec:1.3}). The empty conjunction is
$\top$ and the empty disjunction is $\bot$. Bound variables may be renamed as
long as sorts are preserved and no free variables are captured. A term equation
$t=t'$ abbreviates the formula stating that both sides have the same value:
\[
\exists y\,\bigl(E_t(\mathbf{x},y)\land E_{t'}(\mathbf{x},y)\bigr).
\]
Thus a term equation simultaneously requires both sides to be defined and their
values to agree.

A \textbf{Law} $\ell$ is a triple consisting of a finite variable context
$\Gamma_\ell$ and two positive formulas $\iota_\ell,\chi_\ell$ in that context.
Here $\iota_\ell$ is the \emph{input condition} and $\chi_\ell$ is the
\emph{satisfaction condition}; we write the rule ``if $\iota_\ell$ holds then
$\chi_\ell$ holds'' as a sequent $\iota_\ell\vdash_{\Gamma_\ell}\chi_\ell$.
Writing $A\models\varphi(\gamma)$ to mean that input $\gamma$ satisfies formula
$\varphi$ in structure $A$, we define the input set of $\ell$ and satisfaction
of $\ell$ in $A$ by
\[
\begin{aligned}
I_\ell^A
 &=\{\gamma\in X_{\Gamma_\ell}(A)\mid A\models\iota_\ell(\gamma)\},\\
A\models\ell
 &\iff \forall\gamma\in I_\ell^A,\quad A\models\chi_\ell(\gamma).
\end{aligned}
\]
\end{definition}

If $\iota_\ell$ is false at an input, that input is outside the scope of the
Law. If $\iota_\ell$ is true and $\chi_\ell$ is false, that input witnesses a
violation of the Law. If $I_\ell^A$ is empty, the Law holds vacuously; if
$\iota_\ell$ is $\top$, the satisfaction condition is required on all inputs in
$\Gamma_\ell$. Including the definedness of a partial operation in the input
condition imposes no requirement outside its domain, whereas including it in the
satisfaction condition requires the operation to be defined on all specified
inputs.

\subsection*{Residuals and models}

Suppose the satisfaction condition is $t=t'$ and the value sort carries the
operations and axioms of a commutative ring. On inputs where both sides are
defined, we call the left-hand side minus the right-hand side the
\textbf{residual}:
\[
\begin{aligned}
J_\ell^A &= I_\ell^A\cap\mathrm{Dom}_A(t)\cap\mathrm{Dom}_A(t'),\\
\rho_{\ell,A}(\gamma)&=t_A(\gamma)-t'_A(\gamma)
\qquad(\gamma\in J_\ell^A).
\end{aligned}
\]
By the meaning of term equality, a Law holds if and only if $J_\ell^A=I_\ell^A$
and the residual vanishes identically on $J_\ell^A$. Vanishing of the residual
alone decides satisfaction only when definedness of both sides is ensured
separately.

A signature together with a family of \textbf{mandatory Laws} that must always
hold is called a \textbf{theory} $\mathbb{T}$. A structure satisfying all
mandatory Laws is a \textbf{model} of $\mathbb{T}$. When selecting among
existing models those that meet a new requirement, we specify that requirement
as an \textbf{additional Law}. A rule equipped with a derivation from the
mandatory Laws and the graph axioms is called a \textbf{derived Law}; if an
additional Law can be derived from the existing rules, imposing it does not
change the class of models.

\section{Comparing and assembling structures --- Semantic categories and declaration covers}\label{sec:1.3}

When comparing two structures over the same signature, which maps preserve term
evaluations and formula satisfaction? Below we define maps that preserve atomic
formulas and show that this preservation extends to all positive formulas.

\begin{definition}[Structure-preserving morphism]\label{def:1.3}
A morphism $h:A\to B$ between structures $A,B$ of the same signature is a family
of maps $h_s:X_s(A)\to X_s(B)$, one for each sort $s$, satisfying (with
$h_{\mathbf{s}}$ denoting componentwise action on input tuples):
\begin{itemize}
\item for every total operation and quantity $f$, $h_t(f_A(x))=f_B(h_{\mathbf{s}}(x))$;
\item for every relation $r$, $x\in r_A$ implies $h_{\mathbf{s}}(x)\in r_B$;
\item for every partial operation $d$, $x\in D_d^A$ implies
  $h_{\mathbf{s}}(x)\in D_d^B$ and $h_t(d_A(x))=d_B(h_{\mathbf{s}}(x))$.
\end{itemize}
\end{definition}

The identity maps on all sorts satisfy these conditions, and composing two
structure-preserving morphisms sortwise yields another structure-preserving
morphism. Composition is associative because map composition is associative, and
the family of identity maps acts as the identity for composition. A collection
of objects and morphisms with associative composition and identity morphisms is
called a \textbf{category}. The category whose objects are models of a theory
and whose morphisms are structure-preserving morphisms is its \textbf{semantic
category}.

A morphism with a two-sided inverse is an \textbf{isomorphism}, and two models
connected by an isomorphism are \emph{isomorphic}. When comparing models over a
fixed value ring, we restrict to structure-preserving morphisms whose component
on the value ring is the identity map.

\begin{proposition}[Preservation of evaluation]\label{prop:1.4}
Let $h:A\to B$ be a structure-preserving morphism, $\Gamma$ a variable context,
and $h_\Gamma$ the componentwise action of $h$ on inputs. For every term $t$ of
output sort $s$ and every positive formula $\varphi$,
\[
\begin{aligned}
t_A(\gamma)=y &\ \Longrightarrow t_B(h_\Gamma\gamma)=h_s(y),\\
A\models\varphi(\gamma) &\ \Longrightarrow B\models\varphi(h_\Gamma\gamma).
\end{aligned}
\]
\end{proposition}

\begin{proof}
Equalities are preserved by any map, $\top$ and $\bot$ are preserved trivially,
and membership in relations, graphs, and
domains is preserved by Definition~\ref{def:1.3}; hence all atomic formulas are
preserved. For conjunctions we apply the induction hypothesis to every
component, for disjunctions to the component that holds, and for existential
quantification we transport a witness along the map for its sort. This proves
the claim for positive formulas. For a term $t$, we apply this result to the
positive formula $E_t$ and use the uniqueness of its value.
\end{proof}

In particular, $h_{\Gamma_\ell}(I_\ell^A)\subseteq I_\ell^B$. The conclusion of
any Law holding in $A$ holds on this image, though inputs outside the image
require a separate argument. If $h$ is an isomorphism, applying the proposition
to $h^{-1}$ as well shows that input sets correspond bijectively and Law
satisfaction agrees.

\subsection*{Restriction and assembly along declarations}

As specifications grow, rather than treating the entire specification at once,
we wish to build models on dependency-closed units (corresponding to modules),
check agreement on overlaps, and assemble the whole. A subset $W$ of the
declarations of a primitive presentation $\mathcal{P}$ is called a
\textbf{declaration context} if it contains every declaration referenced by any
declaration in $W$ (including all declarations appearing in both the input and
satisfaction conditions of a Law, and all dependencies in the derivation of a
derived Law). Restricting a model $A$ to $W$ produces $A|_W$ by keeping the
carriers of the retained sorts unchanged and inheriting the interpretations of
all declarations in $W$. Consequently, terms and positive formulas written in
$W$ evaluate identically before and after restriction, by structural induction
(in particular, existential quantifiers range over the same carriers).

\begin{proposition}[Assembly over a declaration cover]\label{prop:1.5}
Let $(W_i)_i$ be a family of declaration contexts whose union contains all
declarations. If models $A_i$ on $W_i$ satisfy
\[
A_i|_{W_i\cap W_j}=A_j|_{W_i\cap W_j}
\]
for all $i,j$, then there exists a unique global model $A$ such that
$A|_{W_i}=A_i$ for all $i$. Moreover, given morphisms between the restrictions
of two global models to each $W_i$ that agree on all overlaps $W_i\cap W_j$,
they glue uniquely to a morphism between the global models.
\end{proposition}

\begin{proof}
Define the interpretation of each declaration by taking it from any $W_i$
containing it; overlap equality ensures independence of the choice. Each
mandatory Law lies together with all its dependencies in some $W_i$, and since
evaluation agrees before and after restriction, it holds globally. Morphisms are
defined sortwise in the same way, and each preservation condition is checked in
a context containing the relevant declaration. Since all declarations are
covered, both the model and the morphism are unique.
\end{proof}

Here we covered the set of declarations and required strict equality of
interpretations on overlaps. In \S\ref{sec:1.7} we instead cover the parameter
space of coefficients and glue local structures along specified isomorphisms on
overlaps.

\section{Switching the world of numbers --- Coefficient realizations and base change}\label{sec:1.4}

In the previous section we compared models over a fixed value ring. Yet
switching the ring from which quantities and operation coefficients take values
---to the integers, the rationals, or the ring of dual numbers handling
infinitesimal variations (\S\ref{sec:1.5})---can change the solution set and the
properties visible from the same equations. To compare solutions across
different rings consistently, we specify how structures and morphisms transport
along ring homomorphisms.

Throughout, rings are commutative with unity, and ring homomorphisms preserve
unity. Fix a base ring $k$. A ring $R$ equipped with a ring homomorphism
$k\to R$ is a $k$-algebra, and a ring homomorphism preserving the image of $k$
is a $k$-algebra morphism. Transporting structures along a $k$-algebra morphism
$R\to R'$ is called \textbf{base change} (or \emph{change of coefficients}).

\begin{definition}[Realization scheme]\label{def:1.6}
A coefficient \textbf{realization scheme} $\sigma$ for a primitive presentation
on a declaration context $W$ specifies four items:
\begin{enumerate}
\item for each $k$-algebra $R$, the permitted carriers and maps between them,
  together with their correspondence to the pre-coefficient carriers and Atoms;
\item the interpretations of operations, relations, domains and graphs of
  partial operations, and quantities, together with the structure that morphisms
  must preserve;
\item how carriers, structures, inputs, and morphisms transport along a
  $k$-algebra morphism $\alpha:R\to R'$;
\item the interpretation of term evaluation, formula satisfaction, and Law
  satisfaction.
\end{enumerate}
A structure satisfying all mandatory Laws is called a \textbf{realization} in
this scheme, and the category of realizations and structure-preserving morphisms
is written $\mathcal{A}_{\mathbb{T},\sigma}(W,R)$.
\end{definition}

We require base change to send realizations to realizations and
structure-preserving morphisms to structure-preserving morphisms while
preserving identities and composition. Such a rule assigning objects and
morphisms is a \textbf{functor}; thus each $\alpha:R\to R'$ induces a functor
\[
\alpha_*:\mathcal{A}_{\mathbb{T},\sigma}(W,R)
\longrightarrow \mathcal{A}_{\mathbb{T},\sigma}(W,R').
\]
In constructions such as tensor products, two successive base changes and a
single composite base change are not literally identical as sets, but correspond
via canonical isomorphisms. We therefore specify comparison isomorphisms
$(\mathrm{id}_R)_*\cong\mathrm{Id}$ and
$\beta_*\alpha_*\cong(\beta\circ\alpha)_*$ for
$R\xrightarrow{\alpha}R'\xrightarrow{\beta}R''$, each given on every realization
and commuting with structure-preserving morphisms (a \textbf{natural
isomorphism}). When any two ways of associating three base changes yield the
same comparison isomorphism and agree with the identity comparisons, this family
forms a \textbf{pseudofunctor}.

\subsection*{Copy mode and tensor mode}

To handle set maps and linear operations under the same base-change formalism,
we represent set-based computation by linear maps. Depending on what is
preserved, we consider two realization modes. \emph{Copy mode} keeps states
distinct as elements of a set while allowing the same input to be used multiple
times (corresponding to discrete state transitions and branching, where values
can be copied or discarded). \emph{Tensor mode} allows linear combinations of
states and preserves linearity in each argument (corresponding to matrices and
weighted sums, where superposition holds in each input).

Both constructions use \textbf{modules}, which generalize vector spaces by
taking scalars in a ring rather than a field; a module with a basis is a
\textbf{free module}. The \textbf{tensor product} converts multilinear maps
(maps linear in each argument separately) into single linear maps: it is the
module constructed so that multilinear maps into any target module correspond
naturally and bijectively to linear maps out of the tensor product.

In \textbf{copy mode}, we take the elements of a set $X$ as a basis of a free
$R$-module, and represent duplicating an input and discarding an input by the
linear maps
\[
C_R(X)=\bigoplus_{x\in X}R e_x,\qquad
\Delta(e_x)=e_x\otimes e_x,\qquad
\epsilon(e_x)=1,
\]
where $\Delta:C_R(X)\to C_R(X)\otimes_R C_R(X)$ and $\epsilon:C_R(X)\to R$.
Extending a set map $f:X\to Y$ linearly by $e_x\mapsto e_{f(x)}$ yields a linear
map commuting with $\Delta$ and $\epsilon$ (sending each basis element to a
single basis element). Via $C_R(X\times Y)\cong C_R(X)\otimes_R C_R(Y)$,
multi-argument operations are handled in the same way. Under base change from
$R$ to $R'$, the isomorphism $C_R(X)\otimes_R R'\cong C_{R'}(X)$ carries
$\Delta$ and $\epsilon$ to the same formulas on the same basis indices.

In \textbf{tensor mode}, each carrier is an $R$-module, and each primitive
operation declared in the signature is given by a multilinear map. Base change
sends an $R$-module $E$ to the $R'$-module $E\otimes_R R'$ and extends
operations multilinearly over $R'$. Maps built from identities, permutations,
and primitive operations by tensor products, composition, finite sums, and
$k$-scalar multiples commute with base change, so equalities among them are
preserved.

When the base ring has few elements, distinct polynomials can take the same
value on every substitution; consequently, for general polynomials allowing
repeated variables, an identity verified on all inputs over the original ring
need not hold on all inputs after base change. The next two sections separate
the problem according to what is taken as variables: \S\ref{sec:1.5} fixes the
inputs passed to quantities and takes the quantity values as variables, whereas
\S\ref{sec:1.6} takes the operation coefficients themselves as variables and
reduces universal validity under all base changes to equations on those
coefficients.

\section{Representing quantities as a space --- Affine schemes over a fixed structure}\label{sec:1.5}

Suppose we fix a structure, find one tuple of quantities, and then receive an
additional requirement. Even if the solution already found fails the new
requirement, another solution may remain. We therefore want to represent the
totality of quantities satisfying the mandatory Laws as a single space. To do
so, we take the value of each quantity at each input as a coordinate, and build
an affine scheme from the equations that the Laws impose on those coordinates.

\subsection*{Quantity coordinates and residuals}

Fix the base ring $k$ from \S\ref{sec:1.4}, and let the ring $R$ of quantity
values vary over $k$-algebras. In this section, $A$ denotes a \textbf{fixed
structure} obtained from Definition~\ref{def:1.1} by omitting the specification
of quantities: we fix the state sets, non-quantity operations, relations, and
partial-operation domains, and choose the quantities so as to satisfy the
mandatory Laws. Let $J$ be the index set of quantities, $D_j(A)$ the domain of
quantity $j\in J$, and $E_\ell(A)$ the input set of a Law $\ell$ whose
satisfaction condition is an equation.

Assume that every mandatory Law constraining quantities has an equational
satisfaction condition (and that any mandatory Laws not involving quantities
already hold in $A$). Assume further that every $D_j(A)$, every $E_\ell(A)$,
and every argument passed to a
quantity at each input are determined by $A$ alone; that every
such argument lies in the domain of the corresponding quantity; and that both
sides of each equation are built from elements of $k$ and quantity values using
addition, subtraction, and multiplication. A family of functions
$\lambda=(\lambda_j)_{j\in J}$,
\[
\lambda_j:D_j(A)\longrightarrow R,
\]
that satisfies all mandatory Laws is called a \textbf{quantity model}; we write
$\mathrm{QMod}_A(R)$ for the set of all quantity models over $R$. By the
assumptions above, both sides of every Law are defined on all of $E_\ell(A)$, so
the only remaining condition for satisfaction in \S\ref{sec:1.2} is that every
residual vanishes on every input.

Assign one indeterminate $T_{j,x}$ to each pair $(j,x)$, reusing the same
indeterminate whenever the same pair occurs. For each Law $\ell$ and input
$e\in E_\ell(A)$, replace each quantity value on both sides by its indeterminate
and subtract the right-hand side from the left-hand side to obtain the
\textbf{universal residual} $\rho_\ell(e)$. Letting $\mathcal{L}_{\mathrm{req}}$
denote the family of mandatory Laws, we form the rings
\[
\begin{aligned}
P_A &= k[T_{j,x}\mid j\in J,\ x\in D_j(A)],\\
I_A &= \bigl(\rho_\ell(e)\mid \ell\in\mathcal{L}_{\mathrm{req}},\ e\in E_\ell(A)\bigr),\\
C_A &= P_A/I_A .
\end{aligned}
\]
Here $I_A$ is the ideal generated by the residuals (all finite sums of multiples
of residuals by arbitrary polynomials), and the quotient ring $C_A$ identifies
two polynomials whose difference lies in $I_A$. While $C_A$ describes solutions
satisfying all equations simultaneously, diagnosing violations requires
identifying which Law failed at which input; we therefore also retain the
correspondence between residuals and pairs $(\ell,e)$ in $P_A$ prior to taking
the quotient.

\subsection*{Affine schemes and valued points}

To extract solutions over any coefficient ring $R$ uniformly from the equations
recorded in $C_A$, we define the geometric space attached to a commutative ring
and describe solutions as morphisms into that space.

\begin{definition}[Schemes and valued points]\label{def:1.7}
We establish in three steps the framework that builds a geometric space from a
commutative ring $C=P/I$ (the quotient of a polynomial ring by the ideal of
residuals) and extracts $R$-solutions uniformly for any ring $R$. In the present
section and Chapter~\ref{chap:2} we directly use the correspondence between
coordinate rings and $R$-valued points; open sets, structure sheaves, and gluing
are used from \S\ref{sec:1.6} onward when the structure itself varies.
\begin{itemize}
\item \textbf{Affine schemes and schemes.} The space associated with a
  commutative ring $C$ is the \textbf{affine scheme} $\mathrm{Spec}\,C$. Its
  points are the prime ideals of $C$ (ideals whose quotient is a nonzero ring in
  which the product of any two nonzero elements is nonzero, i.e., an integral
  domain). For $f\in C$, the set $D(f)$ of prime ideals not containing $f$ is a
  basic open set, and unions of these form the Zariski topology. On $D(f)$ the
  ring of functions is the localization $C[1/f]$ obtained by inverting $f$; the
  assignment of function rings to open sets satisfying restriction and unique
  gluing is the \emph{structure sheaf}. A space obtained by gluing affine
  schemes along open subsets is a \textbf{scheme}.
\item \textbf{Morphisms of schemes.} A morphism of schemes consists of a
  continuous map on underlying topological spaces together with a pullback of
  functions compatible with restriction. Identifying functions defined on
  neighborhoods of a point whenever they agree on a smaller neighborhood
  produces the \textbf{local ring} at that point (which has a unique maximal
  ideal consisting of all non-units). A morphism $f:X\to Y$ is required, at
  every $x\in X$, to pull the maximal ideal of the local ring at $f(x)$ into
  that of the local ring at $x$.
\item \textbf{Coordinate ring and $R$-valued points.} Let $C$ be a $k$-algebra.
  An \textbf{$R$-valued point} of $X=\mathrm{Spec}\,C$ is a $k$-morphism
  $\mathrm{Spec}\,R\to X$, and we write $X(R)$ for the set of all $R$-valued
  points. By the correspondence between morphisms of affine schemes and ring
  homomorphisms, giving an $R$-valued point is equivalent to giving a
  $k$-algebra morphism $C\to R$. We call $C$ the \textbf{coordinate ring} of
  $X$.
\end{itemize}
\end{definition}

\begin{proposition}[Representability of quantities over a fixed structure]\label{prop:1.8}
Under the assumptions above, the family of quantity models is represented by the
affine scheme $M_A=\mathrm{Spec}\,C_A$: for every $k$-algebra $R$, there is a
bijection, natural with respect to base change,
\[
\mathrm{QMod}_A(R)
\ \cong\ \mathrm{Hom}_{k\text{-}\mathrm{Alg}}(C_A,R)
\ \cong\ M_A(R).
\]
\end{proposition}

\begin{proof}
Choosing a family $\lambda$ determines a unique $k$-algebra homomorphism
$P_A\to R$ via $T_{j,x}\mapsto \lambda_j(x)$. Because homomorphisms preserve
addition, subtraction, and multiplication, the image of each universal residual
equals the difference of the two sides of the original equation evaluated at
$\lambda$. Thus $\lambda$ satisfies all mandatory Laws if and only if this
homomorphism annihilates $I_A$ and factors through $C_A$. Conversely, reading
the residue classes of the indeterminates under a homomorphism from $C_A$
recovers $\lambda$. Both constructions are determined on the indeterminates, so
post-composing with $R\to R'$ yields the same values.
\end{proof}

By this bijection, the value of each quantity at each input acts as a coordinate
function on $M_A$. The family corresponding to the identity morphism
$C_A\to C_A$ assigns to each input the residue class of its indeterminate; we
call this the \textbf{universal quantity}. Any solution over any coefficient
ring $R$ is obtained by transporting the universal quantity along a unique ring
homomorphism.

(Note: under copy mode of \S\ref{sec:1.4} over a coefficient ring $R$, the space
corresponding to a set $X$ is the disjoint union of copies of $\mathrm{Spec}\,R$
indexed by $X$. When this mode is used locally in \S\ref{sec:1.8} and elsewhere,
we require a common open cover on each piece of which the carriers, operations,
relations, and partial-operation domains are jointly isomorphic to a constant
structure.)

\subsection*{Additional Laws and first-order deformations}

Consider additional Laws satisfying the same assumptions, and let
$J_{\mathrm{add}}\subseteq C_A$ be the ideal generated by the images of their
residuals. The family of quantities satisfying the additional Laws is
represented by the closed subscheme
\[
M_A^{\mathrm{add}}=\mathrm{Spec}(C_A/J_{\mathrm{add}})
\ \longrightarrow\ M_A,
\]
where a closed subscheme here means a subspace defined by a quotient of the
coordinate ring. An $R$-valued point factors through this morphism if and only
if the corresponding ring homomorphism annihilates $J_{\mathrm{add}}$, and the
factorization is unique.

Varying the coefficient ring also yields first-order deformations of a solution
from the very same equations. Let $k$ be a field, fix a finite presentation
$C_A=k[T_1,\ldots,T_n]/(f_1,\ldots,f_m)$, and fix a $k$-valued point $x$. A
first-order deformation of $x$ is a point valued in the \textbf{ring of dual
numbers} $k[\varepsilon]/(\varepsilon^2)$ (introducing an infinitesimal
$\varepsilon$ with $\varepsilon^2=0$) that reduces to $x$ when setting
$\varepsilon=0$. Each coordinate is uniquely written $x_i+\varepsilon v_i$.
Expanding and using $\varepsilon^2=0$ gives
\[
f_a(x+\varepsilon v)
=f_a(x)+\varepsilon\sum_{i=1}^{n}
\frac{\partial f_a}{\partial T_i}(x)v_i.
\]
Since $f_a(x)=0$, the totality of first-order deformations corresponds to the
kernel $\ker J_x$ of the Jacobian matrix $J_x$ of partial derivatives; this is
the \textbf{tangent space} at $x$. When $x$ also satisfies additional equations,
the first-order deformations preserving them form the intersection of the
original tangent space with the kernels of the differentials of the additional
residuals. Existence of a first-order deformation does not in general imply the
existence of higher-order deformations; \S\ref{sec:10.1} examines why
constraints invisible at first order appear at second order.

\section{Varying the structure itself --- Finite locally free realizations and basis charts}\label{sec:1.6}

In \S\ref{sec:1.5} we fixed the structure and took quantity values as
coordinates. From here on, we allow the underlying structure itself to vary
before quantities are added. Taking operation coefficients as coordinates, the
same structure can have different coordinate descriptions depending on the
choice of basis; moreover, a single global basis may not exist over the entire
parameter space. We therefore specify which descriptions count as isomorphic,
and classify families of structures by gluing local coordinate descriptions
(charts). Such a classification problem is called a \textbf{moduli problem}.

Let us indicate in advance how this connects to the rest of the paper. What
ArchSig computes directly is mainly the affine scheme over a fixed structure
(\S\ref{sec:1.5}: polynomial solving, elimination, and first-order deformation)
and the observation-fiber criteria (\S\ref{sec:1.9}). By contrast, the quotient
stack and relative $\mathrm{Spec}$ framework built in
\S\S\ref{sec:1.6}--\ref{sec:1.8} provides the mathematical home for the
discussion in \S\ref{sec:4.2} (whether two repair candidates are regarded as
isomorphic under coordinate changes at intermediate points, via an action
groupoid) and in \S\ref{sec:5.1} (gluing local repairs and isomorphisms).

Let the parameter space be a $k$-scheme $T$. Pulling back a realization over $T$
along a morphism $T'\to T$ replaces the parameters on $T$ by those on $T'$; for
affine schemes, this is base change along the corresponding ring homomorphism.

\begin{definition}[Finite locally free realization]\label{def:1.9}
Assume the set of sorts is finite, and fix a rank $n_s$ for each sort $s$. Take
the carrier of sort $s$ to be a \textbf{finite locally free module} $E_s$ of
rank $n_s$ over $T$: writing $\mathcal{O}_T$ for the structure sheaf of $T$,
this is a sheaf of modules isomorphic to $\mathcal{O}_T^{n_s}$ on each piece of
an open cover of $T$. Geometrically, an $n_s$-dimensional state space sits over
each parameter point, locally expressible in the same $n_s$ basis elements as
parameters move slightly. Each primitive operation is given by a multilinear
map, i.e., a linear map out of the tensor product:
\[
\mu_e:E_{s_1}\otimes\cdots\otimes E_{s_d}\longrightarrow E_t.
\]
An element of the module assigned to an open set is a \textbf{section} over that
open set. A nullary operation is a map $\mathcal{O}_T\to E_t$, which specifies a
single global section over $T$ as the image of $1$.
\end{definition}

\subsection*{Equations for realizations with a chosen basis}

Once a basis is chosen, each primitive operation is represented by an array of
coefficients. A Law asserting equality of two maps built from compositions and
tensor products of operations becomes polynomial equations setting the
differences of corresponding components to zero. The polynomial terms used here
are built from typed variables, primitive operations, designated sections, sums,
and $k$-scalar multiples, without writing basis-dependent coordinates directly
into the formula. Repeated variables are permitted; in that case, we require the
equation to hold on all sections over every open set after arbitrary base
change. Expanding in formal indeterminates for the input coordinates and setting
the coefficient of every monomial to zero captures this condition: sufficiency
follows by substitution, and necessity follows by enlarging the coefficient ring
to a polynomial ring and substituting the formal indeterminates themselves.

Write $\mathbf{n}=(n_s)_s$ for the tuple of ranks. Assign an independent
indeterminate to each coefficient of each primitive operation, and let
$P_{\mathbf{n}}$ be the resulting polynomial ring over $k$. Let
$K_{\mathbf{n}}\subseteq P_{\mathbf{n}}$ be the ideal generated by all
coefficients of the residuals (in the formal input indeterminates) across all
Laws and all output components. Then
\[
X_{\mathbf{n}}=\mathrm{Spec}(P_{\mathbf{n}}/K_{\mathbf{n}})
\]
represents realizations equipped with a basis: specifying the coefficients
uniquely determines a morphism from $P_{\mathbf{n}}$, and the preceding
computation gives the exact condition for it to factor through the quotient.

\subsection*{Realizations with specified generators}

A global basis need not exist over all of $T$. Instead, for each sort $s$, we
designate $m_s$ named sections and require that locally every section be a
linear combination of them; this is equivalent to giving a surjection
$\mathcal{O}_T^{m_s}\twoheadrightarrow E_s$. Under a local identification
$E_s\simeq\mathcal{O}_T^{n_s}$, this surjection is represented by an
$n_s\times m_s$ matrix whose columns are the coordinates of the generators. A
specified subset of $n_s$ generators forms a basis precisely on the locus where
the corresponding $n_s\times n_s$ minor is invertible. Changing the local basis
merely multiplies this minor by the invertible determinant of the change-of-basis
matrix, so this locus is a well-defined open subset of $T$ independent of the
local basis. On it, we fix the chosen generators as the standard basis and write
out the coordinates of the remaining generators and the operation coefficients;
we call this local coordinate presentation a \textbf{chart}.

\begin{proposition}[Representability of realizations with generators]\label{prop:1.10}
Fix the rank and the number of generators for each sort. Identifying
realizations by isomorphisms that carry each named generator to the generator of
the same name, the family of isomorphism classes is represented by the scheme
obtained by gluing the charts above.
\end{proposition}

\begin{proof}
We first cover $T$ by loci where bases exist. At each point, pass to the residue
field (the quotient of the local ring by its maximal ideal). The images of the
generators span this vector space, so a basis can be chosen among them; the
corresponding minor is invertible on a neighborhood of the point. Because there
are finitely many sorts, open sets on which bases are simultaneously determined
for all sorts cover $T$. On a chart for a fixed choice, the coordinates are the
operation coefficients and the coordinates of the remaining generators, with the
chosen generators set to the standard basis and the Law equations imposed.

\textbf{Coordinate changes on overlaps.} On the overlap of two charts, the
matrix expressing the second basis in terms of the first is invertible. The
entries of its inverse lie in the localization inverting its determinant, so
change of basis yields an isomorphism of the overlap. The cocycle condition on
triple overlaps follows from associativity of matrix multiplication, so the
charts glue to a single scheme. Gluing the free modules, operations, and
generators on each chart by the same transition matrices produces a universal
realization.

\textbf{Correspondence between realizations and morphisms.} Any realization with
generators uniquely determines a morphism to each chart on the open set where
the corresponding generators form a basis. These morphisms commute with the
basis-change isomorphisms on overlaps, and hence glue to a single morphism into
the glued scheme. Conversely, pulling back the universal realization along this
morphism recovers the original realization; because a map preserving all
generators is determined by its values on them, the comparison isomorphism is
unique.
\end{proof}

\section{Gluing without forgetting isomorphisms --- Descent of realizations and quotient stacks}\label{sec:1.7}

The comparison isomorphism in Proposition~\ref{prop:1.10} was unique because the
image of every generator was prescribed. To compare realizations independently of
generator names or basis choices, we now drop the specified generators. A
realization may then admit nontrivial automorphisms (isomorphisms to itself other
than the identity). Consequently, knowing that two local realizations are
isomorphic no longer determines \emph{which} isomorphism identifies them. Rather
than collapsing to isomorphism classes, we record the isomorphisms themselves
alongside the local realizations and ask when they glue to a global realization.
This is why we pass from schemes to stacks.

\subsection*{Gluing realizations and isomorphisms}

A category in which every morphism is invertible is called a \textbf{groupoid}.
Let $\mathcal{M}(T)$ denote the groupoid whose objects are realizations over $T$
and whose morphisms are module isomorphisms preserving the operations (we keep
the semantic category, which also contains non-invertible structure-preserving
morphisms, for comparing realizations).

Realizations and isomorphisms pull back along scheme morphisms $T'\to T$, with
canonical coherence isomorphisms for identities and composition. For a cover
$(T_i\to T)_i$, the overlap of two pieces is their intersection for an open
cover, and in general the fiber product $T_i\times_T T_j$, with projections
$p_1,p_2$ to the two pieces (a morphism into $T_i\times_T T_j$ is a pair of
morphisms into $T_i$ and $T_j$ whose compositions to $T$ agree). Because Zariski
open covers do not always suffice to trivialize structures locally, we use fppf
covers---families of flat, locally finitely presented morphisms whose images
cover $T$ (flatness means base change preserves injections of modules locally;
local finite presentation means the ring extension is locally described by
finitely many generators and relations).

\begin{definition}[Stack]\label{def:1.11}
A family of groupoids equipped with coherent pullbacks is called a
\textbf{stack} (for the fppf topology) if, for every fppf cover
$(T_i\to T)_i$, the following two conditions hold:
\begin{enumerate}
\item \textbf{Gluing of isomorphisms.} Given isomorphisms between the pullbacks
  of two objects to each $T_i$ that agree on all overlaps, there is a
  unique global isomorphism restricting to them.
\item \textbf{Gluing of objects.} Given an object $A_i$ on each $T_i$ and
  isomorphisms $\phi_{ij}:p_2^*A_j\to p_1^*A_i$ on overlaps such that the
  pullback of $\phi_{ii}$ to the diagonal is the identity and
  $\phi_{ij}\circ\phi_{jk}=\phi_{ik}$ after pulling back to triple overlaps,
  there exists a global object whose local presentations recover
  $(A_i,\phi_{ij})$.
\end{enumerate}
\end{definition}

Local realizations together with overlap isomorphisms satisfying the diagonal
and triple-overlap conditions are called \textbf{descent data}, and descent data
arising from a global realization are called \textbf{effective}. Condition~2
asserts that all descent data are effective; Condition~1 ensures that the
comparison isomorphism between any two global realizations matching the given
local data is unique.

For the finite locally free modules and operations of \S\ref{sec:1.6},
faithfully flat descent for modules and linear maps (the standard theorem that
descent data over fppf covers are always effective~\cite{Stacks}) applies: we
glue each module first, then glue the operations as linear maps out of tensor
products. Vanishing of the Law residuals can be checked after pulling back to
the cover, and inverse morphisms glue in the same way, verifying that the glued
morphism is an isomorphism. Thus realizations and isomorphisms satisfy both
conditions. Whereas \S\ref{sec:1.3} partitioned declarations and required
equality on overlaps, here we partition the coefficient space and glue along
specified isomorphisms on overlaps.

\subsection*{Quotient by change of basis}

Return to the scheme $X_{\mathbf{n}}$ of realizations with a chosen basis,
assuming now that operations and Laws do not depend on named generators. Let
$G=\prod_s\mathrm{GL}_{n_s,k}$ be the group of invertible basis changes
($n_s\times n_s$ invertible matrices for each sort). Changing the basis by
$g=(g_s)_s$ transforms the operation coefficients as
\[
(\mu\cdot g)_e
=g_t^{-1}\mu_e(g_{s_1}\otimes\cdots\otimes g_{s_d}),
\]
transporting inputs to the old coordinates, applying the operation, and moving
the output back to the new coordinates. In the terms of \S\ref{sec:1.6},
intermediate basis changes and their inverses cancel along compositions; writing
$g_{\mathrm{in}}$ and $g_{\mathrm{out}}$ for the input and output
transformations, each residual transforms as
$r'(x)=g_{\mathrm{out}}^{-1}r(g_{\mathrm{in}}x)$. Thus all coefficients vanish
after transformation if and only if they vanished before. Two successive basis
changes compose by matrix multiplication, defining a right action of $G$ on
$X_{\mathbf{n}}$.

\begin{proposition}[Quotient-stack presentation of realizations]\label{prop:1.12}
For finite locally free realizations of Definition~\ref{def:1.9} with fixed
ranks $\mathbf{n}$ and operations and Laws independent of named generators,
the stack $\mathcal{M}$ of realizations without specified generators is
equivalent to the quotient stack
\[
\mathcal{M}\simeq[X_{\mathbf{n}}/G].
\]
An object of the \textbf{quotient stack} $[X_{\mathbf{n}}/G]$ over $T$ is a
pair consisting of a right $G$-torsor $P\to T$ and a $G$-equivariant morphism
$P\to X_{\mathbf{n}}$ (a torsor is a space that, locally over an fppf cover
$T'\to T$, becomes isomorphic to $T'\times_k G$ together with its right action:
any two bases on the same open set are linked by a unique basis change). Morphisms
are isomorphisms of $G$-torsors over $T$ commuting with the map to
$X_{\mathbf{n}}$.
\end{proposition}

\begin{proof}[Sketch of proof]
From a realization over $T$, form the space $P$ of all choices of bases for all
sorts. Once one local basis is chosen, all others are uniquely parameterized by
invertible matrices, so $P$ is a $G$-torsor. Reading off the operation
coefficients in each basis gives a morphism $P\to X_{\mathbf{n}}$, which is
$G$-equivariant by the basis-change formula above.

Conversely, choosing local sections of a torsor and reading their images in
$X_{\mathbf{n}}$ places free modules and operations on each piece of a
cover. The transition matrices between local sections satisfy the cocycle
condition on triple overlaps, and equivariance ensures that the induced module
isomorphisms preserve the operations; descent therefore produces a global
realization. Isomorphisms of realizations send bases to bases and induce torsor
isomorphisms, while torsor isomorphisms induce local linear isomorphisms that
glue uniquely. Both constructions are mutually inverse locally where bases
exist, and the comparison isomorphisms glue globally.
\end{proof}

Pulling back $X_{\mathbf{n}}\to\mathcal{M}$ along a realization over $T$
yields its space of bases. Locally this is a product of spaces of invertible
matrices---an open subset of affine space where a product of determinants is
inverted---and is therefore smooth and surjective over $T$. Moreover,
isomorphisms between two realizations are cut out inside the space of sortwise
linear isomorphisms by the polynomial equations of operation preservation; since
this presentation commutes with basis change, the space of isomorphisms is
represented by a scheme over $T$. Thus the diagonal of $\mathcal{M}$ is
representable (pullbacks from any scheme are schemes; \S\ref{sec:1.8}), and
$\mathcal{M}$ admits a smooth surjection from $X_{\mathbf{n}}$ (an
\emph{atlas}). By these two properties, $\mathcal{M}$ is an \textbf{algebraic
stack}.

\section{Measuring quantities over varying structures --- Quantities on a stack and relative Spec}\label{sec:1.8}

Section~\ref{sec:1.5} built the scheme of quantities over a fixed structure, and
\S\ref{sec:1.7} assembled families of structures and their isomorphisms into a
stack. We now merge the two threads to construct, over a stack of structures,
the space representing all quantities satisfying the Laws over each structure.

In \S\ref{sec:1.5} the domains of quantities were fixed, so each input received
a coordinate directly. When the structure itself varies, inputs passed to
quantities also transport along structural isomorphisms. We therefore form the
coordinate ring of quantities for each structure and track how structural
isomorphisms induce isomorphisms between these coordinate rings.

\subsection*{Structures and input types of quantities}

Let $\mathcal{B}$ be an fppf stack of structures (prior to adding quantities)
admitting a representable fppf surjection $X\to\mathcal{B}$ from a scheme $X$;
\emph{representable} means that the fiber product with any morphism
$\xi:T\to\mathcal{B}$ from a scheme $T$ is a scheme. The atlas of
Proposition~\ref{prop:1.12} satisfies this condition.

A morphism $\xi:T\to\mathcal{B}$ specifies a structure over $T$. From this
structure we construct a quasi-coherent module $Q_\xi$ representing the inputs
of quantities (a quasi-coherent module is a sheaf of modules described on each
affine open by a module over the coordinate ring, with restriction to basic
opens given by localization). Input types of quantities are built from the
modules of the structure, the structure sheaf, and free modules with sets as
bases, using direct sums and finite tensor products. When sets are used, we
restrict to those pulled back with the structure so that after refining the
cover the set, primitive maps, and Law inputs become constant.

Inputs of multiple quantities are combined by direct sum. To fold linear
relations that must always hold among quantities directly into a quotient
module, we specify a linear map $d_\xi:P_{1,\xi}\to P_{0,\xi}$ between input
types and require a linear map $P_{0,\xi}\to\mathcal{O}_T$ representing a
quantity to vanish on the image of $d_\xi$. Assuming $d_\xi$ is built from
primitive operations and commutes with structural isomorphisms and base change,
specifying a quantity is equivalent to giving a linear map out of the cokernel
\[
Q_\xi=\mathrm{coker}\,d_\xi=P_{0,\xi}/\mathrm{im}\,d_\xi,
\qquad \lambda:Q_\xi\longrightarrow\mathcal{O}_T.
\]
Cokernels commute with base change. A structural isomorphism $h:\xi\to\xi'$
preserves the relations and therefore descends to an isomorphism
$h_Q:Q_\xi\to Q_{\xi'}$; the condition that $h$ also preserves quantities is
$\lambda=\lambda'\circ h_Q$.

\subsection*{Universal quantities and residual ideals}

Over an affine scheme $T=\mathrm{Spec}\,R$, we denote a quasi-coherent module
and its corresponding $R$-module by the same symbol. The commutative $R$-algebra
generated by the elements of $Q_\xi$ subject to its addition and scalar
multiplication relations is the \textbf{symmetric algebra}
$A_\xi=\mathrm{Sym}_R\,Q_\xi$ (generalizing the polynomial ring by treating
elements of $Q_\xi$ as degree-1 variables). For any commutative $R$-algebra
$R'$, evaluating on generators yields a natural bijection
\[
\mathrm{Hom}_{R\text{-}\mathrm{Alg}}(A_\xi,R')
\ \cong\ \mathrm{Hom}_{R'}(Q_\xi\otimes_R R',R').
\]
The canonical map $Q_\xi\to A_\xi$ corresponding to the identity morphism is the
universal quantity.

Laws imposed on quantities are scalar-valued polynomial equations defined on
specified set inputs and module inputs. Terms passed to quantities are built
from variables, primitive maps of the structure, designated sections, and linear
expressions formed from them, transporting under structural isomorphisms and
base change. Equations are required to hold on all local inputs after arbitrary
base change.

Choose a generating family $(g_{ia})_{a\in H_i}$ for each module input, and for
each finite subset $F_i\subseteq H_i$ introduce independent formal
indeterminates $z_{ia}$ and set $v_i=\sum_{a\in F_i}z_{ia}g_{ia}$. Expand the
residual of a Law on the universal quantity at set input $\gamma$ and formal
module input $\mathbf{v}$ as
\[
\rho_{\ell,\xi}(\gamma,\mathbf{v})
=\sum_\nu c_{\ell,\gamma,\mathbf{F},\nu}\,z^\nu
\quad\in A_\xi[z_{ia}],
\]
where $\nu$ ranges over multi-indices of monomial exponents. Let $I_\xi$ be the
ideal generated by all coefficients $c_{\ell,\gamma,\mathbf{F},\nu}$ across
all Laws, inputs, and finite subsets. If an algebra morphism $A_\xi\to R'$
annihilates $I_\xi$, then since every local input is a finite linear combination
of generators, substitution shows that every Law holds; conversely, if every Law
holds after all base changes, evaluating on the formal input over $R'[z_{ia}]$
forces all coefficients to vanish. Hence the required coordinate ring is
$C_\xi=A_\xi/I_\xi$.

\subsection*{Descent of local presentations}

\begin{proposition}[Relative presentation of quantities]\label{prop:1.13}
Under the assumptions above, the coordinate rings obtained over affine pieces
determine a quasi-coherent algebra $\mathcal{C}$ on $\mathcal{B}$. The family of
structures equipped with quantities satisfying the Laws, together with the
morphism forgetting the quantities, is represented by
\[
\mathcal{L}=\mathrm{Spec}_{\mathcal{B}}\,\mathcal{C}
\longrightarrow\mathcal{B}.
\]
\end{proposition}

Here the \textbf{relative $\mathrm{Spec}$} of a quasi-coherent algebra on a
scheme $T$ is the scheme over $T$ obtained by taking the spectrum of the algebra
on each affine open and gluing along overlap isomorphisms. Over a stack
$\mathcal{B}$, it is characterized by pulling back along any morphism
$\xi:T\to\mathcal{B}$ from a scheme $T$ to the relative spectrum
$\mathrm{Spec}_T(\xi^*\mathcal{C})$, compatibly with further pullbacks.

\begin{proof}[Sketch of proof]
First, changing generating families expresses each formal input as a finite
linear combination of the new generators; each residual coefficient under the
substitution is a linear combination of the new residual coefficients, and doing
this in both directions shows that the two ideals coincide. For a structural
isomorphism $h$, $\mathrm{Sym}(h_Q)$ matches universal quantities and preserves
residuals on transported inputs, sending $I_\xi$ to $I_{\xi'}$ by the same
argument.

Next, under base change $R\to R'$, transporting generators shows that the same
polynomial coefficients generate the new residual ideal. Symmetric algebras
commute with base change, and for quotients we have
\[
C_\xi\otimes_R R'
\cong (A_\xi\otimes_R R')/
\mathrm{im}\bigl(I_\xi\otimes_R R'\to A_\xi\otimes_R R'\bigr),
\]
where taking the image on the right is necessary because tensoring the inclusion
map need not remain injective for a general base change.

Checking on generators shows that these comparison isomorphisms respect
identities and composition. The algebras on affine opens therefore glue to a
quasi-coherent algebra on $X$. Pulling back along the two projections from
$X\times_{\mathcal{B}}X$ gives an isomorphism satisfying the cocycle condition
on triple overlaps; faithfully flat descent for quasi-coherent algebras then
yields $\mathcal{C}$. For any $\xi:T\to\mathcal{B}$, the pullback is
\[
T\times_{\mathcal{B}}\mathcal{L}
\cong\mathrm{Spec}_T(\xi^*\mathcal{C}).
\]
Sections of the right-hand side over $T$ are locally algebra morphisms from
$C_\xi$ to the coefficient ring, which by the correspondence above biject with
quantities satisfying the Laws; since this bijection commutes with restriction,
it holds globally over $T$.
\end{proof}

When quantities are arbitrary functions on fixed sets with no separate linear
relations, as in \S\ref{sec:1.5}, $Q_\xi$ is the free module with basis indexed
by quantity-input pairs and its symmetric algebra is the polynomial ring in
those pairs, so the coordinate ring recovers $C_A$ from
Proposition~\ref{prop:1.8}. Thus the problem of choosing quantities can be
extracted over each structure while retaining structural isomorphisms. Chapters
\ref{chap:2} and \ref{chap:3} use the fixed-structure computations of
\S\ref{sec:1.5} and \S\ref{sec:1.9}, while \S\ref{sec:4.2} and \S\ref{sec:5.1}
use the isomorphism and gluing perspective of \S\S\ref{sec:1.6}--\ref{sec:1.8}
to treat identification of repair candidates and integration of local solutions.

\section{What an observation determines --- Observational sufficiency and repair selection}\label{sec:1.9}

We have constructed the family of realizations carrying structures and
quantities. Specifying an observation determines which realizations in this
family can be distinguished from one another. We first state when an observation
is invariant under replacing a realization by an isomorphic presentation, and
then examine which questions an observed value can answer.

\subsection*{Observing states and observing realizations}

A state observation on a realization $A$ is a map $o_A:X_t(A)\to O$ assigning an
observed value to each state of sort $t$. To obtain an observation of
realizations, we specify a typed finite sequence of operations $w:s\to t$ and an
evaluation (initial) state $a_A\in X_s(A)$ lying in the domain of $w_A$ for each
$A$, and read $o_A(w_A(a_A))$ from the resulting state. For every isomorphism
$h:A\to A'$, we require
\[
h_s(a_A)=a_{A'},\qquad o_{A'}\circ h_t=o_A.
\]
Applying Proposition~\ref{prop:1.4} to the operation sequence $w$ gives
\[
o_{A'}(w_{A'}(a_{A'}))
=o_{A'}(h_t(w_A(a_A)))=o_A(w_A(a_A)).
\]
Hence $A\mapsto o_A(w_A(a_A))$ is well-defined on isomorphism classes of
realizations. Simultaneous observations are combined by taking the product of
these maps. When evaluation states or observations require auxiliary data, those
data are included in the definition of realizations and their isomorphisms.

\subsection*{Deciding via observation fibers}

The next two propositions are stated purely in terms of sets and maps; the
preceding paragraph gave a sufficient condition for an observation to be
well-defined across presentations. Let $U$ be the set of realizations satisfying
known conditions (either isomorphism classes when isomorphic realizations are
not distinguished, or specific presentations when presentations are compared).
Let $Y$ be the set of observed values and $q:U\to Y$ the observation map. For an
observed value $b\in Y$, we call the set of compatible candidates
\[
U_b=q^{-1}(\{b\})=\{u\in U\mid q(u)=b\}
\]
the \textbf{observation fiber} over $b$. If $U_b$ is empty, no candidate
simultaneously satisfies the assumptions and yields $b$. When $U_b$ is nonempty,
if every candidate in $U_b$ gives the same answer to a question, then that
answer is determined without identifying a unique realization.

\begin{proposition}[Observational sufficiency]\label{prop:1.14}
Represent the desired answer by a function $f:U\to Z$. The following two
conditions are equivalent:
\begin{enumerate}
\item The observed value determines the answer: there exists a function
  $h:q(U)\to Z$ on the image $q(U)$ such that $f(u)=h(q(u))$ for all $u\in U$.
\item The function $f$ is constant on every observation fiber: $q(u)=q(u')$
  implies $f(u)=f(u')$.
\end{enumerate}
When these conditions hold, we say that $q$ is \textbf{sufficient} to determine
$f$, and $h$ is uniquely determined.
\end{proposition}

\begin{proof}
If such an $h$ exists, any two elements with the same observed value give the
same answer. Conversely, if $f$ is constant on each fiber, define $h(b)$ to be
that common value; since every point in $q(U)$ has a nonempty fiber, $h$ is
uniquely determined.
\end{proof}

This proof produces a set-theoretic function; obtaining a factorization as a
morphism of schemes additionally requires regular formulas on local pieces and
agreement on overlaps.

Let $S\subseteq U$ be the subset satisfying the additional Laws. Applying
Proposition~\ref{prop:1.14} to the indicator function of $S$ shows that $q$
decides requirement satisfaction if and only if
\[
S=q^{-1}(q(S)).
\]
Indeed, the right-hand side is the union of all observation fibers meeting $S$,
so equality means that every fiber lies either entirely inside $S$ or entirely
outside $S$.

\subsection*{Existence of repairs and common selection}

An edit is an operation specifying which part of a realization to change and
how. Let $E$ be the set of permitted edits; each $e\in E$ has an applicability
domain $D_e\subseteq U$ and an application map $m_e:D_e\to U$. Letting $F$ be
the set of fixed parts that must not change and $\pi:U\to F$ the map extracting
the fixed part, we require $\pi(m_e(u))=\pi(u)$ for all $u\in D_e$. The set of
edits repairing $u$ is
\[
R(u)=\{e\in E\mid u\in D_e,\ m_e(u)\in S\}.
\]
To decide whether a realization is repairable, one applies
Proposition~\ref{prop:1.14} to the truth value of $R(u)\ne\varnothing$.

\begin{proposition}[Selection of a common repair]\label{prop:1.15}
Fix an observed value $b\in q(U)$. There exists a single edit valid for every
realization compatible with $b$ if and only if
\[
\bigcap_{u\in U_b}R(u)\ne\varnothing.
\]
\end{proposition}

\begin{proof}
An edit is applicable to every $u\in U_b$ and sends each into $S$ if and only if
it belongs to $R(u)$ for every $u\in U_b$.
\end{proof}

Here the difference in quantifier order appears starkly. Individual
repairability of every compatible candidate is
$\forall u\in U_b\,\exists e\in R(u)$, whereas prescribing a single edit from
the observed value alone requires $\exists e\in E\,\forall u\in U_b,\, e\in
R(u)$. The former allows choosing a different edit for each candidate; the
latter demands specifying one edit that works for all candidates before knowing
which one is present.

Chapter~\ref{chap:2} applies Proposition~\ref{prop:1.8} to the quantity
equations of a fixed structure and determines which solutions can be
implemented. It then uses Propositions~\ref{prop:1.14} and~\ref{prop:1.15} to
investigate the core of the development cycle---design search, Law verification,
repair selection, and separating-observation selection---on Geth withdrawal
processing using ArchSig.

\subsection*{Sources and Reproduction Materials}

The constructions in \S\S\ref{sec:1.1}--\ref{sec:1.8} formulate in this paper
the introduction of schemes and stacks onto the AAT foundation of \emph{Rising
Sea}~\cite{RisingSea}. The scope of Lean formalization and verification
procedures for each proposition are given in Appendix~\ref{app:A}.

%% file: figures/01-foundations.tex
% Chapter 1 at a glance.
% Redrawn in TikZ from ../../figures/01-foundations.svg.
\begin{tikzpicture}[
    x=1mm, y=1mm,
    arr/.style={-{Stealth[length=4.5pt]}, semithick, draw=black!65},
    line/.style={semithick, draw=black!65},
    hdrbox/.style={rounded corners=1.5mm, fill=cyan!40!black, draw=cyan!40!black},
    leftbox/.style={rounded corners=1.5mm, fill=teal!6, draw=teal!55!black!65, semithick},
    rightbox/.style={rounded corners=1.5mm, fill=black!4, draw=black!45, semithick},
    botbox/.style={rounded corners=1.5mm, fill=white, draw=cyan!40!black, semithick},
    sec/.style={font=\small\bfseries, text=cyan!45!black},
    secw/.style={font=\small\bfseries, text=teal!20!white},
    name/.style={font=\small\bfseries, text=black!88},
    body/.style={font=\small, text=black!82, align=center}
  ]
  % Top banner
  \draw[hdrbox] (0,72) rectangle (148,86);
  \node[secw] at (74,81.8) {\S\S\,1.1--1.2 $\cdot$ ATOMS AND LAWS};
  \node[font=\small\bfseries, text=white] at (74,76) {Which structures satisfy the required Laws?};

  % Subtitle
  \node[body] at (74,65.5) {\S\S\,1.3--1.4 $\cdot$ Comparing models and changing coefficients};

  % Branching arrows
  \draw[line] (74,62) -- (74,58.5);
  \draw[arr]  (74,58.5) -| (35.5,54);
  \draw[arr]  (74,58.5) -| (112.5,54);

  % Left branch: Fixed structure
  \draw[leftbox] (0,28) rectangle (71,54);
  \node[sec]  at (35.5,49.5) {\S\,1.5 $\cdot$ USED IN CHAPTER 2};
  \node[name] at (35.5,43.5) {Fixed structure};
  \node[body] at (35.5,34.8) {The values of quantities are coordinates\\on an affine scheme.};

  % Right branch: Varying structures
  \draw[rightbox] (77,28) rectangle (148,54);
  \node[sec]  at (112.5,49.5) {\S\S\,1.6--1.8};
  \node[name] at (112.5,43.5) {Varying structures};
  \node[body] at (112.5,34.8) {A stack records isomorphisms.\\Relative Spec adds quantities.};

  % Merging arrows
  \draw[line] (35.5,28)  |- (74,24);
  \draw[line] (112.5,28) |- (74,24);
  \draw[arr]  (74,24) -- (74,20);

  % Bottom box: Observation fibers
  \draw[botbox] (0,-10) rectangle (148,20);
  \node[sec]  at (74,15.8) {\S\,1.9 $\cdot$ OBSERVATION FIBERS};
  \node[body] at (74,10.5) {Group realizations that give the same observation.};
  \draw[black!25, semithick] (4,6.5) -- (144,6.5);
  \draw[black!25, semithick] (74,6.5) -- (74,-8);

  \node[name] at (37,1.8)  {Decision};
  \node[body] at (37,-4.2) {Is the answer constant on each fiber?};
  \node[name] at (111,1.8)  {Repair};
  \node[body] at (111,-4.2) {Does one edit work for the entire fiber?};
\end{tikzpicture}

%% file: 02-archsig.tex
\chapter{Computable Geometry --- ArchSig}\label{chap:2}

\section*{Overview of the Chapter}

We apply the fixed-structure quantity equations and observation-fiber criteria
from the SHIGURE framework of Chapter~\ref{chap:1} to real software. The subject
is the processing in Ethereum's execution client Geth that credits withdrawal
amounts to recipient account balances. In the experiment we intentionally remove
this credit loop and use ArchSig to compute the stages of the development cycle
outlined in the Introduction---Law verification (03), design and repair search
(01 and 03), and selection of separating observations (02)---on the same system
of equations. Restricting the candidate sites for the credit loop to three
locations yields two implementations that credit a positive withdrawal amount
($D>0$) once on the block-generation path and once on the replay path: placing
the credit inside the shared function \texttt{Finalize} called by both paths
(the $C$ design), or placing one credit immediately before that call on each
path (the $GV$ design). Both designs produce the same final balances, whereas
observing the balance upon entering the shared function separates them. In a
single-withdrawal experiment across all eight implementations obtained by
toggling the credit loop at the three sites, final balances on both paths
matched the model's predictions in every case.

\textbf{ArchSig} is a command-line tool that checks design rules against
software observation records to detect violations and compute repair candidates.
Its computational core, the \textbf{SHIGURE engine}, implements part of the
mathematical constructions of SHIGURE in Rust. In this chapter we fix the
candidate credit sites, treat the credit counts and balances as quantities,
solve the quantity equations (\S\ref{sec:1.5}) to obtain repair candidates, and
inspect observation fibers (\S\ref{sec:1.9}) to determine which balance reading
separates them.

\section{Withdrawal specification and the two execution paths}\label{sec:2.1}

To introduce withdrawals into Geth, at which stage of block processing should
the recipient's balance be updated? The withdrawal specification
EIP-4895~\cite{EIP4895} defines both the data included in each block and the
procedure for updating balances from it.

Once withdrawals are active, a block processed by Geth carries, in addition to
ordinary transactions, a list of withdrawals specifying recipients and amounts.
After executing all ordinary transactions, the execution client must add each
withdrawal's amount to the designated account. Amounts in the list are given in
Gwei, whereas account balances are in wei, with $1~\text{Gwei} = 10^9~\text{wei}$.

We call the path that constructs a block the \textbf{generation path} and the
path that re-executes a received block to recompute state the \textbf{replay
path}. In the version of Geth that introduced withdrawals (the \emph{introduction
version}), both paths invoke the same function \texttt{Finalize} after
processing transactions~\cite{GethIntro}; we refer to this function as the
\textbf{shared function}. We call the loop that iterates over the withdrawal
list, converts amounts, and credits each recipient's balance the \textbf{credit
loop}. In our experiment we restrict the candidate sites for the credit loop to
the three locations below.

\begin{xltabular}{\linewidth}{@{}p{0.10\linewidth}Lp{0.28\linewidth}@{}}
\toprule
Symbol & Credit site & Paths traversing this site \\
\midrule
\endhead
$C$ & Inside the shared function \texttt{Finalize}, before finalizing state & Generation, Replay \\
\addlinespace[3pt]
$G$ & On the generation path, immediately before calling the shared function & Generation \\
\addlinespace[3pt]
$V$ & On the replay path, immediately before calling the shared function & Replay \\
\bottomrule
\end{xltabular}

The introduction version places the credit loop only at $C$; we call this the
\textbf{$C$ design}. Removing this loop from the introduction version produces
the \textbf{no-credit version} used as the starting point for repair. Placing
the removed loop at both $G$ and $V$ produces the \textbf{$GV$ design}. None of
these versions alters the mechanism that passes the withdrawal list.

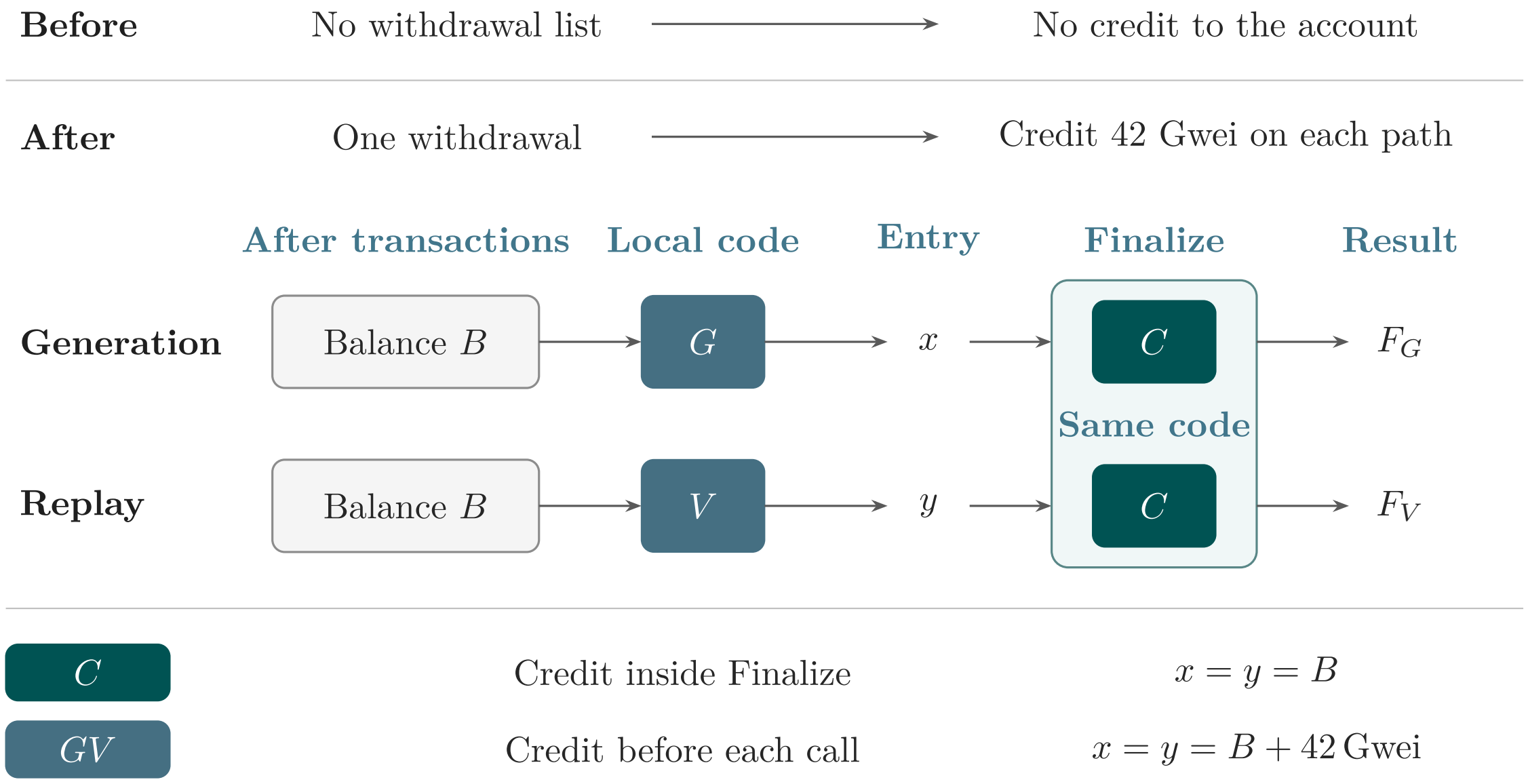
\begin{figure}[tbp]
\centering
\input{figures/01-withdrawals}
\caption{Where withdrawal amounts can be credited. Both copies start from the
same post-transaction balance. The legacy interface prior to withdrawals has no
withdrawal-list argument; $C$ in the extended interface of the introduction
version represents the shared code called by both paths (migration from the
legacy version is discussed in \S\ref{sec:2.6}).}
\label{fig:2.1}
\end{figure}

As shown in Figure~\ref{fig:2.1}, what the two paths share is the code of the
function. The test block contained no ordinary transactions and a single
withdrawal, and generation and replay were given independent copies of the same
initial state; hence in the $GV$ design each copy is credited once. With an
initial recipient balance of $7~\text{wei}$ and a withdrawal of
$42~\text{Gwei}$, the specification dictates a final balance of
$7+42\times 10^9=42{,}000{,}000{,}007~\text{wei}$. We call the balance upon
entering the shared function the \textbf{entry balance} and the balance upon
leaving it the \textbf{final balance}. The table below shows the measured values
on each path (all in wei).

\begin{xltabular}{\linewidth}{@{}Lrrrr@{}}
\toprule
Configuration & Entry (Gen.) & Entry (Replay) & Final (Gen.) & Final (Replay) \\
\midrule
\endhead
No credit & 7 & 7 & 7 & 7 \\
$C$ design & 7 & 7 & 42,000,000,007 & 42,000,000,007 \\
$GV$ design & 42,000,000,007 & 42,000,000,007 & 42,000,000,007 & 42,000,000,007 \\
\bottomrule
\end{xltabular}

Even in the no-credit version, the final balances of the two paths agree with
each other. Checking path-to-path agreement alone therefore cannot detect a
missing credit; comparison against the specification's expected value is
essential. Conversely, both the $C$ and $GV$ designs match the expected final
balance. Their difference appears in the entry balance: upon entering the shared
function, the $C$ design has not yet credited the withdrawal, whereas the $GV$
design has already done so.

\section{Realization space and observation fibers of credit placement}\label{sec:2.2}

How far do measured final balances narrow down the credit placement? Here we
treat the placement as unknown and derive by equations the values each candidate
must return. Grouping candidates that return the same observation yields the
observation fibers of \S\ref{sec:1.9}.

Fix one post-activation block and one recipient. Let $B$ be the balance
immediately after executing all ordinary transactions, and let $D$ be the total
withdrawal amount to this recipient, both in wei and shared by both paths. At
each site we allow either placing one credit loop or placing none, writing
$(c,g,v)$ for $(C,G,V)$ with $1$ for present and $0$ for absent. We assume each
loop processes the entire list once, with no other balance changes or overflows
during this stage.

Writing $x,y$ for the entry balances and $F_G,F_V$ for the final balances on the
generation and replay paths respectively, execution order yields
\[
\begin{aligned}
x &= B+gD, & F_G &= x+cD,\\
y &= B+vD, & F_V &= y+cD.
\end{aligned}
\]
The left equation in each row gives the entry balance and the right gives the
final balance. Because both paths call the same shared function, the same
coefficient $c$ appears in both right-hand equations.

We take these four processing-order equations as the mandatory Laws. Once the
placement is fixed, all four balances are uniquely determined, so we may
identify the set of realizations with $U=\{0,1\}^3$. The no-credit placement
$(0,0,0)$ satisfies all four equations; diagnosing missing credits requires
retaining it in the candidate space.

We then impose as an additional Law that both final balances equal the required
value $B+D$. The requirement-satisfying subset is
\[
S=\{u\in U\mid F_G(u)=F_V(u)=B+D\}.
\]
When $D>0$, subtracting $B$ and dividing by $D$ on both paths gives
\[
c+g=1,\qquad c+v=1.
\]
If $c=1$ then $g=v=0$; if $c=0$ then $g=v=1$; and both satisfy the equations.
These two points correspond to the $C$ and $GV$ designs of \S\ref{sec:2.1}.
When $D=0$, all eight placements in $U$ satisfy the requirement---for instance
on an empty withdrawal list, or when withdrawals exist only for other accounts
so that this recipient's total is $0$, making a missing credit undetectable from
this account's balance.

\subsection*{Rational solutions versus implementable placements}

Although each coefficient is $0$ or $1$ in the implementation, to work inside
the polynomial-equation framework of \S\ref{sec:1.5} (ArchSig's computation
engine), our ArchSig inputs in this chapter declare the three coefficients as
rational numbers. For fixed $B,D$, the residuals of the four equations and the
additional Law are polynomials over $\mathbb{Q}$. Assume $D>0$. Following
Proposition~\ref{prop:1.8}, we quotient the polynomial ring by the ideal of
residuals. Eliminating the entry and final balances via the four equations
leaves $D(c+g-1)=0$ and $D(c+v-1)=0$; since $D$ is invertible in $\mathbb{Q}$,
we divide by $D$ and obtain the coordinate ring of requirement-satisfying
quantities:
\[
\mathbb{Q}[c,g,v]/(c+g-1,\ c+v-1)\ \cong\ \mathbb{Q}[c],
\]
via the substitution $g=v=1-c$. Over $\mathbb{Q}$ the solutions form a line,
including points such as $c=g=v=1/2$. On this line, only the two points
corresponding to the $C$ and $GV$ designs can be implemented by presence or
absence of loops. Fixing $C$ to have no credit corresponds to imposing $c=0$ on
this line.

\subsection*{What observations determine}

Restricting again to $U=\{0,1\}^3$ with $D>0$, observe the pair of final
balances $q(u)=(F_G(u),F_V(u))$. The observation fiber over the expected pair
$b_*=(B+D,B+D)$ is
\[
U_{b_*}=q^{-1}(\{b_*\})=S=\{(1,0,0),(0,1,1)\}.
\]
Requirement satisfaction is decided on every fiber simply by comparing the
observed pair to $b_*$. On $U_{b_*}$, however, $c$ takes both values $1$ and
$0$. By Proposition~\ref{prop:1.14}, the pair of final balances is sufficient to
decide requirement satisfaction, yet insufficient to decide whether $C$ contains
a credit loop.

Next, discard the numerical values of the two final balances and observe only
whether they agree. Both the no-credit placement $u_0=(0,0,0)$ and the
all-three-sites placement $u_3=(1,1,1)$ return the observation ``agree,'' yet
$u_0$ omits the credit on both paths while $u_3$ double-credits both paths.

Allow three edit actions per site---add a loop, remove a loop, or keep
unchanged---forbidding addition where a loop is already present and removal
where none is present. Then $u_0$ is repaired by adding a loop at $C$, and $u_3$
by removing the loop at $C$. However, $u_0$ has no site eligible for removal and
$u_3$ has no site eligible for addition, so the only edit simultaneously
applicable to both is keeping all three sites unchanged, which repairs neither.
Hence $R(u_0)\cap R(u_3)=\varnothing$ in the notation of \S\ref{sec:1.9}. By
Proposition~\ref{prop:1.15}, the observation ``agree'' alone cannot select a
single repair valid for all compatible candidates.

\section{Quantity declarations, observation records, and check rules}\label{sec:2.3}

We now reverse the direction of computation: from the code-verified placement
and measured entry balances, we predict the final balances and compare them
against the requirement, reserving the measured final balances for a posteriori
verification.

To ArchSig v0.6.0~\cite{ArchSig060} we supplied three files: \textbf{Atom
definitions} declaring what is observed and at which sorts, an \textbf{ArchMap}
recording observed facts, and a \textbf{Law file} specifying the check rules and
permitted changes. In addition to individual Laws in the sense of
Definition~\ref{def:1.2}, the Law file records which quantities may be modified
during repair and their edit costs.

\subsection*{Atom definitions and ArchMap}

In the Atom definitions we declared the sorts \texttt{Posting} (shared
function), \texttt{Build} (generation path), and \texttt{Replay} (replay path),
with all observed quantities typed as rational numbers. The ArchMap records each
object's sort, quantity values, and provenance, attaching source locations to
values read from code. Each computation targets one block and one recipient,
with one object per sort. The table below lists the inputs used for the
no-credit version of \S\ref{sec:2.1}.

\begin{xltabular}{\linewidth}{@{}p{0.20\linewidth}Lp{0.16\linewidth}p{0.24\linewidth}@{}}
\toprule
Subject & Declared quantity & Recorded value & Provenance \\
\midrule
\endhead
Shared function & Credit-loop count $c$ & 0 & Shared-function code \\
\addlinespace[3pt]
Gen.\ / Replay paths & Pre-call credit-loop counts $g,v$ & 0 each & Respective caller code \\
\addlinespace[3pt]
Shared function & Total withdrawal to recipient (unconverted) & 42 Gwei & Block withdrawal list \\
\addlinespace[3pt]
Gen.\ / Replay paths & Post-transaction balance $B$ & 7 wei each & Execution record \\
\addlinespace[3pt]
Gen.\ / Replay paths & Entry balances $x,y$ & 7 wei each & Execution record \\
\bottomrule
\end{xltabular}

ArchMap distinguishes automatically extracted observation facts from candidate
values transcribed from logs or records and adopted by the user. Here the three
coefficients were recorded as static-analysis observation facts from code, while
the withdrawal amount and balances were recorded as candidate values from the
withdrawal list and execution logs and adopted (the 42~Gwei total is multiplied
by $10^9$ inside the Laws to obtain $D$ in wei). Final balances are excluded
from the ArchMap.

\subsection*{Laws and residuals}

Does the measured entry balance match the entry balance predicted from the
credit placement? And does the final balance predicted by adding the shared
function's effect to the measured entry balance match the required final
balance? We check both on each path. Following \S\ref{sec:1.2}, subtracting
right-hand sides from left-hand sides yields the entry residuals ($\mathrm{in}$)
and final residuals ($\mathrm{out}$):
\[
\begin{aligned}
\rho_{G,\mathrm{in}} &= x-(B+gD), &
\rho_{G,\mathrm{out}} &= (x+cD)-(B+D),\\
\rho_{V,\mathrm{in}} &= y-(B+vD), &
\rho_{V,\mathrm{out}} &= (y+cD)-(B+D).
\end{aligned}
\]
In Definition~\ref{def:1.2}, the generation-path Law has variable context
$(b:\mathrm{Build},p:\mathrm{Posting})$, input condition $\top$, and
satisfaction condition $\rho_{G,\mathrm{in}}=0\land\rho_{G,\mathrm{out}}=0$;
the replay-path Law has variable context
$(r:\mathrm{Replay},p:\mathrm{Posting})$ sharing the same object $p$, input
condition $\top$, and satisfaction condition
$\rho_{V,\mathrm{in}}=0\land\rho_{V,\mathrm{out}}=0$.

Note the switch in roles between mandatory and additional Laws from
\S\ref{sec:2.2} to \S\ref{sec:2.3}. In \S\ref{sec:2.2}, to place all eight
configurations (including missing credits) in the comparison space $U$, only the
four processing-order equations were mandatory Laws, while $F_G=F_V=B+D$ was an
additional Law carving out $S$. In the ArchSig inputs of \S\ref{sec:2.3}, by
contrast, the required value $B+D$ is substituted directly into the final
balance equations, and all four residuals
$\rho_{G,\mathrm{in}},\rho_{G,\mathrm{out}},\rho_{V,\mathrm{in}},\rho_{V,\mathrm{out}}=0$
are supplied together as the post-repair mandatory Laws: diagnosis checks
whether the observation record satisfies them, and repair searches for a
placement that does.

\subsection*{Permitted change scopes}

During repair, the withdrawal amount and post-transaction balance are held
fixed. We compare two settings: allowing changes at all three sites, versus
keeping $C$ fixed at no credit and allowing changes only at $G$ and $V$. In both
settings, $x$ and $y$ are recomputed according to the modified placement---if a
credit is placed at $G$, then $x=B+D$, so freezing the pre-edit value $x=B$
would eliminate valid solutions whenever $D>0$. We therefore assign cost $1$ per
modified credit-loop coefficient and cost $0$ to recomputing the dependent entry
balances $x,y$. This cost counts modified sites and is not an estimate of
engineering time.

\section{Computing diagnosis, repair, and separation}\label{sec:2.4}

We first check the known placement, then vary the coefficients to find
requirement-satisfying placements, and finally determine how to separate the
remaining candidates when only the candidate set is known.

\subsection*{Diagnosing the missing credit}

In the no-credit version, $c=g=v=0$ and $x=y=B=7$. Substituting into the four
residuals of \S\ref{sec:2.3} gives zero entry residuals on both paths, while
the final residuals are
\[
\rho_{G,\mathrm{out}}=\rho_{V,\mathrm{out}}=-D=-42{,}000{,}000{,}000
\]
in wei. ArchSig reported two violations, one on the generation path and one on
the replay path. Because the two equations share the coefficient $c$, the number
of violations does not tell us how many sites must be changed.

\subsection*{Change scopes required for repair}

When credits are missing on both paths, which sites must be editable to enable a
repair? We call a set of sites where credit placement may be changed a
\textbf{change scope}; it is \textbf{inclusion-minimal} if a repair exists
within that scope but not within any proper subset. On this input, ArchSig
eliminates the entry balances from the equations and computes the
inclusion-minimal change scopes. In Chapter~\ref{chap:4} we call the underlying
repair theory \textbf{Ariadne}; here we compute the portion linking permitted
changes to repair feasibility.

Starting from the no-credit version, coefficients outside the change scope are
fixed to $0$. With $D>0$ known, setting the four residuals to zero gives a
linear system in $(c,g,v,x,y)$. Eliminating $x$ from the generation equations
and $y$ from the replay equations leaves $c+g=1$ and $c+v=1$ from
\S\ref{sec:2.2}. Satisfying the first equation requires editing at least one of
$C,G$; satisfying the second requires editing at least one of $C,V$. If $C$ is
editable, setting $c=1$ satisfies both; if $C$ is not editable, we must set
$g=v=1$, which satisfies both. Thus there are exactly two inclusion-minimal
change scopes, and each uniquely determines the coefficients and entry balances:

\begin{xltabular}{\linewidth}{@{}p{0.32\linewidth}p{0.24\linewidth}L@{}}
\toprule
Inclusion-minimal change scope & Coefficients $(c,g,v)$ & Recomputed entry balances $(x,y)$ (wei) \\
\midrule
\endhead
$\{C\}$ & $(1,0,0)$ & $(7,\ 7)$ \\
$\{G,V\}$ & $(0,1,1)$ & $(42{,}000{,}000{,}007,\ 42{,}000{,}000{,}007)$ \\
\bottomrule
\end{xltabular}

The eliminated equations above were derived on paper from the residuals of
\S\ref{sec:2.3}. ArchSig's computation record (its \textbf{certificate}) does
not print the eliminated equations directly, but records the number of
eliminated internal variables and the tuples of sites whose simultaneous
freezing prevents repair. On this input ArchSig eliminated two internal
variables and reported $\{C,G\}$ and $\{C,V\}$ as the unrepairable frozen sets,
matching our derivation; the recorded inclusion-minimal change scopes,
coefficients, and recomputed entry balances also matched the table above. Even
though coefficients are solved over $\mathbb{Q}$, both minimal scopes yield
$0/1$ coefficients and are therefore directly implementable as loop placements.

Allowing a site to be edited does not require changing it. When all three sites
are editable, the $C$ design changes only one coefficient. Under the unit costs
of \S\ref{sec:2.3}, cost equals the number of modified coefficients, so
minimizing cost retains only the $C$ design. By contrast, although the $GV$
design modifies two sites, neither $G$ nor $V$ can be dropped without losing
repairability, so $\{G,V\}$ is \textbf{inclusion-minimal}. Re-running ArchSig
with $C$ excluded from the change scope indeed returned the $GV$ design as the
unique solution. Retaining only minimum-cardinality edits would discard the
solution needed whenever the shared function cannot be modified.

\subsection*{Observations separating the two designs}

In diagnosis, the three coefficients read from code were known. Now suppose we
know only that the post-repair placement is either the $C$ design or the $GV$
design, with coefficients unknown. Given known $B$ and $D$, what additional
observation separates the two designs?

We restricted observable items to the two runtime entry balances $x,y$ and the
code-level shared-function coefficient $c$. In the ArchMap, the two remaining
candidates ($C$ and $GV$) were represented as separate hypotheses (branches),
each carrying values for the three items, with the target property being
``$C$ contains a credit loop'' ($c=1$). A single item separates the two designs
precisely when its values differ between them; from \S\ref{sec:2.2} we obtain:

\begin{xltabular}{\linewidth}{@{}Lrrr@{}}
\toprule
Observable item & $C$ design & $GV$ design & Condition for single-item separation \\
\midrule
\endhead
Generation entry balance $x$ & $B$ & $B+D$ & $D>0$ \\
Replay entry balance $y$ & $B$ & $B+D$ & $D>0$ \\
Shared-function coefficient $c$ & $1$ & $0$ & Always (independent of $D$) \\
\bottomrule
\end{xltabular}

The minimal separating observation sets returned by ArchSig were $\{x\}$,
$\{y\}$, and $\{c\}$ for the 42~Gwei withdrawal, and only $\{c\}$ for an empty
withdrawal list. Thus even without inspecting the source code, selecting a block
with a positive withdrawal total to the target recipient allows separating the
two designs by a single entry-balance measurement on either path.

\section{Scope of verdicts and evidence}\label{sec:2.5}

In \S\ref{sec:2.4} we computed diagnosis, repair, and separation. We now clarify
which exact proposition ArchSig evaluated as established or refuted in each
computation, and verify that solutions obtained after variable elimination
satisfy the original Laws.

For each input proposition, ArchSig returns \texttt{established},
\texttt{refuted}, or \texttt{undetermined}. The verdict \texttt{undetermined}
means no conclusion was reached under the given information and search bounds;
hitting a search limit does not prove nonexistence of a repair. Care is needed
in interpreting ``refuted'' in the table below. In particular, separation
involves two distinct computations:
\begin{itemize}
\item \textbf{First computation (common-property check).} Check whether all
  remaining candidates share the target property (here, ``$c=1$ in every
  candidate''). While both $C$ and $GV$ remain, $c=0$ in the $GV$ design, so
  this proposition is \texttt{refuted} (meaning $c=1$ cannot be asserted without
  further observation).
\item \textbf{Second computation (observation selection).} Triggered by that
  refutation, find which observable items separate the $C$ and $GV$ designs.
\end{itemize}

\begin{xltabular}{\linewidth}{@{}p{0.24\linewidth}p{0.34\linewidth}L@{}}
\toprule
Computation & Evaluated proposition & Verdict and basis \\
\midrule
\endhead
Diagnosis & The no-credit version satisfies both path Laws & Refuted: final-balance residuals are negative on both paths. \\
\addlinespace[3pt]
Repair & A placement satisfying both path Laws exists with $C$ fixed to no credit & Established: the $GV$ design satisfies the Laws. \\
\addlinespace[3pt]
Separation (common-property check) & Both candidates satisfy $c=1$ & Refuted: $c=0$ in the $GV$ design, so $c=1$ is not determined without further observation. \\
\bottomrule
\end{xltabular}

Comparing the counterexample ($GV$) and the $C$ design from the first
computation shows, as in the table of \S\ref{sec:2.4}, that for $D>0$ any of
$x,y,c$ takes distinct values on the two designs; hence the second computation
(observation selection) concludes that measuring any one of them determines
whether $c=1$.

\subsection*{Re-checking post-repair Laws}

Substituting the eliminated solutions back into the original four equations of
\S\ref{sec:2.3}: in the $C$ design, both entry balances are $B$ and predicted
final balances are $B+1\cdot D$; in the $GV$ design, both entry balances are
$B+D$ and predicted final balances are $(B+D)+0\cdot D$. All four residuals
vanish in both designs. ArchSig likewise re-checked the two inclusion-minimal repairs obtained
when all three sites are editable and the one repair obtained with $C$ fixed,
returning \texttt{established} for all three. All checks up to this point are
within the model; comparison with balances measured in modified Geth binaries is
performed in \S\ref{sec:2.6}.

In ArchSig v0.6.0 output, differences in numeric formatting of equal values
affected the reported cost field; we therefore counted modified sites directly
by comparing pre- and post-repair coefficient values (Appendix~\ref{app:B}).

\section{Verification against implementation and scope of validity}\label{sec:2.6}

\subsection*{All eight placements and measured values}

Do the equations of \S\ref{sec:2.2} accurately predict final balances for
placements other than the repair candidates? We built eight Geth variants by
independently toggling the credit loop from the introduction version at $C$,
$G$, and $V$, executed each in an in-memory test harness on the same single
withdrawal as in \S\ref{sec:2.1}, and measured the final balances excluded from
the ArchMap.

To compare missing credits and double credits, we define the \textbf{credit
multiplicity} on each path as the final-balance increment divided by $D$:
$(F_G-B)/D$ on generation and $(F_V-B)/D$ on replay. By \S\ref{sec:2.2}, the
predicted pair of credit multiplicities is $(c+g, c+v)$. Each pair in the table
below is ordered (generation, replay). The rightmost column reports the result
of Geth's built-in withdrawal test (\texttt{TestWithdrawals}) run separately on
each variant; we call such developer-provided tests \textbf{upstream tests}.

\begin{xltabular}{\linewidth}{@{}Lccc@{}}
\toprule
Credit sites & Predicted multiplicity & Measured multiplicity & Upstream test \\
\midrule
\endhead
None & $(0,0)$ & $(0,0)$ & Fail \\
$C$ & $(1,1)$ & $(1,1)$ & Pass \\
$G$ & $(1,0)$ & $(1,0)$ & Fail \\
$V$ & $(0,1)$ & $(0,1)$ & Fail \\
$G, V$ & $(1,1)$ & $(1,1)$ & Pass \\
$C, G$ & $(2,1)$ & $(2,1)$ & Fail \\
$C, V$ & $(1,2)$ & $(1,2)$ & Fail \\
$C, G, V$ & $(2,2)$ & $(2,2)$ & Fail \\
\bottomrule
\end{xltabular}

\textbf{Prediction agreement is distinct from specification compliance.}
Predicted and measured credit multiplicities agreed across all eight variants.
Four variants had equal multiplicities on both paths: $0\times$ with no credit,
$1\times$ for the $C$ and $GV$ designs, and $2\times$ with all three sites
active. Only the $C$ and $GV$ designs achieved the required $1\times$ on both
paths, and precisely these two passed the upstream test. For both designs, the recomputed entry balances of
\S\ref{sec:2.4} also matched the measurements of \S\ref{sec:2.1}.

These results show that which balance to observe depends on the purpose of the
test. Detecting missing or duplicate credits requires comparing each path's
final balance against the expected value from the specification. Distinguishing
at runtime which of the two passing designs is implemented requires measuring
the entry balance of the shared function for a recipient with positive total
withdrawal.

Across these eight variants, only the placement of the existing credit loop was
varied while withdrawal-list passing was kept fixed; recipient selection and
modifications to the loop body are outside the scope of this check. Moreover,
because ArchSig does not verify the correspondence between observation records
and source code in this workflow, we verified the code revisions and input file
hashes separately.

\subsection*{Connecting the nine questions}

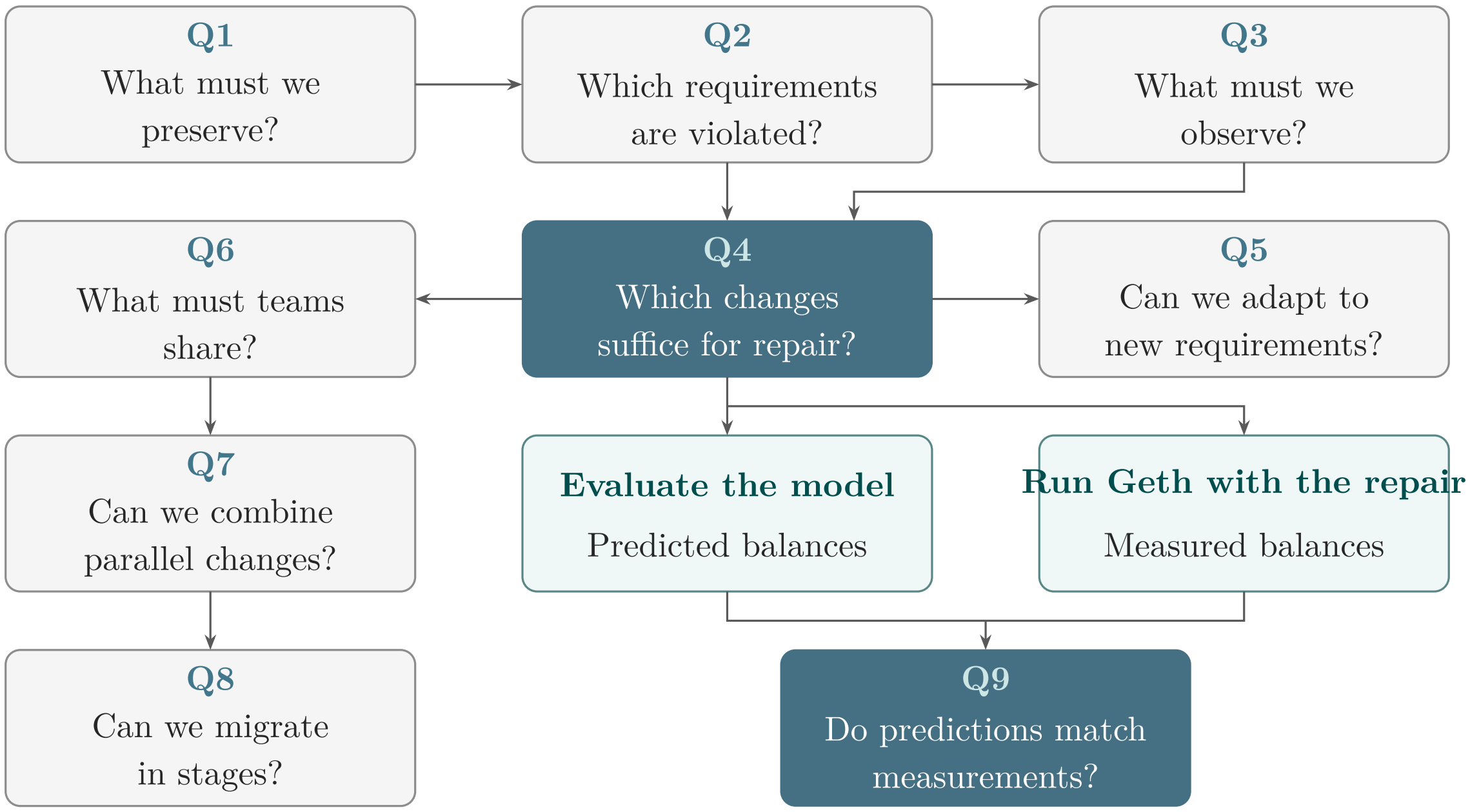
\begin{figure}[tbp]
\centering
\input{figures/02-questions}
\caption{Nine questions on software evolution. Along the two paths from Q4 to
Q9, model predictions for the same repair candidate are checked against balances
measured in Geth.}
\label{fig:2.2}
\end{figure}

Figure~\ref{fig:2.2} connects the nine developer questions from the
Introduction. The starting point is what to preserve when adding withdrawal
processing (Q1). In this chapter we formulated the requirement of crediting the
specified amount to the post-transaction balance, localized the violating paths
(Q2), found the observations separating the two designs (Q3), and determined the
change scopes enabling repair (Q4). Moving right from Q4 leads to future
requirements (Q5); moving left leads to division of labor, composition, and
staged migration (Q6--Q8). The two downward arrows represent two procedures for
computing balances from the same repair candidate: substituting the placement
into the equations to predict balances, versus executing Geth with that
placement to measure them. Checking their agreement is Q9.

Following an arrow in Figure~\ref{fig:2.2}, the answer to one question does not
always uniquely determine the next. A placement uniquely determines balances,
whereas inferring a placement from observed balances retains the entire
observation fiber. The table below summarizes what information carries over at
each transition and what additional conditions must be supplied.

\begin{xltabular}{\linewidth}{@{}p{0.18\linewidth}p{0.36\linewidth}L@{}}
\toprule
Transition & Information carried over & Additional information or conditions required \\
\midrule
\endhead
Q1 $\to$ Q2 & Post-transaction balance and properties preserved by prior processing & Withdrawal-list input format and per-recipient balance requirement \\
\addlinespace[3pt]
Q2 $\to$ Q3 & Pairs of candidates with the same observed value but different verdicts & Observable items and test inputs capable of separating those pairs \\
\addlinespace[3pt]
Q2, Q3 $\to$ Q4 & Requirement-satisfying placements and pre-repair placements compatible with observations & Permitted edits, frozen sites, and whether one edit must apply to all candidates \\
\addlinespace[3pt]
Q4 $\to$ Q5 & Repair candidate and the equations it satisfies & How requirements change and which coefficients may be adjusted \\
\addlinespace[3pt]
Q4 $\to$ Q6 & Maps extracting each team's quantities from a repair candidate & Quantities shared between teams and the agreement condition on their values \\
\addlinespace[3pt]
Q6 $\to$ Q7 & Each team's repair and the shared quantity values & Rules for combining edits against a common base version and post-merge requirements \\
\addlinespace[3pt]
Q7 $\to$ Q8 & Combined edit and operations preserved during migration & Per-version input formats, activation time, and permitted intermediate stages \\
\addlinespace[3pt]
Q4 $\to$ Q9 & Balances predicted from the repair candidate & Code implementing the candidate, identical test input, and measured balances \\
\bottomrule
\end{xltabular}

Below we derive on paper, from the same equations, conditions for handling
future requirement changes (Q5) and for dividing work across teams (Q6).

\textbf{How far can changing requirements be accommodated (Q5)?} Suppose a
future specification change calls for slightly shifting the credit
multiplicities on generation and replay in rational directions $r$ and $s$,
moving $(c+g,c+v)$ to $(1+\varepsilon r, 1+\varepsilon s)$ over the ring of dual
numbers over $\mathbb{Q}$ (\S\ref{sec:1.5}) for $D>0$ around either the $C$ or
$GV$ design. Adding first-order variations $\varepsilon w_C, \varepsilon w_G,
\varepsilon w_V$ to the coefficients yields
\[
w_C+w_G=r,\qquad w_C+w_V=s.
\]
Adjusting $C$ alone ($w_G=w_V=0$) is possible if and only if $r=s$, reducing the
system to $w_C=r=s$. Thus modifying only the shared function $C$ accommodates
only equal proportional changes on both paths; differing changes on the two
paths force edits to $G$ or $V$. This characterizes first-order rational
deformability; reachability under discrete $0/1$ loop placements and actual
implementation behavior are examined separately in Chapters~\ref{chap:4}
and~\ref{chap:7}.

\textbf{What must teams share when dividing work (Q6)?} Suppose the generation
team chooses $(c,g)$ with $c+g=1$ and the replay team chooses $(c',v)$ with
$c'+v=1$. If $c=c'$, the two local choices assemble into a single global design
$(c,g,v)$; conversely, projecting any global design onto the two paths forces
their shared-function coefficients to agree. Whether the two teams' designs
integrate therefore depends on sharing and matching the shared-function
coefficient $c$. Sharing only final balances fails to detect a mismatch when
one team assumes the $C$ design and the other assumes the $GV$ design.

Combining divided edits (Q7) further requires knowing where each team modified
the common base version. Staged migration (Q8) further requires distinguishing
which inputs each version accepts: immediately prior to EIP-4895, Geth's shared
function did not take a withdrawal-list argument~\cite{GethPre}, so that legacy
version cannot be fed the same input as our experimental no-credit version,
which accepts the list and omits only the credit loop.

\section{Summary of Part I}\label{sec:2.7}

Part~I has shown that three core questions---whether requirements are satisfied,
what must be observed to tell, and where to edit to restore satisfaction---can
be treated on the same family of realizations. Starting from Atoms and Laws,
Chapter~\ref{chap:1} represented the totality of quantities satisfying
polynomial equations over a fixed structure as an affine scheme, and constructed
a relative space of quantities over a stack recording structural isomorphisms
when the structure also varies. Chapter~\ref{chap:2} applied the fixed-structure
equations via ArchSig.

\textbf{Whether an observation suffices depends on what one wishes to decide.}
If every realization yielding the same observed value gives the same answer, the
observation alone determines that answer (Proposition~\ref{prop:1.14}). In Geth
withdrawal processing, given the post-transaction balance and total withdrawal,
comparing final balances on both paths against the expected value decided
whether the required amount was credited. Yet the passing $C$ and $GV$ designs
return identical final balances; for a recipient with positive total withdrawal,
their difference appears in the entry balance of the shared function.

\textbf{Individual repairability does not guarantee a common repair.} Selecting
one edit from an observed value alone requires an edit valid simultaneously for
every compatible realization (Proposition~\ref{prop:1.15}). Observing only that
the two paths' final balances agree leaves missing credits and double credits
indistinguishable; each is individually repairable, yet no permitted edit of
\S\ref{sec:2.2} repairs both. Even after missing credits are diagnosed, freezing
the shared function leaves only the $GV$ design editing both caller paths.

Thus, even when connecting design search (01), observation selection (02), and
Law verification and repair (03) on one family of Laws and one realization
space, one must explicitly track which candidates remain in the observation
fiber and which edits are permitted. In Part~II, using the introduction of
withdrawals in Geth as a unified stage, we trace the full development cycle end
to end---including specification changes (04) and the inverse problem of test
design (02)---and determine the exact conditions under which observations and
computations from one stage carry over to the next.

\subsection*{Sources and Reproduction Materials}

\begin{itemize}
\item Stokes and Ryan, EIP-4895~\cite{EIP4895} (version at introduction).
  Withdrawal units and post-transaction state updates follow the sections
  ``System-level operation'' and ``State transition.''
\item Ethereum, \texttt{go-ethereum}: the EIP-4895 introduction
  version~\cite{GethIntro} and the version immediately prior~\cite{GethPre}
  (\href{https://github.com/ethereum/go-ethereum/blob/2b57a27d9e2865d3a82ab8f57eb1d80e23e1cd3c/consensus/beacon/consensus.go\#L318-L330}{\texttt{consensus/\allowbreak{}beacon/\allowbreak{}consensus.go}, lines 318--330}).
  The generation path corresponds to \texttt{FinalizeAndAssemble}, the replay
  path to \texttt{StateProcessor.Process}, and the shared function to
  \texttt{Beacon.Finalize}.
\item ArchSig v0.6.0~\cite{ArchSig060}, built from the same source as the
  published release tag.
\end{itemize}

Experimental inputs, verdicts, and measurement tables are collected in
Appendix~\ref{app:B} (and in the repository companion record
\texttt{claims.md}); the execution environment and construction of the eight
Geth variants are detailed in \texttt{geth/reproduce.md} and
Appendix~\ref{app:B}.

%% file: figures/01-withdrawals.tex
% Where can the withdrawal be credited?
% Redrawn in TikZ from ../../figures/01-withdrawals.svg.
\begin{tikzpicture}[
    x=1mm, y=1mm,
    arr/.style={-{Stealth[length=4.5pt]}, semithick, draw=black!65},
    lane/.style={rounded corners=1.2mm, fill=black!4, draw=black!45, semithick},
    branch/.style={rounded corners=1.2mm, fill=cyan!40!black, draw=cyan!40!black},
    shared/.style={rounded corners=1.2mm, fill=teal!65!black, draw=teal!65!black},
    sharedwrap/.style={rounded corners=1.6mm, fill=teal!6, draw=teal!55!black!65, semithick},
    head/.style={font=\small\bfseries, text=black!88, anchor=west},
    tag/.style={font=\small\bfseries, text=cyan!45!black},
    site/.style={font=\small\bfseries, text=white},
    body/.style={font=\small, text=black!85}
  ]
  % Before / After summary
  \node[head] at (0,68) {Before};
  \node[body] at (44,68) {No withdrawal list};
  \draw[arr] (63,68) -- (91,68);
  \node[body] at (119,68) {No credit to the account};
  \draw[black!25] (0,62.5) -- (148,62.5);

  \node[head] at (0,57) {After};
  \node[body] at (44,57) {One withdrawal};
  \draw[arr] (63,57) -- (91,57);
  \node[body] at (119,57) {Credit 42 Gwei on each path};

  % Column tags
  \node[tag] at (39,47)  {After transactions};
  \node[tag] at (68,47)  {Local code};
  \node[tag] at (90,47)  {Entry};
  \node[tag] at (112,47) {Finalize};
  \node[tag] at (136,47) {Result};

  % Generation & Replay lanes
  \node[head] at (0,37) {Generation};
  \node[head] at (0,21) {Replay};

  \draw[lane] (26,32.5) rectangle (52,41.5);
  \draw[lane] (26,16.5) rectangle (52,25.5);
  \node[body] at (39,37) {Balance $B$};
  \node[body] at (39,21) {Balance $B$};

  \draw[arr] (52,37) -- (62,37);
  \draw[arr] (52,21) -- (62,21);

  \draw[branch] (62,32.5) rectangle (74,41.5);
  \draw[branch] (62,16.5) rectangle (74,25.5);
  \node[site] at (68,37) {$G$};
  \node[site] at (68,21) {$V$};

  \draw[arr] (74,37) -- (86,37);
  \draw[arr] (74,21) -- (86,21);

  \node[body] at (90,37) {$x$};
  \node[body] at (90,21) {$y$};

  \draw[arr] (94,37) -- (102,37);
  \draw[arr] (94,21) -- (102,21);

  % Shared Finalize block
  \draw[sharedwrap] (102,15) rectangle (122,43);
  \draw[shared] (106,33) rectangle (118,41);
  \draw[shared] (106,17) rectangle (118,25);
  \node[site] at (112,37) {$C$};
  \node[site] at (112,21) {$C$};
  \node[font=\small\bfseries, text=cyan!45!black] at (112,29) {Same code};

  \draw[arr] (122,37) -- (131,37);
  \draw[arr] (122,21) -- (131,21);

  \node[body] at (136,37) {$F_G$};
  \node[body] at (136,21) {$F_V$};

  % Bottom legend
  \draw[black!25] (0,11) -- (148,11);

  \draw[shared] (0,2) rectangle (16,7.5);
  \node[font=\small\bfseries, text=white] at (8,4.75) {$C$};
  \node[body] at (66,4.75)  {Credit inside Finalize};
  \node[body] at (122,4.75) {$x = y = B$};

  \draw[branch] (0,-5.5) rectangle (16,0);
  \node[font=\small\bfseries, text=white] at (8,-2.75) {$GV$};
  \node[body] at (66,-2.75)  {Credit before each call};
  \node[body] at (122,-2.75) {$x = y = B + 42$\,Gwei};
\end{tikzpicture}

%% file: figures/02-questions.tex
% Nine questions about software evolution.
% Redrawn in TikZ from ../../figures/02-questions.svg.
\begin{tikzpicture}[
    x=1mm, y=1mm,
    arr/.style={-{Stealth[length=4.5pt]}, semithick, draw=black!65},
    line/.style={semithick, draw=black!65},
    qbox/.style={rounded corners=1.5mm, fill=black!4, draw=black!45, semithick},
    fbox/.style={rounded corners=1.5mm, fill=cyan!40!black, draw=cyan!40!black},
    cbox/.style={rounded corners=1.5mm, fill=teal!6, draw=teal!55!black!65, semithick},
    qnum/.style={font=\small\bfseries, text=cyan!45!black},
    fnum/.style={font=\small\bfseries, text=teal!20!white},
    qtxt/.style={font=\small, text=black!85, align=center},
    ftxt/.style={font=\small, text=white, align=center},
    ctxt/.style={font=\small\bfseries, text=teal!60!black, align=center}
  ]
  % Row 1: Q1, Q2, Q3
  \draw[qbox] (0,66) rectangle (42,82);
  \node[qnum] at (21,78.8) {Q1};
  \node[qtxt] at (21,71.5) {What must we\\preserve?};

  \draw[qbox] (53,66) rectangle (95,82);
  \node[qnum] at (74,78.8) {Q2};
  \node[qtxt] at (74,71.5) {Which requirements\\are violated?};

  \draw[qbox] (106,66) rectangle (148,82);
  \node[qnum] at (127,78.8) {Q3};
  \node[qtxt] at (127,71.5) {What must we\\observe?};

  % Row 2: Q6, Q4 (focus), Q5
  \draw[qbox] (0,44) rectangle (42,60);
  \node[qnum] at (21,56.8) {Q6};
  \node[qtxt] at (21,49.5) {What must teams\\share?};

  \draw[fbox] (53,44) rectangle (95,60);
  \node[fnum] at (74,56.8) {Q4};
  \node[ftxt] at (74,49.5) {Which changes\\suffice for repair?};

  \draw[qbox] (106,44) rectangle (148,60);
  \node[qnum] at (127,56.8) {Q5};
  \node[qtxt] at (127,49.5) {Can we adapt to\\new requirements?};

  % Row 3: Q7, Evaluate, Run Geth
  \draw[qbox] (0,22) rectangle (42,38);
  \node[qnum] at (21,34.8) {Q7};
  \node[qtxt] at (21,27.5) {Can we combine\\parallel changes?};

  \draw[cbox] (53,22) rectangle (95,38);
  \node[ctxt] at (74,33)   {Evaluate the model};
  \node[qtxt] at (74,26.8) {Predicted balances};

  \draw[cbox] (106,22) rectangle (148,38);
  \node[ctxt] at (127,33)   {Run Geth with the repair};
  \node[qtxt] at (127,26.8) {Measured balances};

  % Row 4: Q8, Q9 (focus)
  \draw[qbox] (0,0) rectangle (42,16);
  \node[qnum] at (21,12.8) {Q8};
  \node[qtxt] at (21,5.5)  {Can we migrate\\in stages?};

  \draw[fbox] (79.5,0) rectangle (121.5,16);
  \node[fnum] at (100.5,12.8) {Q9};
  \node[ftxt] at (100.5,5.5)  {Do predictions match\\measurements?};

  % Connecting arrows
  \draw[arr]  (42,74)  -- (53,74);
  \draw[arr]  (95,74)  -- (106,74);
  \draw[arr]  (74,66)  -- (74,60);
  \draw[arr]  (127,66) -- (127,63) -| (87,60);
  \draw[arr]  (53,52)  -- (42,52);
  \draw[arr]  (95,52)  -- (106,52);
  \draw[arr]  (21,44)  -- (21,38);
  \draw[arr]  (21,22)  -- (21,16);
  \draw[arr]  (74,44)  -- (74,38);
  \draw[arr]  (74,41)  -| (127,38);
  \draw[line] (74,22)  -- (74,19) -- (127,19) -- (127,22);
  \draw[arr]  (100.5,19) -- (100.5,16);
\end{tikzpicture}

%% file: 03-diagnosis.tex
\chapter*{Overview of Part II}

In Part~I, using the geometric framework of SHIGURE and ArchSig, we diagnosed
the missing credit in Geth withdrawal processing and derived two repair plans
returning the same final balance (Plan~C and Plan~GV). In Part~II, using this
same Geth withdrawal processing as our stage, we trace nine developer questions
end-to-end across the four stages of the development cycle: Design~(01), Test
Design~(02), Implementation and Verification~(03), and Specification
Change~(04). We then examine how far information gathered for one stage can be
carried over to subsequent repair, requirement change, division of labor,
integration, migration, and test design.

Concretely, for the two processing paths---the block generation path and the
replay path---we ask whether a correction can be prescribed without pinpointing
every missing or duplicated credit site. Conversely, if two repair plans both
return the correct balance, can two developers proceed without knowing which
plan the other chose? The plan that credits withdrawals in the shared function
and the plan that credits them separately on each path return the same final
balance. Yet if two developers adopt different plans, one requires the credit in
the shared function whereas the other would double-credit if it were placed
there; division of labor therefore requires agreement on what the shared
function does.

Suppose a loop crediting the entire withdrawal list can be placed at three
sites. Whether the requirement of crediting each positive withdrawal once can be
repaired using only a specified subset of sites is decided by recording which
paths failed to match the expected balance. Prescribing the direction of each
edit---whether to add or delete a loop---however, requires signed information
telling whether the count is short by one or over by one. On the other hand,
there are cases where a repair can be prescribed safely without knowing which
design was adopted.

Up to this point the entire withdrawal list is processed as a single batch; in
Chapter~\ref{chap:6}, we extend the setting to allow credit presence to vary
item by item across the withdrawal list. Since already-correct items can be left
intact under either Plan~C or Plan~GV, we study repairs that independently
toggle credit presence at the three sites per item while minimizing the number
of toggles. Setting withdrawal amounts to the same account in powers of three
($1, 3, 9, \dots$ Gwei) allows us to determine, from the two paths' balances on
a single block, which items require adding or deleting a credit and at which
sites. Applying these prescriptions to a test implementation produced outputs
matching the EIP-4895 introduction version in all 544 comparisons on separate
inputs.

\chapter{Diagnosis and Observation}\label{chap:3}

\section*{Overview of the Chapter}

In Chapter~\ref{chap:2}, through single-withdrawal experiments, we verified that
the balances predicted from each of the 8 placements of the credit loop agree
with the measured balances. In this chapter we focus on Implementation and
Verification~(03) in the development cycle, establish which balances to compare
before and after introducing withdrawals in order to verify correctness of the
change, and determine how much of the information obtained during diagnosis can
be carried over to repair~(03) and test design~(02).

When placements of a loop processing the entire list are restricted to the 8
possibilities, for a recipient with a positive withdrawal there are four
implementations in which the two paths' final balances agree, of which only two
satisfy the specification. Recording only whether each path matched the expected
value loses the distinction between a missing credit and a double credit,
whereas retaining signed differences from the expected value distinguishes all
six violating implementations. The set of violating paths alone suffices to
answer which sites must be modifiable to permit repair; by contrast, when all
three sites may be modified, prescribing additions and deletions requires
distinguishing the credit counts on both paths. If the code at the same three
sites may be rewritten wholesale (overwritten), repair is possible without
knowing the original implementation.

\section{What to Preserve Before and After Introducing Withdrawals (Q1)}\label{sec:3.1}

The experiments in Chapter~\ref{chap:2} compared only withdrawal credits in
blocks containing no normal transactions. In actual blocks, however, normal
transactions are processed alongside withdrawals. Suppose a normal transaction
increases a recipient's balance from 7~wei to 12~wei, and a withdrawal to the
same account is specified in the same block. Can the correctness of withdrawal
processing be verified solely from the balances before and after the block?

We split the same total amount as in Chapter~\ref{chap:2} into two withdrawals
of 12~Gwei and 30~Gwei and added a normal transaction. The balance handed over
to withdrawal processing is then 12~wei; after crediting the two withdrawals
once each, the balance becomes 42,000,000,012~wei. Using the initial pre-block
balance as baseline would fold the 5~wei from the normal transaction into the
withdrawal increment. We therefore place an observation boundary at the end of
normal transactions~[1].

The pre-change version (\emph{old version}) and post-change version
(\emph{introduction version}) in Figure~\ref{fig:2.1} are the actual Geth
versions immediately before and after introducing withdrawals. For diagnostic
experiments, we created one additional experimental version---the
\emph{no-credit version}---by removing only the credit loop from the
introduction version~[2].

\begin{xltabular}{\linewidth}{@{}p{0.20\linewidth}p{0.28\linewidth}L@{}}
\toprule
Version & Withdrawal list passed to shared function & What is checked after normal transactions finish \\
\midrule
\endhead
Old version & No argument & Baseline balance for processing without withdrawals \\
\addlinespace[3pt]
No-credit version & Same list as introduction version & Which requirements are violated when receiving a list leaves the balance unchanged \\
\addlinespace[3pt]
Introduction version & Accepts even an empty list after activation & Whether each recipient is credited the specified amount according to the list \\
\bottomrule
\end{xltabular}

Starting from the same parent state and transaction sequence, assume that the
post-transaction balances on the generation and replay paths are equal. Fix a
recipient, let $B$ denote this post-transaction balance, and let $D$ denote the
total of withdrawals addressed to that recipient in the list, converted to wei.
Assume no balance changes other than withdrawals and no arithmetic overflow. The
property to preserve is that for a recipient with no withdrawal, both paths
retain $B$. The new requirement is that for a recipient with withdrawals, both
paths return $B+D$. Both conditions are expressed by a single equation that
includes $D=0$.

The old version has no operation for supplying a withdrawal list and testing
this equation. Comparison with the old version is therefore restricted to
executions without withdrawals that both versions can run. With the no-credit
version, we can pass the same list as to the introduction version and isolate
the effect of crediting. The missing-credit fault diagnosed below was created
experimentally after making that operation available.

\subsection*{Aligning the Post-Transaction Point Across Two Versions}

The condition ``equal post-transaction balance'' used here plays two roles. One
is to compare the generation and replay paths within the same version; the other
is to state how much of the preceding processing was preserved across versions.
In a change that introduces withdrawals, we wish to perform both comparisons at
once.

Let $z$ be a pair of a parent state and a normal transaction sequence admissible
for both the old and introduction versions. Let $X$ be the set of such pairs on
which both versions execute all transactions to completion, and fix a finite set
$I$ of accounts to inspect. In each version, read only the balances of these
accounts from the post-transaction state, yielding two maps
$B_0,B_1:X\to\mathbb{Z}^{I}$. We take the codomain to be integers so that
negative differences can be represented, although actual account balances are
non-negative. We consider one path first.

When a withdrawal list $l$ is supplied together with input $z$ in the
introduction version, let $D(l)$ denote the per-account sum converted to wei,
and let $F_1(z,l)$ denote the post-processing balance. Assume that transaction
execution does not depend on the subsequent withdrawal list. The claim that
transaction effects are preserved across versions and the claim that the
introduction version satisfies the withdrawal requirement are, respectively,
\[
B_1(z)=B_0(z),\qquad
F_1(z,l)=B_1(z)+D(l).
\]
If one tries to test both at once by comparing the final balance against the
prediction from the old version, what is actually measured is the sum
\[
F_1(z,l)-B_0(z)-D(l)
=\bigl(B_1(z)-B_0(z)\bigr)
 +\bigl(F_1(z,l)-B_1(z)-D(l)\bigr).
\]
For example, if the first term is $+5$~wei and the second is $-5$~wei, the sum
is $0$ even though both requirements are violated. Admittedly, this is a paper
counterexample allowing faults in both transactions and withdrawals. When only
moving the credit loop as considered below, withdrawal amounts are integer Gwei,
so any discrepancy is an integer multiple of $10^9$~wei and a shortfall of
$5$~wei cannot occur. Thus, whether the final balance alone suffices depends on
which faults can be ruled out in advance. When we also wish to verify that
transaction effects did not change, what comparison separates the two terms?

\begin{proposition}[Separating the effect of withdrawals]\label{prop:3.1}
Suppose that for every $z\in X$, both the empty list $\varnothing$ and each list
$l$ to be compared can be executed in the introduction version, and assume that
$F_1(z,\varnothing)=B_1(z)$ on the empty list. Then the following two conditions
are equivalent:
\begin{enumerate}
\item The transaction effects agree between the two versions, and the withdrawal
  requirement holds in the introduction version for every list under comparison.
\item The final balance of the introduction version on the empty list equals
  $B_0(z)$, and $F_1(z,l)-F_1(z,\varnothing)=D(l)$ for every list under
  comparison.
\end{enumerate}
\end{proposition}

\begin{proof}
Substituting the empty list into the two equations of condition~(1) and
subtracting from the equation for a general list yields condition~(2).
Conversely, the first equality of condition~(2) together with the empty-list
assumption gives $B_0(z)=B_1(z)$. Substituting $F_1(z,\varnothing)=B_1(z)$ back
into the remaining difference equation gives the requirement for the
introduction version.
\end{proof}

The empty-list method shows that when the same transactions can be run twice,
one need not read the intermediate balance directly. However, if another balance
modification occurs even on the empty list, the difference measures only the
relative discrepancy between the two runs. Moreover, omitting the list argument
before activation and passing an empty list after activation can be distinct
operations for a program; we examine this distinction in \S\ref{sec:5.3}.

In the placement experiments below, we keep the introduction version's
transaction processing intact and restrict edits to the three post-transaction
sites. We recorded the post-transaction balance directly in each run. Because
these are finite-input experiments using only the introduction version's
transaction processing, they do not establish agreement of transaction
processing between the old and introduction versions over all of $X$. On the
other hand, if generation and replay already differ immediately after
transactions on the same input, we can immediately detect that the premise for
isolating subsequent credits has broken down.

\subsection*{Which Differences in the List May Be Forgotten}

The values needed for comparison are already listed item by item in the input.
Why is it legitimate to sum them by recipient? Writing $i_j$ for the recipient
and $a_j$~Gwei for the amount of item $j$, the requirement for account $i$ is
\[
D(l)_i=10^9\sum_{j:\,i_j=i}a_j.
\]
Writing $l\,l'$ for list concatenation, we have $D(l\,l')=D(l)+D(l')$.
Accordingly, as long as each item undergoes the same processing and its amount
is added directly, splitting the list midway or reordering items does not change
the action on balances.

This calculation also delineates how much a single observation suffices to
capture. Let $\mathcal{L}$ be the family of withdrawal lists, and let
$q:\mathcal{L}\to Y$ be any summary map extracted from a list (such as total
amount only, item count only, or per-recipient sums). When the post-transaction
balance vector is known, the expected balances of all target accounts are
determined by $q$ if and only if
\[
q(l)=q(l')\quad\Longrightarrow\quad D(l)=D(l').
\]
Indeed, subtracting the common post-transaction balance from the expected
balances recovers $D$, and adding it back recovers the expected balances from
$D$. By Proposition~\ref{prop:1.14} (which states that a quantity constant on
every observation fiber can be recovered), $D$ can be recovered from any summary
that determines the expected balances. Thus, the requirement itself determines
which information in the list must be retained.

Consider sending 12 and 30~Gwei to two recipients versus sending 30 and
12~Gwei. The combined total across both recipients is the same and does not
determine either account's expected balance. By contrast, reversing the order of
items while keeping each recipient-amount pair intact leaves the per-account
expected balances unchanged. When we passed the latter two lists to Geth, the
final balances matched, yet the withdrawals root---the hash value representing
the list---changed~[3]. Thus $D$, though sufficient for the balance requirement,
cannot be used directly to decide whether the lists recorded in the block are
identical.

In Chapter~\ref{chap:6}, we further examine the case where whether an item is
credited may vary from item to item; there, sums alone no longer suffice even to
predict balances. Below, we first assume that all items in the list are
processed together and determine which observations are sufficient when the
placement changes.

\section{What Happened on Which Path (Q2)}\label{sec:3.2}

In \S\ref{sec:3.1}, we defined the expected balance $B+D$ from the
post-transaction balance $B$ and the per-recipient withdrawal total $D$. Next,
consider the situation where a mismatch with this expected value is detected. If
both paths disagree with the expected value, must two sites be edited?
Conversely, if only the block generation path disagrees, should we add a credit
on the generation path?

Encode whether a credit loop is placed in the shared function $C$, immediately
before its call on the generation path $G$, and immediately before its call on
the replay path $V$ by $(c,g,v)\in\{0,1\}^3$. Each loop processes the same list
once. Write $F_G,F_V$ for the final balances on generation and replay, and
$e_G,e_V$ for their differences from the expected value. From \S\ref{sec:2.2},
\[
\begin{aligned}
e_G &= F_G-(B+D)=(c+g-1)D,\\
e_V &= F_V-(B+D)=(c+v-1)D.
\end{aligned}
\]
When $D>0$, a difference of $-D$ indicates a missing credit, $+D$ indicates a
double credit, and $0$ means the path satisfies the requirement.

The table below groups placements that fail on the same set of paths into one
row. For instance, \texttt{CG} denotes loops at $C$ and $G$. Each pair is
ordered as (generation, replay).

\begin{xltabular}{\linewidth}{@{}p{0.22\linewidth}p{0.36\linewidth}L@{}}
\toprule
Paths differing from expected value & Placements and difference pairs $(e_G,e_V)$ & Distinction lost by recording match/mismatch only \\
\midrule
\endhead
None & \texttt{C}, \texttt{GV}: both $(0,0)$ & Whether crediting occurred before entering the shared function \\
\addlinespace[3pt]
Generation only & \texttt{V}: $(-D,0)$; \texttt{CG}: $(D,0)$ & Shortfall vs.\ excess on generation \\
\addlinespace[3pt]
Replay only & \texttt{G}: $(0,-D)$; \texttt{CV}: $(0,D)$ & Shortfall vs.\ excess on replay \\
\addlinespace[3pt]
Both & No-credit: $(-D,-D)$; \texttt{CGV}: $(D,D)$ & Shortfall vs.\ excess on both paths \\
\bottomrule
\end{xltabular}

For example, to repair the two placements that fail only on the generation path
by editing a single site, one adds a credit at $G$ for \texttt{V} but deletes
the credit at $G$ for \texttt{CG}. Even though the violating path is the same,
the edit direction is opposite. On the other hand, when credits are missing on
both paths, adding one loop in the shared function $C$ eliminates both
discrepancies at once. Thus, the number of violating paths does not tell us the
number of sites that must be edited either.

This table was derived on paper from final balances. In Chapter~\ref{chap:2},
the inputs supplied to ArchSig were the placement read from code, the
post-transaction and shared-function entry balances, and the withdrawal amount;
the final balances were measured separately. In this way, the same requirement
can be checked both via predictions from the placement and via direct
measurements~[3].

\subsection*{At Which Stage Did the Residual Arise}

A discrepancy between the final balance and the expected value does not
immediately imply that a loop is missing. For example, code on the generation
path may execute a credit loop once yet leave the balance unchanged if an empty
list is passed. We therefore make explicit which assumptions must be revisited
whenever a placement prediction fails.

Isolate the generation path and compare three kinds of differences. Suppose the
placement is supposed to be \texttt{C}, yet the specified amount $D$ was
already added before entry and nothing was added inside the shared function; the
rightmost column shows this hypothetical case. Every difference is computed as
(compared value) minus (baseline value).

\begin{xltabular}{\linewidth}{@{}Lp{0.14\linewidth}p{0.18\linewidth}p{0.20\linewidth}@{}}
\toprule
Compared value and baseline & Symbol & No-credit as predicted & Two errors canceling under \texttt{C} \\
\midrule
\endhead
Measured final balance vs.\ specification expected value & $e_G$ & $-D$ & $0$ \\
\addlinespace[3pt]
Final balance predicted from measured entry vs.\ specification expected value & $\rho_{G,\mathrm{out}}$ & $-D$ & $D$ \\
\addlinespace[3pt]
Measured vs.\ placement-predicted increments up to entry and from entry & $(\eta_G,\eta_{C,G})$ & $(0,0)$ & $(D,-D)$ \\
\bottomrule
\end{xltabular}

In the rightmost hypothetical case, $\rho_{G,\mathrm{out}}$ equals $D$ because
an extra $D$ was already added before entry, causing ArchSig to predict that
the shared function $C$ will add $D$ once more and estimate $B+2D$, which
exceeds the specification's expected value $B+D$ by $+D$ (the defining formulas
for each term are given below).

Let $B, x, F_G$ be the measured values on the generation path immediately after
transactions, at entry to the shared function, and at the final point. Given
$g,c$ read from code and $D$ computed from the list, define the differences
between measured and predicted increments on the two intervals (measured minus
predicted) by
\[
\eta_G=x-B-gD,\qquad \eta_{C,G}=F_G-x-cD.
\]
Define $\eta_V,\eta_{C,V}$ analogously on the replay path using $y,v,F_V$. When
the two paths have the same post-transaction balance, without assuming that the
credit loops behave as predicted, we have the exact identities
\[
\begin{aligned}
e_G&=(c+g-1)D+\eta_G+\eta_{C,G},\\
e_V&=(c+v-1)D+\eta_V+\eta_{C,V}.
\end{aligned}
\]
Expanding the right-hand sides cancels the intermediate measurements and leaves
the discrepancy between the final balance and the expected value.

Let us check the quantities passed to ArchSig in Chapter~\ref{chap:2}. The
generation entry residual is $\rho_{G,\mathrm{in}}=\eta_G$. Meanwhile, the Law
for the final balance did not use the measured $F_G$, instead using $x+cD$ as
its predicted value. Hence
\[
\rho_{G,\mathrm{out}}=(c+g-1)D+\eta_G,\qquad
e_G-\rho_{G,\mathrm{out}}=\eta_{C,G}.
\]
The last difference is discovered only when one separately reads the final
balance not recorded in the ArchMap. Even if the Laws in ArchSig pass, whether
the actual shared function $C$ executed according to the code ($\eta_{C,G}=0$)
is unknown until the final balance is measured; conversely, even if the final
balance is correct, the segment up to entry need not have followed the
prediction.

In the rightmost column of the table, the discrepancies on the two intervals
cancel out: $e_G=0$ at the end, yet the entry measurement disagrees with the
prediction for Plan~C. Changing the placement in such a situation to cancel only
part of the residual would destroy the evidence of what actually happened on
each interval; one must go back and inspect list passing and which items the
loop processed.

In the mathematical analysis of the eight placements below, we set all interval
discrepancies to zero. Section~\ref{sec:7.2} describes how this assumption is
checked within the measured scope.

\subsection*{Restoring the Withdrawal Amount as a Variable}

We wish to test a placement diagnosed on one positive withdrawal amount on
other amounts as well. If the loop processes all items uniformly, the withdrawal
amount disappears from the two equations obtained at a positive amount. Yet
testing at amount $0$ required the equations before dividing by the amount. We
examine this difference on the space of quantities constructed in
Chapter~\ref{chap:1}.

Fix $B$, let $d$ be the variable representing the withdrawal amount, and treat
$c,g,v$ as variables over $\mathbb{Q}$. Set the pathwise multiplier errors to
$\alpha=c+g-1$ and $\beta=c+v-1$. The triples $(c,g,v)$ and $(c,\alpha,\beta)$
recover each other via $g=1-c+\alpha$ and $v=1-c+\beta$. Eliminating the entry
and final balances, the coordinate ring of the family satisfying both paths'
requirements is
\[
R=\mathbb{Q}[d,c,\alpha,\beta]/(d\alpha,d\beta).
\]
Here $d$ is a parameter encompassing the non-negative integer amounts of the
experiments; we work over $\mathbb{Q}$ in order to compare solutions across
inputs within a single polynomial system.

First substitute rational values. When the withdrawal amount is $0$, any
multipliers pass. When the amount is nonzero, only placements with both
multipliers correct pass. To discard placements that pass only at $d=0$, we
examine the entire family of solutions as the amount varies.

\begin{proposition}[Specialization of input and preservation of requirements]\label{prop:3.2}
This affine scheme is the union of the component $d=0$ and the component
$\alpha=\beta=0$. The scheme-theoretic closure (the smallest closed subscheme
containing the locus where $d$ is invertible) of the solutions over $d\ne 0$ is
the latter component alone. Consequently, inside the fiber over $d=0$, the
configurations that satisfy the requirement uniformly as the amount varies are
precisely those on the line $\alpha=\beta=0$.
\end{proposition}

In other words, taking the closure over $\mathbb{Q}$ of the set of placements
that satisfy the requirement for $d\ne 0$ leaves only the genuinely correct
placements ($\alpha=\beta=0$) over $d=0$ as well. This operation cuts away the
spurious solutions that pass tests by coincidence only at amount $0$ (the $d=0$
component) and carries the condition established at positive amounts onto the
fiber $d=0$.

\begin{proof}
We use the correspondence between intersections of ideals and unions of closed
subschemes. In the polynomial ring before taking the quotient, we show that
\[
(d\alpha,d\beta)=(d)\cap(\alpha,\beta).
\]
The inclusion of the left-hand side in the right-hand side is immediate. Write
an element of the right-hand side as $df$. Setting $\alpha=\beta=0$ gives
$d\,f(d,c,0,0)=0$ in $\mathbb{Q}[d,c]$, hence $f(d,c,0,0)=0$. Therefore
$f\in(\alpha,\beta)$, proving the reverse inclusion. Both ideals are prime and
neither contains the other.

Next, inverting $d$ forces $\alpha=\beta=0$, yielding the coordinate ring
$\mathbb{Q}[d,d^{-1},c]$. The map from $R$ to this ring first sets
$\alpha,\beta$ to $0$ and then adjoins $d^{-1}$ to $\mathbb{Q}[d,c]$. Since the
second map is injective, the kernel is the ideal $(\alpha,\beta)$ in $R$. This
kernel consists of all functions vanishing on the locus where $d$ is invertible;
the closed subscheme defined by its zero locus is the desired closure. Finally,
setting $d=0$ gives $\mathbb{Q}[c,\alpha,\beta]$ as the coordinate ring of the
full fiber and $\mathbb{Q}[c]$ as that of the closure's fiber.
\end{proof}

For example, the no-credit version has $\alpha=\beta=-1$. It passes testing at
amount $0$ because it lies on the $d=0$ component. Even a first-order
perturbation of the amount from that point reveals the problem: setting
$d=\varepsilon$ with $\varepsilon^2=0$ and simultaneously perturbing
$\alpha=-1+\varepsilon\alpha_1$ still leaves $d\alpha=-\varepsilon\ne 0$. No
first-order adjustment of the coefficients can extend a solution from this point
in the specified direction. By contrast, both Plan~C and Plan~GV extend to any
withdrawal amount without changing their coefficients.

The same distinction appears in entry observations. The predicted generation
entry balance $B+gd$ equals $B$ at $d=0$ regardless of placement, whereas its
coefficient of $\varepsilon$ at $d=\varepsilon$ is $g$. That a single positive
amount lets us read $(x-B)/D=g$ reflects the linearity of the entry prediction
in the amount. In this way, both why many placements pass at $0$ and why varying
the input exposes their differences are expressed within a single family.

\section{Which Values to Retain for the Next Decision (Q3)}\label{sec:3.3}

Retaining signed differences separates the two violating placements in every row
of the table in \S\ref{sec:3.2}. Must we continue observing until the placement
is uniquely identified? Let us group placements returning the same value under
each observation.

\textbf{Checking agreement of the two paths.} In $F_G-F_V=(g-v)D$, the
contribution of the shared function cancels. For $D>0$, agreement holds if and
only if $g=v$, with $c$ free. Four placements---no-credit, \texttt{C},
\texttt{GV}, and \texttt{CGV}---fall into a single observation fiber. Because
this fiber contains both violating and conforming placements, cross-path
agreement alone cannot certify conformance.

\textbf{Comparing with the expected value per recipient.} If both differences
are $0$, only \texttt{C} and \texttt{GV} remain. If either difference is
nonzero, the table in \S\ref{sec:3.2} determines the placement uniquely. Hence
the pair of differences partitions the eight placements into seven fibers.

\textbf{Distinguishing the passing plans.} If we need to know whether \texttt{C}
or \texttt{GV} was adopted, we read the generation-path balance immediately
before entering the shared function, $x=B+gD$: it equals $B$ for \texttt{C} and
$B+D$ for \texttt{GV} (the replay entry balance $y$ behaves identically). When
$D=0$, both entry and final balances equal $B$ for every placement, so
distinguishing the two plans requires inspecting $c$ in the code or running
another input with a positive withdrawal~[3].

\subsection*{The Problem of Choosing Observation Items}

To distinguish the two conforming plans, reading one entry balance sufficed.
Before diagnosis, however, we do not yet know that the implementation conforms.
Let us check whether observing at the same points suffices regardless of which
of the eight placements is handed to us.

For each candidate in a finite set $U$, let $f:U\to Z$ be the target answer
(for instance, a pass/fail verdict). Let $q_j:U\to Y_j$ ($j\in J_0$) be the
available observation items (such as final or entry balances), with $J_0$ finite
and the chosen subset fixed in advance. Whenever two candidates $p,p'$ have
different target answers, record the items that separate them:
\[
E(p,p')=\{j\in J_0\mid q_j(p)\ne q_j(p')\}.
\]

\begin{proposition}[Observations separating different answers]\label{prop:3.3}
A subset $J\subseteq J_0$ of observation items is sufficient to determine $f$ if
and only if $J\cap E(p,p')\ne\varnothing$ for every pair $(p,p')$ with
$f(p)\ne f(p')$.
\end{proposition}

\begin{proof}
If some pair fails to meet $J$, those two candidates agree on all chosen
observations yet have different target answers. Conversely, if $J$ meets every
such pair, no two candidates agreeing on all chosen observations can have
different answers; Proposition~\ref{prop:1.14} then applies.
\end{proof}

If $E(p,p')=\varnothing$ for some pair, even measuring every candidate item is
insufficient. Trying to distinguish the two conforming plans from runtime
balances alone on an empty withdrawal list is an instance of this. Switching to
a positive withdrawal changes the separating sets $E(p,p')$ themselves.

\subsection*{What to Measure to Decide Conformance}

Assume $D>0$ with $B$ and $D$ known. Take five candidate observation items: $c$
read from the shared-function code, and $x,y,F_G,F_V$ measured at runtime.
Subtracting $B$ from each balance and dividing by $D$ yields the four readouts
$g, v, c+g, c+v$. In the calculation below, these values are extracted from the
observed balances; we do not assume the placement is known beforehand.

Among sets of items that suffice to decide conformance, a set is called
\textbf{inclusion-minimal} if removing any single item renders it insufficient
(other sufficient sets of smaller cardinality may exist).

\begin{proposition}[Selection from five items]\label{prop:3.4}
The inclusion-minimal observation sets that decide whether both paths conform
across all eight placements are precisely the following six:
\[
\begin{gathered}
\{F_G,F_V\},\qquad \{c,x,y\},\\
\{c,y,F_G\},\quad\{x,y,F_G\},\quad
\{c,x,F_V\},\quad\{x,y,F_V\}.
\end{gathered}
\]
Every one of these six sets also determines the credit counts on both paths. In
practical terms, if both final balances can be measured, the two items
$\{F_G,F_V\}$ suffice; if only one final balance (or neither) can be measured,
combining entry balances $x,y$ and the code value $c$ into three items
substitutes for them.
\end{proposition}

\begin{proof}
If both final balances are read, both credit counts are obtained directly.
Reading only one final balance misses, for instance, adding a credit to the
other path starting from \texttt{C}.

If neither final balance is read, omitting any of $c,g,v$ misses the anomaly
obtained from \texttt{C} by flipping that single site. Conversely, knowing all
three gives both path counts by addition.

If only the generation final balance $F_G$ is read, flipping $V$ on the replay
path is invisible on generation, so $y$ is necessary. The pair $\{F_G,y\}$ does
not distinguish \texttt{C} from \texttt{G}: both have generation count $1$ and
no credit at replay entry, yet \texttt{G} lacks the replay credit. Thus at least
one of $c$ or $x$ is required. Adding either determines the other from the known
sum $c+g$, and hence determines $c+v$ as well. The case of reading only $F_V$
follows by swapping $G$ and $V$. This exhausts all cases and shows that removing
any item from any of the six sets makes it insufficient.
\end{proof}

We only asked whether the implementation conforms, yet we ended up recovering
the exact credit counts as well. This is an artifact of which observations were
allowed for the question: if a single-bit test returning ``do both paths
conform?'' were added to the candidate items, one bit would decide conformance
without recovering the counts. Conversely, to recover the original placement
from the five items alone, one must add one of $c,x,y$ to $\{F_G,F_V\}$; the
other five sets already recovered all three coefficients in the proof.

\section{How Far Diagnostic Results Can Be Used for Repair}\label{sec:3.4}

In the preceding section we chose where to observe. Now we determine which
information may be discarded after measurement. Suppose we save only which paths
disagreed with the expected value. As we saw, this leaves addition versus
deletion ambiguous in some cases. Even so, can it still answer whether the
shared function need not be modified?

Let $\mathcal{E}=\{C,G,V\}$, and identify a placement $p$ with the subset of
sites holding a loop. A permitted change scope $M\subseteq\mathcal{E}$ is
specified afterward: inside $M$, adding, deleting, or keeping a loop is allowed,
whereas outside $M$ the site must be kept unchanged. Assume $D>0$. The set of
conforming placements is $S=\{\{C\},\{G,V\}\}$. The sites that must be flipped
to move from $p$ to a conforming placement $s$ form the symmetric difference
$p\mathbin{\triangle}s$.

Changing the question changes how finely the eight placements must be
distinguished. Each row of the table below refines the partition of the previous
row.

\begin{xltabular}{\linewidth}{@{}Lp{0.34\linewidth}r@{}}
\toprule
Question to answer & Information retained & Classes \\
\midrule
\endhead
Does it satisfy the specification? & Combined pass/fail across both paths & 2 \\
\addlinespace[3pt]
Can it be repaired within a specified scope? & Set of violating paths & 4 \\
\addlinespace[3pt]
When all sites may change, where to add and where to delete? & Pair of credit counts & 7 \\
\addlinespace[3pt]
Which of the two conforming plans was implemented? & Original placement & 8 \\
\bottomrule
\end{xltabular}

Among the seven classes, only \texttt{C} and \texttt{GV} remain grouped
together. Why is this the sole distinction that may be discarded?

\begin{theorem}[Information determining change permissions versus edits]\label{thm:3.5}
For any observation $q$ on the eight placements above:
\begin{enumerate}
\item Repair feasibility can be decided for every subsequently specified change
  scope $M\subseteq\mathcal{E}$ if and only if the set of violating paths is
  determined by $q$.
\item Suppose all three sites may be changed. A single signed edit (prescribing
  additions and deletions) valid simultaneously for all placements sharing the
  same observed value can be returned if and only if the pair of credit counts
  on both paths is determined by $q$.
\end{enumerate}
\end{theorem}

Here \emph{signed} means specifying both which sites to change and whether to
add or delete at each site, requiring that an addition target an empty site and
a deletion target a site holding a loop. Statement~(2) does not yet require
minimizing the number of edited sites.

\begin{proof}
Let $T=p\mathbin{\triangle}\{C\}$, and write $\mathrm{feasible}(p,M)$ for
repairability of $p$ within $M$. Because the two conforming placements are
complements of each other, the sites to flip to reach \texttt{GV} are
$\mathcal{E}\setminus T$. Hence
\[
\mathrm{feasible}(p,M)
\quad\Longleftrightarrow\quad
T\subseteq M\quad\text{or}\quad \mathcal{E}\setminus T\subseteq M.
\]
Neither flip set carries a sign. Replacing $p$ by its complement swaps $T$ and
$\mathcal{E}\setminus T$, leaving feasibility unchanged. The two placements in
each row of the table in \S\ref{sec:3.2} are exact complements of each other.
Computing the flip sets row by row yields:

\begin{xltabular}{\linewidth}{@{}p{0.20\linewidth}Lp{0.24\linewidth}@{}}
\toprule
Violating paths & Condition for repairability & Inclusion-minimal scopes \\
\midrule
\endhead
None & Always feasible & $\varnothing$ \\
\addlinespace[3pt]
Generation only & Permit $G$, or permit $C$ and $V$ & $\{G\},\{C,V\}$ \\
\addlinespace[3pt]
Replay only & Permit $V$, or permit $C$ and $G$ & $\{V\},\{C,G\}$ \\
\addlinespace[3pt]
Both & Permit $C$, or permit $G$ and $V$ & $\{C\},\{G,V\}$ \\
\bottomrule
\end{xltabular}

Distinct rows are separated by feasibility for $\varnothing$ or singleton
scopes. Therefore the feasibility function across all scopes and the set of
violating paths determine each other.

Next, attach signs to edits. The two conforming placements share the same
``no-op'' edit. Any violating placement requires editing at least one site. Pick
one edited site: if the instruction is addition, its post-edit value is $1$; if
deletion, $0$. This single post-edit value uniquely determines which of the two
complementary conforming placements was reached. Tracing all edits backward then
uniquely recovers the original placement. Hence no nontrivial signed repair
instruction can be shared by two distinct placements.

In the table of \S\ref{sec:3.2}, the six violating placements produce six
distinct count pairs, while only the two conforming placements share a pair.
Thus a valid common instruction determines the count pair; conversely, from the
count pair one keeps the placement if conforming, and otherwise identifies the
placement uniquely and returns the signed edit moving it to \texttt{C}.
\end{proof}

\textbf{Moving from feasibility to an edit reverses the quantifier order.} Over
all candidates yielding a given observed value, confirming feasibility requires
that each candidate admit \emph{some} repair ($\forall u\,\exists e$), whereas
prescribing a concrete edit requires choosing \emph{one} edit before knowing the
candidate that works for all of them ($\exists e\,\forall u$). (Deciding
feasibility also covers confirming infeasibility for all candidates,
$\forall u\,\neg\exists e$.) The reason Proposition~\ref{prop:1.15} took the
intersection of repair sets across candidates appears concretely here.

For instance, once we know both paths failed, we immediately know that even if
$C$ cannot be changed, permitting both $G$ and $V$ suffices for repair. Yet the
no-credit version requires adding loops at $G$ and $V$, whereas \texttt{CGV}
requires deleting them; distinguishing the two instructions takes one sign bit,
such as the sign of the generation discrepancy.

\subsection*{What Need Not Be Observed When the Edit Mode Changes}

Suppose only $G$ and $V$ may be modified. Both the no-credit version and
\texttt{CGV} are repaired by \textbf{flipping} (toggling) $G$ and $V$, avoiding
any need to distinguish ``add both'' from ``delete both.'' Moreover, if we
\textbf{overwrite} both sites to $1$, we need not know the current values of $G$
and $V$ at all as long as $C$ has no loop (though the same overwrite does not
repair \texttt{CGV}). How much observation can be omitted depends on the
operation executed by the recipient of the instruction.

\begin{proposition}[Common edits when the permitted scope is fixed in advance]\label{prop:3.6}
Fix a permitted change scope $M\subseteq\mathcal{E}$ in advance for the eight
placements of Theorem~\ref{thm:3.5}. Return ``infeasible'' for unrepairable
placements, and for the remaining placements return one instruction of one of
the following three kinds:
\begin{itemize}
\item \textbf{Signed edit:} specifies addition or deletion at each changed site,
  minimizing the number of edited sites.
\item \textbf{Flip (toggle):} specifies the subset of sites to invert,
  minimizing its cardinality.
\item \textbf{Bulk overwrite:} specifies the target value for every site in $M$
  (setting sites even if unchanged, with no cardinality minimization).
\end{itemize}
An observation suffices to answer if and only if it separates infeasible from
feasible placements and, whenever $M\ne\varnothing$, distinguishes among
feasible placements:
\begin{itemize}
\item \textbf{Signed edit:} the pair of credit counts on both paths;
\item \textbf{Flip:} the set of violating paths;
\item \textbf{Bulk overwrite:} the placement outside $M$.
\end{itemize}
The minimum number of observation classes required is as follows:

\begin{xltabular}{\linewidth}{@{}Lrrrr@{}}
\toprule
Number of permitted sites & Feasible placements & Signed edit & Flip & Bulk overwrite \\
\midrule
\endhead
0 & 2 & 2 & 2 & 2 \\
1 & 4 & 4 & 3 & 3 \\
2 & 8 & 7 & 4 & 2 \\
3 & 8 & 7 & 4 & 1 \\
\bottomrule
\end{xltabular}
\end{proposition}

\begin{proof}
If $\#M\le 2$, the value at any single site outside $M$ narrows the target to
either \texttt{C} or \texttt{GV}. A placement is feasible if and only if all
sites outside $M$ agree with that target, while the original values inside $M$
are arbitrary; there are thus $2\cdot 2^{\#M}$ feasible placements. When
$\#M=3$, all 8 placements are feasible.

\textbf{Signed edit.} By the proof of Theorem~\ref{thm:3.5}, the only distinct
placements that can share a signed instruction are the two conforming ones. If
conforming, keep as is; if violating, the count pair identifies the placement,
allowing selection of the permitted target requiring fewer edits.

\textbf{Flip.} The two flip sets from the proof of Theorem~\ref{thm:3.5} are
complements of each other and therefore have different cardinalities. Two
placements with the same violating paths have the same pair of complementary
flip sets, and hence share the unique minimum-cardinality flip set among those
contained in $M$. Conversely, flipping a given subset starting from the two
conforming placements yields two complementary candidates, which have the same
violating paths.

\textbf{Bulk overwrite.} If the values outside $M$ match, the same target values
can be written inside $M$. When both $M$ and $\mathcal{E}\setminus M$ are
nonempty, any assignment to $M$ uniquely determines the target, so two
placements differing outside $M$ cannot share an instruction. When all three
sites are permitted, \texttt{C} can be written uniformly. Only when
$M=\varnothing$ do the two conforming placements share the empty instruction
without distinguishing values outside $M$.

Adding one class for infeasibility whenever infeasible placements exist yields
the table.
\end{proof}

For example, permitting only $C$ gives four classes for signed edits: no-credit,
\texttt{CGV}, the two conforming placements, and the four infeasible placements.
Permitting only $G$ and $V$ makes all placements repairable, yet signed edits
still require 7 classes, whereas bulk overwrite requires only the single bit
$c$.

Further splitting the conforming class among the 7 classes of signed edits is
needed, for example, when checking whether two developers assume the same
division of labor. Conversely, in the itemwise repairs of Chapter~\ref{chap:6},
being able to discard that final distinction becomes the key to determining many
edits from a single block.

Up to this point, because we already knew the two conforming plans in advance,
we could classify all change scopes simply by taking differences to them. In
general situations of Design~(01) and Repair~(03), however, the set of
conforming plans is precisely what we want to find. How can we derive the same
classification directly from operations and Laws without enumerating targets
first, and extend it to anticipate responses to specification changes~(04)? That
is the question of the next chapter.

\subsection*{Sources and Reproduction Materials}

\noindent\textbf{[1]} The ordering and units of withdrawals follow Chapter~\ref{chap:2},
Source~[1]. The example with a normal transaction is taken from the
\texttt{transfer}, recipient~\texttt{a} row of the balance measurement table
(\texttt{geth/\allowbreak{}results/\allowbreak{}balances.csv}).

\noindent\textbf{[2]} Correspondence between the old and introduction versions
(\texttt{geth/README.md}) and the procedure for varying credit-loop placements
(\texttt{geth/variants.py}). The shared function and its two call sites are
cited in Chapter~\ref{chap:2}, Source~[2].

\noindent\textbf{[3]} Inputs and outputs used for diagnosis and observation
selection (\texttt{claims.md}, Chapter~\ref{chap:2} computation and reproduction
materials). The aggregation script (\texttt{geth/analyze.py}) compares verdicts
derived from measured final balances against ArchSig verdicts.

%% file: 04-ariadne.tex
\chapter{Ariadne --- Repair and Design}\label{chap:4}

\section*{Overview of the Chapter}

In Chapter~\ref{chap:3}, assuming the two conforming plans were known in
advance, we determined the boundary of diagnostic information that can be
carried over to repair. In this chapter, without enumerating target designs
first, we develop a construction---\textbf{Ariadne}---that derives the totality
of repairs and permitted change scopes directly from operations and Laws,
placing design search~(01), repair from violations~(03), and feasibility checks
under specification changes~(04) on the same system of equations.

Crediting a withdrawal at one site (the shared function) versus splitting it
across two sites (the generation and replay paths) can be transformed into each
other by changing how intermediate balances are represented, yet become distinct
designs once the intermediate balance representation is fixed. In this chapter,
we separate and compute three questions---whether a repair exists, how many
distinct repair plans remain, and which coordinate changes preserve a single
repair---and give a method for storing local solutions before deciding which
sites to freeze. Furthermore, we account for the degrees of freedom lost each
time a modifiable site is frozen, linking them to design freedom and the number
of observations needed to decide repair feasibility, and show that in a
finite-dimensional linear system where only the right-hand side of the
requirement changes, retaining the output subspace generated by each candidate
site suffices to re-decide feasibility.

\textbf{Roadmap of Chapter~\ref{chap:4}.} The equations remain intact even as
permitted scopes or requirements change, and the two branches meet in computing
the number of measurements needed to decide repair feasibility.

\begin{figure}[tbp]
\centering
\input{figures/04-ariadne}
\caption{Roadmap of Chapter~\ref{chap:4}. Sections~\ref{sec:4.1}--\ref{sec:4.4}
classify repairs, identify equivalent solutions, and recover all feasible
scopes. Section~\ref{sec:4.5} varies the required output.
Sections~\ref{sec:4.6}--\ref{sec:4.7} compare the measurements needed to decide
feasibility and to give a correction, then account for the freedom lost by
freezing changes.}
\label{fig:4.1}
\end{figure}
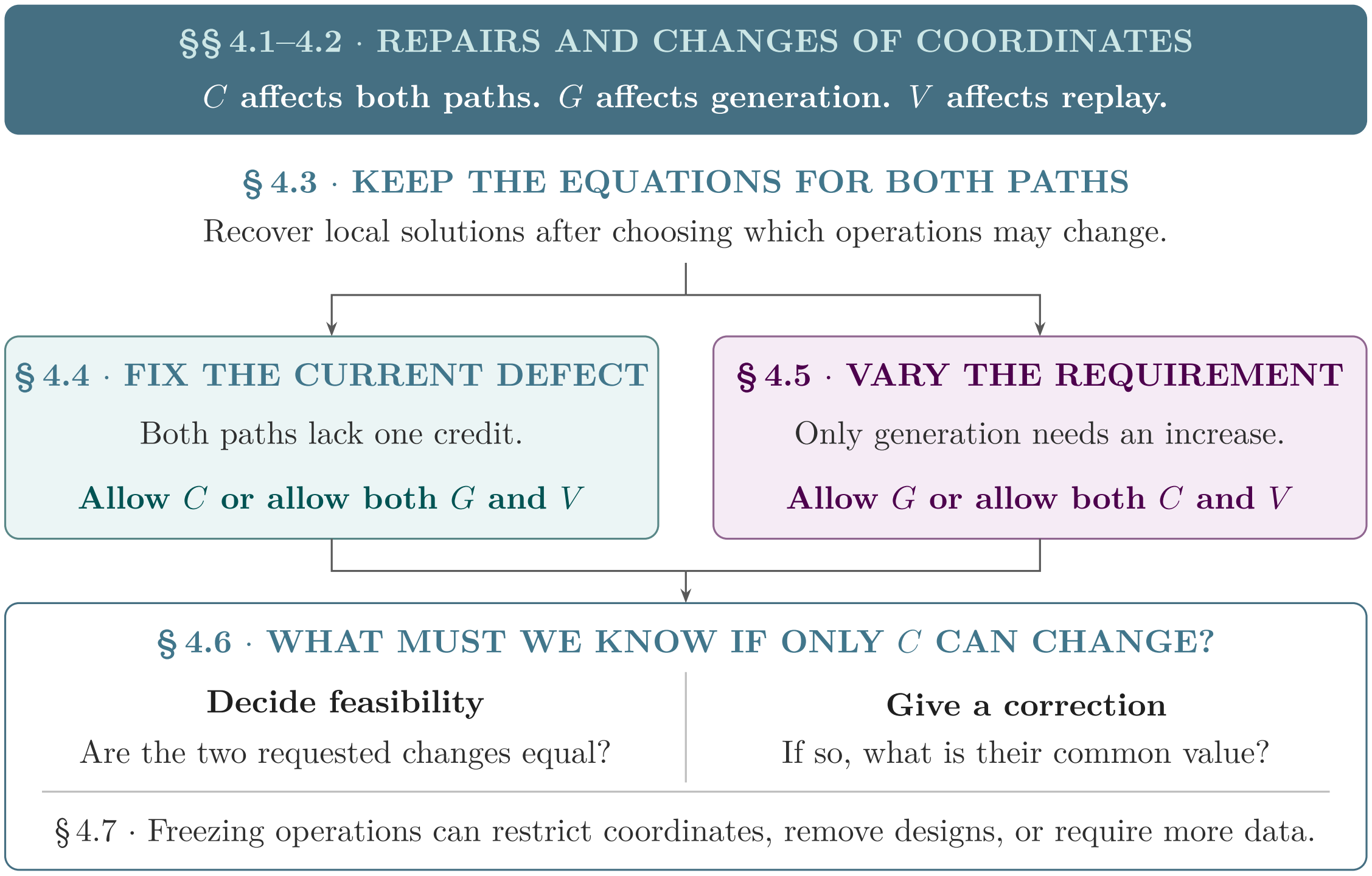

Readers who wish to follow the withdrawal calculations first may read
\S\ref{sec:4.1} for the two-path equations, ``Are Plan~C and Plan~GV the Same
Repair?'' in \S\ref{sec:4.2}, ``Extracting All Conditions for the Two Paths''
in \S\ref{sec:4.4}, and \S\ref{sec:4.5} in that order, returning to the general
theory in \S\ref{sec:4.3} to see how answers are reconstructed from a
precomputed local solution after permissions or requirements change.

\section{Formulating Equations from an Operation-Repair Problem (Q4)}\label{sec:4.1}

Begin with a concrete repair scenario. Starting from a state where credits are
missing on both the block generation and replay paths, suppose the shared
function \texttt{Finalize} cannot be modified, so we place a credit loop on
each of the generation and replay paths. Later, modifying the shared function
becomes permitted, and we consolidate the two loops into it. The final balance
does not change. Are these two different ways of writing the same repair, or
two distinct designs?

In Chapter~\ref{chap:3}, we distinguished the two plans with the same final
balance by their entry balance. Here we ask \emph{why} that observational
difference arises. Moving an amount credited just before entry on the
generation path into the shared function reduces the entry balance by that
amount; moving the same amount on the replay path allows both paths to keep
using a single shared function. What moved together are two pieces of data: the
three coefficients preserving the final balance, and the coordinate
representation of the intermediate state.

In this chapter, \textbf{Ariadne} is a mathematical construction: given a
specification of which parts of an operation are fixed, it computes, for each
permitted scope, all repairs and all isomorphisms between them~[1]. The portion
actually computed by ArchSig is cross-checked in Table~\ref{tab:7.2} of \S\ref{sec:7.2}.
Sections~\ref{sec:4.1}--\ref{sec:4.4} build repair equations from compositions
of invertible affine maps and determine which modifiable sites permit repair.
Section~\ref{sec:4.5} examines requirement changes after repair. Combining the
two in \S\S\ref{sec:4.6}--\ref{sec:4.7} reveals what additional information
about a new requirement must be measured as a result of restricting modifiable
sites.

In the withdrawal example, we need not assume that transaction execution or
block production as a whole is invertible. We fix one recipient and one
positive withdrawal amount, isolating only the part that adds a fixed amount to
the balance, and analyze what happens there first.

\subsection*{Representing Credit Positions as Paths}

Taking the withdrawal amount $D>0$ as unit, write $L_a(z)=z+aD$ for the
operation adding $aD$ to balance $z$, allowing rational coefficients
$a\in\mathbb{Q}$. Viewed as maps on the rational line, $L_b\circ L_a=L_{a+b}$
with inverse $L_{-a}$; negative coefficients are used to express differences
between two operations.

\begin{figure}[tbp]
\centering
\input{figures/04-complex}
\caption{The 3-vertex, 4-edge, 2-face complex of the two withdrawal paths and
its subcover. The two paths from $s$ through $m$ to $t$ together with the
specification edge $R$ form two faces $U_1$ (generation) and $U_2$ (replay),
overlapping on $W=\{s,m,t,C,R\}$ for gluing in Chapter~\ref{chap:5}. Shifting
the midpoint $m$ by $b$ changes $(C,G,V)$ by $(-b,+b,+b)$.}
\label{fig:4.2}
\end{figure}
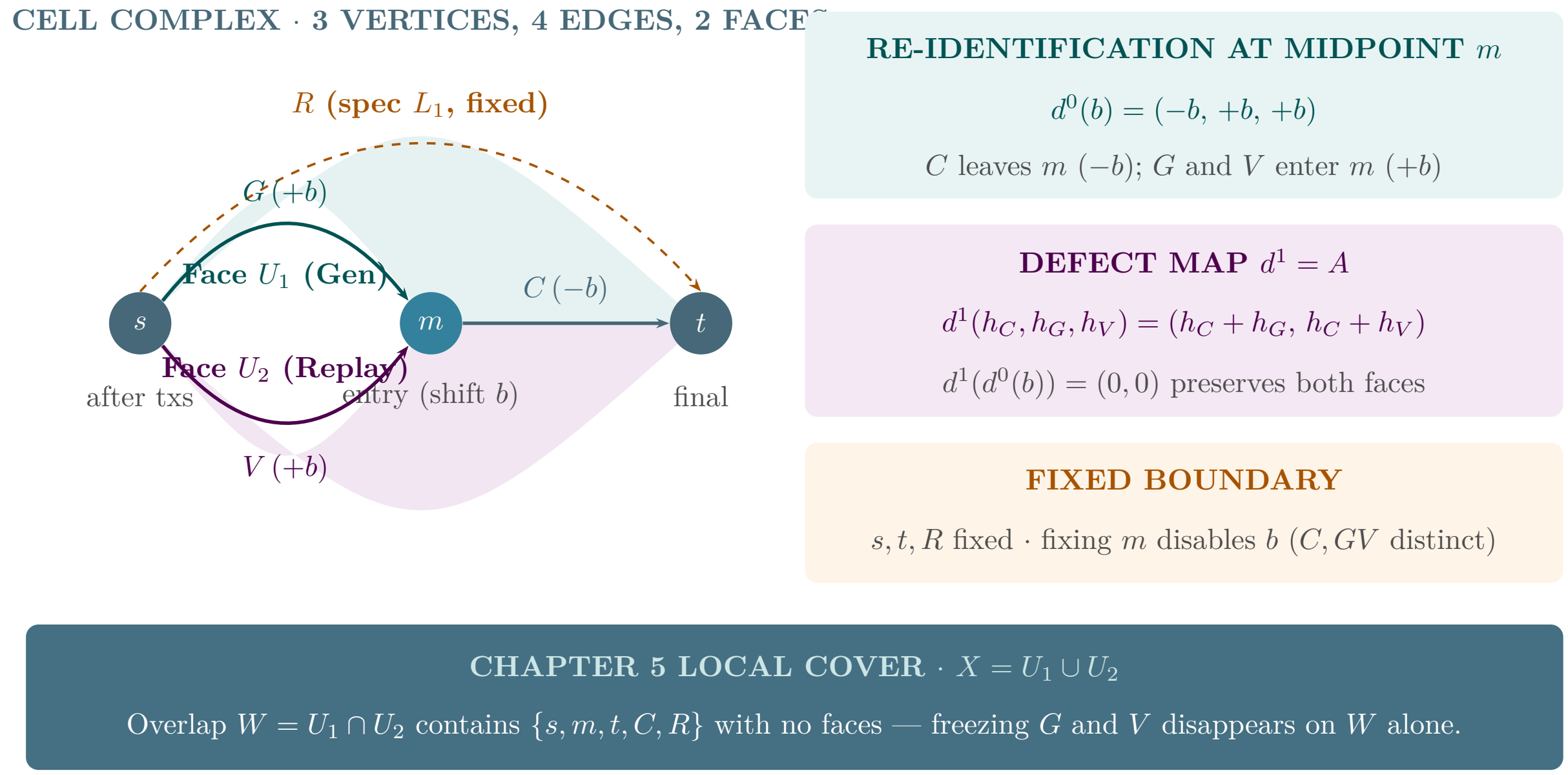

Take the post-transaction point as start vertex $s$, the shared-function entry
as midpoint $m$, and the final point as end vertex $t$. Two edges $G$ and $V$
run from $s$ to $m$, and one edge $C$ runs from $m$ to $t$. In addition, place
a fixed edge $R$ from $s$ to $t$ carrying the specified operation $L_1$. The
implementation need not execute $R$; its role is to provide a common start and
end point for the two paths being compared:
\[
\begin{aligned}
s&\xrightarrow{\,G\,}m\xrightarrow{\,C\,}t,&
L_c\circ L_g&=L_1,\\
s&\xrightarrow{\,V\,}m\xrightarrow{\,C\,}t,&
L_c\circ L_v&=L_1,\\
s&\xrightarrow{\ R\ }t,&
L_{\mathrm{spec}}&=L_1.
\end{aligned}
\]
The first two lines are execution paths and the last line is the specification.
We require each execution path's composite action to equal that of the
specification edge $R$. Such a pair of parallel paths is called a
\textbf{face}. Figure~\ref{fig:4.2} depicts this geometric complex of 3
vertices ($s,m,t$), 4 edges ($G,V,C,R$), and 2 faces, together with the
midpoint shift of \S\ref{sec:4.2} and the subcover $U_1,U_2,W$ used in
Chapter~\ref{chap:5}.

Even though generation and replay operate on independent copies of state, the
operation $C$ is the same. Sharing the midpoint $m$ represents sharing the
balance type there and the downstream operation; it does not assume that the
runtime values passing through $m$ in the two executions coincide.

Let $p=(c,g,v)$ be the triple of coefficients of a baseline version. Composing
each of the two longer paths with the inverse of $R$ leaves $L_{c+g-1}$ and
$L_{c+v-1}$. The pair of translation coefficients
\[
\delta(p)=(c+g-1,\,c+v-1)
\]
is the \textbf{defect} of this version, equal to the signed discrepancies of
Chapter~\ref{chap:3} divided by $D$. That measuring a single input balance
suffices here to learn the difference of operations is because the difference
of two translations does not depend on the input balance.

Perturb the three coefficients by $h=(h_C,h_G,h_V)$ (for instance, $h_G=1$
represents adding $D$~wei on the generation path). The post-edit defect is
\[
\delta(p+h)=\delta(p)+A(h),\qquad
A(h)=(h_C+h_G,\,h_C+h_V),
\]
so a repair is a correction $h$ satisfying $A(h)=-\delta(p)$. This equation
holds exactly even for finite changes of coefficients. To distinguish it from
first-order approximations appearing later, we identify the assumptions that
yield this exact linearity.

\subsection*{How Corrections Are Transported Under Composition}

When balance units change midway along a path, an amount added before the
conversion cannot simply be added to an amount added after it; the earlier
correction must first be transported through the downstream operation. We
organize this into a general linear setting in which intermediate states are
vertices, functions/modules are edges ($\rho_e$ for linear conversions such as
unit scaling, $\ell_e$ for constant offsets), and specification conditions
requiring two paths to agree are faces.

\begin{setting}[Affine operations and fixed part]\label{set:4.1}
Over a field $k$, let there be finitely many vertices, edges, and faces, with
all paths of finite length. Assign a finite-dimensional vector space $X_i$ to
each vertex $i$. The baseline operation of an edge $e:s\to t$ is
\[
\widetilde L_e(z)=\rho_e z+\ell_e,\qquad
\rho_e:X_s\xrightarrow{\sim}X_t,\quad \ell_e\in X_t,
\]
where $\rho_e$ is a linear isomorphism. Permitted edits keep the linear part
fixed and add a correction $h_e\in X_t$ at the target vertex:
$L_e^h(z)=\widetilde L_e(z)+h_e$. Whenever two affine maps share the same
linear part, the difference of their constant terms uniquely determines this
correction.

A path is a sequence of edges traversed in order; writing $\alpha\beta$ for
path $\alpha$ followed by path $\beta$, we have $\rho_{\alpha\beta}=
\rho_\beta\rho_\alpha$. Each face $f$ specifies two paths $l_f,r_f$ with the
same start and end vertices, whose linear parts are assumed to agree (otherwise
no change of constant terms can make the two maps coincide). Under this
assumption,
\[
\delta_f=\widetilde L_{l_f}(z)-\widetilde L_{r_f}(z)
\]
is independent of the starting value $z$. The Law on each face requires this
difference to be $0$.

Collect the fixed vertices, edges, and faces into a subcomplex $P$ (if an edge
is fixed, its endpoints are in $P$; if a face is fixed, both of its paths are
in $P$). Assume the Laws on fixed faces already hold. Corrections on fixed
edges are set to $0$, and state representations at fixed vertices are not
changed. Partition the remaining edges into always-modifiable edges and
candidate edges requiring explicit permission. Let $\mathcal{E}$ be the set of
candidate edges, and $M\subseteq\mathcal{E}$ the permitted change scope.
\end{setting}

In the withdrawal example, every vertex space is $\mathbb{Q}$ with $D$ as unit
and all linear parts are the identity. The edge $R$ and its endpoints $s,t$ are
fixed, and the candidate edges are $C,G,V$. Whether the midpoint $m$ is also
placed in $P$ is chosen below depending on what we wish to observe.

\begin{lemma}[Path correction]\label{lem:4.2}
Let $T_\beta(h)$ denote the net correction at the end of a path $\beta$. It is
computed recursively by
\[
T_{\varnothing}(h)=0,\qquad T_e(h)=h_e,\qquad
T_{\alpha\beta}(h)=\rho_\beta T_\alpha(h)+T_\beta(h).
\]
In particular, $T_\beta$ is linear in $h$, and the corrected path action is
$L_\beta^h(z)=\widetilde L_\beta(z)+T_\beta(h)$.
\end{lemma}

\begin{proof}
For length $0$ and a single edge, this holds by definition. If it holds for
paths $\alpha$ and $\beta$, then
\[
\begin{aligned}
L_\beta^h(L_\alpha^h(z))
 &=\widetilde L_\beta\bigl(\widetilde L_\alpha(z)+T_\alpha(h)\bigr)+T_\beta(h)\\
 &=\widetilde L_{\alpha\beta}(z)+\rho_\beta T_\alpha(h)+T_\beta(h).
\end{aligned}
\]
Induction on path length yields the claim; the last two terms are linear in $h$.
\end{proof}

If the same edge appears twice in a path, the same variable contributes twice;
if two faces share an edge, that variable appears in both equations. Assigning
independent corrections per face would lose this coupling. The shared variable
$h_C$ in both withdrawal equations arises for precisely this reason.

\section{Existence of Repairs, Distinct Repairs, and Repair Symmetries}\label{sec:4.2}

Should two edge edits that satisfy the same Laws be regarded as the same
repair? Proposition~\ref{prop:1.12} in Chapter~\ref{chap:1} addressed cases
where different operator coefficients are related by a change of basis. Here we
ask whether the difference between two repairs arises purely from shifting the
origin of intermediate states. We compute the effect of origin shifts on edges,
classify repairs, and compare Plan~C and Plan~GV; at the end of the section, we
also derive the translation relating the two plans from the basis-change
formula of \S\ref{sec:1.7}.

When all three sites may change and the origin at the midpoint may shift,
Plan~C transforms into Plan~GV; if entry balances are compared in a fixed
coordinate system, this shift is disallowed. Including this distinction, for
every change scope $M$ we separate three questions (the spaces in the table are
defined below).

\begin{xltabular}{\linewidth}{@{}p{0.32\linewidth}p{0.24\linewidth}L@{}}
\toprule
Question & Space giving the answer & What is seen in the two withdrawal plans \\
\midrule
\endhead
Can it be repaired within the permitted scope? & Defect class remaining in $H_M^2$ & Even when $C$ is forbidden, permitting $G$ and $V$ allows repair \\
\addlinespace[3pt]
What distinct ways to repair remain? & Difference of solutions remaining in $H_M^1$ & With all three sites permitted, whether Plan~C and Plan~GV differ depends on whether the entry origin may shift \\
\addlinespace[3pt]
Which coordinate changes preserve a single repair? & $H_M^0$ & Fixing start and end vertices leaves only the identity \\
\bottomrule
\end{xltabular}

\subsection*{Moving Vertices and Repairing Edges}

Shift the state representation at each vertex $i$ by a translation
$z\mapsto z+b_i$. To express an edited edge in the new coordinates, subtract
$b_s$ at the start, apply the edge, and add $b_t$ at the end:
\[
L_e^h(z-b_s)+b_t=\widetilde L_e(z)+h_e+b_t-\rho_e b_s.
\]
Assignments of values to vertices, edges, and faces are called $0$-, $1$-, and
$2$-\textbf{cochains}, respectively (degree~$0$ records coordinate shifts at
intermediate points, degree~$1$ records corrections at processing sites, and
degree~$2$ records discrepancies at specification conditions). Values lie in
$X_i$ at vertex $i$, and in the target vertex's space on edges and faces. Write
$C^0,C^1,C^2$ for the spaces of cochains vanishing on the fixed subcomplex $P$.
Define the maps sending vertex shifts to edge changes and edge changes to face
changes by
\[
(d^0b)_e=b_t-\rho_e b_s,\qquad
(d^1h)_f=T_{l_f}(h)-T_{r_f}(h).
\]
By the closure condition on $P$, both maps preserve vanishing on $P$.

\begin{lemma}[Re-identification leaves the defect unchanged]\label{lem:4.3}
The post-edit defect is $\delta+d^1h$, and $d^1d^0=0$.
\end{lemma}

\begin{proof}
The first equality follows by applying Lemma~\ref{lem:4.2} to both sides of
each face and subtracting. Composing vertex shifts along a path $\beta:s\to t$
cancels intermediate shifts: substituting into the recursion of
Lemma~\ref{lem:4.2} gives $T_\beta(d^0b)=b_t-\rho_\beta b_s$ by induction.
Because the two paths of a face share endpoints and linear parts, their
difference is $0$.
\end{proof}

Here $d^0$ represents the effect of changing state representations, while $d^1$
represents the effect observable on faces. Their composite is $0$, so the image
of $d^0$ lies inside the kernel of $d^1$: changes coming solely from
re-representation are a subset of changes invisible to all face Laws. When the
reverse inclusion fails, the quotient below measures the gap.

One care is needed: the constraint of not modifying a forbidden edge is not
merely $h_e=0$, but also requires that shifting intermediate coordinates not
push a nonzero correction onto a forbidden edge ($(d^0b)_e=0$). When both
endpoints use the same units, shifting both origins by the same amount leaves
the edge unchanged; fixing both endpoints individually would discard valid
isomorphisms. We therefore collect only those coordinate shifts that leave
forbidden edges unchanged:
\[
C_M^1=\{h\in C^1\mid h_e=0\ (e\in\mathcal{E}\setminus M)\},
\qquad C_M^0=(d^0)^{-1}(C_M^1),
\]
imposing $b_t=\rho_e b_s$ on forbidden edges, and setting $C_M^2=C^2$.

\subsection*{Morphisms Between Repairs}

When a vertex shift $b$ yields $h'=h+d^0b$, we call $b$ a
\textbf{re-identification} from repair $h$ to repair $h'$. Composition of
re-identifications is addition, and inverses are given by negation. Write
$\mathcal{R}_M$ for the groupoid whose objects are repairs and whose morphisms
are re-identifications. If multiple $b$ connect the same two repairs, they are
counted as distinct morphisms.

\subsection*{Three Spaces Measuring Existence, Differences, and Symmetries}

Our presentation has only vertices, edges, and faces. For the cochain complex
$C_M^0\xrightarrow{d^0}C_M^1\xrightarrow{d^1}C^2$, the quotient spaces
(\textbf{cohomology}) extracting essential obstructions, design freedom, and
symmetries after modding out representation changes and repairable errors are
\[
H_M^0=\ker d^0,\qquad
H_M^1=\ker(d^1|_{C_M^1})/d^0 C_M^0,\qquad
H_M^2=C^2/d^1 C_M^1,
\]
where the domain of $d^0$ in $H_M^0$ is $C_M^0$, and $H_M^1$ is well-defined by
Lemma~\ref{lem:4.3}. If further relations among faces were imposed, the numerator
of degree~$2$ would also take the kernel of the next differential; we assume no
such higher relations in this chapter.

\begin{theorem}[Classification of relative repairs via Ariadne]\label{thm:4.4}
Under Setting~\ref{set:4.1}, for every change scope $M\subseteq\mathcal{E}$:
\begin{enumerate}
\item A repair exists if and only if the defect class $[\delta]$ vanishes in
  $H_M^2$.
\item Whenever at least one repair exists, $H_M^1$ acts freely and transitively
  on the set of isomorphism classes of repairs (choosing one class as origin
  identifies every class uniquely with an element of $H_M^1$).
\item The automorphism group of every repair is $H_M^0$, independent of the
  permitted scope $M$.
\end{enumerate}
\end{theorem}

\begin{proof}
Subtracting the baseline operation from a repaired operation yields a unique
constant $h_e$ per edge because their linear parts agree; conversely, adding
$h_e$ recovers the operation. The fixed and forbidden conditions mean precisely
$h\in C_M^1$. By Lemma~\ref{lem:4.3}, satisfaction of all face Laws is
equivalent to
\[
d^1 h=-\delta,
\]
which has a solution if and only if condition~(1) holds.

Fix one solution $h_0$. Every other solution is uniquely written as $h_0+z$
with $z\in\ker(d^1|_{C_M^1})$. Two choices of $z$ yield isomorphic repairs if
and only if their difference lies in $d^0 C_M^0$. Hence addition of elements of
$H_M^1$ is well-defined on isomorphism classes, and for any two classes there is
a unique element of $H_M^1$ carrying one to the other; the difference class of
two solutions is independent of the chosen basepoint $h_0$.

Finally, the shifts $b$ fixing a solution are precisely those with $d^0b=0$.
Every such $b\in C^0$ automatically satisfies the constraint on every forbidden
edge, so the kernel is the same for all $M$.
\end{proof}

A nonempty set equipped with a free and transitive group action is called a
\textbf{principal homogeneous space} (\textbf{torsor}) for that group; this is
the single-point case of the torsors in \S\ref{sec:1.7}. In statement~(2) of
Theorem~\ref{thm:4.4}, choosing one isomorphism class as origin puts all
classes in bijection with $H_M^1$, though the equations alone do not canonically
select an origin. Since we classify isomorphism classes, even when $H_M^1=0$
(a single isomorphism class) there can be multiple distinct repairs inside that
class.

\subsection*{What Morphisms Fixing a Repair Represent}

In the withdrawal example, both start and end vertices are fixed. Shifting the
midpoint origin by any nonzero amount changes the corrections on $G$ and $V$
entering it, so the only re-identification preserving a repair is the identity
and $H_M^0=0$. To see what $H_M^0$ records, temporarily leave all vertex
origins unfixed. Connect three vertices by three edges $e_{01},e_{12},e_{02}$,
requiring the two-edge path to agree with the direct edge. Placing the same
field $k$ at every vertex, taking identity linear parts, and allowing all edges
to change gives
\[
d^0(b_0,b_1,b_2)=(b_1-b_0,\,b_2-b_1,\,b_2-b_0),\qquad
d^1(u,v,w)=u+v-w.
\]
Here $d^1$ is surjective, and whenever $w=u+v$ we have
$d^0(0,u,u+v)=(u,v,w)$, so repairs exist and form a single isomorphism class.
Yet the re-identifications preserving a given repair are precisely $(b,b,b)$:
edges transmit only differences between endpoints, leaving a common origin
undetermined. Fixing the origin at vertex~$0$ reduces this automorphism group
to the identity while leaving $(0,u,u+v)$ available, so there is still one
isomorphism class. Recording only feasibility and isomorphism classes would have
erased the distinction before and after fixing the origin.

\subsection*{Are Plan C and Plan GV the Same Repair?}

Compute for the withdrawal example with start and end vertices fixed and the
midpoint $m$ free to translate. Taking the amount as unit, the complex is
\[
\mathbb{Q}\xrightarrow{d^0}\mathbb{Q}^3
 \xrightarrow{d^1}\mathbb{Q}^2,\qquad
b\longmapsto(-b,b,b),\qquad d^1=A.
\]
Consistent with the edge orientations in Figure~\ref{fig:4.2}, $C$ leaves $m$
(minus sign) while $G$ and $V$ enter $m$ (plus signs). The map $A$ is
surjective with kernel spanned by $(-1,1,1)$. When all three sites are
permitted, $H^2=H^1=H^0=0$. Starting from no-credit, the repairs form the line
$(1-b,b,b)$, and the re-identification from Plan~C to Plan~GV is given by
$b=1$.

Now compare measured entry balances. The re-identification $b=1$ increases the
entry value by $D$, so an observation reading the balance in the same wei
representation is not preserved by this re-identification, violating the
condition in \S\ref{sec:1.9} for an observation to descend to isomorphism
classes. Preserving entry readings requires $b=0$. Adding $m$ to the fixed
subcomplex $P$ forces $C^0=0$, leaving $H^1=\ker A$ one-dimensional: Plan~C and
Plan~GV now lie in distinct isomorphism classes.

\textbf{Fixing the entry vertex is different from freezing the entry balance at
its pre-edit value.} The former restricts coordinate changes when comparing the
two plans, whereas the latter would forbid the very balance change that Plan~GV
requires. Recomputing the entry balance in ArchSig and recording it as the
distinguishing difference between the two plans served precisely to separate
these two conditions.

This calculation concerns the presentation retaining only balance translations:
not every point on the rational line can be implemented as a loop, nor do we
claim an isomorphism of the entire Geth programs. Nonetheless, the exact
difference picked up by observation is isolated as the one-dimensional line of
solution differences.

\subsection*{Recovering Translations from Chapter~\ref{chap:1}'s Basis Changes}

When the entry origin is free, which operation in the quotient stack of
Proposition~\ref{prop:1.12} corresponds to the translation taking Plan~C to
Plan~GV? A nonzero translation moves the origin and is therefore not a linear
basis change on $X_i$. We use \textbf{homogeneous coordinates}---the standard
device in geometry and computer graphics for representing translations by
matrix multiplication---appending a constant-$1$ coordinate at each vertex $i$,
so $z\in X_i$ is written $(z,1)\in X_i\oplus k$. Restricting to points whose
last coordinate is $1$, edge operations and origin shifts are represented by
the linear maps
\[
A_e(h)=
\begin{pmatrix}
\rho_e & \ell_e+h_e\\
0 & 1
\end{pmatrix},
\qquad
P_i(b_i)=
\begin{pmatrix}
I & b_i\\
0 & 1
\end{pmatrix},
\]
where $I$ is the identity on $X_i$. Since $A_e(h)(z,1)=(L_e^h(z),1)$, matrix
multiplication computes path composition. If two paths agree for all $z$,
evaluating at $z=0$ equates their last columns, and subtracting equates their
linear parts; hence face Laws can be imposed as matrix equalities.

In \S\ref{sec:1.7}, basis change on a unary operation was
$A_e\mapsto g_t^{-1}A_e g_s$. Restricting to $g_i=P_i(-b_i)$, we have
$P_i(-b_i)^{-1}=P_i(b_i)$ and
\[
P_t(b_t)A_e(h)P_s(-b_s)=
\begin{pmatrix}
\rho_e & \ell_e+h_e+b_t-\rho_e b_s\\
0 & 1
\end{pmatrix}
=A_e(h+d^0b).
\]
Our differential $d^0$ appears verbatim in the upper-right column. Setting
$b_i=0$ on fixed vertices and requiring the upper-right column to remain
unchanged on forbidden edges leaves precisely $b\in C_M^0$. In the withdrawal
example with $D>0$ as unit, taking $g_m=P_m(-1)$ at the midpoint alone
multiplies $C$ on the right by $P_m(-1)$ and $G,V$ on the left by $P_m(1)$,
changing the upper-right coefficients from $(1,0,0)$ to $(0,1,1)$.

Thus, taking repaired matrices of this form inside the framed-realization
construction of Proposition~\ref{prop:1.12} and restricting morphisms to
permitted translations recovers $\mathcal{R}_M$: $h_e$ is uniquely read from
the upper-right column, $b_i$ from the basis change, and matrix multiplication
matches addition of translations. This is the \textbf{action groupoid} whose
objects are solutions and whose morphisms retain the group elements moving one
solution to another. This comparison applies to framed presentations over $k$;
we do not claim equivalence with the full quotient stack allowing arbitrary
basis changes or families admitting only local bases.

\section{What Can Be Computed Before Fixing the Change Scope}\label{sec:4.3}

In the preceding classification, the cochain complex changed whenever the
permitted scope $M$ changed. Early in development, it is hard to foresee which
modules or functions will later be frozen. Saving only a single local repair
from one team offers no guarantee that it will survive another team's
constraints; conversely, solving the entire system in advance for every
possible permission subset would require solving exponentially many problems in
the number of candidate sites.

In this section we show that \textbf{if each module constructs a local
presentation once before freezing decisions are made, then the totality of
repairs and re-identifications can be recovered afterward for any specified
change scope}. We first reread Chapter~\ref{chap:2}'s calculation in this
order.

\subsection*{Exposed Relations and Formulas Restoring Internal Values}

Start from the no-credit version. Without fixing the entry balances, denote
them by $x$ on generation and $y$ on replay. Since the baseline is $0$, $c,g,v$
below denote both corrections and post-edit coefficients.

\begin{xltabular}{\linewidth}{@{}p{0.16\linewidth}p{0.22\linewidth}p{0.26\linewidth}L@{}}
\toprule
Path & Relation at entry & Final balance requirement & Equation after eliminating entry balance \\
\midrule
\endhead
Generation & $x=B+gD$ & $x+cD=B+D$ & $c+g=1$ \\
\addlinespace[3pt]
Replay & $y=B+vD$ & $y+cD=B+D$ & $c+v=1$ \\
\bottomrule
\end{xltabular}

Examine carefully what the generation side must retain. From $c+g=1$ alone, any
$c$ allows $g=1-c$. Suppose we also eliminated $g$ at this stage and reported
only ``any $c$ is accepted.'' If $G$ is later frozen, the report no longer has
a place to impose $g=0$, even though only $c=1$ is now admissible. Although $G$
is used only by the generation side, it must be retained because it may be
frozen later.

The entry balance $x$ is different: it is not a candidate edit site, nor is its
value prescribed by the other path. Once $c,g$ are chosen, $x$ is recovered by
$x=B+gD$. We therefore retain the relation on $(c,g)$ together with the
reconstruction formula for $x$. Doing the same on the replay side lets us later
match $c$ and set forbidden coefficients to $0$.

Compared with the edge presentation of \S\ref{sec:4.2}, entry balances are
values obtained by applying corrected operations to one input; they do not add
new edit sites to the complex. The general construction below also handles
multiple genuinely free internal edges. To avoid confusion with entry balances
$x,y$, we write $\eta$ for the vector of such internal variables. A single
reconstruction formula may not recover all possibilities (the symbols in the
table are defined below).

\begin{xltabular}{\linewidth}{@{}p{0.34\linewidth}L@{}}
\toprule
What to retain & What it is used for \\
\midrule
\endhead
External relation $R_{\mathrm{ext}}$ & Select admissible external values without inspecting the interior \\
\addlinespace[3pt]
Kernel $N$ & Record differences among internal solutions keeping external values fixed \\
\addlinespace[3pt]
Section $s$ & Reconstruct one internal solution from an admissible external value \\
\addlinespace[3pt]
Re-identification $b$ & Match morphisms between solutions with morphisms on other parts \\
\bottomrule
\end{xltabular}

\subsection*{Freedom Remaining After Eliminating Linear Relations}

\begin{lemma}[Elimination without losing local solutions]\label{lem:4.5}
Let $X,Z,V$ be finite-dimensional vector spaces, $L:X\to V$ and $F:Z\to V$
linear maps, and $r\in V$. Regard $\eta\in X$ as internal variables to
eliminate and $z\in Z$ as variables to retain, governed by $L\eta+Fz=r$. Let
$\pi:V\to V/\mathrm{im}\,L$ be the quotient map, and set
\[
R_{\mathrm{ext}}=\{z\in Z\mid \pi Fz=\pi r\},\qquad N=\ker L.
\]
Then the solution set is in bijection with $R_{\mathrm{ext}}\times N$,
preserving $z$.
\end{lemma}

\begin{proof}
For fixed $z$, the equation is $L\eta=r-Fz$, which is solvable if and only if
$r-Fz\in\mathrm{im}\,L$, i.e., $z\in R_{\mathrm{ext}}$. Choose a basis of
$\mathrm{im}\,L$, pick one preimage in $X$ for each basis vector, and extend
linearly to obtain a \textbf{section} (a right inverse returning one internal
solution for each admissible demand) $s:\mathrm{im}\,L\to X$ satisfying
$Ls=\mathrm{id}$.

For $z\in R_{\mathrm{ext}}$, $s(r-Fz)$ is one solution, and every other
solution with the same $z$ differs from it by a unique $n\in N$. This defines
two maps:
\[
\begin{aligned}
\mathrm{rec}(z,n)&=(s(r-Fz)+n,\,z),\\
\mathrm{coord}(\eta,z)&=(z,\,\eta-s(r-Fz)).
\end{aligned}
\]
Substituting the second into the first returns $(\eta,z)$, and the reverse
substitution returns $(z,n)$. If $R_{\mathrm{ext}}$ is empty, both sides are
empty.
\end{proof}

The quotient $V/\mathrm{im}\,L$ is the \textbf{cokernel} of $L$: it identifies
differences absorbable by internal edits and captures the constraints that the
interior alone cannot resolve. By contrast, the kernel $N$ is the internal
freedom remaining while exposing the same external value. For feasibility alone
$R_{\mathrm{ext}}$ suffices, whereas reconstructing all repairs also requires
$N$.

For instance, split a shared function into two stages with internal credits
$\eta_1,\eta_2$ and an external credit $z$ summing to $1$. Since
$L(\eta_1,\eta_2)=\eta_1+\eta_2$ is surjective, every $z$ is admissible. Taking
$s(a)=(a,0)$ gives internal solutions
\[
(\eta_1,\eta_2)=(1-z,0)+(-u,u),\qquad u\in k.
\]
Saving only $u=0$ would lose the option of crediting in the second stage.
Conversely, if the second stage might be frozen later, $\eta_2$ must be kept
alongside $z$ from the outset. Which variables may be treated as internal
depends not only on which file contains them, but also on which future
questions will be asked.

\subsection*{Local Presentations That Also Restore Morphisms}

Lemma~\ref{lem:4.5} suffices to recover solutions, yet changing how an
operation is represented also moves the post-elimination coordinates. How must
the kernel component transform so that the original re-identifications are
recovered?

Cover the presentation of Setting~\ref{set:4.1} by finitely many
subpresentations $U_i$ covering all vertices, edges, and faces, each containing
both endpoints of every edge it includes and both paths of every face it
includes. On each $U_i$, decompose the space of $1$-cochains vanishing on fixed
edges as $X_i\oplus Z_i$, placing in $X_i$ \textbf{only edges that are not
shared with any other part and are always modifiable}, while placing all
candidate edges and all shared edges (even if always modifiable) in $Z_i$.

Working on one part and omitting the index $i$, write $Jb$ for the effect of a
vertex shift $b$ on internal edges $X_i$ and $Kb$ for its effect on the
remaining edges $Z_i$, so the differentials read
\[
d^1(\eta,z)=L\eta+Fz,\qquad d^0b=(Jb,Kb),\qquad LJ+FK=0,
\]
the last identity being Lemma~\ref{lem:4.3}. Apply Lemma~\ref{lem:4.5} with
$r=-\delta|_{U_i}$. Since a re-identification $b$ sends $(\eta,z)$ to
$(\eta+Jb,z+Kb)$, the new internal kernel component is
\[
\begin{aligned}
\eta+Jb-s(r-F(z+Kb))
 &=\eta-s(r-Fz)+Jb+sFKb\\
 &=n+(\mathrm{id}-sL)Jb.
\end{aligned}
\]
Because $L(\mathrm{id}-sL)=0$, the added term indeed lies in $N=\ker L$. Thus the
precomputed local presentation has objects and morphisms
\[
(z,n)\in R_{\mathrm{ext}}\times N,\qquad
b:(z,n)\longmapsto\bigl(z+Kb,\ n+(\mathrm{id}-sL)Jb\bigr).
\]
Morphisms record the original $b$, not merely the coordinate change: even if
shifting both ends of an edge equally leaves the operation unchanged, that
re-identification remains distinct from the identity morphism.

\begin{theorem}[Uniform reconstruction across all change scopes]\label{thm:4.6}
Construct the local presentation above once for each part $U_i$. For every
change scope $M\subseteq\mathcal{E}$, there is a pair of mutually inverse
functors between $\mathcal{R}_M$ and the groupoid of tuples of local data
satisfying:
\begin{enumerate}
\item For objects, every forbidden candidate edge has coordinate $0$, and the
  values of $z$ agree on every shared edge.
\item For morphisms, both source and target objects satisfy~(1), and the values
  of $b$ agree at every shared vertex.
\end{enumerate}
This equivalence commutes with enlarging $M$. That is, global repairs and
tuples of local data satisfying~(1)--(2) convert into each other bijectively
without loss of information.
\end{theorem}

\begin{proof}
\textbf{Global to local.} Restrict a global repair to each part and apply
$\mathrm{coord}$ from Lemma~\ref{lem:4.5}. Since all shared and candidate edges
were kept in $z$, condition~(1) holds. Restricting a global vertex shift $b$ to
each part shifts local objects as computed above and preserves addition and
$0$, defining a functor.

\textbf{Local to global.} Apply $\mathrm{rec}$ to each local object satisfying
condition~(1). Because shared edge values are untouched by $\mathrm{rec}$,
every edge receives the same correction from any part containing it. Every face
lies together with its two paths in some part where the equation holds, so the
assembled global correction satisfies all face Laws while remaining $0$ on
fixed and forbidden edges.

By condition~(2), vertex values glue identically. Since $h'-h=d^0b$ holds on
every edge, the glued $b$ is a global re-identification; on forbidden edges
both pre- and post-shift corrections are $0$, so $b\in C_M^0$. Composition and
identities are preserved vertexwise.

\textbf{Inverses and scope enlargement.} The two composites are the identity on
objects by the mutual inverses of Lemma~\ref{lem:4.5} and on morphisms by
vertexwise agreement. Enlarging $M$ simply drops some conditions $z_e=0$
without changing the formulas of either functor.
\end{proof}

Changing the section from $s$ to $s'$ shifts the internal coordinate of the
same solution to $n+(s-s')(r-Fz)$, where $(s-s')(r-Fz)\in N$ and $\mathrm{rec}$
recovers the same $\eta$. If the cover is refined, one can reconstruct globally
and re-express in the new cover; passing through three covers in sequence
cancels intermediate reconstruction and coordinate extraction, agreeing with
direct transfer. What enabled this is mutual reconstruction on both objects and
morphisms, stronger than merely extracting a single representative.

\section{Recovering All Change Scopes from Obstructions to Repair}\label{sec:4.4}

We can now reconstruct solutions for any specified scope. Next, we want to
describe the minimal permissions that enable repair before choosing scopes one
by one.

A scope $M$ is \textbf{inclusion-minimal} if repair is possible within $M$ and
impossible in every proper subset of $M$. Permitted sites need not all be used,
so enlarging $M$ never destroys existing solutions. For finitely many
candidates, deleting sites one by one from a feasible scope while maintaining
feasibility leaves an inclusion-minimal scope; the problem is how to ensure no
minimal scope is missed depending on deletion order.

\subsection*{Factoring Out Always-Permitted Changes First}

Write the global equation as
\[
L\eta+\sum_{e\in\mathcal{E}}F_e h_e=-\delta,
\]
where $\eta$ now also includes always-modifiable shared edges that were still
retained in Theorem~\ref{thm:4.6}: they could not be eliminated independently
before matching shared values, but once matched they act as single global
variables.

Set $W=C^2/\mathrm{im}\,L$ with quotient map $\pi$, and project the required
correction and each candidate's effect into $W$:
\[
o=\pi(-\delta),\qquad B_e=\pi F_e,\qquad
W_M=\sum_{e\in M}\mathrm{im}\,B_e.
\]
By Lemma~\ref{lem:4.5}, repairability within $M$ is equivalent to $o\in W_M$;
once candidate values are chosen, the remaining internal solution is recovered
by the same section and kernel. Moreover, $W/W_M$ quotients first by
$\mathrm{im}\,L$ and then by the permitted candidate images, so it is naturally
isomorphic to $H_M^2$ of Theorem~\ref{thm:4.4}, with the image of $o$
corresponding to $-[\delta]$.

\subsection*{Quantities Preserved by All Permitted Changes}

When only $C$ may be edited, the difference between the two paths' multipliers
is invariant; any requirement that alters this difference cannot be met. In
general, we seek quantities preserved by all permitted edits that the
requirement changes.

\begin{theorem}[Dual classification of change scopes]\label{thm:4.7}
For each linear functional $\lambda:W\to k$, set
$E_\lambda=\{e\in\mathcal{E}\mid \lambda B_e\ne 0\}$, the set of candidates
capable of changing $\lambda$. The following three conditions are equivalent:
\begin{enumerate}
\item Repair is possible within $M$.
\item $o\in W_M$.
\item $M\cap E_\lambda\ne\varnothing$ for every $\lambda$ with $\lambda(o)\ne 0$.
\end{enumerate}
\end{theorem}

\begin{proof}
The equivalence of~(1) and~(2) was just shown. If $M$ is disjoint from some
$E_\lambda$, then $\lambda$ vanishes on every element of $W_M$,
so $o$ cannot lie in $W_M$ whenever $\lambda(o)\ne 0$.

Conversely, if $o\notin W_M$, extend a basis of $W_M$ by $o$ and then to a
basis of $W$. Defining $\lambda$ to send $o$ to $1$ and all other basis vectors
to $0$ gives $\lambda(o)=1$ while $M\cap E_\lambda=\varnothing$.
\end{proof}

A set intersecting every member of a family of sets is called a
\textbf{hitting set} of that family. Feasible change scopes are precisely the
hitting sets of $\{E_\lambda\mid \lambda(o)\ne 0\}$. When $o=0$, no sets need
be hit and $M=\varnothing$ suffices. Conversely, when repair is impossible even
with all candidates permitted, a separating functional yields
$E_\lambda=\varnothing$, which no $M$ can hit. This distinguishes ``no
constraints'' from ``an unsatisfiable constraint.''

The same structure appeared in Proposition~\ref{prop:3.3}: for observation, one
picks at least one item separating each pair with different answers; for
repair, one permits at least one site capable of changing each linear
functional witnessing infeasibility. The former rests on observation fibers,
the latter on separating subspaces; both reduce to hitting sets once the
counterexamples to eliminate have been constructed.

\subsection*{Extracting All Conditions for the Two Paths}

In the withdrawal example, after eliminating entry balances, $W=\mathbb{Q}^2$,
the three columns of $A:\mathbb{Q}^3\to W$ are $a_C=(1,1)$, $a_G=(1,0)$,
$a_V=(0,1)$, and the required change is $o=(1,1)-A(p)$.

Starting from no-credit, achieving one credit on both paths requires
$o=(1,1)$. Here two sets suffice in Theorem~\ref{thm:4.7}. Writing
$\lambda(z_1,z_2)=\alpha z_1+\beta z_2$, the condition $\lambda(o)\ne 0$ is
$\alpha+\beta\ne 0$. Since $\lambda(a_C)=\alpha+\beta$, every $E_\lambda$
contains $C$; since $\lambda(a_G)=\alpha$ and $\lambda(a_V)=\beta$, at least
one of $G$ or $V$ also lies in $E_\lambda$. Reading the first coordinate alone
gives $\{C,G\}$, the second alone gives $\{C,V\}$, and every other $E_\lambda$
contains one of these two.

Hence we must permit either $C$, or both $G$ and $V$. Solving the equations in
each case and listing all binary solutions yields:

\begin{xltabular}{\linewidth}{@{}p{0.28\linewidth}p{0.18\linewidth}L@{}}
\toprule
Permitted scope $M$ & Selectable placements & Reason \\
\midrule
\endhead
$\varnothing$, $\{G\}$, $\{V\}$ & None & At least one path cannot be credited \\
\addlinespace[3pt]
$\{C\}$, $\{C,G\}$, $\{C,V\}$ & \texttt{C} & One path forces $C$, forbidding extra credit on the other \\
\addlinespace[3pt]
$\{G,V\}$ & \texttt{GV} & $C$ stays $0$, so both $G$ and $V$ are needed \\
\addlinespace[3pt]
$\{C,G,V\}$ & \texttt{C}, \texttt{GV} & $c$ can be chosen as either $0$ or $1$ \\
\bottomrule
\end{xltabular}

The inclusion-minimal scopes are $\{C\}$ with $(c,g,v)=(1,0,0)$ and $\{G,V\}$
with $(0,1,1)$; both are unique over $\mathbb{Q}$ and return to loop
placements. When all three sites are permitted, $(1/2,1/2,1/2)$ is also a
rational solution, so restricting to binary values matters in the final row.

The two unfreezable tuples (certificates returned by ArchSig) and two
inclusion-minimal scopes matched this calculation, and freezing $C=0$ also
yielded Plan~GV~[2]. Minimizing the number of edited sites selects Plan~C; if
permission to edit $C$ might later be revoked, retaining the two-site Plan~GV
is justified.

Let us keep track of the dimensions in the certificate. Eliminating one entry
balance on each part reduces four equations to two, giving a cokernel of
dimension~$2$. Permitting $C$ fills the diagonal direction $(1,1)$ (adding
equally to both paths), leaving only the difference between paths; permitting
$G$ as well eliminates that difference. Thus $H^2=0$ for all three candidates
and the initial post-elimination dimension~$2$ arise in that order.

\subsection*{Conditions Missed by Checking the Two Equations Separately}

Change the starting placement to \texttt{V}: generation is short by one credit
while replay is already correct, so $o=(1,0)$. Looking at generation alone,
permitting $C$ suffices; looking at replay alone, permitting $C$ causes no
harm. Yet one path demands $c=1$ while the other demands $c=0$. How does
Theorem~\ref{thm:4.7} detect this contradiction?

Taking $\lambda(z)=z_1-z_2$ gives $\lambda(o)=1$ and $E_\lambda=\{G,V\}$: only
by subtracting the two equations do we expose a quantity untouched by any edit
to $C$. Now $\lambda(o)=\alpha\ne 0$, so $G\in E_\lambda$ always, with
$C\in E_\lambda$ when $\beta=0$ and $V\in E_\lambda$ when $\beta\ne 0$. The
minimal sets are therefore $\{C,G\}$ and $\{G,V\}$, whose minimal hitting sets
are $\{G\}$ (adding at $G$) and $\{C,V\}$ (moving the credit from $V$ to $C$,
where the negative correction at $V$ is executable because $V$ started at $1$).

The table below aligns the linear functionals and sets $E_\lambda$ for both
starting points; for each row with nonzero value, at least one site in
$E_\lambda$ must be permitted.

\begin{xltabular}{\linewidth}{@{}p{0.18\linewidth}Lp{0.24\linewidth}p{0.22\linewidth}@{}}
\toprule
Linear functional & Sites $E_\lambda$ that can change its value & Value on $o=(1,1)$ from no-credit & Value on $o=(1,0)$ from \texttt{V} \\
\midrule
\endhead
$z_1$ & $C, G$ & $1$ & $1$ \\
\addlinespace[3pt]
$z_2$ & $C, V$ & $1$ & $0$ \\
\addlinespace[3pt]
$z_1-z_2$ & $G, V$ & $0$ & $1$ \\
\bottomrule
\end{xltabular}

For example, the constraint ``$C$ and $G$ cannot be frozen simultaneously''
requires permitting at least one of $C$ or $G$; mistaking it for a repair plan
``edit both $C$ and $G$'' misreads the required permission.

\begin{corollary}[Return to binary values]\label{cor:4.8}
Starting from any of the eight binary placements, for the requirement of
crediting once on both paths, the permitted scopes admitting a rational repair
coincide with those admitting a binary repair.
\end{corollary}

\begin{proof}
Any repaired point takes the form $(u,1-u,1-u)$. If at least one site is
forbidden, its original binary value fixes $u\in\{0,1\}$; if the remaining
constraints are compatible, this yields a binary solution. If all three sites
are permitted, either endpoint may be chosen. Conversely, any binary solution
is rational.
\end{proof}

Since any two columns of $A$ are linearly independent, any solution on a proper
subset $M\subsetneq\mathcal{E}$ is also unique. This corollary depends on the
requirement: demanding half a credit on both paths admits $c=1/2$ with
$M=\{C\}$ over $\mathbb{Q}$, but no binary solution. Chapter~\ref{chap:7}
cross-checks Corollary~\ref{cor:4.8} against implementation outputs across all
starting points and permitted scopes.

Reversing the scalar extension of \S\ref{sec:1.4} back from $\mathbb{Q}$ to
$\mathbb{Z}$, every square submatrix of the withdrawal matrix $A$ has
determinant $0$ or $\pm 1$---\textbf{total unimodularity}. Hence for any
integer right-hand side and any permitted scope, an integer solution exists
whenever a rational solution exists: selecting a basis of the image from the
permitted columns yields an invertible square submatrix of determinant $\pm 1$
whose inverse is integral, making the coordinates of the right-hand side
integral. Yet demanding two credits on both paths with $M=\{C\}$ has an integer
solution without a binary one, so the requirement of crediting once is
essential to Corollary~\ref{cor:4.8}. Section~\ref{sec:9.5} examines an audio
mixer example where rational solutions exist without integer ones.

\section{Can the Same Sites Accommodate the Next Requirement? (Q5)}\label{sec:4.5}

Can the choice between Plan~C and Plan~GV be decided by ease of future change?
Compare increasing the credit multiplier equally on both paths versus
increasing it on the generation path alone---hypothetical requirements probing
responsiveness to change.

First relax the binary loop-presence constraint, since no infinitesimal change
can occur under binary constraints; we return to binary constraints afterward to
compare with adding or removing whole loops. Because the model shifts here from
discrete binary placements to rational computation, we summarize the change in
premises.

\begin{xltabular}{\linewidth}{@{}p{0.18\linewidth}p{0.16\linewidth}p{0.24\linewidth}p{0.18\linewidth}L@{}}
\toprule
Model & Unit & Permitted values and operations & Observed & Decided \\
\midrule
\endhead
Ch.~\ref{chap:2}--\S\ref{sec:4.4} (discrete, fixed req.) & 3 whole-list sites ($C,G,V$) & Start in $\{0,1\}^3$ (8 placements); \S\S\ref{sec:4.1}--\ref{sec:4.4} treat rational linear equations through binary return (Cor.~\ref{cor:4.8}) & Final and entry balances on both paths & Conformance, inclusion-minimal scopes, binary repairability \\
\addlinespace[3pt]
\S\ref{sec:4.5} (rational computation) & 3 whole-list sites ($C,G,V$) & Rational coefficient changes, first-order deformation $\mathbb{Q}[\varepsilon]/(\varepsilon^2)$ & Linear response to multiplier change $(r,s)$ & Feasibility and correction of first-order response under varying requirement directions \\
\bottomrule
\end{xltabular}

Take either conforming plan as basepoint $p$ with $A(p)=(1,1)$. Over the ring
of dual numbers $\mathbb{Q}[\varepsilon]/(\varepsilon^2)$ from \S\ref{sec:1.5},
change the required multipliers to $(1+\varepsilon r, 1+\varepsilon s)$ for
$r,s\in\mathbb{Q}$, and perturb the coefficients to $p+\varepsilon w$ with
$w=(w_C,w_G,w_V)$ vanishing on forbidden sites. Comparing first-order terms in
the balance equations gives
\[
D\,A(w)=D(r,s),
\]
or $A(w)=(r,s)$ when $D>0$. By linearity, the starting plan $p$ drops out: for
the same permitted scope, both plans have identical first-order feasibility.
The table below assumes $D>0$.

\begin{xltabular}{\linewidth}{@{}p{0.24\linewidth}p{0.28\linewidth}L@{}}
\toprule
Permitted sites & Condition to accommodate & Example of $(w_C,w_G,w_V)$ \\
\midrule
\endhead
$C$ only & $r=s$ & $(r,0,0)$ \\
\addlinespace[3pt]
$G$ only & $s=0$ & $(0,r,0)$ \\
\addlinespace[3pt]
$V$ only & $r=0$ & $(0,0,s)$ \\
\addlinespace[3pt]
$G$ and $V$ & Any & $(0,r,s)$ \\
\addlinespace[3pt]
$C$ and $V$ & Any & $(r,0,s-r)$ \\
\addlinespace[3pt]
$C$ and $G$ & Any & $(s,r-s,0)$ \\
\bottomrule
\end{xltabular}

For example, changing only the generation path, $(r,s)=(1,0)$, can be
accommodated by $G$ alone or by $\{C,V\}$ (increasing $C$ and subtracting the
increment from $V$ on replay), while $C$ alone cannot change the difference
between paths. These two minimal scopes $\{G\}$ and $\{C,V\}$ also appeared in
\S\ref{sec:4.4} starting from placement \texttt{V}: both ask to produce $(1,0)$
from columns of $A$, so their permission conditions coincide. When $D=0$,
changing multipliers leaves this recipient's balance unchanged and requires no
edit.

\textbf{Feasibility, correction values, and correction formulas are inherited
separately.} With only $C$ permitted, directions $(1,1)$ and $(2,2)$ share the
same feasibility yet change $w_C$ from $1$ to $2$, while $(1,0)$ changes
feasibility itself. All of them reuse the same equation $A(w)=(r,s)$ by
swapping the right-hand side. Chapter~\ref{chap:7} counts the errors incurred
if one skips recomputation and reuses an earlier feasibility verdict.

What we allowed above is a rational first-order change; $w_V=-1$ is a rate of
change, not an instruction to delete a loop. Indeed, imposing the binary
equation $p_i^2=p_i$ yields $(2p_i-1)w_i=0$ at first order; since
$2p_i-1\in\{1,-1\}$, every $w_i$ must vanish. The table thus measures freedom
after enlarging the design space to arbitrary rational multipliers.

Returning to binary loops, requiring multiplier $2$ on generation and $1$ on
replay for a positive withdrawal forces $c=g=1$ and $v=0$, so the unique target
is \texttt{CG}. Reaching it from \texttt{C} requires adding $G$, whereas from
\texttt{GV} it requires adding $C$ and deleting $V$: permitting only $G$ works
only from \texttt{C}, while permitting only $\{C,V\}$ works only from
\texttt{GV}. That difference had disappeared only because the table enlarged
corrections to all rationals.

\subsection*{How Much Must Be Saved When Requirements Change}

For one right-hand side, recording the simultaneously unfreezable tuples
determines feasibility for all scopes by Theorem~\ref{thm:4.7} (and tuples
strictly containing another may be dropped). When does that answer carry over
to a new right-hand side?

\begin{proposition}[Feasibility under changing requirements]\label{prop:4.9}
Fix the finite-dimensional space $W$, candidate set $\mathcal{E}$, and linear
maps $B_e$ of \S\ref{sec:4.4}. For each post-elimination right-hand side $o$,
set
\[
\mathcal{F}(o)=\{M\subseteq\mathcal{E}\mid o\in W_M\}.
\]
\begin{enumerate}
\item Two right-hand sides $o,o'$ have the same family of inclusion-minimal
  permitted scopes if and only if $\mathcal{F}(o)=\mathcal{F}(o')$.
\item Two systems on the same $W$ and $\mathcal{E}$ return the same feasibility
  verdict for every right-hand side $o$ and every permitted scope $M$ if and
  only if the \textbf{image of each candidate} $\mathrm{im}\,B_e$ coincides.
\end{enumerate}
\end{proposition}

\begin{proof}
Since feasibility is upward-closed and $\mathcal{E}$ is finite,
$\mathcal{F}(o)$ is precisely the family of scopes containing at least one
minimal element, proving~(1). Knowing each $\mathrm{im}\,B_e$ determines every
sum $W_M$; conversely, taking $M=\{e\}$ recovers $\mathrm{im}\,B_e$ as the set
of feasible right-hand sides.
\end{proof}

If feasibility alone is the goal, one need not retain all matrix entries. For a
frequently queried scope $M$, one may store a basis of linear functionals
vanishing on $W_M$ and test a new right-hand side by checking whether all of
them return $0$ (the separation argument of Theorem~\ref{thm:4.7}); scopes with
the same image share a basis, though enumerating all scopes in advance need not
be cheap.

In the rational withdrawal model with required increments $o=(r,s)$, the
conditions for singletons $C,G,V$ are $r-s=0$, $s=0$, and $r=0$, respectively.
Only the origin is feasible for $\varnothing$, while any scope of size at least
$2$ is always feasible. Thus the feasibility verdicts across all eight scopes
partition $\mathbb{Q}^2$ into five regimes:

\begin{xltabular}{\linewidth}{@{}p{0.34\linewidth}L@{}}
\toprule
Right-hand side $o=(r,s)$ & Inclusion-minimal permitted scopes \\
\midrule
\endhead
Origin $(0,0)$ & $\varnothing$ \\
\addlinespace[3pt]
$r=s\ne 0$ & $\{C\}$ or $\{G,V\}$ \\
\addlinespace[3pt]
$s=0,\ r\ne 0$ & $\{G\}$ or $\{C,V\}$ \\
\addlinespace[3pt]
$r=0,\ s\ne 0$ & $\{V\}$ or $\{C,G\}$ \\
\addlinespace[3pt]
$r,s,r-s$ all nonzero & $\{C,G\}$, $\{C,V\}$, or $\{G,V\}$ \\
\bottomrule
\end{xltabular}

Whenever a single site suffices, excluding it leaves a two-site alternative.
Nonzero scalar scaling preserves the regime, though not conversely (for
instance, $(1,2)$ and $(2,3)$ both fall in the last row).

\textbf{Unfreezable tuples alone do not in general determine feasibility for
another requirement.} Replacing the three columns by $(1,1),(1,2),(2,1)$ keeps
every pair linearly independent and preserves both the minimal scopes and the
minimal unfreezable tuples $\{C,G\},\{C,V\}$ for $o=(1,1)$, yet $(1,0)$ can be
realized by $G$ alone only in the original matrix.

\textbf{Knowing feasibility everywhere does not determine correction values.}
Replacing only the $C$-column by $(2,2)$ leaves every image $\mathrm{im}\,B_e$
unchanged, yet the sole-$C$ correction for $(1,1)$ changes from $1$ to $1/2$.
Retaining one solution requires a section on each image; retaining all
solutions also requires the kernel (Lemma~\ref{lem:4.5}).

\textbf{If linear parts themselves change, pre-elimination data may be needed.}
Consider two systems with $a=1,2$ producing internal quantity $\eta=ah$ from
input $h$ and outputting $\eta+(1-a)h$. Both have post-elimination output $h$.
If a downstream change halves $\eta$, the output becomes $(1-a/2)h$; using the
same $h$ in both terms, only $a=1$ can still output $1$. When the linear parts
of Lemma~\ref{lem:4.2} change, one must return to how corrections were
transported before elimination.

\subsection*{Under Nonlinear Constraints, the Starting Candidate Matters}

Both Plan~C and Plan~GV yielded the same response equation because $A$ is
linear, so $A(p+w)-A(p)=A(w)$ is independent of $p$. Under nonlinear
constraints, the same requirement change may be achievable from one candidate
but not another, and a first-order solution may fail to extend to second order.

Let $\theta$ denote the design, $a$ the requirement, and $F(\theta,a)$ the
polynomial constraints. Starting from $F(p,a_0)=0$ and perturbing both yields
\[
F(p+\varepsilon w,\,a_0+\varepsilon r)
=\varepsilon\bigl(D_\theta F(p,a_0)w+D_aF(p,a_0)r\bigr).
\]
Expanding each monomial drops terms with two or more factors of $\varepsilon$,
leaving partial derivatives evaluated at $(p,a_0)$, i.e., the Jacobian matrices
$D_\theta F, D_a F$. Letting $U_0$ be the space of permitted edit directions,
accommodating $r$ requires finding $w\in U_0$ with
$D_\theta F\,w=-D_a F\,r$. Lifting the requirement change to a design change is
possible if and only if the class of $-D_a F\,r$ vanishes in
$\mathrm{coker}(D_\theta F|_{U_0})$, in which case all solutions differ by
$\ker(D_\theta F|_{U_0})$. The existence and freedom calculations of
\S\ref{sec:4.2} reappear locally around a single point.

For example, under $\theta_1\theta_2=a$, moving $a$ from $0$ to $\varepsilon$
succeeds from $(1,0)$ by setting $\theta_2=\varepsilon$, whereas from $(0,0)$
moving both variables still leaves the product $0$. Saving only one solution
and mistaking infeasibility there for global infeasibility loses the first
point. Moreover, a first-order response need not extend: for $\theta^2=0$,
$\theta=\varepsilon$ solves the first-order equation, yet modulo
$\varepsilon^3$ we have $(\varepsilon+b\varepsilon^2)^2=\varepsilon^2\ne 0$ for
all $b$. In the rational withdrawal model, $A(p+uw)=A(p)+uA(w)$ holds for all
$u$, so no higher-order obstruction arises.

\section{What Can Be Answered Before Hearing the Full Requirement}\label{sec:4.6}

If it is agreed that both paths' multipliers will increase equally, we can
answer that $C$ alone suffices even before hearing the increment; writing down
the new coefficient for $C$, however, requires hearing the increment. We now
quantify the gap between these two tasks by the minimum number of measurements.

What if there is no prior agreement and $(r,s)$ is arbitrary? When only $C$ is
permitted, measuring $r-s$ once decides feasibility; when it is $0$, measuring
the common increment $r$ once more determines $w_C=r$. Assuming each
measurement returns the value of one chosen linear functional, are one
measurement for feasibility and two for correction truly necessary?

\subsection*{Solving with Unknown Quantities Retained}

Work over finite-dimensional vector spaces over a field $k$. Distinct from the
internal variables of \S\ref{sec:4.3}, let $\xi$ be the unknown specification
change, $\Phi$ the linear map giving its contribution, $N$ the subspace of
remaining uncertainty after prior measurements, and $D_M$ the repair matrix for
scope $M$. From prior information, $\xi$ is known to lie in a nonempty affine
subspace $\mathcal{A}=\xi_0+N$ (for instance, if prior measurements gave
$L\xi=s$, then $\xi_0$ is one solution and $N=\ker L$). Write the repair
equation for fixed $M$ as
\[
D_M h=r(\xi),\qquad r(\xi)=r_0+\Phi\xi,\qquad
\pi_M:Y\longrightarrow Y/\mathrm{im}\,D_M,
\]
where $Y$ is the space of right-hand sides and $D_M,\Phi$ are known linear
maps. Additional information is acquired via a linear observation $O\xi$:
\begin{itemize}
\item \textbf{Deciding feasibility} means returning without error from $O\xi$
  whether a solution exists.
\item \textbf{Returning a correction} means returning ``infeasible'' when none
  exists, and otherwise returning a concrete $h$ from $O\xi$ that solves the
  equation simultaneously for every $\xi\in\mathcal{A}$ producing that observed
  value.
\end{itemize}
Even in the second task, we need not guess a unique or pre-specified solution;
yet leaving all choice of solution free still produces the following gap~[3].

\begin{theorem}[Observations determining feasibility versus corrections]\label{thm:4.10}
Assume $\mathcal{A}$ contains at least one repairable point. Then:
\begin{enumerate}
\item $O$ suffices to decide feasibility if and only if
  $N\cap\ker O\subseteq\ker(\pi_M\Phi)$.
\item $O$ suffices to return a correction if and only if
  $N\cap\ker O\subseteq\ker\Phi$.
\end{enumerate}
Consequently, when one arbitrary linear functional may be measured per step,
the minimum numbers of measurements required are
\[
m_{\mathrm{dec}}=\mathrm{rank}(\pi_M\Phi|_N),\qquad
m_{\mathrm{fix}}=\mathrm{rank}(\Phi|_N).
\]
Here $m_{\mathrm{fix}}$ includes answering ``infeasible'' when appropriate; we
do not assume all right-hand sides are repairable, nor can these counts be read
as numbers of log fields or bits. Even deterministic adaptive procedures
choosing each linear functional based on previous outcomes cannot reduce these
numbers in the worst case.
\end{theorem}

\begin{proof}
Pick a repairable point $\xi_*\in\mathcal{A}$. For any $n\in N\cap\ker O$, the
points $\xi_*+n$ and $\xi_*$ yield the same observation. If $O$ decides
feasibility, both are repairable; applying $D_M$ to the difference of their
solutions gives $\Phi n$, so $\pi_M\Phi n=0$. If $O$ returns a common
correction $h$, then $D_M h=r(\xi_*)=r(\xi_*+n)$, forcing $\Phi n=0$.

Conversely, under~(1), any two points with the same observation have the same
$\pi_M r(\xi)$, whose vanishing is equivalent to feasibility. Under~(2), they
have the exact same right-hand side $r(\xi)$, so one solution works for both
and infeasibility agrees as well. To compute $h$, construct a linear section
$J$ of $D_M$ on $\mathrm{im}\,D_M$ and return $Jr(\xi)$ when
$r(\xi)\in\mathrm{im}\,D_M$ and ``infeasible'' otherwise.

For the upper bounds, let $T=\pi_M\Phi|_N$ or $\Phi|_N$. Measuring the
coordinates of $T(\xi-\xi_0)$ in a basis of $\mathrm{im}\,T$ suffices (any
linear functional on $N$ extends to the ambient space, and $\xi_0$'s
contribution is known). For the adaptive lower bound, stack the linear
functionals chosen by any deterministic procedure before halting on $\xi_*$
into $O_*$. For every $n\in N\cap\ker O_*$, identical answers at every step
force the procedure to choose the exact same sequence of functionals and halt
with the same output on $\xi_*+n$. Applying the necessity argument above gives
$\ker(O_*|_N)\subseteq\ker T$, so the number of measurements is at least
$\mathrm{rank}(O_*|_N)\ge\mathrm{rank}\,T$.
\end{proof}

If no point in $\mathcal{A}$ is repairable, returning ``infeasible'' always
works with zero measurements; excluding that case provides the basepoint
$\xi_*$ for the lower bound. When permitted observations are restricted to
fixed log fields, the rank gives a lower bound, though basis coordinates may
not be directly measurable.

\subsection*{Freedom Between Feasibility and Correction}

Set $Y_N=\Phi(N)$. Taking the kernel of $\pi_M$ restricted to $Y_N$ gives
\[
m_{\mathrm{fix}}-m_{\mathrm{dec}}
=\dim(Y_N\cap\mathrm{im}\,D_M).
\]
\textbf{The missing information consists precisely of requirement changes
absorbable by permitted repairs.} Changes absorbable by repair do not affect
feasibility and need not be known to decide it; yet absorbing them requires
tuning the concrete correction, so their values are demanded once we actually
repair.

For example, with arbitrary $(r,s)$ and only $C$ permitted, measuring $r-s$
decides feasibility; when feasible, the remaining unknown is $u$ in
$(r,s)=(u,u)$. Instead of storing only ``difference is $0$,'' one can store the
condition $r=s$ together with the symbolic formula $w_C=r$ without knowing $u$,
requiring $u$ only when applying the concrete edit.

\section{What Is Lost Each Time a Change Site Is Frozen}\label{sec:4.7}

We now combine our two calculations. Section~\ref{sec:4.2} measured how many
distinct repairs remain after repair is possible; \S\ref{sec:4.6} measured how
many observations are needed to decide feasibility. One looks at the solution
space, the other at the space of unknown requirements. These two seemingly
separate quantities are linked by a single conservation law counting the
degrees of freedom lost when sites are frozen: some freezes restrict coordinate
changes, others reduce design choices, and still others force new feasibility
checks on previously always-realizable requirements.

Return to the unrestricted complex and set
\[
B^1=\mathrm{im}\,d^0,\qquad Z^1=\ker d^1,
\]
where $B^1$ is the space of changes arising from re-identifications and $Z^1$
is the space of changes leaving defects unchanged, with $B^1\subseteq Z^1$.
Suppose the right-hand side ranges over all globally repairable demands
$\mathrm{im}\,d^1$. Under this assumption, $m_{\mathrm{dec}}(M)$ is the minimum
number of linear measurements deciding whether a demand lies in $d^1 C_M^1$.

\begin{theorem}[Three destinations of frozen degrees of freedom]\label{thm:4.11}
Under the assumptions above,
\[
\dim(C^1/C_M^1)=
\dim(C^0/C_M^0)
+\bigl(\dim H^1-\dim H_M^1\bigr)
+m_{\mathrm{dec}}(M).
\]
The first term counts lost re-identifications, the second counts lost freedom
of repair isomorphism classes, and the third counts newly required feasibility
checks on requirement directions.
\end{theorem}

The key to the proof is a two-step filtration inside the space of forbidden
edits $C^1/C_M^1$, separating the contribution of re-identifications from that
of defect-preserving edits, and summing the dimensions of the three successive
quotients.

\begin{proof}
Filter $C^1/C_M^1$ as
\[
0\subseteq (B^1+C_M^1)/C_M^1\subseteq (Z^1+C_M^1)/C_M^1\subseteq C^1/C_M^1.
\]

\textbf{Re-identifications.} Send vertex shifts $C^0\to C^1/C_M^1$ via $d^0$
followed by projection modulo $C_M^1$. Its image is $(B^1+C_M^1)/C_M^1$ and its
kernel is precisely $C_M^0$, so the first quotient has dimension
$\dim(C^0/C_M^0)$.

\textbf{Isomorphism classes.} Map $Z^1$ onto
$(Z^1+C_M^1)/(B^1+C_M^1)$. Its kernel is
\[
Z^1\cap(B^1+C_M^1)=B^1+(Z^1\cap C_M^1)
\]
(if $z=b+u\in Z^1$ with $b\in B^1,u\in C_M^1$, then $u=z-b\in Z^1$; the reverse
inclusion follows from $B^1\subseteq Z^1$). Meanwhile, the image of $d^0$ in
the restricted complex is $B^1\cap C_M^1$, so
$H_M^1=(Z^1\cap C_M^1)/(B^1\cap C_M^1)$ embeds into $H^1=Z^1/B^1$ with image
$(B^1+(Z^1\cap C_M^1))/B^1$. Hence the second quotient is isomorphic to
$H^1/H_M^1$, giving $\dim H^1-\dim H_M^1$.

\textbf{Feasibility.} Map $h\in C^1$ to the class of $d^1h$ in
$\mathrm{im}\,d^1/d^1 C_M^1$. This map is surjective with kernel
$\{h\mid d^1h\in d^1 C_M^1\}=Z^1+C_M^1$. By Theorem~\ref{thm:4.10} with ambient
demand space $\mathrm{im}\,d^1$, the dimension of this final quotient equals
$m_{\mathrm{dec}}(M)$. Summing the three dimensions completes the proof.
\end{proof}

\subsection*{Freezing the Three Withdrawal Sites One by One}

When the midpoint coordinate is free, $\ker A$ is a single line using all three
sites and coming entirely from re-identifications. Freezing even one site
eliminates this line, yet the remaining two columns stay linearly independent
and still accommodate any requirement.

The table below compares free versus fixed entry origin for each size of $M$;
each pair lists (lost re-identification dimension, lost isomorphism-class
freedom).

{\small\begin{xltabular}{\linewidth}{@{}Lrrrrr@{}}
\toprule
Permitted & Frozen & Free entry & Fixed entry & Meas.\ for & Meas.\ for \\
sites & DOF & (re-id., iso.) & (re-id., iso.) & feas. & corr. \\
\midrule
\endhead
3 & 0 & $(0, 0)$ & $(0, 0)$ & 0 & 2 \\
2 & 1 & $(1, 0)$ & $(0, 1)$ & 0 & 2 \\
1 & 2 & $(1, 0)$ & $(0, 1)$ & 1 & 2 \\
0 & 3 & $(1, 0)$ & $(0, 1)$ & 2 & 2 \\
\bottomrule
\end{xltabular}}

Every row satisfies $(\text{re-id.})+(\text{iso.})+(\text{meas.\ for feas.})
=(\text{frozen DOF})$ (Theorem~\ref{thm:4.11}). Fixing the midpoint coordinate
transfers the lost re-identification dimension directly into lost
isomorphism-class freedom. Which multiplier changes are realizable is
unchanged, yet what is lost upon freezing the first site differs: for a
developer inspecting entry balances, the freedom to redesign entry behavior
without changing final balances has been lost.

Returning to the binary placements of Chapter~\ref{chap:3}, deciding
feasibility across all scopes simultaneously required 4 classes while returning
a signed edit required 7. The table above fixes one scope first and probes
continuously varying requirements via arbitrary linear measurements, so 4
classes cannot be equated with 2 measurements. What holds in both settings is
that \textbf{directions along which feasibility does not change can still alter
the concrete correction}.

In the next chapter, we extend these design candidates and change scopes to
team adoption and integration~(03) and staged migration under specification
changes~(04). Suppose the generation-path developer and the replay-path
developer each prepare a valid repair on their own path. Why can it still be
impossible to assemble a single global implementation even when both report
``my part is repaired'' and their plans can be rewritten to match on the shared
part?

\subsection*{Sources and Reproduction Materials}

\noindent\textbf{[1]} Evidence for the classification of relative repairs,
local presentations, and dual classification (\texttt{claims.md}, Part~II
evidence). Sections~\ref{sec:4.1}--\ref{sec:4.4} prove these results directly
from composition formulas restricted to translations of invertible affine
operations.

\noindent\textbf{[2]} Enumeration of change scopes
(\texttt{geth/\allowbreak{}check\_\allowbreak{}design.py}), baseline solver output
(\texttt{geth/\allowbreak{}results/\allowbreak{}place.json}), and solver output with $C$ frozen
(\texttt{geth/\allowbreak{}results/\allowbreak{}frozen.json}). To avoid notation differences in
Appendix~\ref{app:B}, edited sites are counted by pre- and post-edit
coefficient values.

\noindent\textbf{[3]} Evidence for first-order deformations, observation versus
repair, and decomposition of degrees of freedom (\texttt{claims.md}, Part~II
evidence). The input range on which first-order responses were checked is
reported in \S\ref{sec:7.3}.

%% file: figures/04-ariadne.tex
% Chapter 4 at a glance.
% Redrawn in TikZ from ../../figures/04-ariadne.svg.
\begin{tikzpicture}[
    x=1mm, y=1mm,
    arr/.style={-{Stealth[length=4.5pt]}, semithick, draw=black!65},
    line/.style={semithick, draw=black!65},
    hdrbox/.style={rounded corners=1.5mm, fill=cyan!40!black, draw=cyan!40!black},
    leftbox/.style={rounded corners=1.5mm, fill=teal!8, draw=teal!55!black!65, semithick},
    rightbox/.style={rounded corners=1.5mm, fill=violet!8, draw=violet!55!black!60, semithick},
    botbox/.style={rounded corners=1.5mm, fill=white, draw=cyan!40!black, semithick},
    sec/.style={font=\small\bfseries, text=cyan!45!black},
    secw/.style={font=\small\bfseries, text=teal!20!white},
    name/.style={font=\small\bfseries, text=black!88},
    body/.style={font=\small, text=black!82, align=center}
  ]
  % Top banner
  \draw[hdrbox] (0,76) rectangle (148,90);
  \node[secw] at (74,85.8) {\S\S\,4.1--4.2 $\cdot$ REPAIRS AND CHANGES OF COORDINATES};
  \node[font=\small\bfseries, text=white] at (74,79.8)
    {$C$ affects both paths. $G$ affects generation. $V$ affects replay.};

  % Subtitle
  \node[sec]  at (74,70.5) {\S\,4.3 $\cdot$ KEEP THE EQUATIONS FOR BOTH PATHS};
  \node[body] at (74,65.2) {Recover local solutions after choosing which operations may change.};

  % Branching arrows
  \draw[line] (74,62) -- (74,58.5);
  \draw[arr]  (74,58.5) -| (35.5,54);
  \draw[arr]  (74,58.5) -| (112.5,54);

  % Left box: Fix current defect
  \draw[leftbox] (0,32) rectangle (71,54);
  \node[sec]  at (35.5,49.5) {\S\,4.4 $\cdot$ FIX THE CURRENT DEFECT};
  \node[body] at (35.5,43.2) {Both paths lack one credit.};
  \node[font=\small\bfseries, text=teal!65!black] at (35.5,36.5)
    {Allow $C$ or allow both $G$ and $V$};

  % Right box: Vary requirement
  \draw[rightbox] (77,32) rectangle (148,54);
  \node[font=\small\bfseries, text=violet!60!black] at (112.5,49.5)
    {\S\,4.5 $\cdot$ VARY THE REQUIREMENT};
  \node[body] at (112.5,43.2) {Only generation needs an increase.};
  \node[font=\small\bfseries, text=violet!60!black] at (112.5,36.5)
    {Allow $G$ or allow both $C$ and $V$};

  % Merging arrows
  \draw[line] (35.5,32)  |- (74,28.5);
  \draw[line] (112.5,32) |- (74,28.5);
  \draw[arr]  (74,28.5) -- (74,25);

  % Bottom box
  \draw[botbox] (0,-4) rectangle (148,25);
  \node[sec] at (74,20.5) {\S\,4.6 $\cdot$ WHAT MUST WE KNOW IF ONLY $C$ CAN CHANGE?};
  \draw[black!25, semithick] (74,17.5) -- (74,5.5);
  \draw[black!25, semithick] (4,4.5)   -- (144,4.5);

  \node[name] at (37,14)  {Decide feasibility};
  \node[body] at (37,8.5) {Are the two requested changes equal?};
  \node[name] at (111,14)  {Give a correction};
  \node[body] at (111,8.5) {If so, what is their common value?};

  \node[body] at (74,0)
    {\S\,4.7 $\cdot$ Freezing operations can restrict coordinates, remove designs, or require more data.};
\end{tikzpicture}

%% file: figures/04-complex.tex
% Two-face complex of the withdrawal paths and local cover.
% Redrawn in TikZ from ../../figures/04-complex.svg.
\resizebox{\linewidth}{!}{\begin{tikzpicture}[
    x=1.25mm, y=1.25mm,
    vtx/.style={circle, fill=cyan!35!black, minimum size=7.5mm, inner sep=0pt, font=\small\bfseries, text=white},
    midvtx/.style={circle, fill=cyan!55!black, minimum size=7.5mm, inner sep=0pt, font=\small\bfseries, text=white},
    arrg/.style={-{Stealth[length=4.5pt]}, very thick, draw=teal!65!black},
    arrv/.style={-{Stealth[length=4.5pt]}, very thick, draw=violet!60!black},
    arrc/.style={-{Stealth[length=4.5pt]}, very thick, draw=cyan!35!black},
    arrr/.style={-{Stealth[length=4.5pt]}, thick, dashed, draw=orange!65!black},
    panel/.style={rounded corners=1.5mm, draw=none},
    head/.style={font=\small\bfseries},
    sub/.style={font=\small, text=black!70, align=center}
  ]
  % Left: Cell complex
  \node[head, text=cyan!35!black] at (38,72) {CELL COMPLEX $\cdot$ 3 VERTICES, 4 EDGES, 2 FACES};

  % Shaded faces U1 and U2
  \fill[teal!10]   (11,43) .. controls (25,60) .. (39,43) -- (65,43) .. controls (38,67) .. (11,43) -- cycle;
  \fill[violet!10] (11,43) .. controls (25,26) .. (39,43) -- (65,43) .. controls (38,19) .. (11,43) -- cycle;

  % Face labels
  \node[font=\small\bfseries, text=teal!65!black]   at (25,47.5) {Face $U_1$ (Gen)};
  \node[font=\small\bfseries, text=violet!60!black] at (25,38.5) {Face $U_2$ (Replay)};

  % Vertices
  \node[vtx]    (s) at (11,43) {$s$};
  \node[midvtx] (m) at (39,43) {$m$};
  \node[vtx]    (t) at (65,43) {$t$};

  % Vertex captions
  \node[sub] at (11,36) {after txs};
  \node[sub] at (39,36) {entry (shift $b$)};
  \node[sub] at (65,36) {final};

  % Edges G, V, C, R
  \draw[arrg] (s.north east) .. controls (21,55) and (29,55) .. (m.north west);
  \draw[arrv] (s.south east) .. controls (21,31) and (29,31) .. (m.south west);
  \draw[arrc] (m.east) -- (t.west);
  \draw[arrr] (s.north) .. controls (28,65) and (48,65) .. (t.north);

  % Edge labels
  \node[font=\small\bfseries, text=teal!65!black]   at (25,55.5) {$G\,(+b)$};
  \node[font=\small\bfseries, text=violet!60!black] at (25,29)   {$V\,(+b)$};
  \node[font=\small\bfseries, text=cyan!35!black]   at (52,46.2) {$C\,(-b)$};
  \node[font=\small\bfseries, text=orange!65!black] at (38,64)   {$R$ (spec $L_1$, fixed)};

  % Right panels
  \fill[panel, fill=teal!9] (75,55) rectangle (148,73);
  \node[head, text=teal!65!black] at (111.5,69.5) {RE-IDENTIFICATION AT MIDPOINT $m$};
  \node[font=\small\bfseries, text=teal!65!black] at (111.5,63.5) {$d^0(b) = (-b,\, +b,\, +b)$};
  \node[sub] at (111.5,58) {$C$ leaves $m$ ($-b$); $G$ and $V$ enter $m$ ($+b$)};

  \fill[panel, fill=violet!9] (75,34) rectangle (148,52.5);
  \node[head, text=violet!60!black] at (111.5,49) {DEFECT MAP $d^1 = A$};
  \node[font=\small\bfseries, text=violet!60!black] at (111.5,43)
    {$d^1(h_C, h_G, h_V) = (h_C + h_G,\, h_C + h_V)$};
  \node[sub] at (111.5,37.2) {$d^1(d^0(b)) = (0, 0)$ preserves both faces};

  \fill[panel, fill=orange!9] (75,18) rectangle (148,31.5);
  \node[head, text=orange!65!black] at (111.5,28) {FIXED BOUNDARY};
  \node[sub] at (111.5,22)
    {$s, t, R$ fixed $\cdot$ fixing $m$ disables $b$ ($C, GV$ distinct)};

  % Bottom banner
  \fill[rounded corners=1.5mm, fill=cyan!40!black] (0,0) rectangle (148,14);
  \node[font=\small\bfseries, text=teal!20!white] at (74,9.8)
    {CHAPTER 5 LOCAL COVER $\cdot$ $X = U_1 \cup U_2$};
  \node[font=\small, text=white] at (74,4.2)
    {Overlap $W = U_1 \cap U_2$ contains $\{s, m, t, C, R\}$ with no faces --- freezing $G$ and $V$ disappears on $W$ alone.};
\end{tikzpicture}}

%% file: 05-composition.tex
\chapter{Division of Labor, Composition, and Evolution}\label{chap:5}

\section*{Overview of the Chapter}

In Chapter~\ref{chap:4}, we classified repair change scopes and responses to
specification changes from a single perspective. In this chapter we widen the
perspective to team development, treating change adoption and integration
(stage~03 of the development cycle) and staged migration and re-verification
under specification change (stage~04) within the same geometry.

Even when two developers responsible for the block-generation path and the
replay path each obtain the correct final balance in their local tests, they
need not have assumed the same shared function. When choosing where among three
sites to place the crediting loop, sharing whether the shared function performs
the credit determines whether the two implementation proposals can be integrated
into one. Moreover, even when two local repairs can be transformed into each
other on the overlap alone, freezing constraints on each developer's own site
can make global agreement impossible, and that contradiction is recovered from
the discrepancy on the overlap. When integrating concurrent changes, which base
version received which edits matters: two proposals that each passed the
withdrawal tests merged cleanly in Git without textual conflicts yet caused
double crediting after integration. Likewise, during staged migration from the
pre-EIP-4895 version, whether the same withdrawal list can be passed depends on
both the code version and the feature activation timestamp.

\section{What must developers share? (Q6)}\label{sec:5.1}

When multiple implementation candidates return the same final balance---such as
the $C$ and $GV$ proposals obtained in Chapter~\ref{chap:4}---what happens when
a team divides the implementation work? Suppose the developer responsible for
block generation delegates crediting to the shared function \texttt{Finalize},
while the developer responsible for replay performs the credit immediately
before calling the shared function. Each tests their code against the shared
function they assumed and obtains the expected final balance. Can the two share
a single implementation as is?

We first check whether the values brought by the two developers can be used as
they stand, and then vary how much re-selection is permitted.

\begin{xltabular}{\linewidth}{@{}p{0.34\linewidth}L@{}}
\toprule
What we ask of gluing & What we check \\
\midrule
\endhead
Use the two proposals as is & Do the shared values agree? \\
\addlinespace[3pt]
Allow choosing other proposals & Is there a value realizable by both sides? \\
\addlinespace[3pt]
Allow only isomorphic replacements & Can allowed coordinate changes on each side (e.g., shifting the entry-balance reference) make the values agree? \\
\addlinespace[3pt]
Specify the isomorphism linking the two proposals & Can that coordinate change itself be built from each side's coordinate changes? \\
\bottomrule
\end{xltabular}

Let us view the two proposals from Chapter~\ref{chap:4} from each developer's
side. Assume there is a withdrawal with amount strictly greater than $0$, and
that a crediting loop over the whole list may be placed at three sites. The
generation developer chooses a binary pair $(c,g)$ and the replay developer
chooses $(c',v)$, where we write $c$ and $c'$ separately to compare their
assumptions about the shared function. The local requirements are
\[
c+g=1,\qquad c'+v=1.
\]
Four pairs of local proposals satisfy both equations.

\begin{xltabular}{\linewidth}{@{}p{0.24\linewidth}p{0.24\linewidth}L@{}}
\toprule
Generation assumption $(c,g)$ & Replay assumption $(c',v)$ & Placement preserving both assumptions \\
\midrule
\endhead
$(1,0)$ & $(1,0)$ & $C$ \\
$(1,0)$ & $(0,1)$ & None (the opening example) \\
$(0,1)$ & $(1,0)$ & None (only generation credits early) \\
$(0,1)$ & $(0,1)$ & $GV$ \\
\bottomrule
\end{xltabular}

Restricting any global proposal to each developer's pair necessarily makes the
shared-function coefficients agree. Conversely, if $c=c'$, arranging the three
values as $(c,g,v)$ yields a unique global proposal satisfying both equations.
This is \textbf{gluing} in this example. In Chapter~\ref{chap:4} we kept the
shared variable $c$ uneliminated; here that same value decides whether the two
proposals can be merged into one.

If the two developers in the opening example report only their final balances,
every row of the table returns $B+D$ and $B+D$. When each developer sends
information about their own proposal, if even one of them fails to distinguish
their two assumptions, gluing feasibility flips while the other's proposal is
held fixed. Communicating one bit each---whether the shared function credits---suffices
to decide all four cases.

If a single inspector judges from both reports, entry balances can be sent
instead of coefficients. For a positive withdrawal with known $B$ and $D$, the
generation entry balance $B+gD$ determines $g$ and hence $c=1-g$, and similarly
for replay. Across the four combinations in which each side reports either its
coefficient or its entry balance, dropping one item from any reporting scheme
splits the verdict. On the $42$~Gwei example, ArchSig returned these same four
schemes~[4]. However, if the two developers send values of different kinds, the
inspector must convert them to the same coefficient before comparing.

\subsection*{Published values versus values that must actually match}

If each developer sent their entire implementation, they could compare their
assumptions directly, but every internal change would force the other side to
track it. What we want to know is \textbf{how much internal change can remain
unannounced}.

We start with gluing in the sense of equality of values. Cover the global
variables by several parts, allowing overlap, so that every variable is covered
and every constraint appears together with all variables occurring in it inside
at least one part. Each developer chooses an assignment satisfying their own
constraints. If the same value is assigned to every shared variable on the
overlap, there is a unique global assignment: read each variable's value from
any part containing it, and check each constraint in a part containing it. This
is the object-level argument of Theorem~\ref{thm:4.6}, and it holds equally for
binary values and nonlinear constraints.

The final covering condition matters. If two developers choose $x$ and $y$
respectively and nobody checks $x+y=1$, both may choose $0$ without conflict on
shared variables. Checking ``both paths are correct'' separately on generation
and replay worked because the global requirement was the conjunction (AND) of
two local requirements.

Let the two scopes be $U_1,U_2$ with local solution sets $S_1,S_2$, and let
$r_1,r_2$ be the maps reading the overlap values into a common codomain $Y$. We
write the correspondence just verified as
\[
S_{U_1\cup U_2}\ \cong\ S_1\times_Y S_2
=\{(s_1,s_2)\in S_1\times S_2\mid r_1(s_1)=r_2(s_2)\}.
\]
The right-hand side is the \textbf{fiber product}. Once one side chooses a
solution, the solutions available to the other side form the fiber over that
boundary value.

If instead of reading the full boundary we publish only a quotient $q:Y\to Z$,
we obtain $S_1\times_Z S_2$. Every true global solution remains inside it; the
problem is that spurious pairs may enter.

\begin{proposition}[Which boundary differences to communicate]\label{prop:5.1}
Agreement of published values decides gluing exactly if and only if for all
$b\in r_1(S_1)$ and $b'\in r_2(S_2)$, $q(b)=q(b')$ implies $b=b'$. Moreover,
suppose the spaces are finite-dimensional over a common field, the local
solution sets are affine spaces, the restrictions are affine maps, and $q$ is a
linear map. If at least one pair glues and the achievable boundary values are
$b_0+L_1$ and $b_0+L_2$, then this condition is equivalent to
\[
\ker q\cap(L_1+L_2)=0.
\]
When both sides use the same linear map, the minimum number of scalars each
side must publish is $\dim(L_1+L_2)$.
\end{proposition}

\begin{proof}
If two values violate the first condition, picking one preimage of each gives a
pair that passes on published values yet fails to glue. Conversely, the boundary
values of any spurious pair necessarily violate the condition. In the affine
case, pick $b_0$ from a gluing pair. The set of differences between arbitrary
left and right boundary values is $L_1-L_2=L_1+L_2$. Thus the condition holds
if and only if $0$ is the only difference killed by $q$. Injectivity on
$L_1+L_2$ requires the image dimension to be at least $\dim(L_1+L_2)$, which is
achieved by extending a basis of $L_1+L_2$ to the ambient space and reading the
coordinates along the original basis.
\end{proof}

For example, if the left and right movable directions are the horizontal and
vertical axes of a plane, the only value they can share is the origin. Yet if
both sides use the same linear map and decide solely by equality of its values,
both components are still needed: projecting onto a single line allows splitting
a vector in the kernel into horizontal and vertical components to fabricate a
spurious match. A protocol in which each side knows the other's movable range
in advance, reports whether its value is the origin, and checks that
\emph{both} reports are true is a different problem.

When choosing from finitely many candidate fields, list for each non-matching
pair the fields on which the two values differ. Any subset of fields hitting
every such list publishes enough information to let no spurious pair through.
This comparison only involves pairs that actually occur across the two sides;
there is no need to add fields merely to distinguish two values that only occur
on the same side.

Minimality of published fields can also be analyzed with more developers when a
central inspector judges from the collected reports. Pair each tuple of local
solutions that glues globally with each tuple that does not. Collecting for
each pair the fields on which the reports differ, the inclusion-minimal
publication schemes separating all pairs are the minimal hitting sets of this
family (Proposition~\ref{prop:3.3}). If even one pair is not separated, the
verdict splits; if all pairs are separated, every report tuple determines a
unique verdict. If some pair cannot be separated even by publishing all
available fields, no scheme from those options suffices.

Consider three developers---two on generation and one on replay---each
independently choosing between $C$ and $GV$. Among all $8$ tuples, the
shared-function assumption agrees only when all three choose $C$ or all three
choose $GV$. If any developer fails to distinguish the two proposals in their
report, flipping only that developer's choice turns agreement into
disagreement, so one shared item per developer is required. For a positive
withdrawal amount there are $8$ choices of coefficient versus entry balance
across the three developers; for an empty list entry balances do not differ,
leaving only the single scheme in which everyone reports the shared-function
coefficient. This comparison reuses the generation-side measurements for both
generation developers~[4].

\subsection*{Where room to re-select a candidate remains}

Once a mismatch is discovered, the two developers in the opening example might
be allowed to re-select their proposals. The test above applies to a single
submitted pair. When is there no gluing pair \emph{among all proposals} held by
the two sides?

In the affine setting above, drop the assumption of a common $b_0$. Suppose
each side brings one solution with boundary values $b_1,b_2$. If re-selection
can move the boundary values by $L_1,L_2$, then the class
\[
[b_2-b_1]\in Y/(L_1+L_2)
\]
does not depend on the submitted proposals. If this class is $0$, we can write
$b_2-b_1=l_1-l_2$, so shifting the left by $l_1$ and the right by $l_2$ makes
them agree; conversely, if they can be made to agree, the class is $0$. Once a
matching value is reached, the freedom to move both sides together is
$L_1\cap L_2$. Feasibility of agreement is governed by the sum, and post-agreement
freedom by the intersection.

In the withdrawal example, if both $g$ and $v$ are free, both sides can move
$c$ arbitrarily; even if they first bring the second row of the table, one side
can re-select. If instead $g=0$ and $v=1$ are frozen, both sides lose their
freedom simultaneously, and the difference between $c=1$ and $c'=0$ remains.
This is the requirement unrepairable by $C$ alone obtained in \S\ref{sec:4.4}
by subtracting the two face equations.

\subsection*{How differences between local repairs become a global obstruction}

For instance, starting from configuration $V$ (crediting only on replay) and
permitting changes only to the shared function $C$, block generation requires
correction $1$ whereas replay requires correction $0$. On the overlap alone, a
coordinate shift carries one to the other, yet because changes to $G$ and $V$
are forbidden, neither developer can realize that shift within their own scope.
Where in the equations does this deadlock live? A repair is an edge assignment
canceling defects on faces. Once two developers \emph{cancel the same defect},
their difference has no defect left; hence the discrepancy on the overlap
appears one degree lower than the global defect.

Let the whole complex be $X=U_1\cup U_2$ and the overlap be $W=U_1\cap U_2$.
Assume each part contains both endpoints of every edge it includes and both
paths of every face it includes, and that the fixed subcomplex is restricted
from the whole. Permitted candidate edges are likewise fixed globally and
restricted consistently. We index local choices by part number, writing $h_i$
for a correction on $U_i$, and suppress $M$ to write $C^j(U_1)$ for permitted
cochains, with $Z^1(U_1)=\ker(d^1:C^1(U_1)\to C^2(U_1))$. Writing $|_W$ for
restriction, restricting before applying $d$ agrees with applying $d$ before
restricting, because every value contributing to an edge or face is readable
within that part.

Below, we say an edge assignment is \textbf{closed} if it maps to $0$ on every
face.

Suppose local repairs $h_1,h_2$ exist on the two sides. Subtracting
$d^1h_1=-\delta|_{U_1}$ and $d^1h_2=-\delta|_{U_2}$ gives
\[
z=h_2|_W-h_1|_W,\qquad d^1 z=0.
\]
In the configuration-$V$ example (only $C$ permitted), generation $U_1$ has
correction $h_1=1$ and replay $U_2$ has correction $h_2=0$, so the discrepancy
on the overlap $W$ is $z=h_2|_W-h_1|_W=-1$. Gluing the submitted proposals as
is means $z=0$. When re-selection is allowed, we may subtract all differences
of closed local edge assignments, leaving the quotient space
\[
\Omega=
\frac{Z^1(W)}
     {Z^1(U_1)|_W+Z^1(U_2)|_W},
\]
where the denominator is the sum of the images of restriction. In the
configuration-$V$ example, the correction on $C$ is uniquely forced on both
sides ($Z^1(U_1)=Z^1(U_2)=0$), so $z=-1$ survives in $\Omega$. Keeping these
concrete values $h_1=1$, $h_2=0$, $z=-1$ in mind makes it easier to follow what
the connecting map and coordinate-change extension do in Theorem~\ref{thm:5.2}
and the groupoid gluing below.

\begin{theorem}[Defects eliminated on two parts]\label{thm:5.2}
Under the assumptions above, there is a natural linear isomorphism
\[
\partial:\Omega\xrightarrow{\ \sim\ }
\ker\bigl(H^2(X)\longrightarrow H^2(U_1)\oplus H^2(U_2)\bigr)
\]
sending the class of $z$ to the global defect $[\delta]$. Consequently, the
local solutions can be re-selected to glue if and only if the class of $z$ is
$0$.
\end{theorem}

The key to the proof is extending a closed overlap discrepancy $z$ by zero to
one region (setting all edges outside the overlap to $0$), using the fact that
the differentials $d^1$ agree on the overlap to glue them into a global face
defect.

\begin{proof}
Start with any $z\in Z^1(W)$. Construct permitted edge assignments satisfying
$a_1|_W-a_2|_W=z$ by placing $z$ on the overlap edges of $U_1$ and $0$
everywhere else (and $a_2=0$); since no face condition is imposed at this
stage, this is always possible.

On the overlap, the difference of $d^1a_1$ and $d^1a_2$ is $d^1z=0$. Let $f$ be
the global face assignment obtained by gluing them, and set $\partial[z]=[f]$.
Since $f$ lies in the image of $d^1$ on each part, $[f]$ lies in the kernel on
the right-hand side.

If we change the chosen $a_1,a_2$, the difference from the old choice agrees on
the overlap and therefore glues to a single global edge assignment $a$. Thus
$f$ changes by $d^1a$, leaving $[f]$ unchanged. Adding a difference of
restrictions of closed edge assignments from $U_1$ and $U_2$ to $z$ can be
absorbed by adding those assignments to $a_1,a_2$, leaving $f$ itself
unchanged. Hence $\partial$ is well defined on the quotient, and linearity
follows by applying sums and scalar multiples to the chosen lifts.

Suppose $[f]=0$. Write $f=d^1a$ globally and subtract $a|_{U_1},a|_{U_2}$ from
$a_1,a_2$; both become closed while their overlap difference remains $z$, so
$[z]=0$. This proves injectivity.

Conversely, represent an element of the kernel on the right by a face
assignment $f$. Since its class vanishes on each part, $f|_{U_1}=d^1a_1$ and
$f|_{U_2}=d^1a_2$ for some permitted $a_1,a_2$. Their overlap difference
$a_1|_W-a_2|_W$ is closed and maps to $[f]$, proving surjectivity.

Finally, taking $a_1=-h_1$ and $a_2=-h_2$ yields the given overlap difference
$z$ and glues to $f=\delta$. Applying Theorem~\ref{thm:4.4} globally yields the
conclusion.
\end{proof}

A map sending a closed overlap value to a global class one degree higher is
called a \textbf{connecting map}; here we constructed it directly from lifts on
the two parts. The proof relied on extending an overlap \emph{edge} assignment
to one side. Whether vertex relabelings can likewise be extended is the next
branching point.

\subsection*{Is isomorphism on the overlap sufficient?}

Suppose each side may replace its submitted proposal only by an isomorphic one.
Making $h_1+d^0b_1$ and $h_2+d^0b_2$ agree requires
\[
z=d^0(b_1|_W-b_2|_W).
\]
Hence $[z]=0$ in $H^1(W)$ is necessary, and it is also sufficient whenever
every $b_W\in C^0(W)$ can be written as the difference of restrictions of
permitted relabelings from the two sides.

When all candidate edges are permitted, any values specified on overlap
vertices can be extended by $0$ to one side. Then $d^0C^0(W)$ lies inside the
denominator of Theorem~\ref{thm:5.2}, so we may quotient by it first to obtain
\[
\Omega \cong
\frac{H^1(W)}{\mathrm{im}\,H^1(U_1)+\mathrm{im}\,H^1(U_2)},
\]
where the images are those of restriction to the overlap. That is, we first
quotient the discrepancy between the two repairs by changes of representation,
and then by design differences re-selectable on each side.

In the configuration-$V$ example, the issue is whether a coordinate change on
the overlap extends to each developer's scope. For the concrete values $h_1=1$
and $h_2=0$, on $W$ alone shifting the midpoint coordinate by $b_W=1$ yields
$h_1|_W+d^0b_W=1-1=0=h_2|_W$. Let us first build a framework that records the
specific coordinate transformation carrying one side to the other and verify
that gluing works when all candidate edges are permitted; in the next
subsection we see what breaks in configuration $V$ under freezing constraints.
Pair two local repairs with a relabeling $b_W$ on the overlap sending $h_1|_W$
to $h_2|_W$, i.e., a triple $(h_1,h_2,b_W)$ satisfying
\[
h_2|_W=h_1|_W+d^0b_W.
\]
Restricting a global repair to both sides gives equality on the overlap, so we
can take $b_W=0$. Is every triple with specified $b_W$ isomorphic to one
arising from a global repair?

Suppose each side moves $h_i$ to $h'_i=h_i+d^0b_i$ via $b_i$. To go from
$h_1|_W$ to $h'_2|_W$ on the overlap, one may first cross to the other side and
then change coordinates ($h_1|_W \xrightarrow{b_W} h_2|_W \xrightarrow{b_2|_W}
h'_2|_W$), or first change coordinates and then cross via the new isomorphism
$b'_W$ ($h_1|_W \xrightarrow{b_1|_W} h'_1|_W \xrightarrow{b'_W} h'_2|_W$). We
define $(b_1,b_2)$ to be a morphism between triples when these two relabelings
themselves coincide. Since composition is additive, the condition is
\[
b_W+b_2|_W=b_1|_W+b'_W.
\]
Comparing only the effects of both sides on repairs would risk missing
morphisms differing by automorphisms from Theorem~\ref{thm:4.4}.

When all candidate edges are permitted, extending $b_W$ to one side as $b_1$
and setting $b_2=0$ gives $b'_W=0$. The shifted local repairs then agree on the
overlap and glue to a single global repair by Theorem~\ref{thm:4.6}. Thus every
triple is isomorphic to the restriction of a global repair.

Furthermore, between two triples arising from global repairs we have
$b_W=b'_W=0$, so the morphism condition reduces to $b_1|_W=b_2|_W$. By
Theorem~\ref{thm:4.6}, such a morphism also glues uniquely to a global
morphism. Therefore, restriction from the groupoid of global repairs to the
groupoid of triples with specified overlap isomorphism is an equivalence.

\subsection*{An unextendable isomorphism actually occurs}

Returning to the configuration-$V$ example above (only $C$ permitted, with
$s$, $t$, and $R$ fixed and $m$ unfixed), let $U_1$ contain the
generation face and $U_2$ the replay face (see Figure~\ref{fig:4.2} in
Chapter~\ref{chap:4}). The overlap contains $C$, $R$, and the three vertices,
with no faces.

\begin{xltabular}{\linewidth}{@{}p{0.20\linewidth}p{0.26\linewidth}L@{}}
\toprule
Region & Permitted correction on $C$ & Midpoint relabeling \\
\midrule
\endhead
Generation side & Forced to $1$ & $0$ (since edge $G$ is forbidden) \\
Replay side & Forced to $0$ & $0$ (since edge $V$ is forbidden) \\
Overlap alone & Arbitrary & Any $b_m$ shifts $C$ by $-b_m$ \\
\bottomrule
\end{xltabular}

On the overlap alone, $b_m=1$ carries one correction to the other, and moreover
$H^1(W)=0$. Yet this relabeling cannot be extended to either side, because the
freezing conditions on $G$ and $V$ both disappear when looking only at the
overlap.

What happens in Theorem~\ref{thm:5.2}? Since the correction on $C$ is unique on
each side, $Z^1(U_1)=Z^1(U_2)=0$, while on the overlap $Z^1(W)=\mathbb{Q}$.
Hence the discrepancy $z=-1$ survives in $\Omega=\mathbb{Q}$. Globally,
$H^2(X)=\mathbb{Q}^2/\langle(1,1)\rangle$, and the connecting map sends $z$ to
the class of $(-1,0)$. Taking the difference of the two components gives $-1$:
the linear functional whose value on the requirement was $1$ in
\S\ref{sec:4.4} detects the sign-flipped defect here.

In this example, keeping only the isomorphism class of $C$ on the boundary is
not enough. If both sides instead fix the midpoint coordinate before handing
off, then $b_m=0$ on the overlap as well, and the discrepancy becomes visible
in $H^1(W)=\mathbb{Q}$. With the method of Theorem~\ref{thm:4.6}, which
preserves which edges on each side are frozen, the contradiction is detected
without pre-fixing the midpoint. This recovery relies on using the same
permission rules upon restriction to the two parts and on the linear action of
corrections~[3].

\section{What happens when separately passing changes are combined? (Q7)}\label{sec:5.2}

In the previous section we matched the \emph{post-change values} each developer
wished to use. In code review, teams often add \emph{deltas} taken from a
common base version. If two developers edit disjoint locations, does combining
their changes preserve the withdrawal requirement?

Take the no-credit version as the common base, where both changes preserve
passing the withdrawal list. One change adds the loop at $C$, and the other
adds loops at $G$ and $V$. Each alone satisfies both path requirements. Define
composition of changes as applying all additions at distinct sites; because the
edited sites are disjoint, the two changes compose under this rule. Yet the
combined result is $CGV$, causing double crediting on both paths.

Let us check this algebraically. Let $p$ be the base configuration and
$d_1,d_2$ be two changes on disjoint sites, where addition is $1$, deletion is
$-1$, and no change is $0$, with each change applicable to $p$. Disjointness
ensures $p+d_1+d_2$ is also a binary configuration. If each change alone
satisfies $A(p+d_j)=t$, linearity gives
\[
A(p+d_1+d_2)=A(p+d_1)+A(p+d_2)-A(p)=2t-A(p).
\]
Thus the composition still returns $t$ if and only if $A(p)=t$. In our example
$A(p)=(0,0)$ and $t=(1,1)$, showing that the same deficit was compensated
twice.

Conversely, a change adding only $G$ and a change adding only $V$ each miss the
credit on one path in isolation, yet combining them yields $GV$, which
satisfies the requirement. This corresponds to each developer compensating only
their own path's deficit under an agreement to keep $C$ at $0$.

We first generated each configuration directly and tested it with Geth's
withdrawal tests~[1]. We then created four branches from the same no-credit
version and actually merged pairs in Git~[5]. Neither $C$ with $GV$ nor $G$
with $V$ had any textual conflict. Withdrawing $42$~Gwei increased both paths
by $84$~Gwei in the first merge and by $42$~Gwei in the second. On Geth's
upstream tests, in the first pair both branches passed individually and failed
after merging; in the second pair both failed individually and passed after
merging. We checked the same two pairs in ArchSig: individual $G$ and $V$
branches were given only their own path's requirement, while composed versions
were always given both paths' requirements. Composing $C$ and $GV$ violated
both paths, whereas composing $G$ and $V$ satisfied both~[4].

\subsection*{Was a correction double-counted, or did the combination create a new effect?}

Let us generalize slightly why we compare two changes from the same base. Write
a state as a vector $p$ and its deviation from the requirement as a
vector-valued function $F(p)$. Assume $p$, $p+d_1$, $p+d_2$, and $p+d_1+d_2$
are all permitted states comparable under the same input and requirement. Write
the effect of $d_1$ as $\Delta_{d_1} F(p)=F(p+d_1)-F(p)$, and measure how that
effect changes after the other change (the interaction or interference of the
two changes) by
\[
I_p(d_1,d_2)=\Delta_{d_1} F(p+d_2)-\Delta_{d_1} F(p).
\]
Expanding into values at the four points shows that $I_p(d_1,d_2)$ is symmetric
in $d_1$ and $d_2$.

\begin{proposition}[Defect after combining two changes]\label{prop:5.3}
Suppose both changes satisfy the requirement individually. Then
$F(p+d_1+d_2)=I_p(d_1,d_2)-F(p)$. Hence the combined change satisfies the
requirement if and only if $I_p(d_1,d_2)=F(p)$.
\end{proposition}

\begin{proof}
By definition, $I_p(d_1,d_2)=F(p+d_1+d_2)-F(p+d_1)-F(p+d_2)+F(p)$. Since the
two middle terms vanish, the claim follows.
\end{proof}

As long as we only alter the withdrawal placement, $F(p)=A(p)-(1,1)$ is affine,
so $\Delta_{d_1} F(p)=A(d_1)$ is independent of the base and $I_p(d_1,d_2)=0$.
Thus what appears after combining two repairs is simply minus the original
defect. To rebase the second developer's correction onto the new version, one
re-solves with right-hand side $-F(p)-A(d_1)$. If the first change already
repaired the whole system, the new right-hand side is $0$, so any further
change must be chosen from $\ker A$. The space that represented differences
between equal-balance designs in \S\ref{sec:4.2} reappears here as changes
still addable after repair.

By contrast, take $F(x,y)=xy$ at base $(0,0)$ with $d_1=(1,0)$ and $d_2=(0,1)$.
The base and each single change are valid, yet $I_p(d_1,d_2)=1$ and combining
them violates the requirement. In compositions of operations, whenever an
earlier stage outputs $x$ and a later stage multiplies it by $y$, changing both
simultaneously produces this product. The assumption in \S\ref{sec:4.1} fixing
the linear part is what ruled this out.

If we compute both changes simultaneously as a single first-order variation
$(\varepsilon,\varepsilon)$, their product vanishes and this effect is
invisible. Because grouping them into one variable $\varepsilon$ kills the
cross term via $\varepsilon^2=0$, assigning separate infinitesimal variables
$\varepsilon,\eta$ to the two directions over the ring
$k[\varepsilon,\eta]/(\varepsilon^2,\eta^2)$ leaves the interaction visible as
$\varepsilon\eta\ne 0$. Checking each direction alone does not verify that it
retains the same effect after the other change.

\subsection*{If every pair of changes passes, can all three be combined?}

\begin{corollary}[Defect first appearing under three changes]\label{cor:5.4}
Suppose all combinations of three changes $d_1,d_2,d_3$ from a common base $p$
are applicable. If the base, each single change, and every pairwise combination
satisfy the requirement, then the defect of combining all three equals
$\Delta_{d_3}\Delta_{d_2}\Delta_{d_1}F(p)$.
\end{corollary}

\begin{proof}
Set $F_J=F(p+\sum_{j\in J}d_j)$ and abbreviate index sets by strings of digits.
Expanding the three-fold difference gives
\[
F_{123}-F_{12}-F_{13}-F_{23}+F_1+F_2+F_3-F_{\varnothing}.
\]
By assumption, only the first term remains.
\end{proof}

For example, consider a three-stage pipeline multiplying input $1$ successively
by $x,y,z$ and requiring output $0$. Put $F(x,y,z)=xyz$ at the origin, where
each change sets one coordinate to $1$. Under any two changes, at least one
stage still multiplies by $0$, so the output is $0$; combining all three yields
$1$. Feeding these three changes to ArchSig gave $0$ for all quadratic cross
terms and $1$ for the cubic coefficient~[4]. For this monomial, the coefficient
of the product of distinct coordinate variables matches the third-order
difference above. When $F$ is affine---as in withdrawal placements---all
differences of order two or higher vanish. How high an order of combination
must be tested depends on the conditions imposed on the operations.

\subsection*{Gluing local designs versus adding edits}

In \S\ref{sec:5.1}, what we matched were the \emph{post-change values} of both
sides: if both chose to place the same credit at the same site, that value is
adopted once. In the present section, what we added were two \emph{deltas} at
different sites. If the developer choosing $C$ was also assuming that $G$ and
$V$ stay at $0$, their post-change values already disagreed with the developer
choosing $GV$. ``Not touching a site'' does not mean ``not depending on its
value.''

This distinction also appears in how requirements decompose. Place the errors
of the two paths in $Y_G\oplus Y_V$. Suppose the generation change acts only on
$Y_G$ and the replay change acts only on $Y_V$, each canceling its own
component. In the affine case, the sum of their effects equals minus the global
defect. Fixing $C$ while repairing $G$ and $V$ independently is an instance of
this. The basis for independent composition lies less in which line numbers
each developer edits than in which requirement components each change's image
lands in.

\section{From which stage can versions be compared on the same input? (Q8)}\label{sec:5.3}

Comparing two changes from a common base required that the base version be able
to pass a withdrawal list to both paths. During migration from the pre-EIP-4895
version, when does this precondition hold?

\subsection*{Aligning versions and timestamps that accept the input}

In the pre-EIP-4895 version, the shared function has no parameter for a
withdrawal list. The introduction version has this parameter, and the no-credit
version inherits it. Thus computations moving from the no-credit version to $C$
or $GV$ can hold the list fixed. Going all the way back to the pre-EIP-4895
version first requires adding the list representation and plumbing it through.
Even in versions with the parameter, which values are accepted depends on the
execution timestamp.

In tests on the introduction version, we fixed the withdrawal activation
timestamp $T$. For each pair of timestamp and withdrawal list we constructed a
fresh node, requested block generation, and read the list from the result~[2].
We distinguished an unset Go slice \texttt{nil} from a set length-$0$ slice
(``Empty slice'' in the table). Both are also distinguished from the
pre-EIP-4895 version (lacking the parameter altogether) and from calls
returning an error. The one-item input specified $42$~Gwei.

\begin{xltabular}{\linewidth}{@{}p{0.26\linewidth}p{0.22\linewidth}p{0.24\linewidth}L@{}}
\toprule
Block timestamp & Passing \texttt{nil} & Passing empty slice & Passing one item \\
\midrule
\endhead
$1$~s before $T$ & \texttt{nil} & Empty slice & Error \\
$T$ & Empty slice & Empty slice & One item \\
$1$~s after $T$ & Empty slice & Empty slice & One item \\
\bottomrule
\end{xltabular}

In the two successful pre-activation cases, the total withdrawal amount is $0$
in both. The same $0$ suffices for balance calculations, but if one asks
whether the list was \texttt{nil}, the distinction must be retained. At and
after $T$, the returned empty slice no longer reveals whether the input was
\texttt{nil}.

These nine cases called the introduction version's Go methods directly; the
table shows responses to block-generation requests. Even when a block is
generated before activation with an empty slice, feeding that block back fails
validation~[5]. Next, we varied the producing and receiving versions and passed
actually encoded blocks between them~[5]. All $16$ outcomes are summarized
below.

\begin{xltabular}{\linewidth}{@{}p{0.28\linewidth}p{0.24\linewidth}rL@{}}
\toprule
Producing $\to$ Receiving & Timestamp & Count & Result \\
\midrule
\endhead
Same version (pre $\to$ pre, intro $\to$ intro) & All timestamps & 8 & Replay balance and state root match generation \\
\addlinespace[3pt]
Pre $\leftrightarrow$ Intro & $1$~s before $T$ & 2 & Replay balance and state root match generation \\
\addlinespace[3pt]
Pre $\to$ Intro & $T$ and $1$~s after $T$ & 2 & Rejected at header check (missing withdrawals root) \\
\addlinespace[3pt]
Intro $\to$ Pre & $T$ and $1$~s after $T$ (empty and one-item) & 4 & Rejected (too many header fields to decode) \\
\bottomrule
\end{xltabular}

In the six rejected cases execution never runs, so no balance difference is
defined. What we tested here are two code versions; network-wide migration
involves additional conditions.

\subsection*{Transporting comparable inputs stage by stage}

From this table we ask how inputs of the pre-EIP-4895 and introduction versions
should be related. Matching a single zero-total input is easy, whereas whether
the input was an empty slice or \texttt{nil} becomes unrecoverable from the
introduction version's output depending on the timestamp. We therefore separate
what is passed from what we wish to preserve.

Let $X_i$ be the set of input and initial-state pairs accepted at stage $i$,
and let $R_i\subseteq X_i\times X_{i+1}$ be the relation of pairs that can be
transported to the next stage. When comparing failure itself, we include failure
as a response; when comparing balances of successful runs, failed pairs lie
outside the domain of comparison.

Suppose the first comparison passes an unset list to an intermediate version,
while the second passes an empty slice to that intermediate version. Even if
balances agree, if list representation is to be preserved, the two comparisons
cannot be chained into one migration trace. Across three stages we need the
\emph{same intermediate state} for both comparisons. Such histories form the
fiber product
\[
R_0\times_{X_1}R_1
=\{(x_0,x_1,x_2)\mid (x_0,x_1)\in R_0,\ (x_1,x_2)\in R_1\},
\]
whose projection to the two endpoints is relation composition. If each stage
carries an observation $q_i$ into a common codomain such that
$q_i(x_i)=q_{i+1}(x_{i+1})$ on every permitted adjacent pair, then the endpoint
observations agree along every history by chaining equalities. Yet this alone
does not guarantee that any history exists: to claim that a given input can
always be migrated, existence of a history starting from it must be shown
separately.

Working backward one stage at a time from the final version, we compute the set
$K_i$ of starting states that can migrate all the way while satisfying
intermediate conditions. Let $K_j$ be the set of finally accepted states and
$P_i$ the condition enforced at stage $i$; then
\[
K_i=\{x\in P_i\mid \exists y\in K_{i+1},\ (x,y)\in R_i\}.
\]
Any $y$ chosen on the right-hand side can be extended by a history from the
next stage, and conversely dropping the head of a history leaves a history from
the next stage; by induction, $K_0$ is the exact set of starting points that
can reach the end while preserving all conditions. If success is required under
every external choice, then at least one successor must exist and \emph{every}
successor must lie in $K_{i+1}$.

\subsection*{Can we migrate between two valid designs using only valid versions?}

Even after list plumbing is complete, a question specific to migration remains.
Suppose we migrate from $C$ to $GV$ by changing one site at a time, while every
intermediate version must handle positive withdrawals.

\begin{proposition}[Unavoidable violation in intermediate versions]\label{prop:5.5}
On three-site binary configurations, flip at most one site per step. Along any
path from $C$ to $GV$, count the number of violating paths at each intermediate
version. The minimum over all migration paths of the maximum violation count is
$1$. Maintaining $0$ violations throughout requires changing three sites in a
single step.
\end{proposition}

\begin{proof}
The only valid configurations are $C$ and $GV$, which differ at all three
sites. Hence passing through any other configuration causes a violation on at
least one path. On the other hand, the path
\[
C\ \longrightarrow\ CG\ \longrightarrow\ G\ \longrightarrow\ GV
\]
has intermediate credit-count pairs $(2,1)$ and $(1,0)$, each violating only
one path. Any history visiting only valid configurations must take a direct
step from $C$ to $GV$.
\end{proof}

Along this path, generation first over-credits once and then replay
under-credits once; removing $C$ first would instead under-credit both paths
simultaneously. Even with the same total number of edits to reach the final
version, intermediate violations depend on the order.

Let us trace this difference backward with the recurrence above. To reach $GV$
in $j\ge 1$ steps, start from $K_j=\{GV\}$. If no violations are allowed,
$P_i=\{C,GV\}$. Moving from $C$ requires three flips, and the only state in
$P_i$ reaching $GV$ in at most one flip is $GV$ itself, so $K_{j-1}=\{GV\}$
(and inductively $K_i=\{GV\}$ for all $i$) and $C\notin K_0$ for any number of
steps. Allowing up to one violating path at intermediate stages instead yields
$G\in K_2$, $CG\in K_1$, and $C\in K_0$ starting from $K_3=\{GV\}$.

In ArchSig we tested all four ways of grouping consecutive flips of the three
edits in the proof into steps: zero violations required width $3$, whereas
allowing one violating path allowed width $1$~[4]. The lower bound covering all
paths not enumerated in those candidates is given by Proposition~\ref{prop:5.5}.

In \S\ref{sec:4.2} we joined the two proposals by a straight line satisfying
the requirement at every point; on that line, only the two endpoints are binary
configurations. Moreover, if intermediate testing uses only zero-total
withdrawals, every path passes and this obstruction is invisible. Solutions
created by specializing input to $0$ (Proposition~\ref{prop:3.2}) must not be
interpreted as valid once positive withdrawals begin. Here one step is a
configuration flip; deploying a three-site bundle or pausing and resuming the
feature lies outside this transition rule.

\section{What must be re-verified after a code change? (Q9)}\label{sec:5.4}

Once restricted to stages accepting the same withdrawal list, predictions from
a repair proposal can be compared against the behavior of the modified code. We
trace the two paths in Figure~\ref{fig:2.2} (Chapter~\ref{chap:2}) for $C$ and
$GV$.

First, fix the post-transaction balance and total withdrawal amount per
recipient, compute entry balances from the recovery formula of
Chapter~\ref{chap:4}, and apply the shared-function credit to predict final
balances. Next, run the crediting loops in that configuration, executing
generation and replay from independent copies of the state, and re-read entry
and final balances on both paths. Final balances check conformance to the
specification; entry balances on positive withdrawals check that crediting
occurred at the intended site.

On the transaction-bearing input from the opening of Chapter~\ref{chap:3}, we
compared predictions and measurements on both paths. Since generation and
replay yielded identical values, the table shows the common values in wei~[1].

\begin{xltabular}{\linewidth}{@{}lrrrrL@{}}
\toprule
Config. & Pred.\ entry & Meas.\ entry & Pred.\ final & Meas.\ final & Requirement \\
\midrule
\endhead
$C$ & 12 & 12 & 42,000,000,012 & 42,000,000,012 & Pass \\
$GV$ & 42,000,000,012 & 42,000,000,012 & 42,000,000,012 & 42,000,000,012 & Pass \\
$CGV$ & 42,000,000,012 & 42,000,000,012 & 84,000,000,012 & 84,000,000,012 & Violation \\
\bottomrule
\end{xltabular}

Even for $CGV$, predictions matched measurements because the model accurately
predicted double crediting. We therefore separately cross-checked against
Geth's native withdrawal tests (upstream tests): $C$ and $GV$ passed, while
$CGV$ failed on balance checks. This example checks separately that the model
explains implementation behavior and that this behavior satisfies the
requirement.

\subsection*{What can be predicted from pre-change observations?}

Let $u$ be a combined state of input and implementation, and let the change be
a partial map $\tau$. Write $q(u)$ for the pre-change record and $r(\tau u)$
for the post-change value to compare. For example, adding a loop where one
already exists is inapplicable. We therefore adjoin a symbol $\bot$ (meaning
``inapplicable'') to the codomain of post-change observations, and write
$f_\tau$ for the map returning $\bot$ outside the domain of $\tau$ and
$r(\tau u)$ on its domain.

\begin{proposition}[Observations reusable after a change]\label{prop:5.6}
From the pre-change record alone, one can correctly predict both whether the
change is applicable and, when applicable, the post-change observation if and
only if:
\begin{enumerate}
\item the domain of the change is a union of fibers of $q$; and
\item $r\circ \tau$ is constant on every fiber contained in the domain.
\end{enumerate}
In other words, (1)~states returning the same observed value never disagree on
applicability, and (2)~applicable states returning the same observed value also
agree on the post-change observation.
\end{proposition}

\begin{proof}
The same record can yield only one answer, so $\bot$ cannot mix with actual
values and actual values must be unique on each fiber. Conversely, under these
two conditions, assign to each observed value the constant value of $f_\tau$ on
its fiber. This is Proposition~\ref{prop:1.14} applied to a question that
includes inapplicability.
\end{proof}

Consider adding one credit on generation. Before the change, $C$ and $GV$ have
the same final balance, yet the change is applicable to $C$ and inapplicable to
$GV$ (which already has $G$), violating condition~(1). Consider instead
toggling $G$, which is applicable to both: the targets are $CG$ and $V$,
yielding an over-credit and an under-credit on generation, violating
condition~(2). If we only want to predict that both targets violate the
requirement, $C$ and $GV$ need not be distinguished. Changing what we wish to
predict changes what information must be saved.

\subsection*{Impact of a change and re-verification}

Moving on the same input from configuration $p$ to $p+h$, the model-predicted
differences in the four readings are
\[
(\Delta x,\Delta y,\Delta F_G,\Delta F_V)
=D(h_G,h_V,h_C+h_G,h_C+h_V).
\]
For moving from $C$ to $GV$, $h=(-1,1,1)$ leaves both final balances unchanged
while changing both entry balances. Deleting only $C$ swaps which values are
reusable and which change.

This identity clarifies what the model can guarantee. If an observed
implementation returns the model prediction plus a residual $e_p$, then the
measured difference carries an additional term $e_{p+h}-e_p$. Having $e_p=0$ in
the prior version does not imply $e_{p+h}=0$ after the change. To reuse a
model-invariant value in the implementation, one must either show separately
that the computation and input producing it were preserved, or re-measure after
the change. In the table above we took the latter route, retaining both the
check that entry balances moved and the check that final balances did not.

For example, when migrating from $C$ to $GV$, forgetting to move the credit to
$V$ leaves generation as planned while replay falls short by $D$. Skipping both
final-balance checks on the assumption that final balances should not move
would miss this defect. In Chapter~\ref{chap:7} we compare partial
re-verification (including impact-scope computation) against full
re-verification.

Up to here, we chose candidate implementations first and asked what
observations suffice to verify them and carry them into subsequent changes. In
the next chapter we reverse the arrow and enter test design (stage~02 of the
development cycle): when credits may be missing or doubled independently across
multiple items, can we work backward to design withdrawal amounts so that
reading each path's final balance once prescribes the minimal repair?

\subsection*{Sources and Reproduction Materials}

\begin{enumerate}
\item[{[1]}] Generation of the eight configurations (\texttt{geth/variants.py}),
  two-path test (\texttt{geth/probe\_test.go}), and entry/final balance table
  (\texttt{geth/\allowbreak{}results/\allowbreak{}balances.csv}, \texttt{transfer}, recipient~a). The
  upstream test \texttt{TestWithdrawals} (\texttt{geth/\allowbreak{}results/\allowbreak{}upstream.csv})
  was run separately from the balance measurements.
\item[{[2]}] Pre-/post-activation comparison test (\texttt{geth/fork\_test.go})
  and nine outputs (\texttt{geth/\allowbreak{}results/\allowbreak{}fork.txt}), calling
  \texttt{ForkchoiceUpdatedV2} and \texttt{GetPayloadV2} to check whether the
  resulting \texttt{Withdrawals} slice is \texttt{nil} and its length.
\item[{[3]}] Evidence and scope of applicability for local presentation,
  observation, and gluing (\texttt{claims.md}, Part~II evidence).
\item[{[4]}] ArchSig computations for published fields, change composition, and
  staged migration (\texttt{geth/\allowbreak{}composition/\allowbreak{}README.md}).
\item[{[5]}] Independent branch merges and cross-version block passing between
  the pre-EIP-4895 and introduction versions
  (\texttt{geth/\allowbreak{}transitions/\allowbreak{}README.md}).
\end{enumerate}

%% file: 06-test-design.tex
\chapter{Designing Tests from Observation and Repair}\label{chap:6}

\section*{Overview of the Chapter}

In Chapters~\ref{chap:3}--\ref{chap:5}, we placed candidate implementations
first and asked which observations suffice for verification, repair, division
of labor, and migration. In this chapter we reverse the direction and address
test design (stage~02 of the development cycle): working backward to design
test inputs (withdrawal amounts) so that implementation and verification
(stage~03) can reliably prescribe a minimal repair. We toggle the crediting
loop independently for each item in a withdrawal list, design withdrawal
amounts to a single account, and read the generation and replay balance
increments from a single block.

For anomaly detection alone, binary amounts $1, 2, 4, \ldots$~Gwei achieve the
minimum total. By contrast, although there are only $n+1$ possible anomaly
counts for $n$ items, choosing amounts that determine the count for every fault
configuration also uniquely determines the minimum-cost signed edit adding or
removing credits per item (when additions and deletions are permitted at every
site at unit cost), and ternary amounts $1, 3, 9, \ldots$~Gwei achieve the
minimum total for both. When splitting measurements across multiple blocks, if
the number of blocks divides the number of items then equal ternary blocks
minimize the per-block maximum total, whereas for $3$ items in $2$ blocks
including one item in both blocks lowers the maximum below any disjoint
partition. Finally, measuring the generation-side entry balance as well reduces
the minimum total back to binary amounts while recovering all switch settings.

\section{Two repairs remain from the same balance}\label{sec:6.1}

Up to Chapter~\ref{chap:5}, the crediting loop processed the entire withdrawal
list at once. We now refine the granularity to individual items: when missing
or doubled credits can occur independently per item, can the balance increments
of a single block pinpoint which items to fix?

Consider a simple two-item example showing why the choice of test amounts
matters. Suppose we withdraw $1$~Gwei and $2$~Gwei to the same account, and
both block generation and replay increase the balance by only $2$~Gwei instead
of the expected $3$~Gwei. Which item should be fixed?

\begin{xltabular}{\linewidth}{@{}p{0.34\linewidth}rrL@{}}
\toprule
What happened on both paths & Item~1 & Item~2 & Required repair \\
\midrule
\endhead
Item~1 was dropped & 0 & 2 & Add credit for item~1 \\
\addlinespace[3pt]
Item~1 doubled, item~2 dropped & 2 & 0 & Remove extra credit for item~1; add credit for item~2 \\
\bottomrule
\end{xltabular}

Increments are in Gwei. The first case (item~1 missing) requires fixing one
item; the second (item~1 doubled, item~2 missing) requires fixing two. Leaving
the code unchanged and changing the second amount to $3$~Gwei yields increment
$3$~Gwei in the first case and $2$~Gwei in the second. Without changing what we
observe, the choice of test input separates the two cases.

As seen in Chapter~\ref{chap:1} (Propositions~\ref{prop:1.14} and
\ref{prop:1.15}) and Chapter~\ref{chap:3} (Theorem~\ref{thm:3.5}), when all
three sites are editable, returning a single signed edit valid for all
candidates producing the same observed value is possible if and only if the
observed value determines the credit counts on both paths. We therefore invert
the question: \textbf{can we choose withdrawal amounts so that candidates
requiring different edits never return the same balances?}

The whole-list loops of Chapters~\ref{chap:2}--\ref{chap:5} cannot express
dropping only item~1. We therefore added per-item switches in our test build of
Geth to toggle crediting independently at $C$, $G$, and $V$ for each list item.
Intentionally inducing faulty behavior in this way is called \textbf{fault
injection}~[1]. What we seek here are instructions to repair these switches;
edits to Go source code itself are evaluated separately in \S\ref{sec:7.4}.

The three models applied to withdrawal processing so far differ in their unit
of modeling and permitted operations. Before computing, we list their
assumptions side by side.

\begin{xltabular}{\linewidth}{@{}p{0.18\linewidth}p{0.18\linewidth}p{0.22\linewidth}p{0.20\linewidth}L@{}}
\toprule
Model & Unit & Permitted values \& operations & Observation & Target verdict \\
\midrule
\endhead
Chapter~\ref{chap:2} (whole-list, discrete) & $3$ sites for whole list ($C,G,V$) & Global binary switches $\{0,1\}^3$ ($8$ configs.) & Final and entry balances on both paths & Anomaly presence, design separation, change scopes \\
\addlinespace[3pt]
\S\ref{sec:4.5} (whole-list, rational) & $3$ sites for whole list ($C,G,V$) & Rational coefficient changes \& first-order deformations & Linear response to requirement ratios $(r,s)$ & First-order feasibility and freedom under requirement change \\
\addlinespace[3pt]
\S\ref{sec:6.1} (itemwise, discrete) & $3$ sites per item for $n$ items & Independent binary switches per item ($8^n$ configs.), minimal signed edits & Single-block final increments on both paths (plus entry increment in \S\ref{sec:6.7}) & Anomaly presence, anomaly count, minimal-cost signed edit \\
\bottomrule
\end{xltabular}

We index items in list order by $i=0,\ldots,n-1$ with $n\ge 1$. Each item's
configuration $p_i=(c_i,g_i,v_i)\in\{0,1\}^3$ consists of three binary switches
assumed independent of the withdrawal amounts. Write the generation and replay
credit counts as
\[
(u_i,w_i)=A(p_i)=(c_i+g_i,c_i+v_i).
\]
The goal is to credit every item exactly once on each path. An item whose count
differs from $1$ on at least one path is called \textbf{anomalous}, counted as
one anomaly even if both paths differ. An item of amount $0$ credited twice is
still anomalous even though it leaves no trace in the balance.

\section{Seven distinctions needed to repair one item}\label{sec:6.2}

Even after separating the two cases above, $C$ and $GV$ still return the same
counts. Can a unique repair instruction be prescribed without knowing whether a
normal item uses $C$ or $GV$?

Take flipping a single switch of a single item as the elementary operation,
permitting additions and deletions at all sites at cost $1$ per flip (flipping
$C$ affects both paths and costs $1$). Recording additions as $1$, deletions as
$-1$, and unchanged sites as $0$ in the order $(C,G,V)$ yields a \textbf{signed
edit}, equal to the post-repair minus pre-repair configuration.

\begin{proposition}\label{prop:6.1}
The eight configurations of a single item are partitioned into the exact same
seven classes by the pair of path credit counts and by the minimum-cost signed
edit.
\end{proposition}

\begin{xltabular}{\linewidth}{@{}p{0.22\linewidth}p{0.24\linewidth}p{0.24\linewidth}L@{}}
\toprule
Counts (gen., replay) & Original config. & Minimal edit & Post-repair config. \\
\midrule
\endhead
$(0,0)$ & None & Add $C$ & $C$ \\
$(1,0)$ & $G$ & Add $V$ & $GV$ \\
$(0,1)$ & $V$ & Add $G$ & $GV$ \\
$(1,1)$ & $C$ or $GV$ & No change & Unchanged \\
$(2,1)$ & $CG$ & Remove $G$ & $C$ \\
$(1,2)$ & $CV$ & Remove $V$ & $C$ \\
$(2,2)$ & $CGV$ & Remove $C$ & $GV$ \\
\bottomrule
\end{xltabular}

\begin{proof}
The two normal configurations $C$ and $GV$ differ at all three switches. Hence
the sum of flip distances from any configuration to $C$ and to $GV$ is $3$: for
a normal configuration the distances are $0$ and $3$, and for an anomalous
configuration they are $1$ and $2$. The closer normal configuration is therefore
always unique and reached by the edit in the table. All seven edits in the
table are distinct, and configurations in the same row share the same edit.
\end{proof}

Among the two repairs from the no-credit configuration in Chapter~\ref{chap:4},
only $C$ is selected here because all sites are editable and flip count is
minimized; freezing $C$ changes the first row's instruction to adding $G$ and
$V$.

Assume there are no shared switches across items and no global cap on the
number of edits. Since items are independent, failing to pick the minimal edit
on any item allows lowering total cost by switching that item alone. Hence
stacking the table's edits gives the unique global minimal edit, and its total
number of flips equals the number of anomalous items.

\subsection*{Can we reduce observations if we drop minimality?}

With $8$ configurations per item there are $8^n$ implementations, whereas there
are $7^n$ sequences of count pairs. A sequence with $j$ normal items $(1,1)$
corresponds to exactly $2^j$ implementations, since each normal item can
independently choose $C$ or $GV$; the number of indistinguishable
implementations peaks when all items are normal.

If we drop minimality and ask only for \emph{some} valid signed edit, can we
collapse the $7^n$ count-pair sequences any further?

Suppose a single signed edit repairs two implementations simultaneously. On any
item left unchanged by the edit, both implementations must already be normal,
so both have count pair $(1,1)$. On any edited item, because $C$ and $GV$ are
opposite at all three switches, fixing even one post-edit switch value (to $1$
for addition or $0$ for deletion) uniquely determines which normal
configuration is reached; reversing the edit then determines all three pre-edit
switches. This is the second claim of Theorem~\ref{thm:3.5}. Hence both
implementations must have the same count pair on every item. Conversely, equal
count-pair sequences share the minimal edit from the table.

Thus \textbf{once we have enough information to prescribe any valid signed
edit, optimizing cost under this metric requires no additional observation}.
Equality holds for the \emph{required observational information}, not
necessarily for the computational time to find the minimal edit. Moreover, if
overwrites setting all three switches regardless of their current state are
permitted, every configuration can be repaired by setting all items to $C$
(Proposition~\ref{prop:3.6}). What counts as an edit and what preconditions it
requires changes the conclusion.

\section{What does a test that counts anomalies distinguish?}\label{sec:6.3}

Knowing each item's count pair determines its edit. Yet bundling withdrawals to
the same account into a single block reveals only the sum on each path. If we
ask only for the \emph{number} of anomalous items, can we avoid distinguishing
individual item counts?

Use a single block containing no ordinary transactions. Let the amounts $a_i$
paid to the same recipient be nonnegative integer Gwei with total
$T=\sum_i a_i$. Run generation and replay from the same parent state and
subtract the known initial balance from each final balance, assuming exact
conversion to Gwei with no overflow. The observation consists solely of the two
increments
\[
\Delta_G=\sum_i a_i u_i,\qquad \Delta_V=\sum_i a_i w_i.
\]
Entry balances, source code, and test pass/fail flags are not used. When all
items are normal, $(\Delta_G,\Delta_V)=(T,T)$.

Fix an amount sequence and group configurations returning the same increment
pair. The sequence suffices for a question if and only if the answer is
constant on every fiber (Proposition~\ref{prop:1.14}). Across all $64$
configurations of two items, we counted how many distinct increment pairs had
split answers~[2]; in the ``Anomaly locations'' column, an increment pair is
counted whenever configurations in its fiber disagree on which items are
anomalous.

\medskip
\noindent\textbf{Number of increment pairs with split verdicts.} In the five
rightmost columns, $0$ means the answer is uniquely determined for all
configurations (a $0$ under ``Anomaly count'' means no increment pair left the
count ambiguous).

\begin{xltabular}{\linewidth}{@{}p{0.16\linewidth}rrrrrr@{}}
\toprule
Amounts (Gwei) & Distinct pairs & Presence & Count & Locations & Min.\ edit & Orig.\ config. \\
\midrule
\endhead
1, 1 & 19 & 1 & 7 & 7 & 13 & 13 \\
1, 2 & 37 & 0 & 6 & 6 & 12 & 19 \\
1, 3 & 49 & 0 & 0 & 0 & 0 & 13 \\
1, 6 & 49 & 0 & 0 & 0 & 0 & 13 \\
1, 7 & 49 & 0 & 0 & 0 & 0 & 13 \\
\bottomrule
\end{xltabular}

With $1, 3$~Gwei there are $49$ distinct increment pairs, and every fiber
determines the minimal edit while $13$ fibers leave the original configuration
undetermined. Checking the $64$-configuration table in ArchSig confirmed that
the increment pair decides each item's per-path credit count ($0$, $1$, or $2$,
checked via the predicates $=0$ and $=2$), while full switch values cannot be
recovered~[2].

With $1, 2$~Gwei, anomalies are always detected, yet six increment
pairs---including $(2,2)$ from \S\ref{sec:6.1}---split on the anomaly count.
Observing $(\Delta_G,\Delta_V)=(1,2)$ under $1, 2$~Gwei does determine that
both items are anomalous (since $\Delta_G=1$ forces generation count $0$ on
item~2, and even $\Delta_V$ forces replay count $0$ or $2$ on item~1), yet two
cases remain:
\begin{itemize}
\item item~1 is $G$ and item~2 is $V$: add $V$ on item~1 and add $G$ on item~2;
\item item~1 is $CV$ and item~2 is none: remove $V$ on item~1 and add $C$ on
  item~2.
\end{itemize}
Thus knowing the count for \emph{one} observed value does not guarantee knowing
the edit for that value. Yet in the table, whenever the count column is $0$,
the minimal-edit column is also $0$. Why does knowing the count for \emph{all}
observed values suffice to determine the minimal edit? We prove this next.

\section{Lower bounds on the required total withdrawal amount}\label{sec:6.4}

We generalize the five sequences above to arbitrary length $n$ and nonnegative
integer amounts chosen non-adaptively before knowing the configuration,
requiring the right answer for every configuration.

\begin{theorem}\label{thm:6.2}
Under the assumptions of \S\S\ref{sec:6.1}--\ref{sec:6.3}, the minimum total
withdrawal amount sufficient for each question is as follows:

\begin{center}
\begin{tabular}{@{}lrr@{}}
\toprule
Required answer & Achieving $a_i$ & Minimum total (Gwei) \\
\midrule
Anomaly presence & $2^i$ & $2^n-1$ \\
Anomaly count, locations, or minimal signed edit & $3^i$ & $(3^n-1)/2$ \\
\bottomrule
\end{tabular}
\end{center}

\noindent Moreover, the sets of amount sequences sufficient for the last three
questions coincide regardless of total amount. No amount sequence always
recovers the original configuration.
\end{theorem}

The key to the proof is that even a collision between two configurations with
the same anomaly count can be converted, without changing the amount sequence,
into a collision with different anomaly counts. We fix replay to be normal and
vary only the generation count sequence.

\begin{proof}
Even when observing both paths simultaneously, we must distinguish
configurations differing only on one path. Restricting each item to $V$, $C$,
or $CG$ fixes replay to count $1$ while allowing generation to take counts
$0, 1, 2$ independently. Hence every ternary sequence is realizable on
generation while holding $\Delta_V=T$.

\paragraph*{Detection distinguishes subset sums.}
The generation deviation $\Delta_G-T$ equals the sum of amounts of
double-credited items minus the sum of amounts of dropped items. If two
distinct subsets of items have equal sum, discarding their intersection lets us
double-credit one remainder and drop the other, crediting all other items once.
Then an anomaly exists while $\Delta_G=T$, escaping detection when replay is
normal.

Conversely, if all $2^n$ subset sums are distinct, disjoint double-credited and
dropped subsets have equal sum only when both are empty. Applying this to each
path shows that $(\Delta_G,\Delta_V)=(T,T)$ characterizes normality. Since
subset sums are integers in $\{0,\ldots,T\}$, distinguishing $2^n$ subsets
requires $2^n\le T+1$. Taking $a_i=2^i$ achieves equality by uniqueness of
binary representation.

\paragraph*{Always determining the count distinguishes ternary sequences.}
Suppose two distinct generation count sequences yield the same increment. Their
anomaly counts might initially be equal; we construct from them two sequences
with the same increment and \emph{different} anomaly counts.

Let $b_i$ be the left sequence minus the right sequence at item $i$, so
$\sum_i a_i b_i=0$ with not all $b_i=0$. If no item has $|b_i|=1$, then all
$b_i\in\{-2,0,2\}$ are even, so divide all $b_i$ by $2$; the weighted sum stays
$0$ and now some item has $|b_i|=1$. Using this $b_i$, define two new
generation count sequences by the table below:

\begin{center}
\begin{tabular}{@{}lrrrrr@{}}
\toprule
Difference $b_i$ & $-2$ & $-1$ & $0$ & $1$ & $2$ \\
\midrule
New left sequence & $0$ & $1$ & $1$ & $1$ & $2$ \\
New right sequence & $2$ & $2$ & $1$ & $0$ & $0$ \\
\bottomrule
\end{tabular}
\end{center}

In every column, ``new left minus new right'' equals $b_i$ (after halving if
needed), so the weighted sum of differences remains $0$ and the two sequences
still produce equal increments. Where $|b_i|=2$ both are anomalous; where
$b_i=0$ both are normal; where $|b_i|=1$ only the right sequence is anomalous.
Since at least one item has $|b_i|=1$, fixing replay to be normal produces two
configurations with the same increment pair and strictly different anomaly
counts.

Hence always determining the anomaly count requires the map from ternary
sequences to increments to be injective. Conversely, injectivity recovers each
path's count sequence, which by Proposition~\ref{prop:6.1} determines the
minimal edit, hence the anomaly locations, hence the anomaly count. Thus all
three questions have the exact same set of sufficient amount sequences.

Since there are $3^n$ ternary sequences and increments lie in $\{0,\ldots,2T\}$,
injectivity requires $3^n\le 2T+1$. Taking $a_i=3^i$ reads off counts as base-$3$
digits and achieves equality. Finally, swapping $C$ and $GV$ on one item leaves
both paths' counts unchanged, so no amount sequence can distinguish those two
configurations.
\end{proof}

\subsection*{Why did a small number of count answers yield a large lower bound?}

The anomaly count takes only $n+1$ values ($0,1,\ldots,n$), while increment
pairs take up to $(2T+1)^2$ values. Comparing these two cardinalities alone
does not explain why an exponential total is needed; even counting all $7^n$
edits only yields $2T+1\ge \sqrt{7}^{\,n}$, whereas Theorem~\ref{thm:6.2}
proves the stronger bound $2T+1\ge 3^n$.

Two ingredients drove the proof: first, $3^n$ sequences are realizable on one
path while keeping the other path normal; second, because the measurement is a
weighted sum, any collision can be halved if all differences are even and then
reshaped into two sequences with unequal anomaly counts. Let us inspect this
mechanism on small examples.

For $1, 2$~Gwei, generation count sequences $(2,0)$ and $(0,1)$ both give
increment $2$, with anomaly counts $2$ and $1$. For three items, a subtler
collision occurs: under $1, 2, 3$~Gwei, $(2,2,0)$ and $(0,0,2)$ both give
increment $6$ and both have $3$ anomalies. Halving their difference $(2,2,-2)$
keeps the weighted sum $0$, yielding $(1,1,1)$ ($0$ anomalies) and $(0,0,2)$
($3$ anomalies), both giving $6$~Gwei even with replay normal.

This reshaping is valid because the same amount sequence must determine the
count for \emph{every} configuration. Restricting the allowed configurations in
advance can break the construction: if at most one item can be anomalous,
setting all amounts to $1$~Gwei shifts at least one path's increment by $1$
whenever an anomaly occurs. Since any item may fail, no amount may be $0$, so
the minimum total is $n$, and detection already determines the count---though
for $n\ge 2$ all-$1$ amounts still cannot localize the anomaly.

\subsection*{Is the lower-bound-achieving sequence unique?}

Given that ternary powers minimize the total, can the same total be distributed
more evenly to lower the largest single-item amount? Binary and ternary cases
follow from one lemma.

\begin{lemma}[Uniqueness of weights]\label{lem:6.3}
Let $b\ge 2$ be an integer. Suppose nonnegative integer weights $a_i$ map all
digit sequences in $\{0,\ldots,b-1\}^n$ to distinct weighted sums. If
$1+(b-1)\sum_i a_i=b^n$, then sorted in increasing order the weights must be
$1,b,\ldots,b^{n-1}$.
\end{lemma}

\begin{proof}
The number of available integer sums equals the number of sequences, so every
integer from $0$ to $b^n-1$ occurs exactly once. Weight $0$ contradicts
injectivity. Suppose the first $j$ weights are $1,b,\ldots,b^{j-1}$; they
already represent $0,\ldots,b^j-1$ uniquely (for $j=0$, just $0$). If the next
weight were smaller than $b^j$, using it once would collide with an already
represented sum; if larger, all remaining weights would also exceed $b^j$,
making $b^j$ unrepresentable. Thus the next weight must be $b^j$. Multiplying
it by $0,\ldots,b-1$ and adding the previous interval fills $0,\ldots,b^{j+1}-1$
without gaps. Induction completes the proof.
\end{proof}

Applying Lemma~\ref{lem:6.3} with $b=2$ (subset membership) gives detection in
Theorem~\ref{thm:6.2}, and with $b=3$ (credit counts) gives anomaly count and
edits. Thus, while staying at the minimum total, no freedom remains beyond
reordering items. For $16$ items, a minimum-total test determining the minimal
edit necessarily includes an item of $3^{15}=14{,}348{,}907$~Gwei. Minimizing
the total and capping individual item amounts must be treated as distinct
goals.

\section{Reading out edits from a single block}\label{sec:6.5}

\begin{figure}[tbp]
\centering
\input{figures/03-decoding}
\caption{Reading out two edits from two balance increments. Read each path's
increment in base~$3$, pair the digits of the same weight, and look up the
edit.}
\label{fig:6.1}
\end{figure}
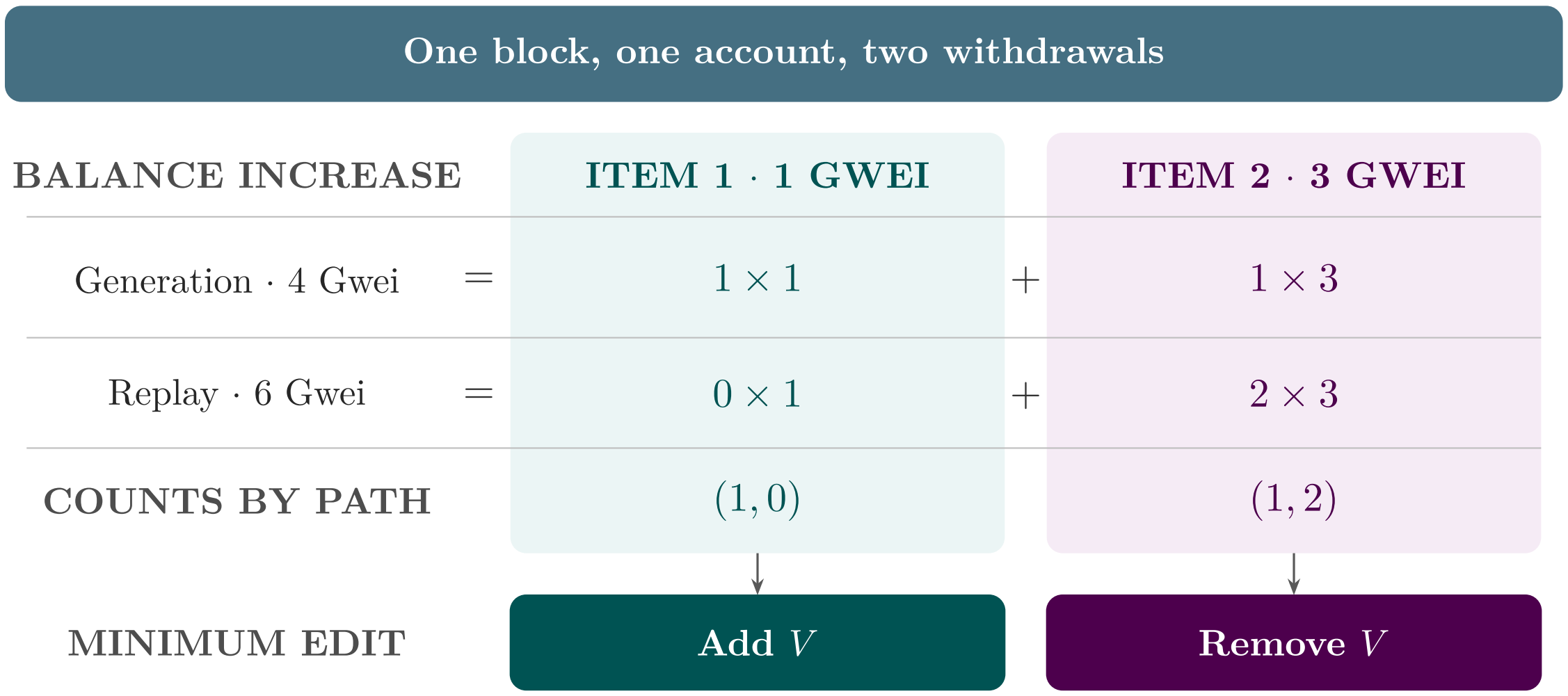

Having chosen amounts achieving the lower bound, how do we turn the two
observed numbers into edit instructions? Figure~\ref{fig:6.1} shows a measured
two-item example~[3].

Sending $1$ and $3$~Gwei yields increments of $4$~Gwei on generation and
$6$~Gwei on replay. Since $4=1+3\times 1$ and $6=0+3\times 2$, the count pairs
are $(1,0)$ for item~1 and $(1,2)$ for item~2. From Proposition~\ref{prop:6.1},
we add $V$ on item~1 and remove $V$ on item~2---combining a $+1$~Gwei addition
and a $-3$~Gwei deletion to reduce the replay total by $2$~Gwei.

\subsection*{Reusing seven solves across every item}

With ternary weights, we expand the two path increments separately in base~$3$,
pair digits of the same weight, and look up each item in the same seven-row
table. Here is how that table is generated.

Encode one item's count pair as a single integer $z=u+2w$, which runs from $0$
to $6$ down the table of \S\ref{sec:6.2}. For a signed edit $d=(d_C,d_G,d_V)$,
adding $C$ increases both paths by $1$ and hence $z$ by $3$, while $G$ adds $1$
and $V$ adds $2$. Since the normal value is $z=3$, we gave ArchSig the
equation~[3]
\[
z+3d_C+d_G+2d_V=3,\qquad d_C,d_G,d_V\in\{-1,0,1\}.
\]

\begin{xltabular}{\linewidth}{@{}p{0.24\linewidth}p{0.34\linewidth}L@{}}
\toprule
Step & What is computed & What is verified \\
\midrule
\endhead
1. ArchSig & Solve once for each of the seven values of $z$ & Candidate edits for each value \\
\addlinespace[3pt]
2. Auxiliary script & Enumerate all $27$ triples in $\{-1,0,1\}^3$ & Agreement of candidate sets; minimum-cost edit \\
\addlinespace[3pt]
3. ArchSig & Re-check the seven chosen edits against the equation & All seven satisfy the equation \\
\bottomrule
\end{xltabular}

When we instead modeled edit operations as an enumerated type and asked the
solver directly to minimize edit cost at $z=0$, the solver returned undecided;
we therefore computed candidates from the integer equation above and selected
the minimal edit (the relation between types and solving methods is detailed in
Appendix~\ref{app:B}).

The equation does not supply current switch values. For instance, at $z=1$,
adding $C$ and $G$ while removing $V$ also satisfies the equation even though
$G$ is already enabled and $V$ is disabled. For the minimal edit, however,
$3-z=0$ gives no change, while $|3-z|\in\{1,2,3\}$ forces a unique single flip;
checking against Proposition~\ref{prop:6.1} confirms that every added site is
currently off and every removed site is currently on, so the edit is always
applicable.

For $16$ items as well, we expand the two increments \emph{separately} in
base~$3$, form $z$ from each digit pair, and look up one of the seven edits.
Forming $\Delta_G+2\Delta_V$ beforehand causes carries because each digit can
reach $6$: indeed, across all $64$ two-item configurations under $1, 3$~Gwei,
keeping only $\Delta_G+2\Delta_V$ left $19$ of $25$ observed values with split
edits~[2].

For $16$ items, the minimum total is $65{,}535$~Gwei for anomaly detection and
$21{,}523{,}360$~Gwei for minimal-edit recovery; this difference concerns the
total test input amount.

\subsection*{What is lost by combining the two numbers first?}

For a single item, $(u,w)$ and $z$ determine each other. For a whole block,
reading the two increments separately before extracting items differs from
combining them first. On two items, compare $(z_0,z_1)=(3,0)$ (normal, none)
and $(0,1)$ (none, $G$): under $1, 3$~Gwei their increment pairs are $(1,1)$
and $(3,0)$, yet $\Delta_G+2\Delta_V$ equals $3$ for both---even their anomaly
counts differ.

\begin{corollary}[Cost of keeping a single weighted sum]\label{cor:6.4}
Restrict a single block's recorded output to $\Delta_G+2\Delta_V$ alone. The
minimum total amount sufficient to choose a valid signed edit for every
configuration is $(7^n-1)/6$, achieved uniquely (up to permutation) by
$a_i=7^i$.
\end{corollary}

\begin{proof}
We have $\Delta_G+2\Delta_V=\sum_i a_i z_i$, where each digit $z_i\in\{0,\ldots,6\}$
is independently realizable. By \S\ref{sec:6.2}, a common valid edit exists if
and only if every count pair---equivalently every $z_i$---is determined. This
requires $7^n$ distinct values in $\{0,\ldots,6T\}$, achieved by base-$7$
weights and unique by Lemma~\ref{lem:6.3}.
\end{proof}

What caused the jump from $3^n$ to $7^n$ is not encoding two integers into one
per se---storing $\Delta_G+(2T+1)\Delta_V$ recovers both via quotient and
remainder---but discarding information through an operation that creates
carries before decoding items.

\section{How far can adding blocks reduce the per-block total?}\label{sec:6.6}

Testing $16$ items across four blocks by assigning $1, 3, 9, 27$~Gwei to four
items per block determines the minimal edit at $40$~Gwei per block. Regardless
of the sum across all four blocks, how low can the \textbf{maximum per-block
total} be driven?

Even at the single-block minimum, adding one item nearly triples the required
total. Let us cap the per-block total and split testing across $k\ge 1$ blocks,
keeping item count and order fixed while allowing $0$~Gwei on inactive items.
Each block runs from the same parent state with the same fixed per-item
switches, reading both paths' increments accurately; all amounts are chosen
non-adaptively before knowing the configuration.

Let $a_{ji}\ge 0$ be the integer amount for item $i$ in test $j\in\{1,\ldots,k\}$,
with per-block total $T_j$. Writing $u,w$ for the column vectors of item counts
and $A_*=(a_{ji})$ for the amount matrix, the observation is $(A_*u,A_*w)$. An
item may receive positive amounts in multiple tests.

\begin{theorem}[Total amounts required for multi-round testing]\label{thm:6.5}
The following are equivalent: (i)~the anomaly count is determined for all
configurations; (ii)~a valid signed edit is determined for all configurations;
(iii)~$A_*$ is injective on $\{0,1,2\}^n$. When they hold,
\[
3^n\le\prod_{j=1}^k(2T_j+1)
\le (2T_{\max}+1)^k,\qquad
T_{\max}=\max_j T_j .
\]
If $k$ divides $n$, the minimum possible value of $T_{\max}$ is
$(3^{n/k}-1)/2$. Equality holds if and only if each item receives a positive
amount in exactly one test and each test assigns ternary weights to $n/k$
items.
\end{theorem}

\begin{proof}
If $A_*$ is not injective, some nonzero difference $b$ of two ternary vectors
satisfies $A_*b=0$. The transformation in \S\ref{sec:6.4} either keeps $b$
unchanged or divides all entries by $2$, preserving $A_*b=0$ in every row. Thus
the reshaped pair collides on all $k$ tests while differing in anomaly count
(with replay held normal). Returning a valid edit determines the count-pair
sequence by \S\ref{sec:6.2} and hence the count; conversely, injectivity
recovers both count sequences and the minimal edit.

On one path, observations lie in the integer box $\prod_j\{0,\ldots,2T_j\}$,
giving the counting inequality. When $m=n/k$ is an integer, partitioning into
blocks of $m$ items with weights $1,3,\ldots,3^{m-1}$ (and $0$ elsewhere)
achieves equality.

Finally, suppose $T_{\max}$ equals the lower bound. Both inequalities are
tight, so all $T_j$ are equal and every point of the box occurs exactly once.
Consider points on the $j$th coordinate axis (arbitrary increment in test $j$
and $0$ in all other tests). Since amounts and counts are nonnegative, any item
with positive amount in another test must have count $0$ and cannot vary. There
are $3^m$ points on the axis and only $3$ choices per item, so (since
injectivity excludes all-zero columns) at least $m$
items must appear exclusively in row $j$. Across all $k$ rows this accounts for
all $km=n$ items; hence each item appears in exactly one row, whose weights are
uniquely ternary by Lemma~\ref{lem:6.3}.
\end{proof}

We did not assume disjoint partitioning in advance: even when items may be
shared across rounds, achieving the minimum cap forces disjointness when
$k\mid n$. For $16$ items in $4$ rounds, capping each round at $39$~Gwei gives
at most $79^4$ values per path, short of $3^{16}=81^4$, proving $40$~Gwei is
minimum. Which four items are grouped together is free; in Chapter~\ref{chap:7}
we group consecutive items.

\subsection*{When reusing the same item across two tests helps}

When $k$ does not divide $n$, balancing block sizes with ternary weights gives
$T_{\max}\le (3^{\lceil n/k\rceil}-1)/2$, yet disjoint partitioning can now
miss the optimum.

\begin{proposition}[Item spanning two tests]\label{prop:6.6}
Under the assumptions of Theorem~\ref{thm:6.5}, to determine the anomaly count
for all configurations of $3$ items in $2$ tests, the minimum value of
$T_{\max}$ is $3$~Gwei, and achieving it requires giving at least one item a
positive amount in both tests. More generally, for $n=2r+3$ ($r\ge 0$), two
tests achieve $T_{\max}=(7\cdot 3^r-1)/2$, strictly smaller than the minimum
achievable when each item is tested with a positive amount only once.
\end{proposition}

\begin{proof}
For $n=3$, $27\le (2T_{\max}+1)^2$ gives $T_{\max}\ge 3$. Under disjoint
testing, one test must hold at least $2$ items, requiring at least $4$~Gwei.
Instead, use:

\begin{center}
\begin{tabular}{@{}lrrrr@{}}
\toprule
Test & Item~1 & Item~2 & Item~3 & Total (Gwei) \\
\midrule
Test~1 & 1 & 2 & 0 & 3 \\
Test~2 & 0 & 1 & 2 & 3 \\
\bottomrule
\end{tabular}
\end{center}

If $(b_0,b_1,b_2)\in\{-2,\ldots,2\}^3$ is a difference giving the same
increments on one path, then $b_0+2b_1=b_1+2b_2=0$. Hence $b_1$ is even, while
$|b_0|\le 2$ implies $|b_1|\le 1$, forcing $b_1=0$ and thus $b_0=b_2=0$. By
Theorem~\ref{thm:6.5}, this matrix suffices.

For $n=2r+3$, split the remaining $2r$ items into two groups of $r$, assigning
$7\cdot 3^j$ ($0\le j<r$) to one group in each test and $0$ to the other. Since
the first three items contribute at most $6$ in each test, reducing each
increment modulo $7$ decodes the first three items via the table above, and
expanding the quotient in base~$3$ decodes the remaining items. Each test has
total $3+7(3^r-1)/2=(7\cdot 3^r-1)/2$. By contrast, any disjoint partition puts
at least $r+2$ items in one test, whose minimum by Theorem~\ref{thm:6.2} is
$(3^{r+2}-1)/2$, larger by $3^r$~Gwei.
\end{proof}

For $r>0$, no disjoint partition can match this construction; whether it is
optimal among all overlapping two-round designs is not determined by this
comparison.

\section{How does measuring one entry point change test amounts?}\label{sec:6.7}

Return to a single block. In Chapter~\ref{chap:4}, reading the entry to the
shared function separated $C$ from $GV$. Does adding that readout also lower
test amounts when faults are present?

\begin{proposition}[Entry and two-path final balances]\label{prop:6.7}
Under the assumptions of \S\ref{sec:6.3}, augment $(\Delta_G,\Delta_V)$ with
the generation-side entry increment $\Delta_{\mathrm{in}}$ from the initial
balance. The following are equivalent: (i)~the minimal signed edit is
determined for all configurations; (ii)~the original configuration is recovered
for all configurations; (iii)~all subset sums of the amounts are distinct. The
minimum total is $2^n-1$~Gwei, achieved uniquely (up to permutation) by
$a_i=2^i$.
\end{proposition}

\begin{proof}
At the entry to $C$ on generation, only $G$'s credits have occurred, so linear
combinations of the three increments isolate $C$, $G$, and $V$ individually:
\[
\Delta_{\mathrm{in}}=\sum_i a_i g_i,\qquad
\Delta_G-\Delta_{\mathrm{in}}=\sum_i a_i c_i,\qquad
\Delta_V-\Delta_G+\Delta_{\mathrm{in}}=\sum_i a_i v_i.
\]
If all subset sums are distinct, each sum recovers the active switch subset,
and the configuration determines the edit by Proposition~\ref{prop:6.1}.
Conversely, if two distinct subsets share the same sum, set $c_i=v_i=0$ for all
items and enable $g_i$ on one subset or the other. All three readouts coincide,
yet on any item belonging to only one subset the minimal edit is adding $C$
(from none) versus adding $V$ (from $G$), so the edit is undetermined.
Counting subsets yields the binary lower bound and achievability as in
Theorem~\ref{thm:6.2}, and Lemma~\ref{lem:6.3} gives uniqueness.
\end{proof}

For instance, on the two configurations returning $(\Delta_G,\Delta_V)=(1,2)$
under $1, 2$~Gwei in \S\ref{sec:6.3}, $\Delta_{\mathrm{in}}=1$ when item~1 is
$G$ and $\Delta_{\mathrm{in}}=0$ when item~1 is $CV$. For $16$ items, two final
balances alone require $21{,}523{,}360$~Gwei to determine the minimal edit,
whereas adding the entry readout drops this to $65{,}535$~Gwei while
recovering the full configuration. What drops here is the test amount; the
implementation effort and runtime of measuring the entry point are not included
in the amount.

All bounds above also depend on per-path item counts being at most $2$: if
triple crediting were possible, $3\times 1$~Gwei could not be separated from
$1\times 3$~Gwei. In the next chapter, we evaluate the entire development cycle
of Chapters~\ref{chap:3}--\ref{chap:6}---including applying the edits
prescribed by these designed tests (stage~02) back to code and verifying them
(stage~03)---on actual Geth code and ArchSig measurements.

\subsection*{Sources and Reproduction Materials}

\begin{enumerate}
\item[{[1]}] Per-item credit toggling and test inputs
  (\texttt{geth/\allowbreak{}positions/\allowbreak{}README.md},
  \texttt{geth/\allowbreak{}positions/\allowbreak{}position\_\allowbreak{}test.go}). Item numbers refer to array
  positions, distinct from the withdrawal record's \texttt{Index} field.
\item[{[2]}] Recorded increment pairs
  (\texttt{geth/\allowbreak{}positions/\allowbreak{}data/\allowbreak{}observed.csv}), configurations
  (\texttt{geth/\allowbreak{}positions/\allowbreak{}data/\allowbreak{}outcomes.csv}), per-question re-aggregation
  (\texttt{related-work/\allowbreak{}check.py}), increment pairs versus weighted sums
  (\texttt{geth/\allowbreak{}positions/\allowbreak{}data/\allowbreak{}collisions.csv}), and ArchSig observational
  sufficiency checks (\texttt{geth/\allowbreak{}positions/\allowbreak{}data/\allowbreak{}fibers.csv}). Anomaly
  presence, count, and locations were aggregated after measurement.
\item[{[3]}] Measurement and computation for Figure~\ref{fig:6.1}
  (\texttt{claims.md}, Part~II evidence), edit equation
  (\texttt{geth/\allowbreak{}positions/\allowbreak{}probe.law}), candidate verification and decoding
  (\texttt{geth/\allowbreak{}positions/\allowbreak{}predict.py}), and seven-edit table
  (\texttt{geth/\allowbreak{}positions/\allowbreak{}data/\allowbreak{}edits.csv}), where input \texttt{y} corresponds
  to $z$ in this chapter.
\end{enumerate}

%% file: figures/03-decoding.tex
% Decoding two edits from one block.
% Redrawn in TikZ from ../../figures/03-decoding.svg.
\begin{tikzpicture}[
    x=1mm, y=1mm,
    arr/.style={-{Stealth[length=4.5pt]}, semithick, draw=black!65},
    hdr/.style={rounded corners=1.5mm, fill=cyan!40!black, draw=cyan!40!black},
    col1/.style={rounded corners=1.5mm, fill=teal!8, draw=none},
    col2/.style={rounded corners=1.5mm, fill=violet!8, draw=none},
    edit1/.style={rounded corners=1.5mm, fill=teal!65!black, draw=teal!65!black},
    edit2/.style={rounded corners=1.5mm, fill=violet!60!black, draw=violet!60!black},
    lbl/.style={font=\small\bfseries, text=black!70},
    num/.style={font=\normalsize\bfseries},
    body/.style={font=\small, text=black!85}
  ]
  % Top banner
  \draw[hdr] (0,56) rectangle (148,65);
  \node[font=\small\bfseries, text=white] at (74,60.5)
    {One block, one account, two withdrawals};

  % Column backgrounds
  \fill[col1] (48,13) rectangle (95,53);
  \fill[col2] (99,13) rectangle (146,53);

  % Column headings
  \node[lbl] at (22,49) {BALANCE INCREASE};
  \node[font=\small\bfseries, text=teal!65!black]   at (71.5,49)  {ITEM 1 $\cdot$ 1 GWEI};
  \node[font=\small\bfseries, text=violet!60!black] at (122.5,49) {ITEM 2 $\cdot$ 3 GWEI};

  % Horizontal dividers
  \draw[black!25] (2,45) -- (146,45);
  \draw[black!25] (2,33.5) -- (146,33.5);
  \draw[black!25] (2,23) -- (146,23);

  % Row 1: Generation
  \node[body] at (22,39) {Generation $\cdot$ 4 Gwei};
  \node[num, text=black!80]       at (45,39)    {$=$};
  \node[num, text=teal!65!black]  at (71.5,39)  {$1 \times 1$};
  \node[num, text=black!80]       at (97,39)    {$+$};
  \node[num, text=violet!60!black] at (122.5,39) {$1 \times 3$};

  % Row 2: Replay
  \node[body] at (22,28) {Replay $\cdot$ 6 Gwei};
  \node[num, text=black!80]       at (45,28)    {$=$};
  \node[num, text=teal!65!black]  at (71.5,28)  {$0 \times 1$};
  \node[num, text=black!80]       at (97,28)    {$+$};
  \node[num, text=violet!60!black] at (122.5,28) {$2 \times 3$};

  % Row 3: Counts by path
  \node[lbl] at (22,18) {COUNTS BY PATH};
  \node[num, text=teal!65!black]   at (71.5,18)  {$(1, 0)$};
  \node[num, text=violet!60!black] at (122.5,18) {$(1, 2)$};

  % Arrows to minimum edits
  \draw[arr] (71.5,13)  -- (71.5,9);
  \draw[arr] (122.5,13) -- (122.5,9);

  % Bottom row: Minimum edits
  \node[lbl] at (22,4.5) {MINIMUM EDIT};
  \draw[edit1] (48,0) rectangle (95,9);
  \node[font=\small\bfseries, text=white] at (71.5,4.5) {Add $V$};
  \draw[edit2] (99,0) rectangle (146,9);
  \node[font=\small\bfseries, text=white] at (122.5,4.5) {Remove $V$};
\end{tikzpicture}

%% file: 07-evaluation.tex
\chapter{Empirical Evaluation}\label{chap:7}

\section*{Overview of the Chapter}

In this chapter we empirically evaluate the analyses of the nine questions
spanning the four-stage development cycle (design, test design, implementation
and verification, and specification change) and the test design developed in
Chapters~\ref{chap:3}--\ref{chap:6}, using actual Geth code and ArchSig. Our
evaluation rests on three pillars: (1)~verification of the nine questions and
reuse of information across them; (2)~the repair effectiveness of itemwise
testing; and (3)~measured runtime and computational cost.

First, among $757$ computed results reused across the nine questions, $756$
served solely for cross-checking; yet when holding requirements fixed and
varying only which sites may be edited, certificates from eight solves decided
all $64$ feasibility queries. Second, in the per-item credit-toggling
experiment across $136$ configurations and four verification inputs each,
agreement with the EIP-4895 introduction version rose from $54/544$ before
repair to $544/544$ after repair. Third, diagnosing $16$ items in a single
block reduced Geth test-process runtime relative to splitting across $16$
blocks, whereas local elimination of partitioned linear systems reduced
re-eliminated rows after a requirement change yet took longer overall than
global elimination at all three tested scales.

\section{How far were the nine questions answered?}\label{sec:7.1}

From initial diagnosis through post-repair re-verification, where did answers
to earlier questions suffice for the next decision? Table~\ref{tab:7.1}
summarizes the whole-list experiments of Chapters~\ref{chap:3}--\ref{chap:5},
recording what information was added and how each answer was verified. Itemwise
toggling from Chapter~\ref{chap:6} is evaluated separately from
\S\ref{sec:7.4} onward.

\begin{xltabular}{\linewidth}{@{}p{0.18\linewidth}p{0.40\linewidth}L@{}}
\caption{Answers to the nine questions and verification scope. Direct answers
were cross-checked against measurements; conditional answers note input or
operation restrictions and cases rejected before execution.}\label{tab:7.1} \\
\toprule
Question & Added information and answer & Verified scope and limitations \\
\midrule
\endfirsthead
\caption[]{Answers to the nine questions and verification scope (continued).} \\
\toprule
Question & Added information and answer & Verified scope and limitations \\
\midrule
\endhead
Q1 (\S\ref{sec:3.1}) What to preserve & Conditional. Add each recipient's total withdrawal to their post-transaction balance; preserve balance when withdrawals are absent. & Compared EIP-4895 spec and code. Pre-EIP-4895 lacks a withdrawal-list parameter, so same-list comparison does not apply. \\
\addlinespace[3pt]
Q2 (\S\ref{sec:3.2}) Where violations occur & Direct. Three-site placement and entry balances decided violations on both paths. & Removed final balances from inputs; matched measurement-based verdicts on $112$ cases. \\
\addlinespace[3pt]
Q3 (\S\ref{sec:3.3}) What to observe & Direct. For positive withdrawals, one path's entry balance separates the two valid designs. & Compared observations of both designs. With zero withdrawal, among the two entry balances and shared-function coefficient, only the coefficient separates them. \\
\addlinespace[3pt]
Q4 (\S\S\ref{sec:4.1}--\ref{sec:4.4}) Where to repair & Direct. From the no-credit version, $C$ or $GV$ can be chosen; freezing $C$ leaves only $GV$. & Enumerated all $8$ change scopes; cross-checked Law re-verification against implementation tests. \\
\addlinespace[3pt]
Q5 (\S\ref{sec:4.5}) Next requirement & Conditional. For positive withdrawals, doubling generation alone cannot be met by $C$ alone. & Matched ArchSig first-order computation and independent rank checks on $496$ cases, binary measurements on $64$ cases, and $3$ multiplier-modified builds. \\
\addlinespace[3pt]
Q6 (\S\ref{sec:5.1}) What to share & Conditional. Each developer's assumed shared-function credit flag suffices; for positive withdrawals, entry balance also suffices. & Cross-checked all publication combinations for $2$ and $3$ developers against ArchSig counterexamples and minimal schemes. \\
\addlinespace[3pt]
Q7 (\S\ref{sec:5.2}) Combining changes & Direct. Adding both $C$ and $GV$ causes double crediting. & Compared ArchSig composition, Git branch merges, post-merge balances, and upstream tests. \\
\addlinespace[3pt]
Q8 (\S\ref{sec:5.3}) Staged migration & Conditional. Mixed pre/intro versions cannot exchange blocks from activation onward. & Executed $16$ cross-version transfers; separately checked $9$ intra-version timestamp/list calls and configuration transitions. \\
\addlinespace[3pt]
Q9 (\S\ref{sec:5.4}) Post-change check & Direct. Omitting the move to $V$ was detected as a replay violation. & Eight conditions including no-op; matched partial and full re-checks against measurements on $224$ cases. \\
\bottomrule
\end{xltabular}

For example, Q3 and Q6 both distinguish $C$ from $GV$: Q3 used one path's
runtime entry balance, whereas Q6 compared uncombined proposals via each
developer's assumed coefficient. The equations of Chapter~\ref{chap:3} apply to
both, while the information available at decision time differs.

\section{Did predictions from configurations match measurements?}\label{sec:7.2}

We dissect the direct answers of Table~\ref{tab:7.1} by input type. Across the
eight configurations varying only crediting-loop placement in the introduction
version, we ran seven test cases---pre-activation, empty list, one withdrawal,
two to the same recipient, two to distinct recipients, their reverse order, and
withdrawals with an ordinary transaction---inspecting two accounts per
case~[1].

Each triple of configuration, case, and account counted as one verdict of
whether both paths satisfied the requirement. Independently of ArchSig, we
compared measured final balances on both paths against expected values.

\begin{xltabular}{\linewidth}{@{}Lrrrr@{}}
\toprule
Withdrawals to recipient & Verdicts & Satisfied & Violated & Agreement \\
\midrule
\endhead
Positive withdrawal & 56 & 14 & 42 & 56 \\
No withdrawal & 56 & 56 & 0 & 56 \\
\bottomrule
\end{xltabular}

In the $56$ zero-withdrawal cases, balances were preserved regardless of
placement; these cannot be counted as detecting missing or doubled credits. In
the $56$ positive-withdrawal cases, only $C$ and $GV$ satisfied the requirement
for every case-account pair, and only those two of the eight configurations
passed Geth's upstream withdrawal tests.

From the no-credit version on the seven positive-withdrawal cases, we computed
both unrestricted repairs ($C, GV$) and the $C$-frozen repair ($GV$),
re-checking all $21$ proposals against the original Laws: all passed, and their
coefficients and entry balances matched readings from the corresponding
implementations. These represent repeated checks of the same two designs under
varying inputs and scopes.

\subsection*{Did segment-level errors cancel out?}

Pass/fail agreement has two weaknesses: zero-withdrawal inputs pass under any
configuration, and even on positive withdrawals errors before and after the
entry point could cancel. We therefore verified the two segments from
\S\ref{sec:3.2} separately against the measurement table~[5].

Taking per-recipient totals from the list and site coefficients from the
configuration specification, we compared post-transaction-to-entry increments
against $G$ and $V$ predictions, and entry-to-final increments against $C$
predictions, yielding four residuals $\eta_G,\eta_{C,G},\eta_V,\eta_{C,V}$ per
row. All $448$ residuals across $112$ rows were $0$ ($224$ of them on positive
amounts). Thus no row exhibited canceling errors across the two segments,
though errors canceling within a single segment remain invisible to this check.

Pairing the case sending $12$ and $30$~Gwei to two accounts with the same two
withdrawals in reverse order across all $8$ configurations and $2$ accounts
($16$ pairs), entry and final balances were unchanged on both paths while the
withdrawals root changed in all $8$ configurations. Per-recipient totals
suffice to explain balances under reordering, whereas predicting the
withdrawals root from the same record yields two distinct ground truths for one
record---precisely why \S\ref{sec:3.1} restricted which outputs use totals.

On the single positive withdrawal, using the five observables (shared-function
coefficient, both entry balances, and both final balances), we checked all $32$
subsets for whether pass and fail configurations ever collided. The
inclusion-minimal sufficient subsets matched the six sets of
Proposition~\ref{prop:3.4}. This drops columns from the same table; actually
removing entry instrumentation is timed on the itemwise build in
\S\ref{sec:7.5}.

\subsection*{How far can a single certificate answer later freezing constraints?}

When a constraint such as ``freeze shared function $C$'' arrives mid-development,
can the original certificate decide feasibility without re-invoking the solver?
The $21$ checks above fixed the starting point to no-credit and varied inputs.
We now fix the input to a single $42$~Gwei withdrawal with post-transaction
balance $7$~wei and vary the starting configuration over all eight placements,
including already-valid placements and single-path-valid placements.

Using saved entry balances and each configuration's three coefficients, we
invoked ArchSig \textbf{once per starting configuration} with all three sites
permitted~[5], passing values as rationals with denominator~$1$. Each solve
partitioned into two parts, eliminated two internal variables, and yielded a
post-elimination cokernel of dimension~$2$. The table below lists the
unfreezable site tuples returned by each certificate (paired configurations
were solved independently and produced identical tuples).

\begin{xltabular}{\linewidth}{@{}p{0.18\linewidth}p{0.24\linewidth}p{0.28\linewidth}r@{}}
\toprule
Starting config. & Unfreezable tuples & Inclusion-minimal scopes & Feasible scopes (each) \\
\midrule
\endhead
$C, GV$ & None & $\varnothing$ & 8 \\
$V, CG$ & $\{C,G\}$, $\{G,V\}$ & $\{G\}$ or $\{C,V\}$ & 5 \\
$G, CV$ & $\{C,V\}$, $\{G,V\}$ & $\{V\}$ or $\{C,G\}$ & 5 \\
None, $CGV$ & $\{C,G\}$, $\{C,V\}$ & $\{C\}$ or $\{G,V\}$ & 5 \\
\bottomrule
\end{xltabular}

Across all $64$ combinations of $8$ starting configurations and $8$ permitted
scopes, three decision methods agreed on every case ($46$ feasible, $18$
infeasible):
\begin{enumerate}
\item \textbf{Certificate hitting check:} check whether the permitted scope
  intersects every unfreezable tuple in the certificate.
\item \textbf{Minimal-scope containment check:} check whether the permitted
  scope contains at least one listed inclusion-minimal scope.
\item \textbf{Direct binary enumeration:} without using certificate outputs,
  enumerate all binary configurations keeping forbidden sites at their starting
  values and test both path equations.
\end{enumerate}
The changed sites obtained by subtracting pre- and post-repair coefficients of
each candidate also matched the inclusion-minimal scopes from enumeration.

For instance, in the second row, permitting only $C$ satisfies generation alone,
but combining both paths freezes both $G$ and $V$, violating $\{G,V\}$: the
overlap discrepancy of \S\ref{sec:5.1} reappears here as the unfreezable pair
$\{G,V\}$. Moreover, although $V$ and $CG$ share the same tuples, repairing via
$\{G\}$ alone adds $G$ from $V$ and removes $G$ from $CG$---the reason
Theorem~\ref{thm:3.5} retains signs. All $64$ scope-varying verdicts were
computed from eight certificates without rewriting Laws per scope.

\subsection*{How much was computed by ArchSig?}

Table~\ref{tab:7.2} aligns our results with the theorems of
Chapters~\ref{chap:4}--\ref{chap:5}. The middle column covers only the queries
given to ArchSig~v0.6.0 on this withdrawal example; even where outputs
correspond to paper proofs, finite outputs alone cannot verify a theorem's
generality.

\begin{xltabular}{\linewidth}{@{}p{0.24\linewidth}p{0.36\linewidth}L@{}}
\caption{Theory of relative repair versus computations on the withdrawal
example.}\label{tab:7.2} \\
\toprule
Theoretical result & Computed by ArchSig & Paper proof and auxiliary checks \\
\midrule
\endfirsthead
\caption[]{Theory of relative repair versus computations on the withdrawal example (continued).} \\
\toprule
Theoretical result & Computed by ArchSig & Paper proof and auxiliary checks \\
\midrule
\endhead
Repair classification (Thm.~\ref{thm:4.4}) & Repair candidates satisfying the original Laws and re-verification results & Isomorphism classes and automorphism groups before/after fixing entry coordinates computed on paper. \\
\addlinespace[3pt]
Recovery from local presentation (Thm.~\ref{thm:4.6}) & Counts of eliminated variables on two parts, post-elimination cokernel dimension, and candidate values including entry balances & Full recovery of solutions and morphisms proved on paper; individual candidates checked by substituting into entry equations. \\
\addlinespace[3pt]
Dual classification of scopes (Thm.~\ref{thm:4.7}) & Unfreezable tuples and inclusion-minimal permitted scopes & Auxiliary script computed all $64$ feasibility verdicts from certificates and checked against binary enumeration. \\
\addlinespace[3pt]
Measurement counts \& freedom decomposition (Thms.~\ref{thm:4.10}--\ref{thm:4.11}) & Three terms (lost relabelings, lost isomorphism-class freedom, added decision dimension) and feasibility measurement counts for all $8$ scopes with movable entry coordinates; concrete correction separation on $4$ right-hand sides & General formula for correction measurement counts and fixed-entry decomposition derived on paper. \\
\addlinespace[3pt]
Overlap discrepancy and global defect (Thm.~\ref{thm:5.2}) & Detected unrepairability by $C$ alone from the certificate & Derivation of the same impossibility via the connecting map from local repair differences done on paper. \\
\bottomrule
\end{xltabular}

For example, permitting only $C$, the three terms of Theorem~\ref{thm:4.11}
(lost relabelings, lost isomorphism-class freedom, added decision dimension)
were $1, 0, 1$, summing to the $2$ frozen degrees of freedom~[6]. Restricting
requirement changes to $(r,s)\in\{0,1\}^2$, we also tested which observations
avoid split verdicts: while $r-s$ alone decides feasibility, the two zero-difference
inputs $(0,0)$ and $(1,1)$ require corrections $0$ and $1$ respectively. Among
five candidate observations (constant, $r-s$, $r$ only, $s$ only, and $(r,s)$),
only reading both $(r,s)$ determined both feasibility and concrete correction.
On this finite set, adding $r+2s$ would separate all four inputs in one reading;
Theorem~\ref{thm:4.10} requires two measurements when all rational pairs are
admitted.

\section{Counting information reused in subsequent questions}\label{sec:7.3}

Cross-checking predictions against measurements also references earlier
computed results. How much does the reuse rate change when separating such
check-only references from reuse that informs a new decision?

The counts below classify observations, Laws, and computed results post hoc
from our initial investigation of the nine questions~[2] (the $8$ certificate
solves and $64$ verdicts added in \S\ref{sec:7.2} are excluded from both
numerator and denominator). Here one item means: for an \textbf{observation},
one field read for a configuration, test input, and recipient (e.g., generation
entry balance); for a \textbf{Law}, one Law imposed on a path and condition;
for a \textbf{computed result}, one ArchSig response to an input-and-query pair
(a solve returning two proposals counts as one response). Each item is counted
once per consumer, and Q1 (which has no predecessor) is excluded from the
denominator. Using a prior item verbatim is \textbf{direct reuse}; re-measuring
or re-checking the same content is \textbf{re-verified}; their sum is total
reuse. Rewriting an item for a new consumer is \textbf{transformed}, and items
with no predecessor are \textbf{new}; both are included in the denominator.

{\small\setlength{\tabcolsep}{3.5pt}\begin{xltabular}{\linewidth}{@{}Lrrrrrr@{}}
\toprule
Kind & Direct (\%) & Re-verif. & Transf. & New & Reused / total & Excl.\ check-only \\
\midrule
\endhead
Observation & 411 (1.91\%) & 10,138 & 20 & 10,948 & 10,549 / 21,517 (49.03\%) & 2,448 / 3,230 (75.79\%) \\
Law & 9 (15.52\%) & 0 & 8 & 41 & 9 / 58 (15.52\%) & 9 / 58 (15.52\%) \\
Result & 757 (14.72\%) & 0 & 0 & 4,385 & 757 / 5,142 (14.72\%) & 1 / 3,870 (0.026\%) \\
\bottomrule
\end{xltabular}}

\begin{figure}[tbp]
\centering
\input{figures/04-reuse}
\caption{Where information from earlier questions was used. Rows show sources
and columns show consumers. Reuse includes direct reuse and re-verification;
transformed items and new inputs are counted separately.}
\label{fig:7.1}
\end{figure}

Because Q7 and Q9 spanned $8$ configurations $\times$ $88$ inputs $\times$
multiple measurement points, the population is in the tens of thousands rather
than the $112$ cases of \S\ref{sec:7.2}. Tracing sources in
Figure~\ref{fig:7.1}, $756$ of the $757$ reused computed results flowed from Q7
to Q9 solely to check post-change outputs; the single result used for a new
decision was the Q4 solve whose two proposals were carried into Q5. Similarly,
$9{,}360$ reused observations were concentrated in Q9 re-verification; excluding
Q9, observation reuse is $1{,}189 / 12{,}133$ ($9.80\%$). Because these counts
include re-executed items for re-verification, reuse rates do not measure
savings in runtime or effort. Details of the $26{,}719$ individual records (including the $2$ Q1 Laws excluded
from the table denominator) and reconciliation checks appear in \S\ref{sec:B.2}
of Appendix~\ref{app:B}. What
counts as informing a decision is a post hoc classification; reproducing the
counts does not by itself validate the taxonomy.

\subsection*{What happens when reusing repair scopes directly for the next requirement?}

We compared blindly reusing Q4's feasibility verdict (``feasible iff $C$ is
permitted or both $G$ and $V$ are permitted'') against the equations of
\S\ref{sec:4.5}. For both $C$ and $GV$, we tested three conditions across seven
examples and eight scopes ($112$ trials per condition)~[2].

\begin{xltabular}{\linewidth}{@{}p{0.34\linewidth}Lr@{}}
\toprule
Withdrawal and requirement direction & Scopes where prediction differs & Mismatches \\
\midrule
\endhead
Positive withdrawal, equal scaling on both paths & None & 0 / 112 \\
Positive withdrawal, generation path only & $\{C\}$ infeasible; $\{G\}$ feasible & 28 / 112 \\
No withdrawal, equal scaling on both paths & $\varnothing$, $\{G\}$, $\{V\}$ also feasible & 42 / 112 \\
\bottomrule
\end{xltabular}

In $70$ of $336$ trials, the prior verdict failed. This counts discrepancies
across chosen conditions rather than a probability of error on future
specification changes; supplying the new direction and amount lets us
recompute from the saved columns.

\subsection*{Re-deciding after changing the requirement}

Next, we retained the subspace of achievable changes for each permitted scope.
By Proposition~\ref{prop:4.9}, for any right-hand side $o=(o_G,o_V)=(Dr,Ds)$ it
suffices to check which of $o_G$, $o_V$, and $o_G-o_V$ vanish. Adding $160$
trials with ratios $(0,0),(2,2),(2,0),(0,1),(1,2)$ ($5\text{ ratios}\times
2\text{ proposals}\times 8\text{ scopes}\times 2\text{ withdrawal inputs}$) to
the $336$ above realized all five distinct feasibility profiles. Across all $496$ cases, this test
agreed with both ArchSig's first-order computation and an independent linear
algebra rank check (comparing coefficient and augmented matrix ranks over
$\mathbb{Q}$)~[6].

\paragraph*{Separating what the implementation can actually move.}
On a $42$~Gwei withdrawal, we tested scaling both paths to $2\times$ and
scaling generation alone to $2\times$. Among binary configurations, only $CGV$
reaches the first target and only $CG$ reaches the second (adding $G$ from $C$,
or adding $C$ and removing $V$ from $GV$). First-order rational calculation
reports that increasing $G$ alone by $1$ suffices from either base, whereas
actual binary switches cannot set $G$ to $2$ from $GV$ and must instead add $C$
and remove $V$. Across $2$ proposals $\times$ $8$ scopes $\times$ $2$ targets
$\times$ $2$ inputs ($64$ cases), binary enumeration and actual measurements
agreed completely: $12/32$ feasible for positive withdrawals and $32/32$ for
zero withdrawals (where balances cannot distinguish multipliers).

We also modified Go's conversion multiplier directly; matching a hypothetical
requirement does not imply passing existing upstream tests~[7].

\begin{xltabular}{\linewidth}{@{}p{0.28\linewidth}rrp{0.18\linewidth}L@{}}
\toprule
Modification & Pred.\ (Gwei) & Meas.\ (Gwei) & State root & Upstream tests \\
\midrule
\endhead
Double shared conversion in $C$ & $(84,84)$ & $(84,84)$ & Match & Fail \\
Double both paths in $GV$ & $(84,84)$ & $(84,84)$ & Match & Fail \\
Double generation only in $GV$ & $(84,42)$ & $(84,42)$ & Mismatch (rejected) & Fail \\
\bottomrule
\end{xltabular}

The last row shows that even when the two target balances are computed, replay
rejects a block whose state root disagrees with its own execution.

\subsection*{Answers, certificates, or equations: what should be kept?}

Excluding check-only references, only $1$ of $3{,}870$ computed results was
reused, and it merely carried two candidate designs forward. How should we
interpret this low number? Suppose a developer starting from the no-credit
configuration faces two follow-up questions.

\paragraph*{Can we still repair if the shared function is frozen?}
Recording only ``repairable'' loses whether that answer relied on $C$. Keeping
the unfreezable tuples $\{C,G\}$ and $\{C,V\}$, however, immediately reveals
upon freezing $C$ that both $G$ and $V$ are necessary and sufficient. As long
as the requirement stays fixed while freezing constraints vary, this
certificate preserves all needed decision information---the mechanism behind
deciding $64$ cases from $8$ certificates in \S\ref{sec:7.2}.

\paragraph*{Can we double only the generation multiplier?}
Now $C$ alone---sufficient under the old certificate---no longer works. In
Theorem~\ref{thm:4.7}, which linear functionals constrain scopes depends on
which functionals are nonzero on the requirement change. Equal scaling on both
paths annihilates the difference functional; scaling generation alone does not,
bringing $\{G,V\}$ into play. This condition is recoverable from the movable
directions of each candidate: saving $A$ itself works, and for feasibility
alone the images of Proposition~\ref{prop:4.9} suffice (concrete corrections
also require how to form each direction).

Thus what remains useful separates into three levels according to what changes
later:
\begin{itemize}
\item \textbf{Keeping only the feasibility verdict:} breaks when conditions
  change ($70/336$ mismatches).
\item \textbf{Keeping the certificate (unfreezable tuples):} decides new
  freezing constraints immediately for the same requirement ($64$ cases from
  $8$ certificates).
\item \textbf{Keeping movable-direction images or equations:} re-decides
  feasibility under new requirement directions by substituting the right-hand
  side into the eliminated system. If the linear part itself changes (such as
  conversion multipliers), the transport map of Lemma~\ref{lem:4.2} must also
  be re-checked.
\end{itemize}

This distinction also affects counting units: a fresh response obtained for a
new requirement is not counted as direct reuse of an earlier response even when
the same equations are shared, while reading an earlier response into a new
question does not guarantee the old verdict remains valid ($70/336$
mismatches). What we verified here are the conditions preserving the equations
and the procedures deriving new verdicts from them; the fraction of shared
equations and resulting time savings cannot be read from the table above.

\subsection*{Matching local proposals, merging code, and switching versions}

\paragraph*{Q6: Does showing the same output establish agreement?}
Enumerating independent choices of $C$ or $GV$ by two developers ($4$ tuples)
and by three developers reusing generation measurements for two generation
developers ($8$ tuples), sharing only final balances misidentified mismatched
assumptions as compatible in $2/4$ pairs and $6/8$ triples (these counts
enumerate colliding combinations, not empirical developer error rates); ArchSig
likewise returned counterexamples~[8]. When a central inspector compares all
reports on a $42$~Gwei withdrawal, each developer must report either their
shared-function coefficient or their entry balance, giving $4$ inclusion-minimal
publication schemes for two developers and $8$ for three. On an empty list,
entry balances do not differ, leaving only the single scheme reporting
coefficients.

\paragraph*{Q7: Does merging files cleanly preserve requirements?}
From the no-credit base we created four independent Git branches and merged
three pairs; all merged without textual conflicts and built cleanly~[7].

\begin{xltabular}{\linewidth}{@{}p{0.24\linewidth}rp{0.22\linewidth}L@{}}
\toprule
Merged changes & Incr.\ for $42$~Gwei & State root & Post-merge upstream tests \\
\midrule
\endhead
$C$ and $GV$ & $(84,84)$ & Match & Fail \\
$G$ and $V$ & $(42,42)$ & Match & Pass \\
$C$ and $G$ & $(84,42)$ & Mismatch & Fail \\
\bottomrule
\end{xltabular}

In the first two rows, combining two individually passing branches failed,
whereas combining two individually failing branches passed. In ArchSig,
composing $C$ and $GV$ violated both paths, while composing $G$ and $V$
(requiring only each branch's own path beforehand and both afterward) passed.
On the cubic product of Corollary~\ref{cor:5.4}, all pairwise cross terms were
$0$ while the cubic term was $1$~[8].

\paragraph*{Q8: When is compatibility lost?}
Passing eight blocks generated by the pre-EIP-4895 and introduction versions to
both versions, all $8$ same-version transfers and $2$ pre-activation mixed
transfers reproduced balances and state roots. At and after activation, $2$
pre-to-intro transfers failed header checks (missing withdrawals root) and $4$
intro-to-pre transfers failed decoding (excess header fields), leaving no
replay balance~[7].

Across the $9$ intra-version timestamp and list-format calls, ArchSig's
permitted return values matched the $8$ successes and $1$ rejection. Importing
withdrawal lists and expected balances from Ethereum's cross-client integration
suite Hive~\cite{Hive}, both paths matched on $4$ inputs and $2$ accounts at
activation. Passing an empty slice just before activation via in-process
JSON-RPC, however, yielded \texttt{VALID} on block generation and
\texttt{INVALID} on validation, neither returning the argument error expected
by Hive; this comparison is specific to the two pinned revisions~[7].

Even within the introduction version, migrating from $C$ to $GV$ across the
four groupings of the three flips showed that zero intermediate violations
cannot be achieved at width $1$ or $2$ and requires width $3$ (one step),
whereas allowing one violating path yields minimum lengths $3, 2, 1$ steps for
widths $1, 2, 3$---matching ArchSig's staged-migration check against
exhaustive enumeration of the eight configurations~[8].

\section{What changed after applying minimal edits?}\label{sec:7.4}

We now evaluate the tests designed in Chapter~\ref{chap:6}, moving from
whole-list toggles to per-item toggles. We tested all $64$ configurations for
$2$ items, and for $16$ items all $8$ uniform configurations plus $64$
pre-selected samples ($72$ total)~[3].

The workflow proceeded in six steps:
\textbf{136 configurations $\to$ ternary diagnosis $\to$ base-$7$ cross-check
$\to$ disclosure and minimality check $\to$ edit application $\to$ verification
on four inputs each}.

The prediction script did not receive the ground-truth configuration; it
decoded edits solely from ternary increment pairs. Independently, we ran a
base-$7$ input ($a_i=7^i$~Gwei), where the base-$7$ digits of
$\Delta_G+2\Delta_V$ directly give $z_i$ from \S\ref{sec:6.5}. After verifying
both methods agreed and freezing predictions, we disclosed the configurations
and checked minimality directly by comparing flip distances to $C$ and $GV$ per
item. (Although the prediction script was blind to configurations, the
experimenters knew the fault model and input generation rules, so this is not a
fully blind evaluation on unknown bugs.)

We then applied the predicted edits to the test switches and ran four
verification inputs distinct from the diagnostic input: split recipients,
ordinary transaction included, repeated single recipient, and positive head
only. A comparison counted as matching the introduction version only if both
accounts' balances and state roots on both paths, the withdrawals root, and
gas used all agreed with the introduction version on the same input.

\begin{xltabular}{\linewidth}{@{}p{0.28\linewidth}p{0.28\linewidth}L@{}}
\toprule
Verification input & Item $i$ amount (Gwei, 0-based) & Recipient \\
\midrule
\endhead
Split recipients & $17+i^2+2i$ & Account~2 iff $i\equiv 1\pmod{3}$ \\
Swapped, with transaction & Same as above & Swap the two accounts above \\
Repeated recipient & Cycling $8, 9, 10, 11$ & Account~1 \\
Positive head only & $37$ for item~0, $0$ for rest & Account~1 \\
\bottomrule
\end{xltabular}

\begin{xltabular}{\linewidth}{@{}lrrrrr@{}}
\toprule
Items & Configs. & Needing edit & Total flips & Pre-repair match & Post-repair match \\
\midrule
\endhead
2 & 64 & 60 & 96 & 28 / 256 & 256 / 256 \\
16 & 72 & 70 & 858 & 26 / 288 & 288 / 288 \\
Total & 136 & 130 & 954 & 54 / 544 & 544 / 544 \\
\bottomrule
\end{xltabular}

The $544$ comparisons cover all $136$ configurations, including $6$ already
normal. On the positive-head-only input, $20$ of the $72$ configurations for
$16$ items matched the introduction version before repair, even though only $2$
were normal on all items: agreement on one input can hide faults on zero-amount
items.

\subsection*{Which agreements missed defects?}

We break down the $54$ pre-repair matches by input and comparison criterion. In
practice, teams often check whether generation and replay agree, yet identical
faults on both paths pass such a consistency check. Below, ``Paths only''
counts configurations whose generation and replay state roots matched each
other while failing the full comparison against the introduction version.

\begin{xltabular}{\linewidth}{@{}Lrrrr@{}}
\toprule
Verification input & 2-item intro & 2-item paths only & 16-item intro & 16-item paths only \\
\midrule
\endhead
Split recipients & 4 & 12 & 2 & 2 \\
Swapped, with transaction & 4 & 12 & 2 & 2 \\
Repeated recipient & 4 & 12 & 2 & 3 \\
Positive head only & 16 & 16 & 20 & 16 \\
\bottomrule
\end{xltabular}

The identical counts across the first three rows for $2$ items follow from
credit counts. The first two inputs separate recipients; the third sends $8$
and $9$~Gwei to one account. Because per-item path differences satisfy
$g_i-v_i\in\{-1,0,1\}$, amounts $8$ and $9$ cannot cancel across items (nor can
deviations from expected values). Thus paths agree on $4^2=16$ configurations
and match the specification on $2^2=4$, leaving $12$ configurations where both
paths agree on the wrong balance. Implementation comparisons matched this exact
breakdown (though equal balances alone do not in general prove equal state
roots).

With only the first item (index~$0$) positive ($37$~Gwei), the second item
(index~$1$) never affects balances, giving
$2\times 8=16$ matches with the introduction version and $(4-2)\times 8=16$
path-only agreements. Across all $8^{16}$ configurations for $16$ items,
$2\times 8^{15}$ would pass the head-only check; the $20$ in the table reflects
our $72$-configuration sample.

\subsection*{One configuration where the verdict changes three times}

On $16$ items, path-only agreement rose from $2$ to $3$ solely on the repeated
recipient input. Extracting that extra configuration revealed the first item (index~$0$) was $GV$
with $12$ anomalous items overall~[5].

\begin{xltabular}{\linewidth}{@{}p{0.34\linewidth}L@{}}
\toprule
Input given & What this configuration revealed \\
\midrule
\endhead
Positive head only & Matched introduction version; remaining faults invisible \\
Repeated single recipient & Differed from introduction version, yet both paths agreed \\
Split recipients & Difference between generation and replay became visible \\
Ternary & Itemwise minimal edits were uniquely determined \\
\bottomrule
\end{xltabular}

Consider the second row, repeating $8, 9, 10, 11$~Gwei four times. Grouping
the four items of each amount and summing their count deviations from $1$ gives:

\begin{xltabular}{\linewidth}{@{}Lrrrrr@{}}
\toprule
Per-item amount (Gwei) & 8 & 9 & 10 & 11 & Weighted diff.\ (Gwei) \\
\midrule
\endhead
Generation & 0 & $-3$ & 0 & 3 & 6 \\
Replay & $-1$ & $-2$ & 1 & 2 & 6 \\
Generation minus replay & 1 & $-1$ & $-1$ & 1 & 0 \\
\bottomrule
\end{xltabular}

In the last row, $8-9-10+11=0$: both paths are predicted to credit $158$~Gwei
instead of the required $152$~Gwei, and the measurement table records equal
state roots on both paths while failing comparison against the introduction
version---\textbf{distinct faults on different items summing to the same
total}. Switching to split recipients with amounts $17+i^2+2i$~Gwei gives
combined over-credits of $212$~Gwei on generation and $64$~Gwei on replay, and
the measured state roots differ. (The weighted differences above are computed
after disclosure; the recorded empirical outputs are state-root equality and
introduction-version pass/fail.) After applying the $12$ flips decoded from the
ternary test, all four verification inputs matched the introduction version.
What the ternary test guarantees is stronger than revealing faults on a few
inputs: no two count sequences can collide.

\subsection*{Two examples editing Go source code directly}

After observing the switch results, we selected two configurations, removed
runtime switching, edited the Go loop conditions directly, and rebuilt before
and after repair. On an example with all $16$ items anomalous ($16$ fixes),
Geth's upstream withdrawal tests failed before repair and passed after. On an
example with $13$ anomalous items, upstream tests passed even before repair,
yet $3$ of the $4$ verification inputs disagreed with the introduction version
before repair and all $4$ matched afterward~[3]. We do not estimate upstream
test detection rates from two post hoc examples.

\section{What reductions change runtime?}\label{sec:7.5}

Our repair workflow reused a seven-row edit table per item and packed multiple
items into a single block. To separate what actually affects runtime, we
independently measure equation solving, post-change re-verification scope, and
the number of test blocks.

\subsection*{Does solving equations part by part make it faster?}

Starting from no-credit, we solved for equal scaling ($1\times$ on both paths)
and then changed the requirement to $2\times$ on generation alone. For $2$
parts we used the rational input of \S\ref{sec:7.2}; for $8$ and $64$ parts we
constructed synthetic inputs splitting each path into equal stages. Using an
instrumented build of ArchSig~v0.6.0, we toggled standard local elimination
against global elimination on identical inputs, cross-checking local outputs
against the unmodified binary~[9].

Across $3$ scales $\times$ $2$ requirements $\times$ $8$ scopes ($48$ cases),
feasibility agreed completely, with inclusion-minimal scopes shifting from
$\{C\},\{GV\}$ to $\{CG\},\{CV\},\{GV\}$. Substituting all $15$ obtained
solutions into the original equations confirmed validity (negative rational
coefficients are allowed here: e.g., the new $CV$ sets $C=2, V=-1$, which
cannot be transferred directly to binary switches).

\begin{xltabular}{\linewidth}{@{}rcccc@{}}
\caption{Elimination of the same rational system (local / global). With cache
enabled, initial and requirement-change runs were measured four times each.
Re-eliminated rows count leaf equations re-eliminated on change (excluding
higher-level composition). Times and peak RSS are medians per CLI
process.}\label{tab:7.3} \\
\toprule
Parts & Initial (ms) & Re-elim.\ rows & On change (ms) & Peak RSS on change (MiB) \\
\midrule
\endfirsthead
\caption[]{Elimination of the same rational system (continued).} \\
\toprule
Parts & Initial (ms) & Re-elim.\ rows & On change (ms) & Peak RSS on change (MiB) \\
\midrule
\endhead
2 & 26.72 / 27.06 & 2 / 4 & 27.39 / 25.39 & 24.23 / 24.11 \\
8 & 71.90 / 56.44 & 2 / 16 & 77.28 / 60.97 & 31.79 / 31.73 \\
64 & 2661.61 / 525.54 & 2 / 128 & 2639.49 / 547.87 & 61.57 / 67.85 \\
\bottomrule
\end{xltabular}

At $64$ parts, local elimination reused $63$ parts and $60$ compositions while
recomputing $1$ part and $3$ compositions; nevertheless, local elimination was
slower than global elimination on change at all three scales. Timings include
partitioning and composition-order planning, and this comparison does not break
down how many milliseconds each sub-step took. Repeating the post-change input
verbatim at $64$ parts took $159.28 / 162.17$~ms. \textbf{Repeating an
identical query and modifying a subset of equations reuse different parts of
the computation.}

\subsection*{What about re-checking only affected Laws?}

Splitting $7$ cases $\times$ $2$ accounts across generation and replay gave
$28$ saved pre-change verdicts. Under partial re-verification, an auxiliary
script selects affected target-Law pairs from ArchSig's changed-site and impact
outputs, re-checks those pairs with ArchSig, and inherits the remaining
verdicts; full re-verification rebuilds all inputs from the modified files~[10].

Across $8$ conditions ($224$ verdicts), partial re-verification re-checked
$116$ and inherited $108$. On all $224$ verdicts, partial re-verification, full
re-verification, and saved Geth final balances agreed (also with default
caching enabled).

\begin{xltabular}{\linewidth}{@{}p{0.22\linewidth}rrrrr@{}}
\caption{Re-verification including impact computation. Re-extraction shows
functions / values re-read by partial re-check (full always reads $3 / 56$).
Time and RSS show partial / full with cache disabled: median of four runs after
one warmup, and peak CLI RSS across all five runs.}\label{tab:7.4} \\
\toprule
Comparison & Re-extr. & Re-chk / 28 & Changed & Time (ms) & RSS (MiB) \\
\midrule
\endfirsthead
\caption[]{Re-verification including impact computation (continued).} \\
\toprule
Comparison & Re-extr. & Re-chk / 28 & Changed & Time (ms) & RSS (MiB) \\
\midrule
\endhead
No change & 0 / 0 & 0 & 0 & 61.89 / 866.48 & 14.97 / 17.69 \\
Comment outside fn & 0 / 0 & 0 & 0 & 60.64 / 824.45 & 14.95 / 17.69 \\
None $\to G$ & 1 / 7 & 14 & 7 & 458.64 / 823.50 & 16.69 / 17.69 \\
None $\to V$ & 1 / 7 & 14 & 7 & 457.59 / 825.19 & 16.69 / 17.69 \\
None $\to C$ & 2 / 0 & 28 & 14 & 843.53 / 846.11 & 16.70 / 16.16 \\
Recipient change & 0 / 2 & 4 & 2 & 197.06 / 937.99 & 17.64 / 17.70 \\
$C \to GV$ & 3 / 14 & 28 & 0 & 981.48 / 927.96 & 16.75 / 16.16 \\
$C \to G$ & 2 / 7 & 28 & 7 & 834.74 / 817.61 & 17.62 / 17.69 \\
\bottomrule
\end{xltabular}

Times include impact computation, re-extraction, locking, Law checking, and
verdict assembly, excluding Geth execution and measurement file preparation.
Freshness checks inspect all $59$ targets in both modes, so files are still
read even when re-extraction is $0$. Single-path edits halved re-checks and
reduced runtime, whereas migrating $C\to GV$ placed all $28$ verdicts in the
impact scope even though $0$ verdicts changed, making partial re-verification
slightly slower. Skipping verification on the assumption that migration
preserves final balances would miss all $7$ positive-withdrawal replay
violations in the last row ($C\to G$).

\subsection*{Per-block total versus runtime}

To cap per-block amounts, items can be split across multiple blocks. How does
runtime vary with block count? On the same $72$ configurations of $16$ items,
we varied the number of diagnostic blocks per configuration, keeping all $16$
items in every block while assigning $1,3,9,\ldots$~Gwei to consecutive active
items and $0$ to the rest (e.g., $4$ items with $1,3,9,27$~Gwei per block in
the $4$-block scheme). All schemes decoded identical edits.

Each run in Table~\ref{tab:7.5} executed all $72$ configurations in one
process; after one warmup per scheme, we ran $10$ timed iterations rotating and
reversing scheme order, and repeated the entire $10$-run experiment once
more~[4].

\begin{xltabular}{\linewidth}{@{}rrrr@{}}
\caption{Amounts and Geth test-process runtime for $16$-item diagnosis across
$72$ configurations.}\label{tab:7.5} \\
\toprule
Blocks / config. & Per-block total (Gwei) & Initial median (ms) & Replication median (ms) \\
\midrule
\endfirsthead
\caption[]{Amounts and Geth test-process runtime (continued).} \\
\toprule
Blocks / config. & Per-block total (Gwei) & Initial median (ms) & Replication median (ms) \\
\midrule
\endhead
1 & 21,523,360 & 93.61 & 94.84 \\
2 & 3,280 & 136.29 & 135.75 \\
4 & 40 & 216.68 & 214.98 \\
8 & 4 & 382.51 & 374.94 \\
16 & 1 & 707.38 & 696.68 \\
\bottomrule
\end{xltabular}

Dividing the $16$-block median by the $1$-block median gives $7.56\times$
initially and $7.35\times$ on replication. Timings cover Geth test-process
startup, in-memory chain setup, generation, replay, output emission, and exit,
excluding compilation, the seven ArchSig solves, Python decoding/checks, and
repair application. This ratio does not tell us how much SHIGURE-engine solve
time or end-to-end development time shrinks.

\subsection*{Comparing theoretical lower bounds with runtime measurements}

The first two columns of Table~\ref{tab:7.5} satisfy equality in
Theorem~\ref{thm:6.5}. For example, in the $2$-block row, lowering either
block's total by $1$~Gwei without raising the other leaves at most
$6559\times 6561$ distinct values per path, below $3^{16}=6561^2$. That lower
bound requires returning edits for all configurations beyond the $72$ tested;
if only those $72$ were known in advance, the same lower bound would not apply.

Runtime, meanwhile, depends on the target and environment. Across the $10$
runs, min--max ranges were $92.27$--$97.46$~ms (initial) and
$93.08$--$102.06$~ms (replication) for $1$ block, versus $684.27$--$722.23$~ms
and $684.07$--$725.75$~ms for $16$ blocks~[5], with no overlap between any
adjacent block counts in either run. Reducing blocks $16\times$ does not cut
runtime $16\times$ because process startup, input assembly, and output happen
in every scheme; we did not instrument those sub-intervals individually.

Fixing $1$ block per configuration, we also tested whether amount magnitude
(all $1$s, ternary, base-$7$) or adding the entry readout of \S\ref{sec:6.7}
affects runtime, measuring $12$ interleaved runs after one warmup~[11].

\begin{xltabular}{\linewidth}{@{}p{0.22\linewidth}rrr@{}}
\toprule
16-item amounts & Total (Gwei) & Without entry (median, ms) & With entry (median, ms) \\
\midrule
\endhead
All $1$s & 16 & 92.74 & 94.24 \\
Ternary & 21,523,360 & 93.62 & 93.65 \\
Base-$7$ & 5,538,821,761,600 & 94.60 & 93.43 \\
\bottomrule
\end{xltabular}

Across all $3\times 72=216$ scheme--configuration pairs, adding entry
measurement left final increment pairs unchanged. Timing ranges overlapped with no consistent trend across
amount magnitudes, though input/output formatting lengths vary so the effect
cannot be declared strictly zero.

\section{Summary of Part II}\label{sec:7.6}

\paragraph*{Can information gathered for diagnosis prescribe a repair?}
In Chapter~\ref{chap:3}, recording only violating paths failed to separate
configurations needing opposite signs of edits. In Chapter~\ref{chap:4}, the
same deficit admitted different repairs depending on permitted change scopes.
In Chapter~\ref{chap:6}, fixing unit-cost flips at all sites narrowed repair
distinctions to seven classes per item; choosing withdrawal amounts so both
paths' final balances decode these seven classes prescribed minimal edits
without knowing whether normal items used $C$ or $GV$.

\paragraph*{Is information omitted for repair also unnecessary afterward?}
In Chapter~\ref{chap:5}, what two developers needed to share was precisely the
$C$-versus-$GV$ distinction omitted during minimal-edit selection. Under future
requirements, reusing only prior feasibility verdicts failed in $70/336$ trials.
When requirements stayed fixed and only freezing constraints changed, $8$
certificates decided all $64$ cases; when requirements also changed, keeping
each candidate's movable directions decided feasibility across all scopes from
the right-hand side alone.

\paragraph*{Can we switch designs while preserving final balances?}
In the translation model of Chapter~\ref{chap:4}, moving from $C$ to $GV$ was
an equivalent relabeling shifting the entry balance. Fixing the entry
coordinate turned them into distinct designs, and restricting Chapter~\ref{chap:5}
to one binary flip per step prevented connecting them through valid
configurations at all. Only after specifying which observations are preserved
and which operations connect versions can an answer be transferred to design or
migration decisions.

\paragraph*{Does skipping computation always save time?}
Reducing block count and re-checking only affected single-path rules shortened
runtime, whereas local elimination lengthened post-change total time despite
re-eliminating fewer rows. Preserving answers and reducing runtime must be
checked separately.

\paragraph*{How far was this verified on implementation?}
Both whole-list diagnosis and per-item repair matched model predictions against
Geth executions; in the latter, post-repair agreement with the introduction
version reached $544/544$. Our study covers one specification change in one
codebase with faults injected relative to a known reference implementation; it
does not evaluate bug-fixing rates on unknown defects or developer productivity
including model authoring and maintenance.

Ternary amounts worked because items were independent and per-path credit
counts lay in $\{0,1,2\}$. By contrast, the principle of grouping candidates in
an observation fiber and testing whether the required answer is constant on
each fiber does not depend on withdrawal amounts. Across Part~II, connecting
design, test design, implementation and verification, and specification change
in one geometry showed that when prior answers alone fall short, retaining
geometric structures---certificates and movable-direction images---enables
re-decision. When we carry this framework to entirely different subjects, which
relations survive and which assumptions, once relaxed, split the boundary? In
Part~III we move to rhythms, five cards, clocks, a cube of bells, audio mixers,
linkages, and twins on a circular stage to probe the universality and limits of
these principles.

\subsection*{Sources and Reproduction Materials}

\begin{enumerate}
\item[{[1]}] Seven-case measurement table (\texttt{geth/\allowbreak{}results/\allowbreak{}balances.csv}),
  upstream tests (\texttt{geth/\allowbreak{}results/\allowbreak{}upstream.csv}), re-verification and
  change-scope comparison (\texttt{geth/results.md}), and reproduction steps
  (\texttt{geth/reproduce.md}).
\item[{[2]}] Per-consumer reuse counts (\texttt{geth/\allowbreak{}reuse/\allowbreak{}summary.csv}),
  source-by-consumer matrix for Figure~\ref{fig:7.1}
  (\texttt{geth/\allowbreak{}reuse/\allowbreak{}matrix.csv}), requirement-scaling verdicts
  (\texttt{geth/\allowbreak{}reuse/\allowbreak{}profiles.csv}), and classification scope and checks
  (\texttt{geth/\allowbreak{}reuse/\allowbreak{}README.md}).
\item[{[3]}] Configuration generation (\texttt{geth/\allowbreak{}positions/\allowbreak{}probe.py}),
  frozen predictions (\texttt{geth/\allowbreak{}positions/\allowbreak{}data/\allowbreak{}predictions.csv}),
  comparison definition (\texttt{geth/\allowbreak{}positions/\allowbreak{}evaluate.py}), per-configuration
  results (\texttt{geth/\allowbreak{}positions/\allowbreak{}data/\allowbreak{}outcomes.csv}), and two direct Go
  source-edit cases (\texttt{geth/\allowbreak{}positions/\allowbreak{}data/\allowbreak{}static/\allowbreak{}results.csv}).
\item[{[4]}] Timing intervals and run ordering
  (\texttt{geth/\allowbreak{}positions/\allowbreak{}batch.py}), initial
  (\texttt{geth/\allowbreak{}positions/\allowbreak{}data/\allowbreak{}timings.csv}) and replication
  (\texttt{geth/\allowbreak{}positions/\allowbreak{}data/\allowbreak{}replication.csv}) logs, and environment and
  reproduction instructions (\texttt{geth/\allowbreak{}positions/\allowbreak{}README.md}). Measured on
  macOS~27.2.1 arm64, Go~1.21.0, Python~3.14.0.
\item[{[5]}] Segment residuals, observable selection, verification-input
  breakdowns, and timing ranges (\texttt{geth/\allowbreak{}check\_\allowbreak{}part2.py}), eight-certificate
  verification (\texttt{geth/\allowbreak{}check\_\allowbreak{}scopes.py}), and all-scope results
  (\texttt{geth/\allowbreak{}results/\allowbreak{}scopes.csv}). The $16$-item example is
  \texttt{tag=ac7b6a5620ee} from~[3]; the four input amounts follow
  \texttt{geth/\allowbreak{}positions/\allowbreak{}position\_\allowbreak{}test.go}.
\item[{[6]}] Requirement-direction checks and measurement-count verification
  (\texttt{geth/\allowbreak{}directions/\allowbreak{}README.md}), per-scope verdicts
  (\texttt{geth/\allowbreak{}directions/\allowbreak{}comparisons.csv}), and three-term decomposition
  output (\texttt{geth/\allowbreak{}directions/\allowbreak{}conservation.csv}).
\item[{[7]}] Multiplier edits, Git merges, pre/intro block transfers, and Hive
  cross-checks (\texttt{geth/\allowbreak{}transitions/\allowbreak{}README.md}).
\item[{[8]}] Published-field, composition, and staged-migration computations
  (\texttt{geth/\allowbreak{}composition/\allowbreak{}README.md}).
\item[{[9]}] Local-elimination instrumentation and reproduction
  (\texttt{geth/\allowbreak{}elimination/\allowbreak{}README.md}) and cached/uncached comparison
  (\texttt{geth/\allowbreak{}elimination/\allowbreak{}summary.csv}).
\item[{[10]}] Impact-scope computation and re-verification
  (\texttt{geth/\allowbreak{}impact/\allowbreak{}README.md}) and initial/repeated timings
  (\texttt{geth/\allowbreak{}impact/\allowbreak{}summary.csv}).
\item[{[11]}] Comparison with and without entry measurement
  (\texttt{geth/\allowbreak{}probes/\allowbreak{}README.md}) and single-block timings
  (\texttt{geth/\allowbreak{}probes/\allowbreak{}data/\allowbreak{}timings.csv}).
\end{enumerate}

%% file: figures/04-reuse.tex
% Information used across questions.
% Redrawn in TikZ from ../../figures/04-reuse.svg.
\resizebox{\linewidth}{!}{\begin{tikzpicture}[
    x=1.18mm, y=1.18mm,
    hdr/.style={font=\small\bfseries, text=white},
    grp/.style={font=\small\bfseries, text=black!85, anchor=west},
    src/.style={font=\small\bfseries, text=black!65},
    cell/.style={rounded corners=0.9mm, fill=white, draw=black!12},
    hicell/.style={rounded corners=0.9mm, fill=teal!18, draw=teal!40},
    dir/.style={font=\small\bfseries, text=teal!65!black},
    chk/.style={font=\small\bfseries, text=blue!55!black},
    trn/.style={font=\small\bfseries, text=orange!65!black},
    num/.style={font=\small, text=black!85},
    note/.style={font=\small, anchor=west}
  ]
  % Header bar
  \fill[rounded corners=1.2mm, fill=cyan!40!black] (0,89) rectangle (148,96);
  \node[hdr] at (11,92.5)  {Item};
  \node[hdr] at (28,92.5)  {From};
  \node[hdr] at (42,92.5)  {Q2};
  \node[hdr] at (56,92.5)  {Q3};
  \node[hdr] at (70,92.5)  {Q4};
  \node[hdr] at (84,92.5)  {Q5};
  \node[hdr] at (98,92.5)  {Q6};
  \node[hdr] at (112,92.5) {Q7};
  \node[hdr] at (126,92.5) {Q8};
  \node[hdr] at (140,92.5) {Q9};

  % --- Group 1: Observations ---
  \fill[black!4]  (0,66) rectangle (148,88);
  \fill[black!10] (0,59) rectangle (148,66);
  \node[grp] at (2,84.3) {Observations};

  % Obs from Q2 (y=80.8..87.6, center 84.2)
  \node[src] at (28,84.2) {Q2};
  \draw[cell] (49.5,80.8) rectangle (62.5,87.6);
  \node[dir] at (56,85.7) {182 D};
  \node[chk] at (56,82.6) {2 R};
  \draw[cell] (63.5,80.8) rectangle (76.5,87.6);
  \node[dir] at (70,84.2) {67 D};
  \draw[cell] (77.5,80.8) rectangle (90.5,87.6);
  \node[dir] at (84,85.7) {162 D};
  \node[trn] at (84,82.6) {20 T};
  \draw[cell] (91.5,80.8) rectangle (104.5,87.6);
  \node[chk] at (98,84.2) {48 R};
  \draw[cell] (105.5,80.8) rectangle (118.5,87.6);
  \node[chk] at (112,84.2) {24 R};

  % Obs from Q6 (y=73.6..80.4, center 77.0)
  \node[src] at (28,77.0) {Q6};
  \draw[cell] (105.5,73.6) rectangle (118.5,80.4);
  \node[chk] at (112,77.0) {704 R};

  % Obs from Q7 (y=66.4..73.2, center 69.8)
  \node[src] at (28,69.8) {Q7};
  \draw[cell] (133.5,66.4) rectangle (146.5,73.2);
  \node[chk] at (140,69.8) {9,360 R};

  % Obs New (y=59..66, center 62.5)
  \node[src] at (28,62.5)  {New};
  \node[num] at (42,62.5)  {774};
  \node[num] at (56,62.5)  {0};
  \node[num] at (70,62.5)  {0};
  \node[num] at (84,62.5)  {0};
  \node[num] at (98,62.5)  {1,362};
  \node[num] at (112,62.5) {8,632};
  \node[num] at (126,62.5) {156};
  \node[num] at (140,62.5) {24};

  % --- Group 2: Rules ---
  \fill[black!4]  (0,35) rectangle (148,57);
  \fill[black!10] (0,28) rectangle (148,35);
  \node[grp] at (2,53.2) {Laws};

  % Rules from Q1 (y=49.8..56.6, center 53.2)
  \node[src] at (28,53.2) {Q1};
  \draw[cell] (35.5,49.8) rectangle (48.5,56.6);
  \node[dir] at (42,53.2) {2 D};
  \draw[cell] (63.5,49.8) rectangle (76.5,56.6);
  \node[dir] at (70,53.2) {2 D};
  \draw[cell] (77.5,49.8) rectangle (90.5,56.6);
  \node[trn] at (84,53.2) {3 T};
  \draw[cell] (91.5,49.8) rectangle (104.5,56.6);
  \node[trn] at (98,53.2) {1 T};
  \draw[cell] (105.5,49.8) rectangle (118.5,56.6);
  \node[dir] at (112,53.2) {2 D};

  % Rules from Q4 (y=42.6..49.4, center 46.0)
  \node[src] at (28,46.0) {Q4};
  \draw[cell] (77.5,42.6) rectangle (90.5,49.4);
  \node[trn] at (84,46.0) {2 T};
  \draw[cell] (105.5,42.6) rectangle (118.5,49.4);
  \node[dir] at (112,47.5) {1 D};
  \node[trn] at (112,44.4) {2 T};

  % Rules from Q7 (y=35.4..42.2, center 38.8)
  \node[src] at (28,38.8) {Q7};
  \draw[cell] (133.5,35.4) rectangle (146.5,42.2);
  \node[dir] at (140,38.8) {2 D};

  % Rules New (y=28..35, center 31.5)
  \node[src] at (28,31.5)  {New};
  \node[num] at (42,31.5)  {0};
  \node[num] at (56,31.5)  {1};
  \node[num] at (70,31.5)  {2};
  \node[num] at (84,31.5)  {6};
  \node[num] at (98,31.5)  {14};
  \node[num] at (112,31.5) {0};
  \node[num] at (126,31.5) {18};
  \node[num] at (140,31.5) {0};

  % --- Group 3: Results ---
  \fill[black!4]  (0,11.5) rectangle (148,26);
  \fill[black!10] (0,4.5)  rectangle (148,11.5);
  \node[grp] at (2,22.2) {Results};

  % Results from Q4 (y=18.8..25.6, center 22.2)
  \node[src] at (28,22.2) {Q4};
  \draw[hicell] (77.5,18.8) rectangle (90.5,25.6);
  \node[dir] at (84,22.2) {1 D};

  % Results from Q7 (y=11.8..18.6, center 15.2)
  \node[src] at (28,15.2) {Q7};
  \draw[hicell] (133.5,11.8) rectangle (146.5,18.6);
  \node[dir] at (140,15.2) {756 D};

  % Results New (y=4.5..11.5, center 8.0)
  \node[src] at (28,8.0)  {New};
  \node[num] at (42,8.0)  {48};
  \node[num] at (56,8.0)  {6};
  \node[num] at (70,8.0)  {20};
  \node[num] at (84,8.0)  {160};
  \node[num] at (98,8.0)  {128};
  \node[num] at (112,8.0) {1,596};
  \node[num] at (126,8.0) {19};
  \node[num] at (140,8.0) {2,408};

  % Legend
  \node[note, text=teal!65!black]   at (2,-1)  {\textbf{D}\; Direct use};
  \node[note, text=blue!55!black]   at (32,-1) {\textbf{R}\; Re-verified};
  \node[note, text=orange!65!black] at (62,-1) {\textbf{T}\; Transformed};
  \node[note, text=black!80]        at (95,-1) {\textbf{New}\; No earlier source};
  \node[note, text=black!75]        at (2,-6)
    {Only sources with recorded transfers are shown. Blank cells indicate no recorded transfer.};
\end{tikzpicture}}

%% file: 08-observation.tex
\chapter*{Overview of Part III}

In Part~II, using Geth's withdrawal processing as our stage, we followed a
development cycle---design, test design, implementation and verification, and
specification change---on a single geometry. In particular, we showed that if
test amounts are chosen so that the number of anomalies can always be answered,
then where to add credits and where to remove them is automatically determined
as well. Why did checking only the count reveal so much? In Part~III we broaden
the subject from software to rhythms, clocks, cubes, audio sources, linkages,
and a circular stage, clarifying the conditions under which the relations
connecting test design, repair with division of labor and migration, and
specification change with history tracking hold for other subjects, and the
boundaries where those conditions break.

Consider replacing a single credit with advancing a clock hand by one tick.
Each button advances the hand by one tick when normal, and by either $0$ or $2$
ticks every time when faulty. If the press schedule is fixed in advance and
always determines the number of faults in every state, then it also determines
which buttons are faulty. On a clock, however, differences of one full turn
disappear, so whether a faulty button under-advances or over-advances may remain
undetermined. When a single clock is shrunk to its minimum size, every minimal
design concentrates this ambiguity on a single button. Moreover, if the first
clock is read before choosing the next press schedule, a method emerges that
determines the fault count without pinpointing the faulty positions.

What information must be preserved also depends on what follows repair. Color
the eight corners of a cube white or black so that a bell rings on every edge
whose endpoints have different colors. When flipping one corner silences every
bell, even if that corner cannot be touched, flipping the remaining seven
corners still works. Can one then move from all-white to all-black without
making a sound? To keep adjacent corners the same color at every step, all
eight corners must be flipped at once.

A linkage joining two rods in a straight line satisfies the first-order
condition to begin moving straight upward. Yet as long as both anchors remain
fixed, its height cannot change at all. Conversely, there are examples where
motion can continue everywhere locally, yet one cannot return to the starting
point. On a circular stage, twins stand opposite each other across the center,
and a front dial rotates by twice the angle through which they turn. When the
dial completes one full turn, the two twins have swapped places. In an example
where the dial moves among four positions, a swap that cannot be told from the
visit counts of each position is determined solely by the parity of how many
times a particular interval is crossed.

Withdrawal histories also contain differences that vanish from the final state
alone. For multiple withdrawal items to the same account, under the condition
that no other balance changes occur, suppose the same sequence of positive
integer amounts is used across all inspected versions. Starting from a known
initial version (for example, one that credits every item in the shared
function) and restricting changes between adjacent inspected versions to at most
one site, merely choosing all item amounts to be distinct positive integers
suffices to recover every change from the sequence of final balance increment
pairs across both paths. On the other hand, starting from the version that
credits every item in the shared function and imposing no limit on change width,
always deciding whether a double credit ever occurred at an arbitrary item and
path specified afterward in some inspected version requires a total amount that
grows exponentially in the number of items, and the ternary amount sequence
achieves this minimum total (though with unrestricted width, even the ternary
amount sequence cannot recover all individual changes themselves).

Let us preview which conditions of Part~II are varied across the three chapters.
At the end of each chapter we return to Geth and test the same decisions in the
implementation.

\begin{xltabular}{\linewidth}{@{}p{0.10\linewidth}p{0.25\linewidth}p{0.34\linewidth}L@{}}
\toprule
Chapter & Question carried from Part~II & Examples varying the conditions & What we test back in withdrawals \\
\midrule
\endhead
Ch.~\ref{chap:8} & How much can be decided from observations? & Rhythms retain only aggregates; cards allow up to one wrong answer; clocks wrap sums modulo a full turn; the box makes the operations themselves unknown & Whether to choose the next amounts from the first reading, or to measure the entry \\
\addlinespace[3pt]
Ch.~\ref{chap:9} & If each team can repair, can the whole be repaired? & Shadows vary shared variables; bells vary simultaneous change scope; flags vary each side's visible input; audio sources vary coefficients and equation groupings & Conditions for checking shared-function coefficients, and procedures for migrating between valid versions \\
\addlinespace[3pt]
Ch.~\ref{chap:10} & Can a change that worked once be continued? & Rods move from first order to second order; twins move from local to a full turn; the carousel moves from single operations to composition & How to choose test amounts according to the number of changes between observed versions \\
\bottomrule
\end{xltabular}

\chapter{Geometry of Observation and Identification}\label{chap:8}

\section*{Overview of the Chapter}

In the withdrawal tests of Chapter~\ref{chap:6}, even when the original
configuration could not be fully recovered, the minimum-edit decision was still
uniquely determined. This chapter generalizes that phenomenon---which underpins
test design and the choice of observation conditions (02) in the development
cycle---and investigates when the required answer agrees across all candidates
returning the same observed value, using three subjects: rhythms, five cards,
and clocks. In rhythms, we show that the presence of three consecutive beats can
be decided even when two beat types remain indistinguishable up to rotation and
reflection; in five cards, we determine the minimum number of questions needed
to decide which cards to flip to unify the colors even when at most one answer
is wrong. For clocks, we prove that any fixed test capable of reading the fault
count from the sum of three-valued responses also determines the fault
positions, establish the conditions and minimum display counts for also
determining the repair direction, and prove that using a 7-tick clock followed
adaptively by a 3-tick clock decides the fault count without pinpointing the
fault positions.

Furthermore, in a subject where the transition rules themselves are unknown (the
red-and-blue button box), we reconstruct a linear model from short records to
generate the next test input. Finally, we return to Geth's withdrawal processing
and verify across all 64 configurations that two rounds of testing determine the
edits, while a single round together with an entry measurement recovers the
original configuration itself.

\section{Three consecutive beats in a rhythm --- can deciding a property recover the beat type?}\label{sec:8.1}

In the withdrawal model of Chapter~\ref{chap:6}, even after designing the test
amounts, one could not distinguish whether a normal item was running under the C
scheme or the GV scheme. Even so, the repair decision ``no change'' was uniquely
determined. Here we drop the requirement of full state recovery and examine the
boundary where ``the original state cannot be recovered, yet deciding the
required property is still determined.'' In software development, this
corresponds to deciding whether a specific anomaly pattern is present solely
from aggregate metrics or summary logs without retaining detailed execution
traces. We first test this boundary on a periodic rhythm.

Suppose we want to know whether three consecutive beats sound anywhere in a
measure (the presence of a triple-hit). No audio recording remains, but for
every separation we know how many pairs of beats occur at that distance. If we
can add one type of three-beat aggregate, does knowing whether a triple-hit
occurs also determine the original rhythm type?

In Chapter~\ref{chap:6}, even when test amounts were changed, the C scheme
(crediting in the shared function) and the GV scheme (crediting separately on
the generation and replay paths) returned the same final balances. Neither
requires repair. The distinction between the two schemes mattered only when the
next developer needed to know where the credits live. In rhythms as well, we
must specify in advance what we wish to recover. If two sequences that differ
only by shifting the starting beat are counted separately, failure to recover
might simply reflect having forgotten the starting point.

Table~\ref{tab:8.1} places the withdrawals of Chapter~\ref{chap:6} alongside the
rhythms, cards, and clocks treated in \S\S\ref{sec:8.1}--\ref{sec:8.4}. In each
row, we ask whether an observation that answers the middle question also
captures the further distinction on the right.

\begin{xltabular}{\linewidth}{@{}p{0.26\linewidth}p{0.35\linewidth}L@{}}
\caption{How much recovery is demanded for the same realization.}\label{tab:8.1}\\
\toprule
Realization & Question to answer from observation & Further distinction sought \\
\midrule
\endhead
Withdrawal credit placement & Which switches to flip and in which direction & Where credits remain on valid items \\
\addlinespace[3pt]
Periodic beat sequence & Whether three consecutive beats sound & Beat type ignoring starting point and orientation \\
\addlinespace[3pt]
Five cards and error position & Which cards to flip & Color of each card before flipping \\
\addlinespace[3pt]
Per-button step size & How many buttons are faulty & Which buttons to fix and in which direction \\
\bottomrule
\end{xltabular}

\subsection*{Checking triple-hit presence and original beat sequences from the same aggregates}

Represent the beat positions of period $n$ as a subset
$X\subseteq \mathbb{Z}/n\mathbb{Z}$. Indices start at $0$, and the position
after the last wraps around to $0$. Define the two-point correlation $P_d$ at
distance $d$ and the three-point correlation $T_d$ checking a beat together with
offsets $1$ and $d$ by
\[
P_d(X)=\#\{i\in X:i+d\in X\},\qquad
T_d(X)=\#\{i\in X:i+1\in X,\ i+d\in X\}.
\]
Both count the number of starting positions satisfying the condition. The
property we wish to know is $T_2(X)>0$. When this value cannot be recorded
directly, we ask whether another $T_d$ can substitute for it.

Fix all values of $P_d$, and let $U$ be the set of sequences satisfying them. In
Proposition~\ref{prop:1.14} (if the answer is constant on each observation fiber,
it is determined by the observation), take the observation $q$ to be $T_d$ and
the answer $f$ to be the presence of a triple-hit. When asking about recovery,
we keep the same $q$ and replace $f$ with either the sequence itself or its
\textbf{type}, grouping together sequences related by rotation and reflection.
Reflecting a three-point configuration can change the aggregate value. Hence we
first compute the observation on each sequence and then count how many types
appear among sequences returning the same value.

We first confirm a case at length $8$ where the type is determined, and then
search at length $16$ for a case where the decision succeeds without determining
the type. At length $8$, take the sequence with beats at $\{0,1,3,4\}$ and its
complement~\cite{Mandereau11,Jedrzejewski13}. Writing $1$ for a beat and $0$
for a rest gives \texttt{11011000} and \texttt{00100111}. Their two-point
correlations coincide: indeed, the correlation of the complement is
$n-2\#X+P_d(X)$, and here $n=8$, $\#X=4$, so $n-2\#X=0$. Yet only the
complement contains three consecutive beats (at $5,6,7$). Checking all sequences
shows that the sequences sharing this two-point correlation consist solely of
the $8$ rotations of each of these two sequences.

\begin{xltabular}{\linewidth}{@{}Lrrrr@{}}
\caption{Separating decision from recovery within identical observed values. The last two columns count distinct observed values (not candidate counts) where the decision splits or multiple original states remain. For withdrawals, both paths' increments are read for two items to the same account, asking for the signed minimum edit. For rhythms, the question is triple-hit presence, distinguishing the starting position here (Sources, item~[2]).}\label{tab:8.2}\\
\toprule
Subject and test input / observation & Candidates & Distinct obs. & Decision splits & Multiple states remain \\
\midrule
\endhead
Withdrawal amounts 1, 2 Gwei & 64 & 37 & 12 & 19 \\
Withdrawal amounts 1, 3 Gwei & 64 & 49 & 0 & 13 \\
8 slots, $T_4$ & 16 & 1 & 1 & 1 \\
8 slots, $T_3$ & 16 & 2 & 0 & 2 \\
\bottomrule
\end{xltabular}

When $T_3=0$ a triple-hit is present; when $T_3=1$ none is present. In this
example, once the answer is decided, which of the two types occurred is also
decided. What remained unrecovered in the last row of Table~\ref{tab:8.2} was
precisely the starting position.

\subsection*{Two types remaining at length 16 even when a triple-hit is confirmed}

We now extend to $16$ slots. The following three types listed by Jedrzejewski
and Johnson~\cite{Jedrzejewski13} share identical two-point correlations at all
distances. Since $P_0=6$, it suffices to examine $\binom{16}{6}=8008$ sequences.
Among them, $64$ sequences have the specified correlations; we partitioned them
into the three types and counted observed values within each type (Sources,
item~[2]).

\begin{xltabular}{\linewidth}{@{}p{0.08\linewidth}Lrllr@{}}
\toprule
Type & Representative beats & Sequences & Triple-hit & $T_3=0$ count & $T_7=0$ count \\
\midrule
\endhead
A & 0, 1, 2, 4, 6, 9 & 32 & Yes & 16 & 32 \\
B & 0, 1, 2, 4, 9, 14 & 16 & Yes & 0 & 16 \\
C & 0, 1, 3, 5, 7, 8 & 16 & No & 0 & 0 \\
\bottomrule
\end{xltabular}

For each observation, every sequence not counted as $0$ in this table takes the
value $1$. Under $T_3$, which worked at length $8$, all three types appear at
value $1$. Under $T_7$, however, all $48$ sequences with value $0$ contain a
triple-hit, whereas none of the $16$ sequences with value $1$ does.
\textbf{One added aggregate suffices for the decision, yet at value $0$ two
types remain that cannot be brought into coincidence by any rotation or
reflection.}

Without any added aggregate, A and C cannot be separated, so adding one
aggregate is minimal. Position $7$ is not unique: searching $2\le d\le 15$
excluding $2$ and $15$ (which count three consecutive beats directly), both $7$
and $10$ suffice. We generated the sequences and aggregates in Python and gave
ArchSig a Law deciding triple-hit presence from beat sequences. Checking whether
equality of observed values implies equality of the verdict for $d=3$ and $d=7$
yielded a counterexample at $3$ and confirmation at $7$.

\section{Five cards --- minimum questions to unify colors despite one wrong answer}\label{sec:8.2}

So far we have assumed that the same realization always yields the same reading
(noiseless observation). Here we relax that assumption and consider observations
in which at most one answer is wrong---analogous to monitoring logs or test
results containing a single flaky response or single-bit recording error. When
erroneous records can occur, one realization can produce multiple records, yet
we can still ask whether the required edit agrees across all candidates
compatible with the same record.

Place five cards in a row, each red on one side and blue on the other. We may
pick two cards and ask ``Are they the same color?'', recording $0$ for the same
color and $1$ for different colors. All questions are fixed in advance, with no
pair repeated. The coloring is fixed, and at most one comparison answer may be
wrong; any single question may be the wrong one, with no probability
distribution assumed. How many questions are needed to guarantee that we can
prescribe which cards to flip in order to unify all colors with the minimum
number of flips?

Write $0$ for red and $1$ for blue. Let $\mathbb{F}_2$ denote the two-element
field of $\{0,1\}$ with addition and multiplication modulo $2$. Represent a
coloring by $x\in \mathbb{F}_2^5$ and the question set by an edge set $E$. The
true answer vector is $c(x)_{ij}=x_i+x_j$ (the XOR of the two cards' colors),
with $1$ indicating different colors. An error vector $e$ has at most one $1$.
Enlarging the realization to the pair $(x,e)$ makes the observation once again a
function $q(x,e)=c(x)+e$. The minimum-cardinality flip set is the set of
minority-color cards; since there are five cards, no tie occurs. Flipping all
colors leaves the flip set unchanged, and conversely two colorings share the
same flip set if and only if they are identical or total color-complements.

\begin{proposition}[Condition for determining edits despite an error]\label{prop:8.1}
Whenever the vertices are partitioned into two nonempty groups, if at least
three questions cross between the two groups for every partition, and only then,
the minimum flip positions are always determined. The minimum number of required
questions is $8$.
\end{proposition}

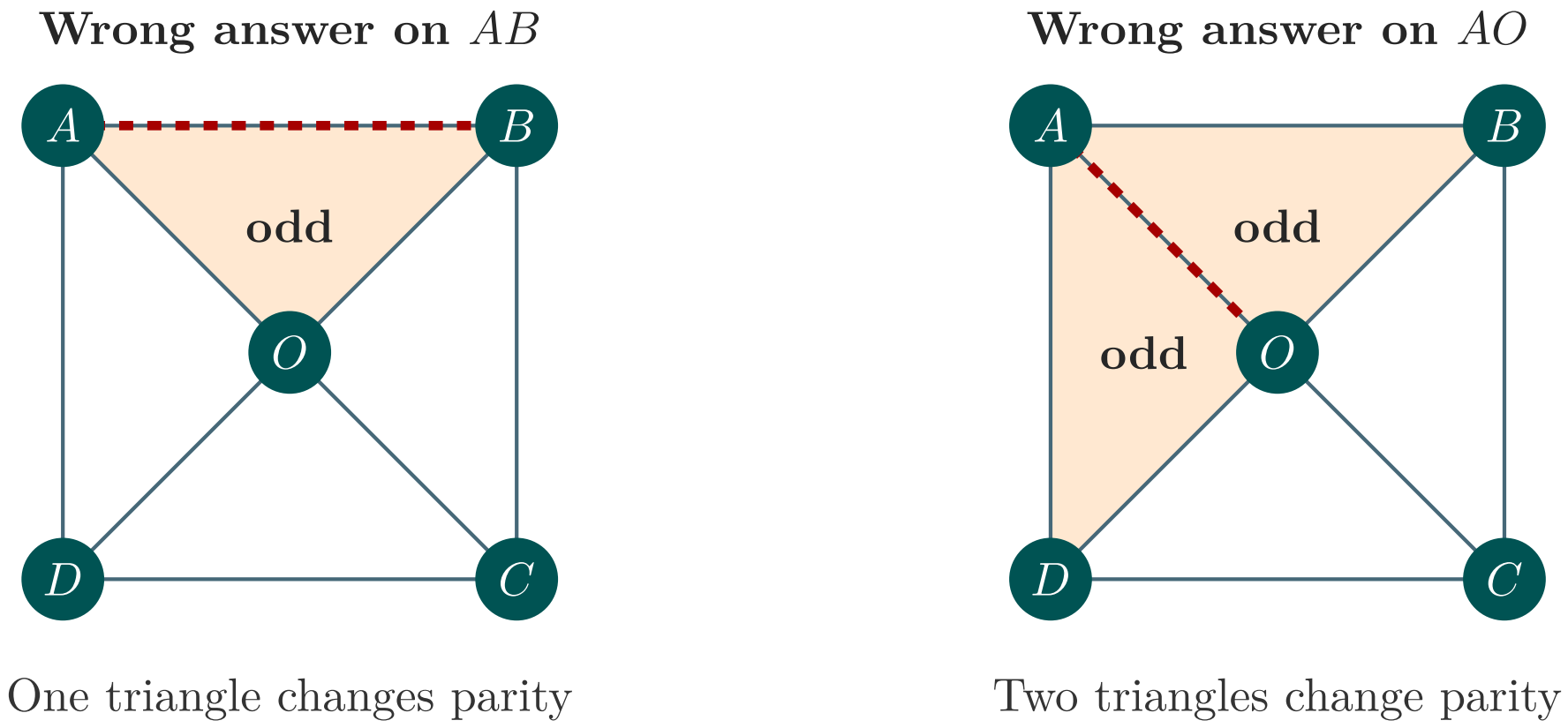
\begin{figure}[tbp]
\centering
\input{figures/card-questions}
\caption{Eight questions on five cards. Edge $AO$ belongs to two triangles, edge
$AB$ belongs to one, and every bipartition has at least three crossing
questions.}
\label{fig:8.1}
\end{figure}

\begin{proof}
Let $S$ be the set of vertices whose colors differ between two colorings. The
two true answer vectors differ precisely on the edges connecting $S$ to its
complement. If they differ on at most two edges, one can alter at most one
entry in each to produce the same record; if they differ on three or more edges,
this is impossible. Since the edit is shared only when $S$ is empty or the whole
vertex set, we obtain the cut condition.

Separating a single vertex shows that every vertex must have degree at least
$3$. Since the sum of degrees equals twice the number of edges, at least $8$
edges are needed. Place four cards at the corners of a square and one at the
center, as in Figure~\ref{fig:8.1}, and choose the four perimeter edges plus the
four edges from the center. Every vertex has degree at least $3$; separating two
vertices removes at most one internal edge, leaving at least $3+3-2=4$ crossing
edges. Since the smaller side of any partition has size $1$ or $2$, this
suffices.
\end{proof}

Denote the central card by $O$. Each perimeter edge belongs to one triangle,
while each edge meeting $O$ belongs to two. In Figure~\ref{fig:8.1}, a single
edge with an erroneous answer is drawn dashed, and triangles with an odd number
of different-color edges are shaded light orange.

In practice, it suffices to inspect the four triangles formed by the center and
each perimeter edge. Under true answers, every triangle has an even number of
different-color edges. If one triangle has an odd count, its perimeter edge is
the error; if two triangles have odd counts, their shared edge is the error; if
none has an odd count, there is no error. After correction, tentatively setting
the center to red determines the remaining colors; setting it to blue instead
produces the exact same cards to flip.

With these eight questions, the $288$ combinations of $32$ colorings and $9$
error conditions yielded $144$ distinct records. ArchSig verified that the flip
decision for every card is determined by every record, while the color of the
first card is not determined by the observation. There are $\binom{5}{2}=10$
possible pairs among five cards; comparing all $2^{10}$ subsets in Python showed
that $15$ of the $\binom{10}{8}=45$ eight-question sets succeed (Sources,
item~[3]). If the two edges omitted from the complete graph share an endpoint,
that vertex has degree $2$; if they are disjoint, we obtain the square-and-center
graph above, whose count is $5$ choices for the center times $3$ pairings of the
remaining four vertices, giving the same $15$.

\section{One clock --- tick count and the ``half-turn'' wall}\label{sec:8.3}

In the card example, we separated answer vectors corresponding to different
edits in at least three places before errors could occur. Now we remove reading
errors, and instead drop the Chapter~\ref{chap:6} assumption that integer sums
are read verbatim, moving to a model where addition wraps around modulo a fixed
period (as in 32-bit integer overflow or modular arithmetic, where addition
returns to $0$ after a full cycle). We investigate where deciding the anomaly
count separates from determining the repair direction under this change.

There are two buttons $A$ and $B$. Each button advances a clock hand by a fixed
step per press: $1$ when normal, and $0$ or $2$ when faulty. Starting with the
hand at $0$, we press $A$ once and $B$ three times, reading only the final
position.

\begin{xltabular}{\linewidth}{@{}rrrrr@{}}
\toprule
Step of $A$ & Step of $B$ & 6-tick reading & 7-tick reading & Fault count \\
\midrule
\endhead
0 & 0 & 0 & 0 & 2 \\
0 & 1 & 3 & 3 & 1 \\
0 & 2 & 0 & 6 & 2 \\
1 & 0 & 1 & 1 & 1 \\
1 & 1 & 4 & 4 & 0 \\
1 & 2 & 1 & 0 & 1 \\
2 & 0 & 2 & 2 & 2 \\
2 & 1 & 5 & 5 & 1 \\
2 & 2 & 2 & 1 & 2 \\
\bottomrule
\end{xltabular}

On a 6-tick clock, the remainder modulo $3$ gives the step of $A$. Subtracting
it leaves $3$ if $B$ is normal and $0$ if $B$ is faulty. When the reading is
$1$, only $B$ needs repair, yet whether $B$'s step should be increased or
decreased by $1$ is unknown. On a 7-tick clock, when the reading is $0$, one
cannot even tell whether both buttons are faulty or only $B$ is faulty. Can
changing the press schedule save the 7-tick clock?

\subsection*{Why fault count and fault positions are decided from the same reading, and the role of the half-turn}

In the theorem below, ``if the count is known, the positions are also known''
means that both can be decoded from the same test reading. Being told only the
fault count does not reveal the positions: on the 6-tick clock, readings $1$ and
$3$ both have fault count $1$, yet the former has $B$ faulty and the latter has
$A$ faulty.

Generalize to $n$ buttons, allowing all states $x\in\{0,1,2\}^n$. Multiple
predetermined tests may be performed. Treat the tuple of readings across rounds
as an element of an additive abelian group $H$. Let $a_i\in H$ be the tuple of
press counts for button $i$ across rounds, taken modulo each clock's tick count.
Including the case of plain integer sums, set
\[
q(x)=\sum_i x_i a_i,\qquad F(x)=\{i:x_i\ne 1\},\qquad
H[2]=\{h\in H:2h=0\}.
\]
Thus $H[2]$ is the subgroup of reading differences that vanish when doubled.
Prescribing the repair direction means returning $1-x_i$ for each $i$.

\begin{theorem}[Condition for additive observations to determine the fault count]\label{thm:8.2}
The following three conditions are equivalent:
\begin{enumerate}
\item The fault count $\#F(x)$ is always determined by the observation.
\item The fault position set $F(x)$ is always determined by the observation.
\item Whenever $b_i\in\{-2,-1,0,1,2\}$ satisfy $\sum_i b_i a_i=0$, every $b_i$ is
  even.
\end{enumerate}
When any of these conditions holds, there is an injection from each observation
fiber into $H[2]$. In particular, if $H[2]=\{0\}$, the repair direction is also
determined. If $H$ is finite, then $3^n\le \#H\cdot \#H[2]$ is necessary.
\end{theorem}

\begin{proof}
Applying condition~(3) to the difference of two states with the same reading
shows that their entries have the same parity at every position. Since $1$ is
the unique odd step value, condition~(2) follows. Condition~(2) trivially
implies condition~(1).

Suppose condition~(3) fails. Construct two states $x,y$ with the same reading
and different fault counts such that $x_i-y_i=b_i$: set $x_i=y_i=1$ when
$b_i=0$; set $(x_i,y_i)$ to $(2,0)$ or $(0,2)$ when $|b_i|=2$; and set $x_i=1$,
$y_i=1-b_i$ when $|b_i|=1$. Then $x$ and $y$ yield the same reading, while $y$
has an extra fault precisely at each position with $|b_i|=1$, of which there is
at least one. This contradicts condition~(1).

Fix a base state $x^*$ in a given observation fiber. Since $x_i-x_i^*$ is even
for every $x$ in the fiber, the map
\[
x\longmapsto \sum_i \frac{x_i-x_i^*}{2}\,a_i
\]
is well defined. Doubling it gives the reading difference $0$, so its values lie
in $H[2]$. If two states $x,y$ have the same image, then $(x_i-y_i)/2\in\{-1,0,1\}$
yields a zero linear combination, which forces $x=y$ by condition~(3). Thus the
map is injective. Summing fiber sizes over all readings gives the lower bound.
\end{proof}

Here we divided integer coefficients by $2$. For the integer sums of
Chapter~\ref{chap:6}, the only element whose double is zero is $0$, so the
relation persisted after halving. On a 6-tick clock, $2\cdot 3=0$: halving the
difference between step $0$ and step $2$ of $B$ yields a reading difference of
$3$. It is at this exact point that the argument of Chapter~\ref{chap:6} stops.

However, the mere existence of a half-turn on a clock does not by itself force
direction ambiguity. On a 10-tick clock, pressing $A$ once and $B$ three times
maps the $9$ states injectively onto $0$ through $8$. The half-turn $5$ cannot
be written as a $\{-1,0,1\}$-linear combination of the press counts of $A$ and
$B$. Only differences that actually occur as values of the injection affect
direction identifiability.

\subsection*{Same 36 displays, different diagnosis on one clock versus two}

On a 7-tick clock, $H[2]=\{0\}$. Thus deciding the fault count requires
distinguishing all $9$ states, for which $7$ readings are too few---regardless
of the press schedule. For $4$ through $9$ ticks, we checked all $271$ press
schedules (taking press counts modulo the tick count), testing count sufficiency
in ArchSig and cross-checking with Python enumeration (Sources, item~[3]).

\begin{xltabular}{\linewidth}{@{}Lrrrrrr@{}}
\toprule
Tick count & 4 & 5 & 6 & 7 & 8 & 9 \\
\midrule
\endhead
Total press schedules & 16 & 25 & 36 & 49 & 64 & 81 \\
Fault count determined & 0 & 0 & 8 & 0 & 16 & 24 \\
Repair direction determined & 0 & 0 & 0 & 0 & 0 & 24 \\
\bottomrule
\end{xltabular}

With four buttons, a single 36-tick clock has $36\cdot 2=72<81$, so the fault
count cannot be determined. With two 6-tick clocks, splitting the buttons into
two pairs and pressing each pair $1$ and $3$ times determines even the fault
positions. Both setups have $36$ displays. Counting only the cardinality of the
observation range misses which differences cancel under addition.

\subsection*{How small can a single clock be?}

For three buttons, how many ticks are needed at minimum? Theorem~\ref{thm:8.2}
alone seems to allow an even clock with $2m\ge 27$. Yet fitting $27$ states into
$14$ ticks requires at least $13$ pairs of colliding states. Once the press
schedule is fixed, however, step differences producing a half-turn are unique up
to sign, and this restriction bites.

\begin{theorem}[Clocks that determine the fault count in one round]\label{thm:8.3}
For $n\ge 1$ buttons allowing all ternary state vectors under a fixed press
schedule, write $\pmod m$ for congruence modulo $m$ (reading modulo one full
turn). A design on an $m$-tick clock ($m\ge 2$) that always determines the fault
count exists if and only if
\[
\begin{cases}
m\ge 3^n & (m\equiv 1\pmod 2),\\
m\ge 2\cdot 3^{n-1} & (m\equiv 0\pmod 2).
\end{cases}
\]
At the minimum $m=2\cdot 3^{n-1}$, exactly one button is pressed by a half-turn,
and the readings of the remaining $n-1$ buttons exhaust all states without
duplication on a clock whose full turn is the half-turn. Conversely, every
design satisfying these two conditions achieves the minimum. Regardless of the
parity of $m$, a design that always determines the repair direction exists if
and only if $m\ge 3^n$.
\end{theorem}

\begin{proof}
When $m\ge 3^n$, press counts $1,3,\ldots,3^{n-1}$ distinguish all states, and
at least $3^n$ readings are necessary to distinguish all states. For odd $m$,
Theorem~\ref{thm:8.2} gives the same lower bound even for the fault count alone.

Now suppose $m$ is even. Fix a press schedule determining the fault count, and
write the half-turn as $h=m/2$. The difference of two distinct states with the
same reading has only even entries; its half $u$ satisfies
\[
u_i\in\{-1,0,1\},\qquad \sum_i u_i a_i \equiv h \pmod m.
\]
Indeed, doubling the left-hand side gives $0$, and if the left-hand side itself
were $0$, condition~(3) of Theorem~\ref{thm:8.2} would force $u=0$.

If this equation has two solutions $u,v$, then condition~(3) applies to $u-v$,
so $u$ and $v$ have the same support. Moreover, $w=(u-v)/2$, which picks out the
positions where $u$ and $v$ have opposite signs, has reading zero when doubled.
If $w\ne 0$, then by the same argument its reading is also $h$. Applying the
same reasoning to $u$ and $w$ shows they share the same support, meaning the
signs flip at every nonzero position. \textbf{Hence there is at most one pair
$\pm u$ producing the half-turn.}

Let $k$ be the number of nonzero entries of $u$. To form a pair of states with
difference $2u$, the ordered values $0$ and $2$ are forced at those $k$
positions while the remaining $n-k$ positions may take any common values. Thus
there are exactly $3^{n-k}$ unordered colliding pairs. Since each fiber has size
at most $2$, the number of readings actually used is
\[
3^n - 3^{n-k} \ge 3^n - 3^{n-1} = 2\cdot 3^{n-1},
\]
and even larger if there are no collisions. Equality requires $k=1$, so the
press count at that position equals the half-turn (reading press counts modulo
one full turn).

Excluding this half-turn button, suppose two states on the remaining $n-1$
buttons gave the same reading modulo $h$. Their difference on the original clock
would be $0$ or $h$, allowing us to match them by setting the half-turn button
to step $0$ or $1$, contradicting the uniqueness of the colliding form for
distinct states. Thus the remaining readings are injective modulo $h$, and
surjective as well at the minimum clock size.

Conversely, if $h\ge 3^{n-1}$, assigning powers of $3$ starting at $1$ to the
remaining buttons distinguishes all their states modulo $h$. In any such design,
we first recover the remaining steps modulo $h$, subtract their contribution
from the full reading, and see whether $h$ (normal) or $0$ (faulty) remains for
the half-turn button.
\end{proof}

For example, with three buttons on an 18-tick clock pressed $1,3,9$ times, a
reading of $14$ has remainder $5$ modulo $9$, revealing steps $2$ and $1$ for
the first two buttons, while the remaining $9$ shows step $1$ for the third. A
reading of $5$ leaves only the third button ambiguous between steps $0$ and $2$.
A 14-tick clock would need $13$ collisions, whereas at most $9$ collisions can
preserve the fault count.

\subsection*{Complete classification of minimal clock schedules}

For the integer amounts of Chapter~\ref{chap:6}, the minimum-total amounts were
unique up to permutation. On a clock, there is additional freedom beyond choosing
the half-turn button. Let us classify all admissible press counts.

\begin{corollary}[All minimal clock designs]\label{cor:8.4}
Set $d=n-1$. View the $d$ buttons other than the half-turn button modulo $3^d$.
A design achieves the minimum of Theorem~\ref{thm:8.3} if and only if none of
their press counts is $0$ modulo $3^d$ and the exponents of $3$ dividing them
are $0,1,\ldots,d-1$ each occurring once. With labeled buttons and press counts
taken modulo one full turn, the total number of minimal designs is
\[
n!\,4^d\,3^{d(d-1)/2},
\]
with the condition vacuous for $d=0$.
\end{corollary}

\begin{proof}
Order the $d$ buttons by their $3$-adic valuation and take the first position
where two states differ. Since the difference coefficient is $\pm 1$ or $\pm 2$,
the highest power of $3$ dividing this term is strictly smaller than that of any
subsequent nonzero term, so the sum is not divisible by $3^d$.

Conversely, suppose all states appear exactly once modulo $3^d$. Placing the
ticks equally around the unit circle, the sum of the corresponding complex
numbers vanishes. For each $1\le j\le d$, let $\zeta=\exp(2\pi\mathrm{i}/3^j)$
be a primitive $3^j$-th root of unity. Summing $\zeta^r$ over all readings $r$
and factoring by independence of the button steps gives
\[
0=\sum_{r=0}^{3^d-1}\zeta^r
 =\prod_{i=1}^d\bigl(1+\zeta^{a_i}+\zeta^{2a_i}\bigr).
\]
Some factor vanishes, so the corresponding $\zeta^{a_i}$ has order $3$; that is,
$a_i$ is divisible by $3^{j-1}$ but not by $3^j$. Each $j$ requires a distinct
button, which exhausts all $d$ buttons.

Assigning roles (including the half-turn button) gives $n!$ choices. Modulo
$3^d$, there are $2\cdot 3^{d-j}$ values divisible by $3^{j-1}$ and not by
$3^j$, each lifting in $2$ ways to modulo $2\cdot 3^d$. Multiplying gives the
total.
\end{proof}

For two buttons this gives $8$ designs, matching the 6-tick calculation above;
for three buttons it gives $288$ designs (Sources, item~[5]). This
classification assigns a division of labor: one button forgets its repair
direction to preserve the fault count, while the remaining buttons serve as
ternary digits. Splitting into two clocks lets each clock host one
direction-forgetting button; for four buttons, one clock needed at least $54$
ticks, whereas two clocks needed only $36$ displays.

\subsection*{How far can displays be reduced by adding more clocks?}

For four buttons, splitting from one clock to two lowered the display count from
$54$ to $36$. What happens with three or four clocks? As long as the press
schedule is fixed, at least $2^n$ displays are needed, because by
Theorem~\ref{thm:8.2} even answering the fault count requires distinguishing all
subsets of faulty positions. Assigning one 2-tick clock to each button and
pressing it once achieves this lower bound.

When the group $H$ may be chosen freely, the lower bound on display count is
governed by the number of readings whose double is zero. For independent clocks,
odd clocks contribute only $0$, while even clocks contribute $0$ and the
half-turn, so $r$ even clocks give $\#H[2]=2^r$.

\begin{theorem}[Minimum display count for fixed multiple clocks]\label{thm:8.5}
In Theorem~\ref{thm:8.2}, let $H$ be finite with $\#H[2]=2^r$ and
$0\le r\le n$. When choosing the group and press schedule so that the fault
count is always determined, the minimum group size is
\[
2^r\,3^{n-r}.
\]
At this size, the press counts $a_i$ of exactly $r$ buttons form a basis of
$H[2]$ over $\mathbb{F}_2$, and the ternary states of the remaining buttons are
in bijection with the quotient group $H/H[2]$ (ignoring differences in $H[2]$).
These two conditions are also sufficient. In other words, with $r$ even clocks,
the display limit is reached by assigning $r$ buttons to half-turn roles
(distinguishing only normal versus faulty: $2$ outcomes) and the remaining $n-r$
buttons to digit roles (distinguishing all $3$ steps $0,1,2$).
\end{theorem}

The key to the proof is partitioning binary vectors by their doubled readings
and lower-bounding the number of readings used by each class via an inductive
inequality on coordinate projections.

\begin{proof}
\emph{Where readings overlap.} Partition binary vectors $b\in\{0,1\}^n$ into
classes $C$ having the same doubled reading $2q(b)$. Before doubling, all
readings in $C$ are distinct by condition~(3) of Theorem~\ref{thm:8.2}. Since
differences within a class lie in $H[2]$, each class has size $\#C\le 2^r$.

Fix the set $T$ of normal positions. At the remaining positions each step is $0$
or $2$, so the set of attained readings is
\[
\left\{\sum_{i\in T}a_i + 2q(b) : b\in\{0,1\}^n,\ b_i=0\ (i\in T)\right\}.
\]
Replacing the zero coordinates on $T$ by any fixed binary vector merely
translates this set without changing its cardinality. Averaging the cardinality
over all binary vectors on $T$, a class $C$ contributes a reading precisely when
the specified vector appears in the projection $\pi_T C$ onto the coordinates in
$T$. Distinct normal sets $T$ share no readings. Hence the total number of
distinct readings used is
\[
\sum_C P_n(C),\qquad
P_n(C)=\sum_{T\subseteq\{1,\ldots,n\}}\frac{\#\pi_T C}{2^{\#T}}.
\]

\emph{Lower-bounding one class.} Set $p=\log_2(4/3)$. We prove by induction on
$n$ that for any set $C$ of binary vectors,
\[
P_n(C) \ge (3/2)^n(\#C)^p.
\]
For $n=0$, equality holds for both the empty set and the singleton. Split $C$ by
its last coordinate into $0$ and $1$, and let $A,B$ be the resulting sets of
prefixes ordered so that $a=\#A\ge \#B=b$. Separating subsets $T$ according to
whether they contain the last coordinate gives
\begin{align*}
P_n(C)
 &=P_{n-1}(A\cup B)+\tfrac{1}{2}\bigl(P_{n-1}(A)+P_{n-1}(B)\bigr)\\
 &\ge (3/2)^n(a^p+b^p/3)
  \ge (3/2)^n(a+b)^p.
\end{align*}
The last inequality holds because $0<p<1$, so $(a+b)^p-a^p$ decreases as $a$
increases and equals $b^p/3$ at $a=b$. Equality requires either $B=\emptyset$,
or $a=b$ and $\#(A\cup B)=a$, i.e.\ $A=B$. By induction, every nonempty set
achieving equality is obtained by fixing some coordinates and letting the rest
vary freely.

\emph{Global lower bound and equality.} Since $(\#C)^p\ge \#C\,(2^r)^{p-1}$ for
every class,
\[
\#H \ge \sum_C P_n(C)
 \ge (3/2)^n\,2^n(2^r)^{p-1}
 = 2^r 3^{n-r}.
\]
At equality, every class has size $2^r$ and achieves equality in the projection
bound. Thus the class containing the zero vector has exactly $r$ free
coordinates. Each such coordinate satisfies $2a_i=0$, and since their undoubled
readings are all distinct, these $r$ elements $a_i$ form a basis of $H[2]$.
Reading the remaining ternary vectors in the quotient $H/H[2]$ exhausts all
$3^{n-r}$ elements of the quotient, because all elements of $H$ are used and the
basis buttons vanish in $H/H[2]$. Conversely, reading the remaining steps in
$H/H[2]$, subtracting their contribution, and reading the basis coordinates
determines normal versus faulty for every button.

Finally, $r$ 2-tick clocks and $n-r$ 3-tick clocks, each pressed once by its own
button, achieve the bound.
\end{proof}

For four buttons, the minima for $r=0,1,2,3,4$ are $81, 54, 36, 24, 16$
(Sources, item~[6]). For instance, a 5-tick clock paired with a 10-tick clock
satisfies the cardinality bound $50\cdot 2\ge 81$ of Theorem~\ref{thm:8.2}, yet
has only one even clock and therefore falls short of $54$. Up to this point, we
have kept the condition that all press schedules are fixed in advance.

\section{Two clocks --- choosing the next press schedule from the first reading}\label{sec:8.4}

In \S\ref{sec:8.3} we saw that under a batch (non-adaptive) test fixing all
inputs in advance, even deciding the fault count requires distinguishing fault
positions, imposing a strict lower bound on tick counts. Now we drop the
assumption that all test inputs are fixed beforehand, switching to an
interactive, adaptive setting where the next test input may be chosen after
seeing the first observation. Can this relaxation overcome the limit of
non-adaptive tests?

To test this question, consider three buttons using a 7-tick clock and a 3-tick
clock once each. The buttons' step sizes remain fixed across both rounds, and
the hand is reset to $0$ before each round. If both press schedules are fixed in
advance, the reading lies in $\mathbb{Z}/7\mathbb{Z}\times\mathbb{Z}/3\mathbb{Z}$.
Here $H[2]=\{0\}$ and $21<27$, so no fixed schedule can always answer the fault
count.

What if the second press schedule depends on the first reading? In the linear
measurements of Chapter~\ref{chap:4}, re-choosing measurements adaptively did
not reduce the worst-case measurement count. Here the two clocks have different
moduli, so the same linear argument need not apply to the candidates surviving
the first round. Choosing the next test from previous outcomes is also used in
group testing~\cite{Aldridge19}; here, however, we read modular sums of button
steps. Keeping this difference intact, we ask whether order has an effect.

\subsection*{Counting adaptive versus predetermined second-round strategies}

Fix the first round with observation $q$ and reachable reading $z$. Let $V$ be
the set of available second-round press schedules, $r_v$ the observation for
$v\in V$, and $f$ the desired answer. Collect the second rounds sufficient on
the first-round fiber $U_z=q^{-1}(z)$:
\[
D_z=\{v\in V:\ \forall x,y\in U_z,\quad
r_v(x)=r_v(y)\ \Longrightarrow\ f(x)=f(y)\}.
\]

\begin{proposition}[When the second round is chosen]\label{prop:8.6}
When all sets are finite, the number of adaptive strategies (choosing the second
round from the first reading) that always answer correctly is $\prod_z \#D_z$.
The number of strategies fixing the second round in advance is
$\#(\bigcap_z D_z)$. Choices for unreachable readings are not counted.
\end{proposition}

\begin{proof}
States returning different first-round readings are already separated. Within
each fiber $U_z$, Proposition~\ref{prop:1.14} says that $v\in D_z$ is necessary
and sufficient. Independent choices per reading give the Cartesian product; a
single choice across all readings gives the intersection.
\end{proof}

Just as Proposition~\ref{prop:1.15} gathered valid edits per candidate, here we
gather admissible observations per first-round reading. Only when the second
round is fixed in advance must the same choice work across different first-round
readings.

\subsection*{From 7 ticks to 3 ticks, the fault count is decided without pinpointing positions}

On the 7-tick clock, press $A,B,C$ respectively $1,2,3$ times. Use the resulting
reading to pick a row of the table below. The second column gives the press
counts for $A,B,C$ on the 3-tick clock; the right three columns then give the
fault count for 3-tick readings $0,1,2$.

\begin{xltabular}{\linewidth}{@{}rlrrr@{}}
\toprule
7-tick reading & 3-tick press counts & Faults at 0 & Faults at 1 & Faults at 2 \\
\midrule
\endhead
0 & $(1,0,2)$ & 3 & 1 & 2 \\
1 & $(1,1,0)$ & 1 & 2 & 3 \\
2 & $(0,1,2)$ & 3 & 2 & 1 \\
3 & $(0,1,2)$ & 3 & 1 & 2 \\
4 & $(1,1,0)$ & 2 & 1 & 3 \\
5 & $(1,0,2)$ & 3 & 2 & 1 \\
6 & $(1,0,2)$ & 0 & 3 & 3 \\
\bottomrule
\end{xltabular}

For example, if the first reading is $0$, the surviving step triples are
$000, 021, 102, 211$. Pressing $A$ once and $C$ twice on the 3-tick clock yields
readings $0, 2, 2, 1$ respectively. Both $021$ and $102$ have two faults, yet
the normal button is $C$ in the former and $A$ in the latter. Across all $21$
pairs of readings, fault positions split in $6$ pairs. The hypothesis of
Theorem~\ref{thm:8.2} that fails here is that the second-round weights now
depend on the state.

In ArchSig, we encoded this selection as conditional expressions in a Law and
checked fault count and fault positions separately across all $27$ states. For
strategy comparison, we enumerated all second-round candidates per first-round
reading in Python (Sources, item~[3]). The counts below distinguish strategies,
not numbers of distinguished states.

\begin{xltabular}{\linewidth}{@{}Lrrrr@{}}
\toprule
Order & Total 1st rounds & Valid 1st rounds & Strategies deciding count & Strategies deciding positions \\
\midrule
\endhead
7 then 3 & 343 & 48 & 55,296 & 0 \\
3 then 7 & 27 & 0 & 0 & 0 \\
\bottomrule
\end{xltabular}

For the first round $(1,2,3)$ above, readings $0$ through $5$ each have $2$
valid second rounds and reading $6$ has $18$, yielding $2^6\cdot 18=1152$
strategies. In the reverse order, every first round has at least one reading
with $D_z=\emptyset$. None of the $343\cdot 27=9261$ fully predetermined pairs
succeeds, matching Theorem~\ref{thm:8.2}.

Separately, for the surviving candidates at each first-round reading, we used
ArchSig to test whether a single second round decides the fault count (Sources,
item~[8]), collapsing schedules that induce the same partition in Python before
passing them to ArchSig. For $(1,2,3)$, restoring multiplicities gave
$2,2,2,2,2,2,18$ sufficient schedules across the seven readings. In the reverse
order, for $(1,0,0)$ at reading $1$, $(1,1,0)$ at reading $2$, and $(1,1,1)$ at
reading $1$ (each leaving nine states), no sufficient second round existed.

\subsection*{Why 3-then-7 always fails, and which first rounds succeed in 7-then-3}

Let us derive the $0$ and $55{,}296$ in the table from the structure of the
first round. In this subsection we switch notation to the deviation
$x_i\in\{-1,0,1\}$ obtained by subtracting the normal step $1$ from each step,
and subtract the normal reading from each observed reading (so for $(1,2,3)$ we
subtract $1+2+3=6$, mapping reading $6$ above to $0$ here). Even adaptively,
this normal reading is computable from the chosen press counts. The fault count
is now the number of nonzero entries of $x$.

\begin{theorem}[Order of two clocks and classification of first rounds]\label{thm:8.7}
A strategy answering the fault count across all states of three buttons exists
if and only if the 7-tick clock is used first and its three coefficients are
$1,2,3$ up to permutation and independent sign flips. For every such first
round, there are $1{,}152$ successful second-round strategies, none of which
determines the fault positions.
\end{theorem}

\begin{proof}
Flipping signs of variables preserves the fault count; flipping the
corresponding second-round coefficients gives a bijection of strategies.
Permuting variables and multiplying all first-round coefficients by a nonzero
constant modulo the clock size merely relabel states or readings.

\emph{Using the 3-tick clock first.} Nonzero first-round coefficients can be
scaled to $1$.
\begin{itemize}
\item If at most one coefficient is nonzero, the remaining two variables must be
  tested on the 7-tick clock alone, which is impossible by Theorem~\ref{thm:8.3}.
\item If two coefficients are nonzero, consider states $x=(u,-u,v)$ giving first
  reading $0$. The fault count adds $2$ if $u\ne 0$ and $1$ if $v\ne 0$, so
  knowing it determines the fault count of $(u,v)$. Since the second round is a
  fixed linear combination of $u,v$ modulo $7$, this is again impossible.
\item If all three are nonzero, take the nine states with first reading $1$.
  Let the second-round coefficients be $a,b,c$ with sum $s$. The sets of
  readings for fault counts $1,2,3$ are $\{a,b,c\}$, $\{a-s,b-s,c-s\}$, and
  $\{s-2a,s-2b,s-2c\}$ respectively (for instance, fault count $3$ has two $1$s
  and one $-1$). If $a,b,c$ are pairwise distinct, each set has $3$ elements,
  which cannot fit disjointly into $7$ ticks. If $a=b$, then $s-2a=c$, colliding
  fault counts $3$ and $1$; other equalities behave symmetrically.
\end{itemize}

\emph{Failing first rounds on the 7-tick clock.} If some button is not pressed
in the first round, take it to be the third. By Theorem~\ref{thm:8.3}, the first
two buttons admit two states with the same first reading and different fault
counts. For either state, all three values of the third button remain possible.
If the third coefficient is $0$ in the second round, faults on the third button
cannot be detected; if it is nonzero, varying the third step hits all three
readings of the 3-tick clock once each. If the total fault count were decodable
from the reading, its minimum over these three readings would occur when the
third button is normal, equaling the fault count of the first two buttons---a
contradiction since two different minima would be required on the same three
readings.

If all coefficients are nonzero but two agree up to sign, we may normalize the
first round to $(1,1,k)$ with $k\in\{1,2,3\}$. Denote the second-round
coefficients by $a,b,c$.

\begin{center}
\begin{tabularx}{\linewidth}{@{}rrL@{}}
\toprule
$k$ & 1st reading & Reason separation fails in the second round \\
\midrule
1 & 1 & Compare the three states with one $1$ and the three states with one $-1$ and two $1$s. If $a,b,c$ are distinct, the former already use all three ticks; if two coincide, the same collision $s-2a=c$ occurs. \\
\addlinespace[3pt]
2 & 0 & Survivors are $(0,0,0)$, $\pm(1,-1,0)$, and $\pm(1,1,-1)$. Each pair of fault counts $2$ and $3$ must avoid $0$ and thus exhausts the remaining two ticks. \\
\addlinespace[3pt]
3 & 3 & Separating $(0,0,1)$ from $\pm(1,-1,0)+(0,0,1)$ requires $a\ne b$, exhausting all three ticks while leaving the 2-fault state $(-1,0,-1)$. \\
\bottomrule
\end{tabularx}
\end{center}

\emph{Succeeding first rounds and count of second rounds.} Up to sign and
permutation, the only remaining first round is $(1,2,3)$. At first reading $0$,
the survivors are $(0,0,0)$ and $\pm(1,1,-1)$, so $a+b-c\ne 0\pmod 3$ is
necessary and sufficient, giving $18$ choices.

At first reading $1$, the survivors are
\[
(1,0,0),\quad (-1,1,0),\quad (0,-1,1),\quad (-1,-1,-1).
\]
To separate three distinct fault counts on $3$ ticks, the middle two states must
share a reading, so $-a+b\equiv -b+c\pmod 3$, i.e.\ $a+b+c\equiv 0\pmod 3$. The
last state then reads $0$, so the first and middle must give distinct nonzero
values; thus $-a+b\equiv -a\pmod 3$, leaving only $(a,b,c)=(1,0,-1)$ and its
negation. The middle two states have different fault positions.

Multiplying by a nonzero constant modulo $7$ permutes the three pairs
$\{\pm 1\},\{\pm 2\},\{\pm 3\}$. A variable change restoring the original order
and signs maps any nonzero first reading to reading $1$. Hence there are
$3!\cdot 2^3=48$ valid first rounds, each with $18\cdot 2^6=1152$ strategies,
whose product is $55{,}296$, matching full enumeration.
\end{proof}

\subsection*{Does the order effect stop at three buttons?}

Partition $3l$ buttons into $l$ groups of three. Assign one 7-tick and one
3-tick clock to each group, read all 7-tick clocks first, and choose each
group's second round adaptively. Summing the group fault counts gives the total
using $21^l$ display combinations.

By contrast, with a predetermined press schedule---even allowing every clock to
connect to buttons across all groups and re-choosing tick counts
freely---\textbf{as long as all clocks have odd tick counts, the minimum display
count of a fixed design is $27^l$.} Indeed, $H[2]=\{0\}$ in any product of odd
cyclic groups, so Theorem~\ref{thm:8.2} forces full state distinction, achieved
by ternary readings. The ratio between the minimal fixed odd-clock display count
and our adaptive display count is $(9/7)^l$. (We have not determined the global
minimum over all adaptive designs, and the comparison is in the product of tick
counts rather than clock count or press count.)

In Theorem~\ref{thm:4.10} of Chapter~\ref{chap:4}, adaptively re-choosing the
next measurement did not reduce worst-case measurements, because each fiber was
an affine subspace (solution set of linear equations). Here, the set surviving
before the 3-tick step is cut out by a sum modulo $7$: for instance, the four
points above cannot form an affine subspace over $\mathbb{F}_3$, whose
cardinalities must be powers $3^k$. The first observation changes the geometry
of the second problem.

\section{The red-and-blue button box --- recovering a model from short records and finding a counterexample}\label{sec:8.5}

In both the withdrawals of Chapter~\ref{chap:6} and the clocks above, we knew
how outputs are computed when inputs vary. What if we are replacing a black-box
component for which only short input-output traces remain, and we want to know
which test to add next? In the next box, we recover a linear model explaining
the records and extract the first operation sequence on which that model
violates the requirement as a concrete test input for the real box.

A box has three chambers---left, middle, and right---starting each run with one
ball in the left chamber. Pressing the red button $R$ swaps left and middle;
pressing the blue button $B$ swaps middle and right. At the end, we read the
number of balls in the left chamber. Only the record generator knows this rule.
To test systematically whether a single error or specification discrepancy in
the record can be rejected by a 3-dimensional model or instead predicts an
anomaly at step $6$, we run all $63$ sequences of length at most $5$ (including
the empty sequence) and form $62$ perturbed tables by flipping $0$ and $1$ at a
single nonempty sequence.

The analyst is told only that the state is a rational vector of dimension at
most $3$, each button and the readout are linear, and the initial state is
fixed; neither conservation of balls nor nonnegativity of coordinates is
assumed. \textbf{Is there a model consistent with all records? Is there an input
where that model first returns a value other than $0$ or $1$?}

The $62$ tables split three ways: $60$ tables are incompatible with the
dimension bound, one table yields a model returning $0$ or $1$ for all lengths,
and the remaining table predicts $2$ for the first time at length $6$. Let us
first establish how far short records determine outputs on longer sequences.

\subsection*{When records up to length 5 uniquely determine a linear model}

Write $h(w)$ for the output on sequence $w$. In the original box, pressing red
then blue moves the ball from left through middle to right, so $h(RB)=0$.
Let $s_p$ be the state column after executing prefix $p$, and $\ell_v$ the linear
functional row combining suffix $v$ and the readout. Then
\[
K_{v,p}=h(pv)=\ell_v s_p.
\]
A matrix indexed by prefixes on columns and suffixes on rows is called a
\textbf{Hankel matrix}. Because it factors through the state space, every
submatrix has rank at most $3$. We call a linear model reproducing the outputs a
\textbf{linear realization}. Basis selection for linear
realizations~\cite{Quattoni17} reduces here to naming three sequences.

\begin{proposition}[Uniqueness from short records]\label{prop:8.8}
Choose three prefixes and three suffixes of length at most $2$ such that the
corresponding $3\times 3$ matrix $K$ is invertible. If a linear realization of
dimension at most $3$ agrees with all records of length at most $5$, it is
unique up to change of basis, and its output is determined on every operation
sequence.
\end{proposition}

\begin{proof}
The three states $s_p$ are linearly independent, since any dependence would
induce the same dependence among the columns of $K$ upon applying each $\ell_v$.
Hence the dimension is $3$ and these three states form a basis. For each button
$a$, the shifted matrix $K_a=(h(pav))_{v,p}$ involves words of length at most
$2+1+2=5$ and is therefore known. In this basis, the transition matrix $M_a$
satisfies
\[
K M_a = K_a,\qquad M_a = K^{-1}K_a.
\]
The initial state has coordinates $K^{-1}(h(v))_v$, and the readout row is
$(h(p))_p$. Since all transition matrices, the initial state, and the readout
are determined, outputs of arbitrary length are determined.
\end{proof}

Computing these matrices does not by itself guarantee consistency with the
remaining records; that must be checked separately. Conversely, without the
dimension bound, one can adjoin a linear component that adds $1$ solely upon
reading a chosen word of length $6$ (placing one basis vector per prefix of that
word, advancing on the matching letter, sending mismatches to $0$, and adding
the final coordinate to the output). It is the dimension bound that lets length
$\le 5$ data predict length $6$.

\subsection*{Predicting a step-6 anomaly from a single-entry perturbation}

We formed two rectangular Hankel matrices with prefix/suffix length bounds
$(2,3)$ and $(3,2)$. Taking the larger of their two ranks gave rank $4$ in $31$
tables, rank $5$ in $18$ tables, and rank $6$ in $11$ tables, so those $60$
tables have no realization. In the remaining two tables, taking prefixes
$(\epsilon,R,RB)$ and suffixes $(\epsilon,R,BR)$ (where $\epsilon$ is the empty
word) makes $K$ the identity matrix.

With initial state $(1,0,0)$, readout as the first coordinate, and state vector
$(x,y,z)$, the recovered rules are as follows.

\begin{xltabular}{\linewidth}{@{}p{0.25\linewidth}p{0.20\linewidth}p{0.22\linewidth}L@{}}
\toprule
Perturbed entry & After pressing $R$ & After pressing $B$ & Output always in $\{0,1\}$? \\
\midrule
\endhead
$RBRBR$: $1\to 0$ & $(y,x,0)$ & $(x,z,y)$ & Holds for all lengths \\
$RBBBR$: $0\to 1$ & $(y,x,z)$ & $(x,z,y+z)$ & Returns $2$ on $RBBBBR$ \\
\bottomrule
\end{xltabular}

In the first row, the set consisting of the three standard basis vectors and $0$
is closed under both operations. In the second row, pressing $R$ sets the middle
and right pair to $(1,0)$; four presses of $B$ evolve it as
\[
(1,0)\longrightarrow(0,1)\longrightarrow(1,1)
\longrightarrow(1,2)\longrightarrow(2,3),
\]
and a final $R$ puts $2$ in the left coordinate. Since all length $\le 5$
records are $0$ or $1$, length $6$ is shortest.

In ArchSig we attempted recovery from all $62$ tables, transferred the two
recovered matrix pairs to separate Laws via an auxiliary script, verified
agreement on all $63$ entries, and checked arbitrary-length behavior. Rational
rank computation and exhaustive enumeration up to length $6$ were performed
independently in Python (Sources, item~[3]). This counterexample is the output
one must predict if both the record and the dimension bound are accepted. If
testing $RBBBBR$ on the actual box does not return $2$, one can question first
the accuracy of the record, and next whether a fixed initial state and a linear
model of dimension at most $3$ explain the box. We have not identified three
physical chambers inside.

\section{How to choose the next test in Geth}\label{sec:8.6}

Return to the two withdrawal items of Chapter~\ref{chap:6}. With amounts $1,2$
Gwei, both paths increased by $2$ Gwei, leaving credit counts $(0,1)$ or $(2,0)$
on each path. What input should be run next?

Assume item order and switches stay fixed across both rounds, so credit counts
do not change with amounts. If the second-round amounts are $a,b$ Gwei, the two
candidates give $b$ and $2a$ on each path. Thus $b\ne 2a$ recovers both paths'
credit counts; if $b=2a$, the two configurations of \S\ref{sec:6.1} remain
unresolved. Requiring positive integer amounts gives a minimum additional total
of $2$ Gwei (achieved by $1,1$ Gwei); allowing $0$ as in Chapter~\ref{chap:6}
lowers this to $1$ Gwei (via $0,1$ Gwei). Neither re-test separates all
candidates on its own; it suffices once restricted to the candidates surviving
the first round.

\subsection*{How much the additional total depends on the first reading}

Take first-round amounts $a_i=2^i$ Gwei ($i=0,\ldots,n-1$), reading only the
final increments on both paths. By Proposition~\ref{prop:6.1}, determining the
edit reduces to identifying each item's credit-count pair. Unlike the clocks
above, the two paths' counts are not independent: each item has $7$ of the $9$
pairs. Using $D_z$ from Proposition~\ref{prop:8.6} with nonnegative integer
second-round amounts, we increased the additional total from $0$ upward and
recorded the first total for which $D_z$ becomes nonempty for each first reading
$z=(\Delta_G,\Delta_V)$ (Sources, item~[6]). Additional total $0$ means no
re-test is needed.

\begin{xltabular}{\linewidth}{@{}rrrrrrL@{}}
\toprule
Items & 1st increment pairs & +0 Gwei & +1 Gwei & +2 Gwei & +3 Gwei & Example 2nd round working for all readings \\
\midrule
\endhead
2 & 37 & 25 & 12 & 0 & 0 & $(0,1)$ \\
3 & 169 & 67 & 102 & 0 & 0 & $(0,1,0)$ \\
4 & 721 & 157 & 330 & 192 & 42 & $(0,2,0,1)$ \\
\bottomrule
\end{xltabular}

In all three rows, the worst-case additional total was the same whether the
second-round amounts were fixed in advance or chosen from the first reading;
what changes is whether readings needing less still spend the maximum.

To see why $4$ items can require $3$ Gwei, take first reading $(23,18)$. Five
candidates survive, all with generation counts $(1,1,1,2)$ and replay counts
\[
(0,1,0,2),\ (0,1,2,1),\ (2,0,0,2),\ (2,0,2,1),\ (2,2,1,1).
\]
Separating them with additional total $2$ would force replay readings to exhaust
$0$ through $4$: using one item gives at most $3$ values, using index~$3$
never yields $0$, and placing $1$ on any two of indices~$0,1,2$ collides
either candidates $1$ and $2$ (indices~$0,1$), candidates $2$ and $3$
(indices~$0,2$), or candidates $2$ and $5$ (indices~$1,2$). Conversely, with
$(0,2,0,1)$,
the difference $b$ of two states matching in both rounds on one path satisfies
$2b_1+b_3=0$ and $b_0+4b_2=14b_1$; since $|b_0+4b_2|\le 10$, we get $b_1=b_3=0$
and hence $b_0=b_2=0$.

\subsection*{Comparing a second block with one added observation}

Across all $64$ two-item configurations of the test Geth implementation from
Chapter~\ref{chap:7}, we paired the first-round and re-test readings for each
configuration (Sources, item~[7]). The last two columns count distinct observed
values where the corresponding decision splits.

\begin{xltabular}{\linewidth}{@{}Lrrr@{}}
\toprule
Reading added to 1st increment pair & Distinct obs. & Min.\ edit splits & Orig.\ config.\ splits \\
\midrule
\endhead
None & 37 & 12 & 19 \\
Re-run same 1, 2 Gwei & 37 & 12 & 19 \\
Increment pair for 1, 1 Gwei & 49 & 0 & 13 \\
Increment pair for 0, 1 Gwei & 49 & 0 & 13 \\
0, 1 Gwei pair only when 1st edit splits & 49 & 0 & 13 \\
1st-round generation entry increment before shared function & 64 & 0 & 0 \\
\bottomrule
\end{xltabular}

Re-testing only the $30$ configurations belonging to the $12$ split first
readings still determined every edit, without using the entry balance for either
selection or decoding. Conversely, measuring the first-round entry balance
recovered the full configuration, as predicted by Proposition~\ref{prop:6.7}.

In this comparison, candidate filtering and next-input selection ran in Python.
Separately, we passed each fixed-observation condition over all $64$ measured
configurations to ArchSig, querying credit-count pairs and original
configurations separately; both were judged always determined if and only if the
corresponding split count in the table was zero (Sources, item~[8]).

Furthermore, for each of the $12$ split first readings, we used ArchSig to
compute a decision tree choosing the minimum-additional-total re-test among
three candidates. Supplying only the count vectors consistent with the first
increment pair as answer candidates caused ArchSig to choose the $0,1$ Gwei
re-test in all $12$ cases. Because the first round alone splits, ArchSig's
overall verdict on ``whether a single answer works for all candidates before
observing'' returns a counterexample, while the decision tree in the same output
shows that adding the $0,1$ Gwei observation reaches a unique answer on every
branch. By contrast, in a control on first reading $(1,2)$ supplying all $3^4$
four-tuples directly as answer candidates, the search hit its complexity limit
and remained undecided.

For $16$ items, how should the second round be chosen? Measure either the
even-indexed items or the odd-indexed items with ternary amounts and set the
other half to $0$. For example, recovering the odd-indexed counts and
subtracting their contribution from the first increment leaves amounts
$1,4,16,\ldots$, whose base-4 digits give the even-indexed counts; starting with
even indices works identically after dividing the remainder by $2$. Thus for
general $n$, choosing the smaller half needs at most $(3^{\lfloor n/2\rfloor}-1)/2$
Gwei.

In our experiment, for both the even and odd subsets we dropped items from the
largest index downward whenever the surviving first-round candidates stayed
separated, re-assigned ternary amounts to the remaining items, and took the
smaller additional total. Among the $72$ configurations of the 16-item
experiment in Chapter~\ref{chap:7}, $8$ needed no re-test, $4$ added $364$ Gwei,
$27$ added $1{,}093$ Gwei, and $33$ added $3{,}280$ Gwei (values for this
chosen heuristic; exact minimum search was limited to $n\le 4$ above).

Across all $136$ configurations combining $2$ and $16$ items (including $6$
needing no change), the minimum edits obtained from increment pairs matched
direct flip-count comparison against the two valid schemes once configurations
were disclosed. Applying the prescribed edits and testing with ternary amounts
gave the expected increments on both paths in all $136$ configurations. In a
separate calculation also using the entry balance, the first round alone
recovered all $136$ configurations.

\subsection*{Finding differences between two versions from short records}

The method from the button box also applies to withdrawals. Starting from a
balance of $7$ wei, each block contains either a transaction receiving $5$ wei
or a withdrawal of $42$ Gwei. Across all $15$ sequences of length at most $3$
(including the empty sequence), we measured the final generation-path balance
for three versions: no-credit, C, and GV (Sources, item~[8]). Setting the linear
dimension bound to $2$, we compared the models recovered by ArchSig. The
shortest input separating no-credit from C was a single withdrawal, with
measured values $7$ and $42{,}000{,}000{,}007$ wei; C and GV yielded isomorphic
minimal linear realizations.

Since the single-withdrawal result was already in the record, we separately
tested all $16$ held-out sequences of length $4$. Applying the recovered
matrices for no-credit and C in Python (and using C's matrices to predict GV),
all $48$ predictions across the three versions matched Geth's measured values.
For these inputs, constant increments are representable in two coordinates
(balance and the constant $1$); there is no reason to impose the same dimension
bound on Geth as a whole.

When the goal of test design (02) and verification (03) is restricted to minimum
edits, we did not need to ask which valid scheme was adopted. Once edits are
divided among developers and staged migration under specification change (04)
begins, however, a new question arises: whether choices left open on one side
are compatible with choices on the other. Chapter~\ref{chap:9} examines the
geometry linking design agreement, local repair, global composition, and
migration when the same family of realizations is constrained from multiple
parts.

\subsection*{Sources and reproduction materials}

\begin{itemize}
\item[{[1]}] Mandereau et al.~\cite[proof of Theorem~2.10 and Definition~3.5]{Mandereau11}; Jedrzejewski and Johnson~\cite[p.~5]{Jedrzejewski13}. Starting from known beat sets, we varied the position of the added three-point observation.
\item[{[2]}] Comparison for Table~\ref{tab:8.2} (\texttt{compare\_fibers.py}), 16-slot enumeration and observation checks (\texttt{related-work/\allowbreak{}rhythm.py}), and per-distance counts (\texttt{related-work/\allowbreak{}rhythm.csv}).
\item[{[3]}] Input generation and independent calculations for cards, clocks, and the box (\texttt{applications/\allowbreak{}replay/\allowbreak{}observations.py}), all states of two clocks (\texttt{applications/\allowbreak{}data/\allowbreak{}clock.csv}), and reproduction steps (\texttt{applications/\allowbreak{}replay/\allowbreak{}README.md}). Part~III propositions are proved on paper, with finite-case computations distinguished in \texttt{claims.md} (Part~III evidence).
\item[{[4]}] Aldridge, Johnson, and Scarlett~\cite[\S1.5]{Aldridge19}; Quattoni, Carreras, and Gall{\'e}~\cite{Quattoni17} (complete bases and Hankel matrices).
\item[{[5]}] Independent verification of minimal clock designs and order (\texttt{applications/\allowbreak{}replay/\allowbreak{}bridges.py}); minimal tick counts and first-round classification follow the paper proofs of Theorem~\ref{thm:8.3}, Corollary~\ref{cor:8.4}, and Theorem~\ref{thm:8.7}.
\item[{[6]}] Independent verification for multiple clocks and second-round withdrawal amounts (\texttt{applications/\allowbreak{}replay/\allowbreak{}designs.py}; run \texttt{python3 -B applications/\allowbreak{}replay/\allowbreak{}designs.py} from the paper directory). For $1$--$4$ buttons and each $r$, we enumerated products of cyclic groups of order at most the Theorem~\ref{thm:8.5} bound (in invariant-factor form), searching $146$ conditions up to press-count signs and permutations; all $91{,}417$ designs determining fault positions achieved the bound and satisfied the basis and quotient conditions. For withdrawals, all $7^n$ count-pair sequences were checked up to the additional-total bound.
\item[{[7]}] Test selection and re-execution (\texttt{geth/\allowbreak{}probes/\allowbreak{}adaptive.py}), readings (\texttt{geth/\allowbreak{}probes/\allowbreak{}data/\allowbreak{}observed.csv}), verdicts and additional amounts (\texttt{geth/\allowbreak{}probes/\allowbreak{}data/\allowbreak{}predictions.csv}), and instructions (\texttt{geth/\allowbreak{}probes/\allowbreak{}README.md}).
\item[{[8]}] Clock second rounds (\texttt{geth/\allowbreak{}fibers/\allowbreak{}data/\allowbreak{}clocks.csv}), sufficiency checks on measured values (\texttt{geth/\allowbreak{}fibers/\allowbreak{}data/\allowbreak{}placements.csv}), decision-tree selection (\texttt{geth/\allowbreak{}fibers/\allowbreak{}data/\allowbreak{}amounts.csv}), traces and balances (\texttt{geth/\allowbreak{}fibers/\allowbreak{}data/\allowbreak{}traces.csv}), 4-step predictions (\texttt{geth/\allowbreak{}fibers/\allowbreak{}data/\allowbreak{}predictions.csv}) and measurements (\texttt{geth/\allowbreak{}fibers/\allowbreak{}data/\allowbreak{}holdout.csv}), and model comparison instructions (\texttt{geth/\allowbreak{}fibers/\allowbreak{}README.md}).
\end{itemize}

%% file: figures/card-questions.tex
% Locating one wrong answer among eight pairwise comparisons.
% Redrawn in TikZ from ../../figures/card-questions.svg.
\begin{tikzpicture}[
    x=1mm, y=1mm,
    card/.style={circle, fill=teal!65!black, minimum size=6.2mm, inner sep=0pt, font=\small\bfseries, text=white},
    edge/.style={thick, draw=cyan!35!black},
    wrong/.style={line width=2pt, dashed, draw=red!65!black},
    title/.style={font=\small\bfseries, text=black!85},
    odd/.style={font=\small\bfseries, text=black!85},
    caplbl/.style={font=\small, text=black!80}
  ]
  % Left: Wrong answer on AB
  \begin{scope}
    \node[title] at (32,50) {Wrong answer on $AB$};
    \coordinate (A) at (15,43);
    \coordinate (B) at (49,43);
    \coordinate (C) at (49,9);
    \coordinate (D) at (15,9);
    \coordinate (O) at (32,26);

    \fill[orange!18] (A) -- (B) -- (O) -- cycle;
    \draw[edge] (A) -- (B) -- (C) -- (D) -- cycle (A) -- (C) (B) -- (D);
    \draw[wrong] (A) -- (B);

    \node[card] at (A) {$A$};
    \node[card] at (B) {$B$};
    \node[card] at (C) {$C$};
    \node[card] at (D) {$D$};
    \node[card] at (O) {$O$};

    \node[odd] at (32,35.5) {odd};
    \node[caplbl] at (32,0) {One triangle changes parity};
  \end{scope}

  % Right: Wrong answer on AO
  \begin{scope}[xshift=74mm]
    \node[title] at (32,50) {Wrong answer on $AO$};
    \coordinate (A) at (15,43);
    \coordinate (B) at (49,43);
    \coordinate (C) at (49,9);
    \coordinate (D) at (15,9);
    \coordinate (O) at (32,26);

    \fill[orange!18] (A) -- (B) -- (O) -- (D) -- cycle;
    \draw[edge] (A) -- (B) -- (C) -- (D) -- cycle (A) -- (C) (B) -- (D);
    \draw[wrong] (A) -- (O);

    \node[card] at (A) {$A$};
    \node[card] at (B) {$B$};
    \node[card] at (C) {$C$};
    \node[card] at (D) {$D$};
    \node[card] at (O) {$O$};

    \node[odd] at (32,35.5)   {odd};
    \node[odd] at (22,26)     {odd};
    \node[caplbl] at (32,0) {Two triangles change parity};
  \end{scope}
\end{tikzpicture}

%% file: 09-repair.tex
\chapter{Geometry of Repair and Composition}\label{chap:9}

\section*{Overview of the Chapter}

Chapter~\ref{chap:8} examined when required decisions can be extracted from test
design and observation (02). This chapter shifts perspective to design agreement
(01), repair (03), and staged migration under specification change (04),
extending the division-of-labor problem from Chapter~\ref{chap:5} to
cross-domain models. When two developers split the repair of withdrawal
processing, even if each matches the balance on their own path, their
implementations cannot be integrated unless they agree on whether the shared
function credits the withdrawal. Here we study how to extract the values
requiring cross-team agreement from the constraints. In a model reading color
differences along cube edges, we show that both the single-step repair scopes
(one corner or seven corners) and the simultaneous change width needed to
migrate silently from all-white to all-black (flipping all eight corners at
once) arise from the same connected components. We next derive the signaling
condition when two parties choose based on separate inputs, and in a ring of
audio sources we show that a single cross-team relation simultaneously yields
three answers: global consistency requires one comparison, a broken order is
repaired by adjusting one output, and migrating between valid orders requires
moving two outputs at once.

Finally, we return to Geth's withdrawal processing, confirm the condition for
checking shared-function coefficients, and show that even when migration between
valid versions is known to be feasible, prescribing a concrete migration
procedure requires distinguishing which scheme is currently deployed---a
difference measurable at the entry balance of the shared function.

\section{Three shadows --- if every pair agrees, do all three agree?}\label{sec:9.1}

In Chapter~\ref{chap:5} we saw cases where each developer produces a valid local
repair that nevertheless fails to integrate globally. Here we examine the naive
assumption that pairwise local consistency implies global consistency, starting
with the simplest setting that exhibits the obstruction: three shadows
(photographs).

Divide a transparent box into $2\times 2\times 2$ cells, each holding at most
one ball. Suppose you are handed photographs from three orthogonal directions
and asked to place balls to reproduce all three photographs, where each pixel
records the sum of the two cells along the line of sight. You are told that any
two photographs admit a unique placement. May you promise completion before
seeing the third photograph?

Index cells by $x,y,z\in\{0,1\}$ and occupancy by $u_{xyz}\in\{0,1\}$. For
example, the $xy$ photograph is $P_{xy}(u)_{ij}=\sum_z u_{ijz}$. Compare the
top-left pixel across the three photographs:

\begin{xltabular}{\linewidth}{@{}p{0.18\linewidth}p{0.25\linewidth}L@{}}
\toprule
Photograph & Fixed coordinates & Two cells summed \\
\midrule
\endhead
$xy$ & $x=y=0$ & $000$ and $001$ \\
$yz$ & $y=z=0$ & $000$ and $100$ \\
$xz$ & $x=z=0$ & $000$ and $010$ \\
\bottomrule
\end{xltabular}

Cell $000$ appears in all three photographs, but paired with a different cell in
each. Consider the following order, with both rows and columns indexed $0,1$:
\[
P_{xy}=P_{yz}=
\begin{pmatrix}1&0\\0&1\end{pmatrix},
\qquad
P_{xz}=\begin{pmatrix}0&1\\1&0\end{pmatrix}.
\]
In $P_{xy}$, pixels with $x\ne y$ are $0$; since occupancy is nonnegative, all
balls must lie in cells with $x=y$. Similarly, $P_{yz}$ forces $y=z$. The unique
placement matching both is one ball at $000$ and one at $111$. Yet $P_{xz}$
demands $x\ne z$, and since each photograph requires two balls, the empty box is
not a solution either.

\begin{xltabular}{\linewidth}{@{}p{0.20\linewidth}p{0.24\linewidth}L@{}}
\toprule
Photographs used & Unique placement & Diagonal seen in remaining photograph \\
\midrule
\endhead
$xy, yz$ & $000, 111$ & $xz$ has main diagonal (top-left to bottom-right) \\
$xy, xz$ & $001, 110$ & $yz$ has anti-diagonal (top-right to bottom-left) \\
$yz, xz$ & $011, 100$ & $xy$ has anti-diagonal (top-right to bottom-left) \\
\bottomrule
\end{xltabular}

In every pair, the remaining photograph disagrees with the order. If an allowed
edit swaps the two diagonals of one photograph, any single photograph can be
repaired.

Notice the distinction between pairwise solvability and
Proposition~\ref{prop:1.5} of Chapter~\ref{chap:1} (local models glue globally
when they agree strictly on overlaps). The top two rows of the table agree on
the $xy$ photograph, yet both determine all eight cells and already disagree on
cell $000$. Sharing only photographs erases the distinction between variables
that must actually take the same value---an instance of
Proposition~\ref{prop:5.1} where agreement on published values fails to imply
the required agreement. In \S\ref{sec:9.6}, allowing negative numbers in cells
makes all three equations simultaneously solvable: both which values are shared
and which values are permitted matter.

\subsection*{Two placements remaining when all three photographs are all-ones}

Now set every pixel of all three photographs to $1$. Along every line of sight,
exactly one of the two cells is occupied. Viewing the eight cells as the eight
vertices of a cube, occupancy flips across every edge. Fixing $000$ determines
all remaining cells by the parity of the coordinate sum: there are two solutions
(filling even-parity vertices or odd-parity vertices), separated by observing
one corner.

We gave ArchSig the binary cell constraints and pixel sums. Across ten
conditions---all three photographs, the three pairs, three single-photograph
repairs, all-ones, and all-ones with one corner fixed to $0$ or $1$---the
returned solution sets matched exhaustive filtering of all $256$ placements
(Sources, item~[1]).

\section{The bell cube --- minimal flip scopes to silence the bells}\label{sec:9.2}

In the box of \S\ref{sec:9.1}, color occupied cells black and empty cells white.
When all three photographs are all-ones, every cube edge has endpoints of
different colors. Now switch from nonnegative sums to modulo-2 agreement along
edges (whether endpoints share a color) and study minimal repair scopes when
some corners are frozen. Keeping only the parity of the sum at each edge, a bell
rings when endpoints differ in color and stays silent when they match; all-white
and all-black edges become indistinguishable.

Suppose only the three bells meeting one corner are ringing. We want to silence
all bells without seeing the colors. Flipping that corner clearly works, but if
that corner lies inside a sealed housing and cannot be touched, what other
repairs remain?

\subsection*{The same linear map governs both observation and editing}

Work on a finite undirected graph $G$ with vertex set $V_G$ and edge set $E_G$.
Represent colors by $x\in\mathbb{F}_2^{V_G}$ and define the linear map reading
edge differences by
\[
\partial:\mathbb{F}_2^{V_G}\longrightarrow \mathbb{F}_2^{E_G},\qquad
(\partial x)_{ij}=x_i+x_j.
\]
The bell record is $b=\partial x$. Adding a flip vector $u$ ($1$ at flipped
vertices) changes the record to $b+\partial u$, so silencing all bells requires
\[
\partial u = b.
\]
The equation for recovering the original coloring and the equation for finding
a valid edit coincide, because the observation is linear, the target is $0$,
and every element is its own additive inverse (flipping twice returns to the
original state, so $+u$ and $-u$ agree). Every coloring producing the same $b$
has the exact same set of valid edits, so taking the intersection in
Proposition~\ref{prop:1.15} loses no options.

\begin{proposition}[All repairs obtained from a bell record]\label{prop:9.1}
A coloring realizing a bell record $b$ exists if and only if the sum of $b$
around every cycle (closed path with no repeated vertices except the start and
end) is $0$. When one
exists, fixing any solution $u_0$, all repairs are obtained by adding to $u_0$ a
vector that is constant on each connected component.
\end{proposition}

\begin{proof}
Summing along a cycle cancels every vertex color twice. Conversely, pick a
starting vertex in each component, set its color to $0$, and sum $b$ along a
path to any target vertex. Going out along one path and returning along another
forms a closed walk (allowing repeated vertices and edges), in which backtracks
cancel and the remainder decomposes into cycles; hence the sum is independent of
the path and satisfies the edge differences. The difference of any two solutions
is constant across every edge, hence constant on each connected component.
\end{proof}

When $b$ comes from an actual coloring, the cycle condition holds automatically.
When answers can contain errors (as in the five cards of Chapter~\ref{chap:8}),
this cycle condition itself serves as the check.

\subsection*{Recovering Ariadne's two scopes}

Let $M\subseteq V_G$ be the permitted flip scope, imposing $u_i=0$ outside $M$.
In Theorem~\ref{thm:4.7} of Chapter~\ref{chap:4}, taking the columns of
$\partial$ as the effects of flipping each vertex extracts from sums of edge
equations the defects that cannot be removed without permitting at least one
vertex.

Let $o$ be the corner where the three ringing edges meet. Summing the repair
equations along any path from $o$ to another corner $j$ cancels intermediate
variables twice, yielding
\[
u_o + u_j = 1.
\]
Thus $o$ and $j$ cannot both be frozen: every one of the seven pairs $\{o,j\}$
must contain at least one permitted vertex. Conversely, satisfying this forces
either permitting $o$ or permitting all corners other than $o$, and both scopes
indeed repair the bells. By Proposition~\ref{prop:9.1}, on the connected cube
these two solutions are exhaustive.

\begin{xltabular}{\linewidth}{@{}Lp{0.34\linewidth}r@{}}
\toprule
Change condition & Inclusion-minimal permitted scopes & Minimum flips \\
\midrule
\endhead
All corners selectable & $\{o\}$ and $V_G\setminus\{o\}$ & 1 \\
$o$ frozen & $V_G\setminus\{o\}$ & 7 \\
\bottomrule
\end{xltabular}

We gave ArchSig initial flip bits $0$ and the bell readings without passing the
colors, eliminating post-change bell values along the three directions to check
Ariadne's seven pairs and two scopes (Sources, item~[1]). Had we saved only the
minimum-cardinality 1-corner repair, freezing $o$ would have forced a fresh
search for the 7-corner repair---for the same reason Chapter~\ref{chap:4} could
still return GV after freezing C.

\section{Migrating silently --- simultaneous flip width from all-white to all-black}\label{sec:9.3}

The two repairs above end at all-white and all-black. Rather than a single
repair, we now impose the intermediate-version requirement that all constraints
hold at the end of every step, and investigate how to migrate from one valid
design to another (checking consistency at step endpoints only, without modeling
mid-switch coexistence or zero-downtime deployment). Can we break the work into
smaller steps without ringing any bell along the way?

At each step, a set of vertices is flipped simultaneously, and constraints are
checked upon completion of the step. Fix the edges to keep silent as
$E_0\subseteq E_G$, and let $\partial_0$ be $\partial$ restricted to $E_0$.
Starting from a silent state, the condition for the next flip is
$\partial_0 u=0$. The kernel that gave differences between solutions in
\S\ref{sec:9.2} (componentwise constant vectors) now becomes the entire set of
permitted single-step operations.

\begin{proposition}[Simultaneous changes required for migration]\label{prop:9.2}
To migrate between two colorings silent on $E_0$ while remaining silent at every
step, the minimum possible value of the maximum number of vertices flipped in a
single step equals the maximum vertex count among connected components of
$(V_G,E_0)$ on which the two colorings differ (and $0$ if the colorings are
identical).
\end{proposition}

\begin{proof}
Setting $b=0$ in Proposition~\ref{prop:9.1} shows that each step flips a union
of connected components. Every component whose color changes must be flipped as
a whole at least once; conversely, flipping those components one by one
succeeds.
\end{proof}

When $k$ edge directions of the cube are kept silent, vertices reachable by
varying only those $k$ coordinates form a component of size $2^k$:

\begin{xltabular}{\linewidth}{@{}rp{0.32\linewidth}L@{}}
\toprule
Silent directions & Minimal step containing one corner & Migration from all-white to all-black \\
\midrule
\endhead
1 & Two endpoints of one edge & Flip four parallel edges sequentially \\
2 & Four corners of one face & Flip two opposite faces sequentially \\
3 & All eight corners & Flip all eight corners simultaneously \\
\bottomrule
\end{xltabular}

We used ArchSig to compute minimal single-step scopes containing a specified
corner, and Python to verify agreement with all valid flip sets and intermediate
states (Sources, item~[1]). With all three directions kept silent, a system
where silencing a fault took one corner still requires flipping all eight
corners to move between two valid states. Repair cancels a defect $b$; migration
preserves $0$. Changing only the right-hand side changes what ``minimal change''
means.

\subsection*{Observations deciding reachability to a specified target under linear constraints}

How much of the per-scope calculation from Chapter~\ref{chap:4} can be reused
for migration? For bells, finding connected components sufficed. For general
linear equations, merely counting how many sites differ between two solutions
overestimates the required width: differences expressible as sums of smaller
valid steps must be factored out first.

For a system partitioned into modules $\mathcal{E}$ with configuration space
$V$, restricting each deployment to touch at most $w$ modules yields the space
$K_w$ of reachable differences defined below. Over a field $k$, decompose a
finite-dimensional vector space $V=\bigoplus_{e\in\mathcal{E}} V_e$ over a
finite index set $\mathcal{E}$ (allowing multiple variables per site). Fix a
linear map $A:V\to W$ and a nonempty solution set $X=\{x:Ax=b\}$. As long as
each step ends in $X$, variables at the modified sites may take arbitrary
values. Write $V_M$ for the subspace vanishing outside $M$, and set
\[
K=\ker A,\qquad K_M=K\cap V_M,\qquad
K_w=\sum_{\#M\le w} K_M.
\]
Here $w$ is the per-step change width, $K_M$ gives single-step differences, and
$K_w$ gives differences reachable across multiple steps with varying scopes.

\begin{theorem}[Migration and required observations]\label{thm:9.3}
Let $x,y\in X$, with at most $w$ sites changed per step.
\begin{enumerate}
\item Moving from $x$ to $y$ is possible if and only if $y-x\in K_w$. Fixing a
  base solution $x_0$, the set of mutually reachable equivalence classes
  (islands) of solutions is in bijection with $K/K_w$.
\item Suppose the current solution $x$ is read via a linear observation $O$, and
  we wish to decide whether $x$ can migrate to an arbitrary target $y$ specified
  afterward. This is possible if and only if $K\cap\ker O\subseteq K_w$. If one
  arbitrary linear functional may be measured per round, the worst-case minimum
  number of measurements is $\dim K-\dim K_w$, even when measurements are chosen
  adaptively.
\item To construct this minimum set of measurements, take a basis of linear
  functionals on $K$ vanishing on $K_w$ and extend them to $V$. Any discrepancy
  between $x$ and $y$ on one of these functionals witnesses infeasibility.
\end{enumerate}
\end{theorem}

\begin{proof}
Each step's difference lies in some $K_M$ with $\#M\le w$, so summing gives
$y-x\in K_w$; conversely, decomposing $y-x$ into such terms and adding them one
by one keeps every intermediate state in $X$. Sending $x$ to the coset of
$x-x_0$ proves~(1).

If two solutions with the same observation cannot reach each other, choosing one
as the target splits the verdict; conversely, if they can reach each other,
reachability agrees for every target. Since differences of indistinguishable
solutions form $K\cap\ker O$, the condition in~(2) follows.

Extending a basis of $K_w$ to a basis of $K$ and reading the coordinates of the
added basis vectors (extended by zero to a complement in $V$) decides
reachability for all targets. Conversely, fix a target $y$, run an adaptive
procedure on $x=y$, and collect the linear functionals it measures. Perturbing
$x$ in their common kernel keeps all answers identical, so this common kernel
inside $K$ must lie in $K_w$, forcing at least $\dim K-\dim K_w$ measurements.
\end{proof}

\subsection*{Which operations must be saved?}

Theorem~\ref{thm:4.7} finds all inclusion-minimal scopes that cancel a given
defect. Setting the right-hand side to $0$ alone would allow the empty scope. We
add one requirement: \textbf{preserve $0$ while forcing a chosen site to move.}

When each site holds one variable, the following procedure spans $K_w$:
\begin{enumerate}
\item For each site $e\in\mathcal{E}$, fix $u_e=1$. Writing $A_e$ for column $e$
  of $A$, the remaining sites must satisfy $\sum_{j\ne e}A_j u_j=-A_e$.
\item Apply Theorem~\ref{thm:4.7} to find all inclusion-minimal scopes for this
  right-hand side, save one solution per scope, and restore $u_e=1$.
\item Retain only those operations whose support (including $e$) has size at
  most $w$.
\end{enumerate}
Indeed, for any nonzero $v\in K_M$ with support $S=\{j\in\mathcal{E}\mid v_j\ne 0\}\subseteq M$
and any $e\in S$, $(v_j/v_e)_{j\ne e}$ solves the equation for $e$, so $S\setminus\{e\}$
contains some minimal scope $T$. The saved operation $u$ for $T$ has support in
$T\cup\{e\}\subseteq S$, so $v-v_e u$ vanishes at $e$ and introduces no new
nonzero entries, strictly shrinking the support. Induction decomposes $v$ as a
linear combination of saved operations. Saving one solution per scope worked
precisely because we saved \textbf{all inclusion-minimal scopes}; keeping only
minimum-cost scopes breaks this argument.

\subsection*{Being repairable, being reachable, and knowing the procedure}

For example, take four switches over $\mathbb{F}_2$ keeping the sums of the
first two and last two equal to $0$. The solutions are $0000, 1100, 0011, 1111$:
$0000$ and $1111$ differ in four sites yet connect in two width-2 steps. What if
we drop the grouping and keep only the total sum equal to $0$?

\begin{xltabular}{\linewidth}{@{}Lrrr@{}}
\toprule
Preserved condition & Solutions & Nonzero width-$\le 2$ ops & Width-2 equivalence classes \\
\midrule
\endhead
All three adjacent pairs equal & 2 & 0 & 2 \\
First pair equal, last pair equal & 4 & 2 & 1 \\
Total sum is $0$ & 8 & 6 & 1 \\
\bottomrule
\end{xltabular}

In the last row, any pair of sites may be flipped simultaneously. Fixing any
site to move offers three equal-cost partners; saving only the paired operations
$\{1,2\}$ and $\{3,4\}$ misses the path from $0000$ to $1010$, which simply flips
sites $1$ and $3$.

In the last two rows, every solution reaches every other, so deciding
reachability needs no observation. Yet prescribing a fixed flip sequence to
reach a target without re-reading mid-way still requires knowing the starting
point (3 bits in the last row), because applying the same flips preserves the
difference of two starting points. The same split between feasibility and
correction from Theorem~\ref{thm:4.10} carries over from single repairs to full
migration sequences.

This linear theory assumes each step can be applied regardless of the current
solution. Restricting variables to $\{0,1\}$ under rational addition breaks that
assumption: $x_1+x_2+2x_3=2$ has only binary solutions $110$ and $001$. Over
$\mathbb{Q}$, $(-1,-1,1)=(-1,1,0)+(0,-2,1)$, whose first step exits to $020$, so
binary migration requires changing all three sites at once. When returning to
binary withdrawal placements, we must re-check which arithmetic governs the
moves.

\section{Two flag-wavers --- signals for matching colors across all questions without consulting}\label{sec:9.4}

In Chapter~\ref{chap:5}, the generation and replay teams brought their proposals
together to check agreement on the shared function. What if two services must
respond using only their local inputs, unable to consult before responding? Even
when a consistent response exists for every input pair, separate response rules
need not exist. Using two flag-wavers, we ask what information given to one side
suffices for a globally consistent rule.

On a $5\times 5$ board (rows and columns indexed $0$ to $4$), a moderator tells
row $i$ only to $A$ and column $j$ only to $B$. $A$ must raise an even number of
black flags in row $i$, and $B$ an odd number of black flags in column $j$ (the
rest white); they win if the colors match at the intersection $(i,j)$. They may
agree on deterministic response tables beforehand, with no communication after
receiving $(i,j)$. This examines the parity magic-square game~\cite{Cleve04}
restricted to deterministic responses plus an extra signal from the moderator.

\subsection*{No universal response table exists without a signal}

If every intersection is set to white, $A$ can raise all white flags, and $B$
could raise a single black flag outside $(i,j)$ if $B$ knew $i$. The obstruction
is how $B$ can choose ``outside $(i,j)$.''

Without any signal, stacking $A$'s row responses and $B$'s column responses into
$5\times 5$ grids must produce identical grids if every query succeeds. Yet the
total number of black flags is even summed by rows and odd summed by columns, so
at least one query fails. Conversely, if $B$ always places one black flag in row
$0$ and $A$ places black flags in row $0$ at columns $1$--$4$ only, only
$(0,0)$ fails, achieving the upper bound of $24$ out of $25$:

\begin{xltabular}{\linewidth}{@{}Lrrrrr@{}}
\toprule
No signal (row 0; black = 1, white = 0; rows 1--4 all 0) & Col 0 & Col 1 & Col 2 & Col 3 & Col 4 \\
\midrule
\endhead
Row 0 of $A$ & 0 & 1 & 1 & 1 & 1 \\
Row 0 of each column of $B$ & 1 & 1 & 1 & 1 & 1 \\
\bottomrule
\end{xltabular}

Now let the moderator tell $B$, solely in column $0$, whether $i=0$. If $i=0$,
$B$ moves the black flag to row $1$; otherwise $B$ keeps it in row $0$. Every
column of $B$ keeps one black flag, and every intersection matches $A$.

\subsection*{Does every column need a signal?}

Let the moderator send a value $s(i,j)$ only to $B$, who chooses a column
response based on $(j,s(i,j))$. How small a distinction breaks the contradiction?

\begin{proposition}[One-sided signal]\label{prop:9.4}
On the $5\times 5$ board above, a deterministic strategy winning every query
exists if and only if in at least one column $j_*$, the signal $s(i,j_*)$ is not
constant in $i$.
\end{proposition}

\begin{proof}
If $s(i,j)$ never depends on $i$, then $B$'s response depends only on $j$,
reproducing the parity contradiction.

Conversely, suppose column $j_*$ is partitioned into at least two nonempty
groups of rows by the signal. In the other four columns, $B$ places a single
black flag in row $0$, and $A$ places black flags at those exact four cells of
row $0$ and white everywhere else. In column $j_*$, upon receiving the signal,
$B$ knows $i$ lies in a proper subset of the five rows, picks a row
\emph{outside} that candidate subset, and places a single black flag there. The
intersection $(i,j_*)$ is then guaranteed white, matching $A$'s all-white column
$j_*$.
\end{proof}

For example, light a lamp whenever $(i-j)\bmod 5\in\{0,1\}$. In every column,
lamp-on leaves two candidate rows and lamp-off leaves three, so $B$ never knows
$i$; under uniform independent queries, the lamp lights with probability $2/5$
in every row and every column. Yet pairing the lamp with $j$ always lets $B$
avoid $(i,j)$.

In ArchSig we created five binary variables per row of $A$ and per pair
$(j,\text{signal})$ of $B$, sharing variables across queries with the same
information, and imposed parity and intersection agreement over $\mathbb{F}_2$.
Across four conditions---no signal, flagging $(0,0)$, the lamp above, and a lamp
depending only on $j$---ArchSig returned unsatisfiable, satisfiable,
satisfiable, and unsatisfiable respectively (Sources, item~[1]). As in
Proposition~\ref{prop:8.6}, which inputs share a choice determines feasibility.
In distributed services, this shows that independent responses can stay
consistent by passing a minimal signal (such as a 1-bit header) without sharing
the full request identifier.

\section{A ring of audio sources --- how many tracks can be specified independently?}\label{sec:9.5}

So far, shared corners or intersections were visible directly in the problem
statement. Now we drop the assumption that shared quantities are explicit,
extracting hidden shared quantities from coupled linear equations.

Arrange four audio sources $A,B,C,D$ in a ring, with four mixers summing
adjacent sources. We want the first three mixers to output bell, bass, and flute
tracks individually. Can the fourth mixer be silenced? Conversely, can it output
percussion alone?

Assume all sources are synchronized, adding rational sample values at each
instant with no delay or clipping. At a fixed instant, write source values
$A,B,C,D$ and outputs $X,Y,Z,W$:
\[
A+B=X,\qquad B+C=Y,\qquad C+D=Z,\qquad D+A=W.
\]
Subtracting the first two equations gives $A-C=X-Y$; the last two also give
$A-C=W-Z$. Hence every choice of sources satisfies
\[
W = X - Y + Z.
\]
Conversely, choosing $A$ freely and solving for $B,C,D$ in turn realizes every
output satisfying this relation. Only three tracks can be specified
independently, and the fourth is silent if and only if $Y=X+Z$ at every instant.

\begin{figure}[tbp]
\centering
\input{figures/05-mixers}
\caption{Two paths around the four-source ring. The two pairs of mixers
constrain the same difference $A-C$. Flipping the sign of the last input changes
the second constraint to the sum $A+C$.}
\label{fig:9.1}
\end{figure}
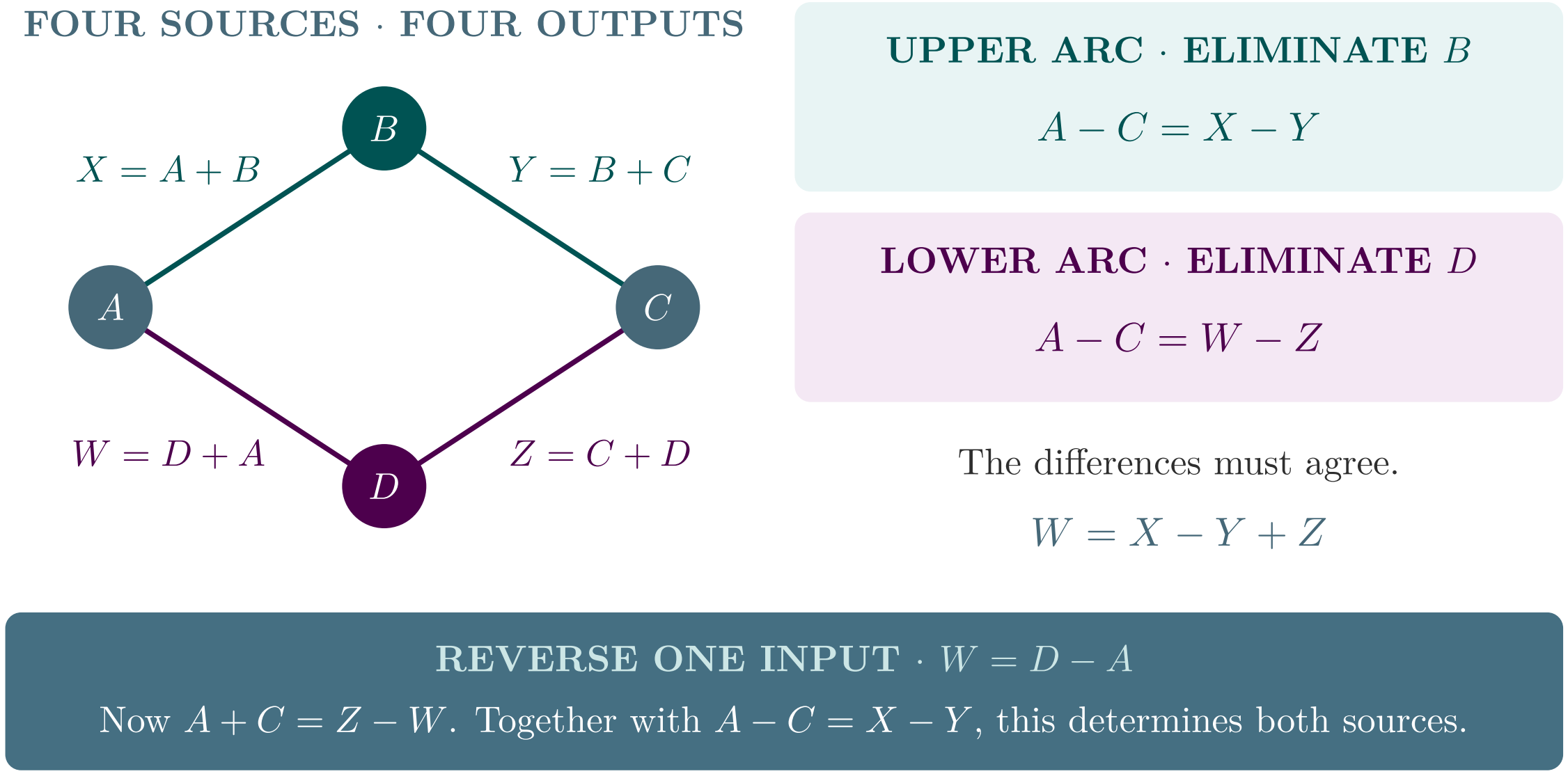

Figure~\ref{fig:9.1} compares the two paths connecting $A$ and $C$: both
constrain the same difference, blocking independent choice of the fourth track.

Now change only the last mixer to $D-A=W$. The second arc gives $A+C=Z-W$. From
the difference and sum we solve for $A$ and $C$---for instance,
$2A=X-Y+Z-W$---so all four tracks including percussion can be specified
independently. Here we used division by $2$; over $\mathbb{F}_2$ (as in the flag
problem), changing the sign leaves the equation unchanged.

\subsection*{Varying source count and signs simultaneously}

\begin{proposition}[Degrees of freedom of ring outputs]\label{prop:9.5}
Over $\mathbb{Q}$, for $n\ge 3$ sources $a_i$ and fixed signs
$s_i\in\{1,-1\}$, define cyclically $y_i=a_i+s_i a_{i+1}$. The maximum number of
independently specifiable outputs is $n-1$ if $\prod_i(-s_i)=1$, and $n$
otherwise.
\end{proposition}

\begin{proof}
Eliminating cyclically via $a_{i+1}=s_i(y_i-a_i)$ around the ring yields
$a_1$ multiplied by $\prod_i(-s_i)$ plus a linear combination of all $y_i$ with
coefficients $\pm 1$. If the product is $1$, $a_1$ cancels, leaving one linear
relation among the outputs in which each $y_i$ has nonzero coefficient; if the
product is $-1$, $a_1$ is uniquely determined from any outputs.
\end{proof}

For $n=3$ and $n=4$ across all $8+16$ sign patterns, we tested specifying each
single output to $1$ and all others to $0$ (which always violates the linear
relation when present). Half the sign patterns succeed for each $n$, predicting
$3\cdot 4+4\cdot 8=44$ successes; ArchSig found rational solutions in exactly
$44$ of the $88$ queries (Sources, item~[1]).

For three all-plus sources and four sources with a minus at the last mixer, we
synthesized tracks using the solved weights on even integer samples (avoiding
rounding halves). Across seven 3-second tracks at 24~kHz, all $504{,}000$
samples matched their targets; the audio demonstration
(\texttt{applications/\allowbreak{}data/\allowbreak{}demo4.wav}) plays the first three tracks followed by
the fourth mixer under addition (mixing all three) and under subtraction
(percussion alone). This verifies digital signal arithmetic, not acoustic
cancellation in air.

\subsection*{Can orders repairable over rationals also be repaired over integers?}

Let us test changing the coefficient ring (Chapter~\ref{chap:1}) on the same
wiring. In the four-source ring with a final subtraction, restrict both sources
and outputs to integers. From $2A=X-Y+Z-W$, the right-hand side must be even,
which is also sufficient since integer $A$ determines integer $B,C,D$ by
subtraction. (Our seven-track test satisfied this by using even samples; all-odd
outputs also work for four sources.)

\begin{proposition}[Residues obstructing integer repair]\label{prop:9.6}
Let $B_M$ be an integer matrix collecting the permitted edit columns, and let
$o$ be an integer requirement vector. Perform invertible integer row and column
operations to obtain the \textbf{Smith normal form}
\[
P B_M Q = \mathrm{diag}(d_1,\ldots,d_\ell,0,\ldots),
\qquad d_i>0,\qquad d_i\mid d_{i+1},
\]
with zeros outside the first $\ell$ diagonal entries (called the \textbf{invariant
factors}). An equation $B_M h=o$ solvable over $\mathbb{Q}$ is also solvable
over $\mathbb{Z}$ if and only if $d_i\mid (Po)_i$ for every $i\le\ell$. Rational
and integer solvability agree for all integer requirements $o$ if and only if
all invariant factors equal $1$.
\end{proposition}

\begin{proof}
Row/column swaps, sign flips, and adding an integer multiple of one row/column
to another are invertible over $\mathbb{Z}$. For a nonzero matrix, place the
smallest positive entry reachable by these operations at the top-left. Dividing
the first row and column by it leaves zero remainders by minimality; if any
remaining entry is not divisible by it, adding that row to the first row
produces a smaller positive remainder. Inducting on the lower-right block yields
the normal form.

Setting $h'=Q^{-1}h$, rational solvability requires $(Po)_i=0$ for $i>\ell$,
while integer solvability additionally requires $d_i\mid (Po)_i$ for $i\le\ell$.
If some $d_i>1$, choosing $Po$ with $1$ in entry $i$ separates the two.
\end{proof}

Thus the integer cokernel (integer requirements modulo the image of integer
edits) contains a part that vanishes over $\mathbb{Q}$: elements annihilated by
some positive integer, forming the \textbf{torsion subgroup}
$\bigoplus_{i=1}^\ell \mathbb{Z}/d_i\mathbb{Z}$. Reducing modulo a prime $p$
drops the rank relative to $\mathbb{Q}$ by the number of invariant factors
divisible by $p$.

For the two-equation withdrawal matrix, as seen after Corollary~\ref{cor:4.8},
every $2\times 2$ minor is $\pm 1$ and every nonzero entry is $1$, so no
permitted scope has torsion (whether an integer solution stays binary is checked
separately). For the four-source ring with final subtraction, eliminating
$B,C,D$ leaves coefficient $2$ on the last row, giving invariant factors
$1,1,1,2$---the same $2$ that erased polarity over $\mathbb{F}_2$.

Varying each of the four outputs from $-2$ to $2$, comparing Cramer's-rule
solutions against parity showed $313$ integer-solvable orders and $312$ orders
requiring non-integer rationals among all $625$ orders (Sources, item~[5]). In
ArchSig, $(1,0,0,0)$ was feasible over $\mathbb{Q}$ and infeasible over
$\mathbb{Z}$ (with certificate showing infeasibility modulo $4$, while the
equation already shows it modulo $2$), whereas $(2,0,0,0)$ had an integer
solution; for withdrawals with target $(2,1)$ across three columns, the
invariant factors were $1,1$ (Sources, item~[6]).

\section{Constraints under silence --- extracting cross-team comparison equations from first $\mathrm{Tor}$}\label{sec:9.6}

In \S\ref{sec:9.5}, changing the last mixer's sign altered how many tracks could
be specified independently. What about when all four outputs are $0$ (silence)?
Both wirings achieve silence by setting all sources to $0$. Can we distinguish
the two wirings before a new track order arrives?

Under all-plus, both the first two equations and the last two equations imply
$A=C$. Splitting the four equations into two teams, the first team can re-choose
$B$ internally and the second can re-choose $D$, yet the first fixes $X-Y$ and
the second fixes $W-Z$---shared values that neither team can move unilaterally
(Chapter~\ref{chap:5}).

\subsection*{Equations shared by two sets of constraints}

Let $R=\mathbb{Q}[A,B,C,D]$ be the polynomial ring representing quantities
(Chapter~\ref{chap:1}), and let $I,J\subseteq R$ be the ideals generated by the
two teams' residuals. Polynomial relations implied by both teams form $I\cap J$.
However, even if two constraint sets are completely unrelated, $f=0$ and $g=0$
mechanically imply $fg=0\in IJ$. Quotienting out these trivial products $IJ$
leaves the essentially overlapping constraints, captured by the \textbf{first
$\mathrm{Tor}$}:
\[
\mathrm{Tor}_1^R(R/I,R/J)\simeq (I\cap J)/IJ.
\]
We want quantities computable separately by each team and compared after outputs
change. Here $A-C$ is a linear form in both $I$ and $J$. Under silence,
residuals have no constant terms, so no polynomial combination of products in
$IJ$ has a degree-1 term; thus $A-C$ survives on the right-hand side. All
diagnostics below are computed directly from $(I\cap J)/IJ$.

\emph{Remark on the $\mathrm{Tor}_1$ isomorphism (optional for computing the
examples below).} Tensoring the short exact sequence $0\to J\to R\to R/J\to 0$
with $R/I$ yields a long exact sequence in $\mathrm{Tor}$~\cite[Tag 00LY]{Stacks}.
Since $R$ is free over itself, $\mathrm{Tor}_1^R(R/I,R)=0$, so
$\mathrm{Tor}_1^R(R/I,R/J)$ is isomorphic to the kernel of $J/IJ\to R/I$, which
consists precisely of elements of $J$ also lying in $I$, i.e.\ $(I\cap J)/IJ$.

\begin{proposition}[Shared relations under silence and output changes]\label{prop:9.7}
For finitely many rational variables, take two sets of homogeneous linear forms
(no constant terms) spanning subspaces $L_1,L_2$, generating polynomial ideals
$I,J$.
\begin{enumerate}
\item The degree-1 part of $\mathrm{Tor}_1^R(R/I,R/J)$ is $L_1\cap L_2$.
  Moreover, if the degree-1 part vanishes, then $\mathrm{Tor}_1^R(R/I,R/J)=0$.
\item Suppose the right-hand sides of both sets are changed while each set
  remains individually solvable. A common solution exists if and only if the two
  sets yield the same value on every linear form in $L_1\cap L_2$.
\end{enumerate}
\end{proposition}

\begin{proof}
Elements of $IJ$ have no degree-1 terms, while the degree-1 part of $I$ (resp.\
$J$) is $L_1$ (resp.\ $L_2$), giving the first statement. If $L_1\cap L_2=0$,
extend a combined basis of $L_1$ and $L_2$ to a linear coordinate system; $I$
and $J$ are then generated by disjoint variable sets, so every monomial in
$I\cap J$ contains a variable from each set and hence lies in $IJ$.

After changing right-hand sides, evaluating forms in $L_1$ on any solution of
team~1 defines a linear functional $\lambda_1$ on $L_1$ independent of the
chosen solution; similarly $\lambda_2$ on $L_2$. Any common solution forces
$\lambda_1=\lambda_2$ on $L_1\cap L_2$. Conversely, when they agree on
$L_1\cap L_2$,
\[
u+v\longmapsto \lambda_1(u)+\lambda_2(v)\qquad (u\in L_1,\ v\in L_2)
\]
is well defined on $L_1+L_2$. Extending it linearly to all linear forms and
evaluating on the coordinate functions produces a common solution.
\end{proof}

\subsection*{Extracting what to compare next from the diagnostic}

In the all-plus four-source ring, any two individual equations are linearly
independent, so all six pairwise $\mathrm{Tor}_1$ groups vanish. Grouping into
pairs, however, gives
\begin{align*}
L_1&=\langle A+B,\ B+C\rangle,\\
L_2&=\langle C+D,\ D+A\rangle,\\
L_1\cap L_2&=\langle A-C\rangle.
\end{align*}
Indeed, a shared form cannot involve $B$ or $D$; eliminating $B$ from $L_1$ or
$D$ from $L_2$ leaves multiples of $A-C$. Flipping the last sign changes $L_2$'s
eliminated form to $A+C$, making the intersection zero.

\begin{xltabular}{\linewidth}{@{}p{0.18\linewidth}p{0.26\linewidth}p{0.24\linewidth}L@{}}
\toprule
Last equation & Pairwise single equations (silence) & Pairwise groups of two (silence) & Setting 1st output to 1 \\
\midrule
\endhead
$D+A=W$ & 0 of 6 pairs nonzero & $A-C$ remains & No solution \\
$D-A=W$ & 0 of 6 pairs nonzero & Zero & Unique solution \\
\bottomrule
\end{xltabular}

ArchSig returned $A-C$ as a nonzero representative under silence, and separately
solved the shifted right-hand sides (Sources, item~[1]). Silence itself is
realizable even when $\mathrm{Tor}_1\ne 0$; setting only the first output to $1$
triggers the conflict $A-C=1$ versus $A-C=0$, whereas setting both the first and
last outputs to $1$ keeps both sides at $1$ and succeeds. What the diagnostic
extracts is which quantity to compare when future orders arrive. What linked the
two parts of Proposition~\ref{prop:9.7} was the homogeneous linear starting
point and per-team solvability.

\subsection*{What is missed when dividing into three or more teams}

Without knowing in advance to group the mixers two by two, how can we check
consistency as teams are added one at a time---never double-counting past
checks while guaranteeing global consistency at the end?

Let $V$ be the finite-dimensional space of variable assignments, and $V^*$ its
\textbf{dual space} of linear forms (linear queries on variables; e.g.\ $A-C$
reads the difference of two sources). Let $L_i\subseteq V^*$ be the span of
linear forms handled by team~$i$, assuming each team's equations are solvable.
As in Proposition~\ref{prop:9.7}, team~$i$'s target values define a linear
functional $\lambda_i\in L_i^*$, which may be assigned arbitrarily on a basis of
$L_i$. The following holds over any field.

Assign each of the four equations in Figure~\ref{fig:9.1} to a separate team.
Under all-plus, alternating signs on the left-hand sides sums identically to
$0$, while the same combination of right-hand sides gives $X-Y+Z-W$: the
relation depends only on the wiring, while its value depends on the order.

In general, let $N$ be the space of tuples of forms (one per team) summing to
$0$, and write $\delta_\lambda$ for the resulting sum of target values:
\[
N=\ker\left(\bigoplus_{i=1}^s L_i \longrightarrow V^*,\quad
(u_i)_i\longmapsto\sum_i u_i\right),
\qquad
\delta_\lambda((u_i)_i)=\sum_i \lambda_i(u_i)\quad ((u_i)_i\in N).
\]
This value is invariant under each team re-choosing its internal solution.

\begin{theorem}[All comparisons required for composition]\label{thm:9.8}
Under the assumptions above:
\begin{enumerate}
\item There exists a single $v\in V$ satisfying all teams' requirements if and
  only if $\delta_\lambda=0$ on $N$.
\item Checking pairwise agreement (on $L_i\cap L_j$ for all pairs $i,j$)
  guarantees global solvability for all requirements if and only if $N$ is
  spanned by pairwise relations.
\item If one arbitrary linear combination of all teams' requirement values may
  be measured per round, the worst-case minimum number of measurements to decide
  global solvability is $\dim N=\sum_i\dim L_i-\dim(\sum_i L_i)$, even
  adaptively.
\item Adding teams in any order, letting $P$ be the sum of previous teams'
  subspaces and $L$ the next team's subspace, comparing values on a basis of
  $P\cap L$ at each step achieves this minimum. For homogeneous linear
  constraints over $\mathbb{Q}$, each step's space $P\cap L$ is the degree-1
  part of first $\mathrm{Tor}$ in Proposition~\ref{prop:9.7}.
\end{enumerate}
\end{theorem}

The key to the proof is bundling all teams' requirements in the dual space and
reducing solvability, pairwise comparison, measurement lower bounds, and
incremental construction to the single question of whether $\delta_\lambda$
vanishes on $N$.

\begin{proof}
\emph{Common solution.} A common solution $v$ evaluates any zero-sum tuple to
$0$. Conversely, if $\delta_\lambda=0$, mapping $\sum_i u_i$ to
$\sum_i\lambda_i(u_i)$ is well defined on $\sum_i L_i$ and extends linearly to
$V^*$, yielding a common solution as in Proposition~\ref{prop:9.7}.

\emph{Pairwise sufficiency.} Pairwise relations have $u\in L_i\cap L_j$ in slot
$i$, $-u$ in slot $j$, and $0$ elsewhere; let $N_2\subseteq N$ be their span.
Pairwise agreement means $\delta_\lambda$ vanishes on $N_2$. If $N_2\ne N$,
construct a linear functional on $\bigoplus_i L_i$ vanishing on $N_2$ and taking
value $1$ on some element of $N$; restricting to each $L_i$ gives requirements
that agree pairwise yet have no global solution.

\emph{Linear measurement lower bound.} By the same extension,
$\lambda\mapsto\delta_\lambda$ maps $\bigoplus_i L_i^*$ surjectively onto $N^*$,
so the subspace of consistent requirements has codimension $\dim N$. Running any
adaptive procedure on the all-zero requirement collects a sequence of linear
measurements; any requirement in their common kernel receives $0$ at every step
and cannot be distinguished from $0$. Hence this common kernel must lie in the
consistent subspace, forcing at least $\dim N$ measurements. Measuring
$\delta_\lambda$ on a basis of $N$ achieves this, and the rank-nullity theorem
gives $\dim N=\sum_i\dim L_i-\dim(\sum_i L_i)$.

\emph{Incremental construction.} Write $N^{(j)}$ for the relations among the
first $j$ teams. Projecting to the $j$-th component yields the exact sequence
\[
0\longrightarrow N^{(j-1)}
\longrightarrow N^{(j)}
\longrightarrow (L_1+\cdots+L_{j-1})\cap L_j
\longrightarrow 0.
\]
Indeed, the last component is minus the sum of the earlier ones, every element
of the intersection lifts by decomposing its negative across earlier teams, and
elements with zero last component are precisely $N^{(j-1)}$. Lifting a basis of
the intersection at each step builds a basis of $N$ in any order.
\end{proof}

So far we assumed each team is individually solvable; Corollary~\ref{cor:10.3}
in Chapter~\ref{chap:10} incorporates per-team obstructions as well.

Here we counted linear combinations taken by a verifier seeing all teams'
reports. Communication from individual teams is a separate question: for two
teams, if team~1 sends linear measurements of its requirements and team~2
decides feasibility using all of its own requirements, sending values on a basis
of $L_1\cap L_2$ suffices. Conversely, if two reports of team~1 produce the same
message while differing on $L_1\cap L_2$, team~2 can choose its requirements
from a solution to one of them, splitting feasibility; thus team~1 must send at
least $\dim(L_1\cap L_2)$ values. Observational sufficiency from
Chapter~\ref{chap:8} here governs inter-team communication volume.

\subsection*{One relation invariant under comparison order}

Assign each of the four all-plus mixer equations to its own team. Any three
equations are independent (removing one turns the ring into a path solvable from
one end). Thus $N_2=0$: no comparison is needed for the first three teams, and a
1-dimensional intersection appears only at the fourth, regardless of order.
Grouping into two pairs first exposes the exact same relation as comparing the
two values of $A-C$.

Now pass this relation to Ariadne (Chapter~\ref{chap:4}). For the broken order
$X=1$, $Y=Z=W=0$, allowing edits to selected outputs while keeping the wiring
fixed restores consistency precisely when
\[
\Delta X - \Delta Y + \Delta Z - \Delta W = -1.
\]
Any single output can repair the order on its own, whereas a knob adjusting the
first and last outputs equally changes two outputs without affecting the
left-hand side at all. More generally, if adjustment $u$ shifts team
requirements by $Bu$, we solve
\[
\delta_{Bu} = -\delta_\lambda \qquad (\delta_{Bu},\delta_\lambda\in N^*).
\]
Feeding the columns of $u\mapsto\delta_{Bu}$ to Theorem~\ref{thm:4.7} identifies
minimal knob scopes for composition, and feeding its kernel to
Theorem~\ref{thm:9.3} governs post-composition migration: adjusting one output
at a time cannot move at all between valid orders, whereas adjusting two outputs
at a time moves between any two valid orders (matching the first three outputs
in turn while compensating with the fourth). From one extracted relation emerge
three answers: \textbf{one comparison to check, one output to repair, two
outputs to migrate.}

\subsection*{Nonnegativity missed by linear equations in the three shadows}

Does the same calculation suffice for the three shadows of \S\ref{sec:9.1}?
Allowing rational numbers in the eight cells makes all three photographs
simultaneously solvable: with $u_{000}=a$ and cells listed in binary order
$000$ to $111$, all solutions are
\[
(a,\ 1-a,\ -a,\ a,\ 1-a,\ a-1,\ a,\ 1-a).
\]
Thus the linear checks of Theorem~\ref{thm:9.8} all pass. Yet
$u_{010}+u_{101}=-1$, so nonnegativity alone eliminates all solutions. Missing a
constraint by checking only pairs differs from missing a constraint by relaxing
the value domain too far.

\section{Returning to the division of labor in withdrawal processing}\label{sec:9.7}

Suppose the developers owning block generation and replay choose their local
credit counts $g,v$. For target multipliers $r,s$, the credit count $c$ each
demands from the shared function \texttt{Finalize} is
\[
c = r - g,\qquad c = s - v.
\]
Both subspaces in Proposition~\ref{prop:9.7} are the 1-dimensional space reading
$c$. Reporting only each team's final balance does not reveal whether these
demands agree; communicating the demanded shared credit count $c$ does. If $g,v$
may still be re-chosen, each team must compute its realizable set of $c$ values
and take the intersection.

By contrast, treating $g,v$ as free variables from the start makes $c+g$ and
$c+v$ linearly independent. Merely calling a shared function in code does not
automatically produce a nonzero first $\mathrm{Tor}$: which variables are fixed
and how constraints are grouped both matter.

We verified this distinction on rational equations specified by two Laws in
ArchSig, checking existence of a common solution and vanishing of first
$\mathrm{Tor}$ independently (Sources, item~[6]):

\begin{xltabular}{\linewidth}{@{}p{0.28\linewidth}p{0.20\linewidth}p{0.18\linewidth}L@{}}
\toprule
Path-local coefficients & Multipliers $(r,s)$ & Common solution & First $\mathrm{Tor}$ \\
\midrule
\endhead
Fixed at $g=v=0$ & $(1,1)$ & Yes & Nonzero, rep.\ $c-1$ \\
Fixed at $g=v=0$ & $(1,0)$ & No & Zero \\
$g,v$ both free & $(1,1)$ & Yes & Zero \\
$g,v$ both free & $(1,0)$ & Yes & Zero \\
\bottomrule
\end{xltabular}

In row~1, shifting variables to $c-1$ reproduces Proposition~\ref{prop:9.7} on
the same linear form. In row~2, the ideals $(c-1)$ and $(c)$ are coprime, so
their intersection equals their product---because no common starting solution
satisfies $c-1=0$ and $c=0$ simultaneously, violating the hypothesis of
Proposition~\ref{prop:9.7}. Inspecting first $\mathrm{Tor}$ only \emph{after}
agreement has already broken hides the shared variable! Rows~3 and~4 shift a
common solution to the origin and yield two independent linear forms.
\textbf{What to compare under the next requirement must be extracted while the
current requirement still agrees.}

Through the lens of the flag-wavers, the order of choice also becomes clear: if
the generation team chooses C or GV first and replay adapts, both schemes give
the same generation final balance, yet replay must omit its own credit under C
and include it under GV. Passing one bit indicating whether the shared function
credits lets replay use a single rule for both; if both teams fix C up front,
even that bit is unnecessary.

\subsection*{How many bits must be read before migrating a valid version?}

Returning from rational coefficients to the three binary switches per item of
Chapter~\ref{chap:6}, requiring exactly one credit on each path reads
\[
c_i+g_i=1,\qquad c_i+v_i=1.
\]
For two binary variables, summing to $1$ means the same thing over $\mathbb{Z}$
and over $\mathbb{F}_2$. Treating bit flips as $\mathbb{F}_2$-addition therefore
restores the hypotheses of Theorem~\ref{thm:9.3} specifically for migration
between valid configurations (though not for diagnosis distinguishing $0$ from
$2$ credits).

\begin{corollary}[Itemwise withdrawal migration]\label{cor:9.9}
For $n\ge 1$ items, suppose each item is currently valid (either C or GV). At
each step at most $w$ switches are flipped, and every item must remain valid at
the end of every step. The starting version is unknown and the target version is
specified afterward.
\begin{center}
\begin{tabularx}{\linewidth}{@{}Lp{0.28\linewidth}p{0.24\linewidth}@{}}
\toprule
Decision / prescription & $w<3$ & $w\ge 3$ \\
\midrule
Mutually reachable equivalence classes & $2^n$ & 1 \\
Min.\ fixed record deciding reachability to any target & $n$ bits & 0 bits \\
Min.\ fixed record selecting a valid flip sequence to target & Cannot move between versions & Min.\ $n$ bits \\
\bottomrule
\end{tabularx}
\end{center}
Here the record has fixed length, is read from the current version before the
target is specified, no mid-migration re-reading is allowed, and overwriting a
switch to a specified value (rather than flipping) is disallowed.
\end{corollary}

\begin{proof}
Two valid solutions differ on each item either in all three bits or in none.
Hence $K$ has basis given by the $n$ disjoint 3-bit item flips, and $K_w$ jumps
from $0$ to $K$ at $w=3$. Theorem~\ref{thm:9.3} gives the equivalence classes.
If two solutions in different classes share a record, picking one as target
splits feasibility, giving the lower bound for any encoding. Even for $w\ge 3$,
applying the same flip sequence to two different starting versions preserves
their difference at the end. Conversely, reading each item's shared-function bit
suffices to flip only the differing items one by one.
\end{proof}

Returning to Chapter~\ref{chap:6} testing, what does it cost to obtain these $n$
bits from one balance reading? On valid versions, final balances on both paths
never separate schemes for any amounts. Reading the generation balance just
before entering the shared function, subtracting the known post-transaction
balance, and scaling to Gwei yields
\[
\sum_i a_i g_i,
\]
the subset sum over items using GV. Choosing one sequence of positive integer
amounts therefore requires a minimum total of $2^n-1$ Gwei: total $T$ allows at
most $T+1$ integer readings, achieved by binary amounts $1,2,\ldots,2^{n-1}$
(under the Chapter~\ref{chap:6} assumptions of no overflow and no other balance
changes to the account).

For two items, deciding signed edits from final balances needed at least $4$
Gwei. Now the version is already known to be valid and needs no repair, yet
reading the generation entry with $1,2$ Gwei gives increments $0,1,2,3$ that
prescribe migrating to all-C by flipping none, item~1, item~2, or both.
\textbf{The two valid schemes that repair could ignore still demand one bit per
item to prescribe migration.}

\subsection*{Executing flip sequences chosen from the entry balance}

Proposition~\ref{prop:6.7} used both final increments and the generation entry
increment to recover arbitrary faulty configurations; Corollary~\ref{cor:9.9}
restricts to valid versions, so the entry increment alone suffices. At width
$3$, feasibility needs $0$ bits, while prescribing the procedure needs $n$
bits. Taking deduplicated valid post-repair configurations from \S\ref{sec:8.6}
---all $4$ two-item configurations and $66$ sixteen-item configurations---we ran
them in the test Geth implementation (Sources, item~[7]). With binary amounts,
the final increment pairs had only $1$ distinct value for each $n$, whereas the
generation entry increments took $4$ and $66$ distinct values respectively,
decoding every GV item.

To migrate every GV item to C, we applied G-removal, V-removal, and C-addition
in order, measuring after each single operation at width $1$, after both
removals and after C-addition at width $2$, and after all three operations at
width $3$, counting steps where at least one path's increment deviated from the
required total:

\begin{xltabular}{\linewidth}{@{}Lrrr@{}}
\toprule
Starting versions & Width 1 violations / steps & Width 2 violations / steps & Width 3 violations / steps \\
\midrule
\endhead
4 two-item configs & 8 / 12 & 4 / 8 & 0 / 4 \\
66 sixteen-item configs & 1,024 / 1,536 & 512 / 1,024 & 0 / 512 \\
\bottomrule
\end{xltabular}

Could changing the flip order avoid intermediate violations while staying at
width $1$ or $2$? Across all $4$ two-item configurations and the all-GV 16-item
configuration, we tested every first move flipping $1$ or $2$ switches: all $84$
and $1{,}176$ moves respectively violated the balance requirement. General
impossibility below width $3$ follows from Corollary~\ref{cor:9.9} (Sources,
item~[4]).

Here every intermediate stage between two schemes could be checked by the same
linear equations. In real design changes under specification change (04),
however, constraints themselves are often nonlinear, with linear equations
appearing only for small perturbations. Chapter~\ref{chap:10} investigates
whether a deformation chosen at one step extends to higher orders or around a
full loop---indicating whether an existing design can track specification
changes (04)---and derives test-design conditions for distinguishing change
histories.

\subsection*{Sources and reproduction materials}

\begin{itemize}
\item[{[1]}] Input generation and verification for cubes, flags, and audio sources (\texttt{applications/\allowbreak{}replay/\allowbreak{}repairs.py}), audio synthesis and checking (\texttt{applications/\allowbreak{}replay/\allowbreak{}audio.py}), diagnostics across $44$ conditions for $3$--$6$ sources (\texttt{applications/\allowbreak{}data/\allowbreak{}mixers.csv}), and reproduction steps (\texttt{applications/\allowbreak{}replay/\allowbreak{}README.md}).
\item[{[2]}] Cleve, H{\o}yer, Toner, and Watrous~\cite[\S3.3]{Cleve04}. The original paper uses a $3\times 3$ grid where one player outputs a row or column and the other outputs a single cell; here we use a $5\times 5$ grid with one player outputting a row, the other a column, and compare signals from a moderator who knows both indices.
\item[{[3]}] The Stacks Project~\cite[Tag 00LY]{Stacks} (definition of $\mathrm{Tor}$ and Lemma~10.75.2); intersection of two Laws and scope in Chapter~\ref{chap:9} (\texttt{claims.md}, Part~III evidence).
\item[{[4]}] Combining small changes, three-shadow constraints, withdrawal migration, and entry records (\texttt{applications/\allowbreak{}replay/\allowbreak{}bridges.py}); additional checks in \S\ref{sec:9.3}, \S\ref{sec:9.6}, and \S\ref{sec:9.7} were run in Python.
\item[{[5]}] Integer verification (\texttt{applications/\allowbreak{}replay/\allowbreak{}designs.py}), computing all minors of the withdrawal matrix and the determinant of the four-source ring, and checking denominators and parity across all $625$ orders.
\item[{[6]}] Integer solutions and first $\mathrm{Tor}$ results (\texttt{geth/\allowbreak{}fibers/\allowbreak{}data/\allowbreak{}linear.csv}) and ArchSig inputs and instructions (\texttt{geth/\allowbreak{}fibers/\allowbreak{}README.md}).
\item[{[7]}] Migration procedure generation and execution (\texttt{geth/\allowbreak{}probes/\allowbreak{}migrate.py}), per-step measurements (\texttt{geth/\allowbreak{}probes/\allowbreak{}data/\allowbreak{}migration.csv}), and instructions (\texttt{geth/\allowbreak{}probes/\allowbreak{}README.md}).
\end{itemize}

%% file: figures/05-mixers.tex
% Two arcs of a four-source mixer.
% Redrawn in TikZ from ../../figures/05-mixers.svg.
\begin{tikzpicture}[
    x=1mm, y=1mm,
    src/.style={circle, fill=cyan!35!black, minimum size=8mm, inner sep=0pt, font=\small\bfseries, text=white},
    srcb/.style={circle, fill=teal!65!black, minimum size=8mm, inner sep=0pt, font=\small\bfseries, text=white},
    srcd/.style={circle, fill=violet!60!black, minimum size=8mm, inner sep=0pt, font=\small\bfseries, text=white},
    wiretop/.style={line width=1.4pt, draw=teal!65!black},
    wirebot/.style={line width=1.4pt, draw=violet!60!black},
    panel/.style={rounded corners=1.5mm, draw=none},
    head/.style={font=\small\bfseries},
    eq/.style={font=\normalsize\bfseries}
  ]
  % Left: Four-source diamond
  \node[head, text=cyan!35!black] at (36,71) {FOUR SOURCES $\cdot$ FOUR OUTPUTS};

  \coordinate (A) at (10,44);
  \coordinate (B) at (36,61);
  \coordinate (C) at (62,44);
  \coordinate (D) at (36,27);

  \draw[wiretop] (A) -- (B) -- (C);
  \draw[wirebot] (A) -- (D) -- (C);

  \node[src]  at (A) {$A$};
  \node[srcb] at (B) {$B$};
  \node[src]  at (C) {$C$};
  \node[srcd] at (D) {$D$};

  \node[font=\small, text=teal!65!black]   at (15.5,57) {$X = A + B$};
  \node[font=\small, text=teal!65!black]   at (56.5,57) {$Y = B + C$};
  \node[font=\small, text=violet!60!black] at (15.5,30) {$W = D + A$};
  \node[font=\small, text=violet!60!black] at (56.5,30) {$Z = C + D$};

  % Right panels
  \fill[panel, fill=teal!9] (75,55) rectangle (148,73);
  \node[head, text=teal!65!black] at (111.5,68.5) {UPPER ARC $\cdot$ ELIMINATE $B$};
  \node[eq, text=teal!65!black]   at (111.5,61)   {$A - C = X - Y$};

  \fill[panel, fill=violet!9] (75,35) rectangle (148,53);
  \node[head, text=violet!60!black] at (111.5,48.5) {LOWER ARC $\cdot$ ELIMINATE $D$};
  \node[eq, text=violet!60!black]   at (111.5,41)   {$A - C = W - Z$};

  \node[font=\small, text=black!82] at (111.5,29) {The differences must agree.};
  \node[eq, text=cyan!35!black]            at (111.5,22.5) {$W = X - Y + Z$};

  % Bottom banner
  \fill[rounded corners=1.5mm, fill=cyan!40!black] (0,0) rectangle (148,15);
  \node[font=\small\bfseries, text=teal!20!white] at (74,10.5)
    {REVERSE ONE INPUT $\cdot$ $W = D - A$};
  \node[font=\small, text=white] at (74,4.5)
    {Now $A + C = Z - W$. Together with $A - C = X - Y$, this determines both sources.};
\end{tikzpicture}

%% file: 10-deformation.tex
\chapter{Geometry of Deformation and Possibility}\label{chap:10}

\section*{Overview of the Chapter}

In the linear models of Chapter~\ref{chap:4} and the linear constraints of
Chapter~\ref{chap:9}, solving a first-order equation immediately reached a
finite change. This chapter moves to nonlinear constraints and asks how far an
existing design can track changing requirements during specification change (04)
and where a design revision (01) becomes necessary. Starting with a linkage
joining two rods, we examine in turn whether a first-order direction of motion
exists, whether it extends to second order and beyond, and whether a specified
target height is reachable. Why a linkage that can move at first order stalls at
second order is explained by the cross-team comparison condition of
Chapter~\ref{chap:9}. We next encounter a global obstruction in twins who can
follow a dial locally at every position yet swap places after one full turn. We
then derive the condition for canceling a full-turn swap on a masked carousel,
and the minimum record size required to detect twin swaps afterward.

In \S\ref{sec:10.8} we return to Geth's withdrawal processing and ask whether a
double credit ever occurred at a given item and path. Starting from the version
crediting every item in the shared function, we read only the final balances on
both paths at each inspected version using the same positive integer amounts
every time, with no rounding or overflow. Increasing the allowed change width
between observed versions from $1$ to $2$ shifts the minimum single-block total
from quadratic to cubic in the number of items; removing the width limit makes
it exponential. We prove these bounds and compare two histories that actually
become indistinguishable in the test Geth implementation.

\section{Two rods (first order) --- detecting a fixed joint by first-order deformation}\label{sec:10.1}

Because Chapters~\ref{chap:4} and~\ref{chap:9} assumed linear constraints, any
first-order response automatically extended to a finite change. Here we drop
linearity and study what happens under nonlinear (quadratic) constraints, using
a two-rod linkage as the sharpest illustration.

Consider two devices, each joining two rods of length $1$ in a straight line
between left and right anchors, where we wish to nudge the central joint
straight upward. In one device, the joint is constrained to the horizontal line;
in the other, that constraint is removed. When the distance between anchors is
exactly $2$, both linkages are fully stretched. How can we detect the effect of
removing the horizontal constraint?

Place the left anchor at $(-1,0)$, the central joint at $(x,y)$, and the right
anchor at $(1+d,0)$. Retaining the right-anchor displacement $d$, the length
residuals are
\[
f_L=(x+1)^2+y^2-1,\qquad
f_R=(x-1-d)^2+y^2-1.
\]
First fix $d=0$. Since $f_L-f_R=4x$, over $\mathbb{Q}$ the ideal generated by
both residuals is $(x,y^2)$. Adding the horizontal lock $y=0$ yields $(x,y)$.
As point sets over $\mathbb{Q}$ or $\mathbb{R}$, both consist solely of the
origin $(0,0)$ and look identical; keeping the ideal retains the difference
between $y^2$ and $y$, namely the room for an infinitesimal motion.

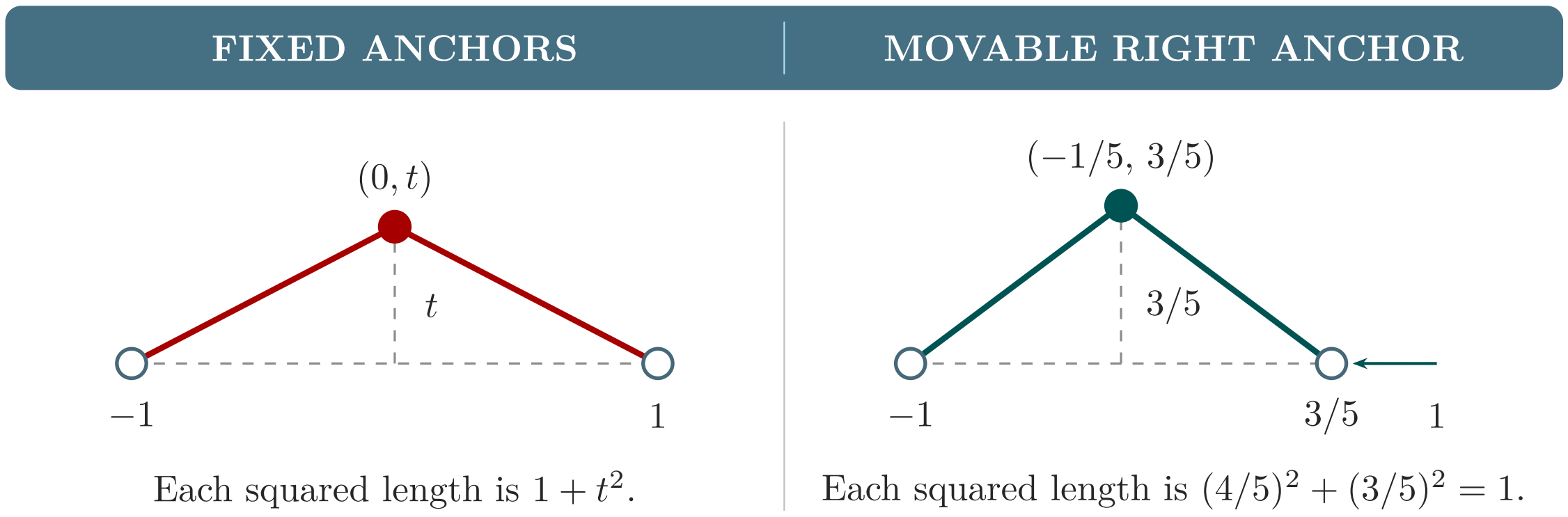
\begin{figure}[tbp]
\centering
\input{figures/10-hinge}
\caption{The two-rod linkage. With fixed anchors, both squared lengths grow by
$t^2$ (left). Allowing the right anchor to move admits an exact solution
(right).}
\label{fig:10.1}
\end{figure}

Removing the horizontal lock and moving the height by $t$ while keeping $x=0$
increases both squared lengths by $t^2$. With fixed anchors (Figure~\ref{fig:10.1},
left), this error remains; allowing the right anchor to slide inward
(Figure~\ref{fig:10.1}, right) opens room for horizontal compensation.

Following Proposition~\ref{prop:1.8} of Chapter~\ref{chap:1}, comparing the
solution families via their coordinate rings leaves $\mathbb{Q}[y]/(y^2)$ when
unlocked and $\mathbb{Q}$ when locked: in the former, $y\ne 0$ while $y^2=0$.
To read this difference, we seek solutions in the first-order ring
$\mathbb{Q}[t]/(t^2)$ (writing $t$ in place of $\varepsilon$ from
Chapter~\ref{chap:4} so we can track higher orders in \S\ref{sec:10.2}).

Setting $x=ut$, $y=vt$ from the origin reduces the length equations to $2u=0$
and $-2u=0$. Requiring upward motion $v=1$ admits $(u,v)=(0,1)$ when unlocked,
whereas the locked device also forces $v=0$ and has no solution. Passing the
same initial position and target direction to ArchSig confirmed this difference
with and without the lock (Sources, item~[1]).

What we have detected so far is only that no first-order length error appears.
That is not yet enough to conclude that the rods can actually begin to bend.

\section{Two rods (second order) --- why fixing the anchors stops motion at second order}\label{sec:10.2}

What error appears next along a first-order direction? Keeping the first-order
solution intact, allow arbitrary second-order corrections, including a
second-order displacement of the right anchor (still zero at first order):
\[
x=at^2,\qquad y=t+ct^2,\qquad d=bt^2
\quad\text{in }\mathbb{Q}[t]/(t^3).
\]
The left squared length is $(1+at^2)^2+(t+ct^2)^2$, while on the right the
first term is $(-1+(a-b)t^2)^2$. Writing $[t^2]f$ for the coefficient of $t^2$,
\[
[t^2]f_L = 2a+1,\qquad [t^2]f_R = 2(b-a)+1.
\]
The second-order height correction $c$ does not appear in either equation, so
feasibility is identical whether height is fixed strictly to $t$ or only its
initial velocity is specified.

\begin{proposition}[Freedom to cancel the second-order error]\label{prop:10.1}
The upward first-order solution extends to second order preserving both rod
lengths if and only if the right anchor has second-order coefficient $b=-1$, in
which case the central horizontal coefficient is uniquely $a=-1/2$.
\end{proposition}

\begin{proof}
Adding the two equations forces $2b+2=0$, so $b=-1$. Then the first equation
uniquely gives $a=-1/2$, which also satisfies the second.
\end{proof}

\subsection*{Returning to the repair equation of Chapter~\ref{chap:4}}

With fixed anchors, the accumulated error is $(1,1)$ and horizontal motion
produces corrections $(2a,-2a)$. The linear functional summing the two entries
annihilates every correction while sending the error to $2$---the exact
obstruction certificate of Theorem~\ref{thm:4.7}. Freeing the right anchor adds
a new column $(0,2)$ that changes the sum.

More generally, for a polynomial system $F$ over $\mathbb{Q}$ with solution $p$
and Jacobian matrix $J$ at $p$, fix a first-order direction $v$ with $Jv=0$.
Writing $r_2(v)$ for the $t^2$-coefficient of $F(p+tv)$,
\[
F(p+tv+t^2w)\equiv t^2\bigl(r_2(v)+Jw\bigr)\pmod{t^3}.
\]
In every monomial, a term picking $t^2w$ once contributes at degree $2$ only
when all other factors take their constant terms, summing to $Jw$. Thus when
permitted second-order corrections form a subspace $M$, extension is possible if
and only if $-r_2(v)\in J(M)$: the first-order Jacobian is reused, while the
right-hand side is recomputed from the first-order solution.

For the rods, we expanded by hand and passed the two coefficient equations to
ArchSig: fixing the anchor gave no solution, while freeing it returned the
coefficients of Proposition~\ref{prop:10.1} (Sources, item~[1]). Whether new
errors arise at third order or higher is not yet checked by this test.

\subsection*{Why the motion stalls even though left and right teams can each repair}

Fix the right anchor again. The left-rod team demands $a=-1/2$, while the
right-rod team demands $a=1/2$; each is individually solvable. How closely does
this match the audio-mixer teams of Chapter~\ref{chap:9} demanding different
values for $A-C$?

Let team~$i$ hold polynomials $F_i$ with Jacobian $J_i$ at a common rational
solution $p$ (finitely many variables and equations over $\mathbb{Q}$). For
$m\ge 2$, fix an already chosen truncation
\[
z(t)=p+tv_1+\cdots+t^{m-1}v_{m-1},\qquad F_i(z(t))\equiv 0\pmod{t^m}.
\]
Let $M$ be the space of permitted order-$m$ corrections $w$, and set
$A_i=J_i|_M$ and $r_i=[t^m]F_i(z(t))$. Each row of $A_i$ is a linear form in
$M^*$; let $L_i\subseteq M^*$ be the row space of $A_i$.

\begin{theorem}[Agreement and extension at each order]\label{thm:10.2}
The truncation $z(t)$ extends to order $m$ satisfying all teams' equations if
and only if:
\begin{enumerate}
\item For each team~$i$, $A_i w_i=-r_i$ has a solution $w_i\in M$.
\item The functionals $\lambda_i(u)=u(w_i)$ on $L_i$ satisfy $\delta_\lambda=0$
  for every cross-team relation in Theorem~\ref{thm:9.8}.
\end{enumerate}
When solvable, all extensions of $z(t)$ are obtained by adding $\bigcap_i\ker A_i$
to one solution. Fixing the base point, each team's equations, and the
permitted space $M$, \textbf{both the cross-team comparison forms and the
freedom of re-choosing corrections are identical at every order $m$.}
\end{theorem}

\begin{proof}
Substituting $z(t)+t^m w$ into any monomial, terms using $w$ at least twice have
degree at least $2m$, while terms using $w$ once contribute at degree $m$ only
when all other factors take their values at $p$. Hence
\[
F_i(z(t)+t^m w)\equiv t^m(r_i+A_i w)\pmod{t^{m+1}}.
\]
Replacing $w_i$ by another solution shifts it by $\ker A_i$, leaving
$\lambda_i$ unchanged on $L_i$. By Theorem~\ref{thm:9.8}(1), a single common
$w\in M$ exists if and only if condition~(2) holds. The difference of two common
solutions lies in $\bigcap_i\ker A_i$.
\end{proof}

\emph{Which coefficients were fixed.} Consider $x^2-y^4=0$ at the origin with
$y=t$ and first-order $x$-coefficient $0$. Setting $x=at^2$ works through order
$3$ for any $a$, while order $4$ demands $a^2=1$: committing to $a=0$ hits a
dead end, whereas $a=1$ solves the original equation exactly. What
Theorem~\ref{thm:10.2} rejects is a single history with its earlier coefficients
frozen---just as keeping only one repair in Chapter~\ref{chap:9} lost migration
paths, keeping earlier choices open matters here too.

\subsection*{Separating per-team errors from cross-team disagreement}

Using the cokernels of Chapter~\ref{chap:4} clarifies the two checks. Let
$A_i:M\to Y_i$ and $A:M\to\bigoplus_i Y_i$, $w\mapsto (A_i w)_i$. Here
$\mathrm{coker}\,A_i=Y_i/A_i(M)$ measures errors team~$i$ cannot cancel alone,
and $N$ is the space of zero-sum tuples of forms from $L_i$ in
Theorem~\ref{thm:9.8}. When the per-team obstructions on the right vanish, the
remaining global obstruction in $\mathrm{coker}\,A$ reads directly as the
cross-team agreement obstruction in $N^*$:

\begin{corollary}[Decomposition of extension obstructions]\label{cor:10.3}
There is a short exact sequence
\[
0\longrightarrow N^*
\longrightarrow \mathrm{coker}\,A
\longrightarrow \bigoplus_i \mathrm{coker}\,A_i
\longrightarrow 0.
\]
\end{corollary}

\begin{proof}
The right-hand map takes componentwise quotients; it is clearly surjective with
kernel $(\bigoplus_i A_i(M))/A(M)$. Identifying $A_i w_i$ with the functional
$\lambda_i\in L_i^*$ evaluating forms at $w_i$ (every $\lambda_i\in L_i^*$
extends to $M^*$ and thus arises from some $w_i$), the surjective map
$\lambda\mapsto\delta_\lambda$ onto $N^*$ from Theorem~\ref{thm:9.8} has kernel
precisely $A(M)$. Hence the kernel is isomorphic to $N^*$, yielding the left
injection.
\end{proof}

Concretely, one first saves row dependencies within each $A_i$ (check~1 tests
them against $-r_i$), and saves a basis of cross-team relations $N$ built via
the incremental exact sequence of Theorem~\ref{thm:9.8} (check~2 applies those
coefficients directly to $(-r_i)_i$, without even solving for individual $w_i$
at every order).

For the fixed-anchor rods, the horizontal column is $(2,-2)$ and the cross-team
relation is the sum of the two rows, evaluating to $-2$ on the second-order
right-hand side. Freeing the right anchor adds column $(0,2)$, eliminating this
relation: both rows become independent, so \textbf{at second order and every
subsequent order, the horizontal and anchor coefficients are uniquely determined
for any chosen height coefficients} using the same invertible $2\times 2$
matrix. (This determines all series coefficients; convergence at a finite target
height is a separate question.)

\subsection*{First $\mathrm{Tor}$ of the original equations versus the linearized equations}

For the fixed-anchor rods, first $\mathrm{Tor}$ of the original equations
vanishes, whereas linearizing leaves a shared form whose evaluation on the
second-order right-hand side exposes the contradiction. What are these three
calculations seeing?

In $R=\mathbb{Q}[x,y]$ with $I=(f_L)$ and $J=(f_R)$, any common factor divides
$f_L-f_R=4x$, yet restricting $f_L$ to $x=0$ leaves $y^2$; hence $f_L$ and $f_R$
are coprime. By unique factorization, $I\cap J=IJ$, so
$\mathrm{Tor}_1^R(R/I,R/J)=0$. Linearizing at the origin gives $2x$ and $-2x$,
both generating $(x)$, whose $(I\cap J)/IJ=(x)/(x^2)$ has 1-dimensional
degree-1 part.

\begin{xltabular}{\linewidth}{@{}p{0.34\linewidth}p{0.24\linewidth}L@{}}
\toprule
Quantity computed & Result for fixed two rods & What it reveals \\
\midrule
\endhead
$(I\cap J)/IJ$ for original equations & Zero & The two polynomials share no common factor \\
Coordinate ring $R/(I+J)$ & $\mathbb{Q}[y]/(y^2)$ & First-order height change survives; its square vanishes \\
Shared linear form of linearizations & $\langle x\rangle$ & Both teams specify the same horizontal shift at next order \\
Evaluating that relation on 2nd-order RHS & $-2$ & The upward first-order motion cannot extend \\
\bottomrule
\end{xltabular}

In the audio ring, the original equations were already linear, so original and
linearized coefficients coincided. For the rods, mistaking the vanishing of
original first $\mathrm{Tor}$ for an extension guarantee is an error:
differentiation identifies \emph{where} to compare, while higher-order residuals
decide \emph{whether} an actual discrepancy occurs.

\subsection*{Distinguishing intersection dimension from first-order freedom}

If each team uses up one degree of freedom, do we always lose two? For the rods,
the solution set shrank to a single point, yet first order still allowed height
to vary. Let us compare these two numbers in general.

\begin{proposition}[Intersection dimension and transversality]\label{prop:10.4}
Let $R$ be the localization of the $d$-variable polynomial ring over
$\mathbb{Q}$ at a common rational point $p$. Suppose two teams hold $c_1$ and
$c_2$ equations whose differentials at $p$ are linearly independent within each
team, generating ideals $I,J\subseteq R$, and allow corrections in all
variables. Set the expected dimension to $D=d-c_1-c_2$.
\begin{enumerate}
\item $\mathrm{Tor}_1^R(R/I,R/J)=0$ if and only if the local dimension of the
  intersection (solution degrees of freedom near $p$) satisfies
  $\dim R/(I+J)=D$.
\item The space of first-order solutions has dimension $D+\dim N$. The
  intersection is called \textbf{transverse} when the combined differentials
  are linearly independent, i.e.\ $N=0$; in that case~(1) also holds, and every
  first-order solution extends to all orders.
\end{enumerate}
\end{proposition}

The key to the proof is that first-order dimension comes directly from Jacobian
rank, whereas local intersection dimension and vanishing of $\mathrm{Tor}_1$ are
linked in a regular local ring via regular sequences and the Koszul complex
---algebraic tools certifying that adding equations one by one drops dimension
by $1$ each time without hidden dependencies or extra degeneracies.

\begin{proof}
For two teams, $N\cong L_1\cap L_2$ via $u\mapsto (u,-u)$, so the combined
Jacobian has rank $c_1+c_2-\dim N$, giving $\dim\ker=D+\dim N$. When $N=0$, all
rows are independent, so Theorem~\ref{thm:10.2} extends any first-order solution
to every order.

For~(1) (using three standard facts from commutative
algebra~\cite[Tags 00NQ, 09CC, 02JN]{Stacks}; readers interested only in the
conclusions may skip ahead to the comparison below): $R$ is a regular local ring
of dimension $d$. Since each team's differentials are linearly independent in
$\mathfrak{m}/\mathfrak{m}^2$, each equation set extends to a minimal generating
set of $\mathfrak{m}$, hence forms a regular sequence, and $R/I$ and $R/J$ are
regular local rings of dimensions $d-c_1$ and $d-c_2$ (and similarly for $I+J$
when transverse). The Koszul complex on the generators of $I$ is a free
resolution of $R/I$; tensoring with $R/J$ computes $\mathrm{Tor}_1^R(R/I,R/J)$
as its first homology, which vanishes in the local ring $R/J$ if and only if the
image of the generators of $I$ forms a regular sequence in $R/J$. Because $R/J$
is regular (hence Cohen--Macaulay), being a regular sequence is equivalent to
dropping dimension by exactly $c_1$, i.e.\ $\dim R/(I+J)=D$.
\end{proof}

Thus vanishing of original $\mathrm{Tor}_1$ and vanishing of $N$ agree when
local intersection dimension equals first-order dimension. \textbf{Even a smooth
intersection need not be transverse:} in the plane, if both teams impose $x=0$,
the intersection is a smooth line (one dimension higher than expected), both
original $\mathrm{Tor}_1$ and $N$ are nonzero, yet every motion along the line
extends (just like the all-plus audio ring). Conversely, the fixed rods have
expected local dimension $0$ ($\mathrm{Tor}_1=0$) while first-order dimension is
$1$ ($N\ne 0$), so~(1) does not imply transversality.

\subsection*{How high an order is enough?}

For any $m\ge 2$, let the two teams require $x=0$ and $x-y^m=0$. At the origin
their differentials coincide, original $\mathrm{Tor}_1$ vanishes, and the
coordinate ring is $\mathbb{Q}[y]/(y^m)$. Fixing upward velocity $1$,
$x=0, y=t$ works through order $m-1$, yet regardless of higher $y$-corrections,
$[t^m]y^m=1$, so at order $m$ one team demands $x$-coefficient $0$ and the other
demands $1$. Without bounding equation degrees, no uniform finite order excludes
all such obstructions.

\section{Two rods (design change) --- moving the right anchor to reach a target height}\label{sec:10.3}

So far $t$ was a formal parameter comparing series coefficients. Now we specify
an actual target height: can we raise the central joint to height $3/5$ while
preserving both rod lengths exactly? Substituting $t=3/5$ into the second-order
truncation alone leaves a left residual of $t^4/4$, so we return to the exact
equations.

The difference of the two residuals is $(2+d)(2x-d)$. While the anchors stay in
left-to-right order ($d>-2$), this forces $x=d/2$, leaving
\[
(1+d/2)^2+y^2=1.
\]
Setting $s=y/(2+x)$ parametrizes the unit circle rational points through the
origin:
\[
x=\frac{-2s^2}{1+s^2},\qquad
y=\frac{2s}{1+s^2},\qquad
d=\frac{-4s^2}{1+s^2}.
\]
For $0\le s<1$, anchor order is preserved and both residuals vanish identically.
At $s=1/3$, $(x,y,d)=(-1/5,3/5,-2/5)$ gives horizontal rod projections of $4/5$
and exact length $1$. Substituting $s=t/2$ and reading through $t^2$ recovers
$x=-t^2/2, y=t, d=-t^2$ from Proposition~\ref{prop:10.1}.

To test reachability under another rational parametrization, we separately
restricted the right anchor to $d=-2r^2/(1+r^2)$ for rational $r$; for height
$3/5$, ArchSig returned $r=-1/2$ (and $r=1/2$ yields the same position; Sources,
item~[1]). That solve checks only reachability of the target height, not that
every intermediate point along the $s$-motion corresponds to a rational $r$.

In Chapter~\ref{chap:4}, the multiplier map $A(c,g,v)=(c+g,c+v)$ is linear, so
$A(w)=(r,s)$ implies $A(p+tw)=A(p)+t(r,s)$ for all $t\in\mathbb{Q}$ with no
second-order error at all. Restoring binary constraints on credit loops removes
that straight-line freedom.

\section{Twins on a circular stage --- why one full turn swaps them}\label{sec:10.4}

In the rods, an obstruction appeared locally right after motion began. Now we
satisfy local continuation everywhere and drop the assumption that going around
a loop returns to the starting state: even when every local step is consistent,
the global loop condition can fail.

Behind a circular stage of radius $5$, twins stand at opposite points $z=(x,y)$
and $-z$. A front dial displays
\[
P(x,y)=(x^2-y^2,\,2xy),
\]
or $P(z)=z^2$ in complex notation: radius $25$ and double the angle. Both $z$
and $-z$ produce the same display, exhausting the preimage. After the dial makes
one full turn, can the twin who started on the right stand on the right again?

\subsection*{Backstage starting point and dial velocity determine twin velocity}

As in \S\ref{sec:10.2}, compute the Jacobian of $P$:
\[
J_P(z)=\begin{pmatrix}2x&-2y\\2y&2x\end{pmatrix},\qquad
\det J_P(z)=4(x^2+y^2)=100.
\]
Every dial velocity uniquely determines the backstage velocity. At
$(a,b)=P(z)$, specifying tangent velocity $(-b,a)$ uniquely yields $(-y/2,x/2)$,
tangent to the backstage circle. Realizing a change of display starting from a
chosen backstage point is called a \textbf{lift}.

\subsection*{Tracking one full turn across four displays}

Stepping away from continuous motion first, give only four displays and a rule
for moving between adjacent ones (negating the bottom row gives the other
candidate at each display):

\begin{xltabular}{\linewidth}{@{}Lcccc@{}}
\toprule
Display & $A$ & $B$ & $C$ & $D$ \\
\midrule
\endhead
Dial position & $(25,0)$ & $(-7,24)$ & $(-25,0)$ & $(7,-24)$ \\
Backstage representative $z_i$ & $(5,0)$ & $(3,4)$ & $(0,5)$ & $(-4,3)$ \\
\bottomrule
\end{xltabular}

To forbid teleportation and enforce smooth steps to the closer candidate,
require each backstage step angle to be under $90^\circ$ (equivalently, positive
dot product between consecutive position vectors). Along $A,B,C,D,A$, the dot
products of the chosen representatives are $15, 20, 15, -20$: the first three
edges preserve sign, while the last edge must flip sign.

Thus the twin starting at $(5,0)$ over $A$ arrives at $(-5,0)$ after one turn,
and returns only after a second turn. The permutation induced on the two
candidates over the base point by transport around a loop is called
\textbf{monodromy}---here, swapping the two twins. Replacing $B$'s
representative flips the sign rule on both adjacent edges, leaving the full-turn
swap unchanged.

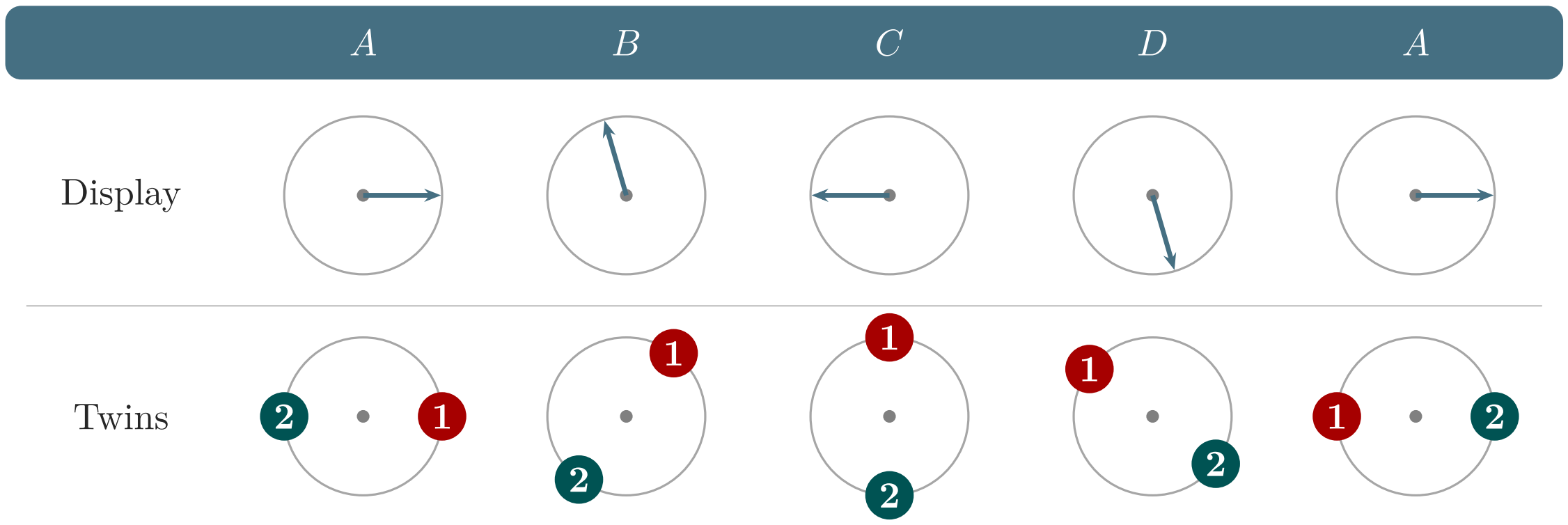
\begin{figure}[tbp]
\centering
\input{figures/10-lift}
\caption{Movement of the twins during one full turn of the front dial. As the
display goes from $A$ around the circle back to $A$, twin~1 travels from right
to left and twin~2 from left to right.}
\label{fig:10.2}
\end{figure}

In Figure~\ref{fig:10.2}, the dial returns to $A$ while twins~1 and~2 each
travel half a circle. Invertibility of the Jacobian at every point does not
guarantee that the starting and ending backstage states coincide.

In ArchSig we computed the preimages of the four displays, checked first-order
lifts at all eight points, and imposed the positive dot-product condition on
candidate choices across steps: one turn with return-to-start was unsatisfiable,
two turns with fixed start had a unique solution, and relaxing the angle bound on
any single edge allowed closing in one turn (Sources, item~[1]).

\subsection*{One full turn under continuous motion}

Continuously, write the dial path as $25e^{i\theta(t)}$ with continuous angle
$\theta(t)$ (by path lifting for the covering of the
circle~\cite[Proposition~1.30]{Hatcher02}). Starting at $5e^{i\theta(0)/2}$ lifts
to $5e^{i\theta(t)/2}$; any other continuous lift has ratio $\pm 1$, continuous
and equal to $1$ at $t=0$, hence identically $1$. When $\theta$ increases by
$2\pi k$, the endpoint multiplies the start by $(-1)^k$. Connecting the four
discrete frames along shorter arcs matches the discrete sign rule; allowing
extra full turns between frames changes the outcome, so finite frames do not
recover arbitrary continuous paths.

\section{The masked carousel --- conditions for preserving composition of rotations}\label{sec:10.5}

In the twin stage, one full turn always swapped the twins. Now allow swapping
externally indistinguishable states at each step: can we define a single
station-advance rule that returns to the exact same backstage state after one
full turn?

For instance, with two stations and two masks (red and blue), normal operation
$T$ advances $0\to 1$ unchanged and flips the mask on $1\to 0$. Spectators see
$1+1=0$, while backstage red becomes blue. Can we combine $T$ with an in-place
mask adjustment $U$ to form $S=TU^{-1}$ that cancels this discrepancy?

Think of a communication protocol whose public state returns to itself after $n$
steps, where advancing step by step and advancing in batches must yield the same
internal state. Whereas Chapter~\ref{chap:5} applied two edits to one version,
here we choose implementations of public operations so that every composition
is preserved.

Consider an $n$-station carousel ($n\ge 2$) with states $(i,a)$, where
$i\in\mathbb{Z}/n\mathbb{Z}$ and $a$ belongs to a nonempty finite set $L$ of
costume-and-mask labels. Normal operation $T$ advances the station by $1$,
applying a fixed permutation $p$ to $L$ only when wrapping from $n-1$ to $0$;
hence $T^n(i,a)=(i,p(a))$. Spectators see only the station. A one-station show
$S$ must satisfy:
\begin{enumerate}
\item $S$ is a bijection advancing every state to the next station.
\item $S$ commutes with normal operation: $ST=TS$.
\item One full turn restores labels as well: $S^n=1$.
\end{enumerate}
The first two conditions alone are met by $T$ (and $T^j$ for $j$-station
turns), while the third requires $n$ turns to act as the identity backstage.

\begin{proposition}[Rotations preserving composition]\label{prop:10.5}
Shows $S$ satisfying the three conditions are in bijection with label
permutations $r$ satisfying $r^n=p$.
\end{proposition}

\begin{proof}
Given $S$, $U=S^{-1}T$ fixes stations and commutes with $T$. Writing $U$'s
label permutation at each station, since $T$ preserves labels except at
$n-1\to 0$, adjacent stations share the same permutation $r$, and wrapping gives
$rp=pr$. Commutativity gives $U^n=S^{-n}T^n=T^n$, so $r^n=p$.

Conversely, if $r^n=p$, then $r$ commutes with $p=r^n$. Defining $U$ to apply
$r$ at every station gives $UT=TU$, and $S=TU^{-1}$ satisfies all three
conditions. The two maps are mutually inverse.
\end{proof}

\subsection*{Group-extension splittings and the 2-cocycle measuring composition discrepancy}

In Chapter~\ref{chap:4}, uncancelable linear residuals lived in $H^2$; here,
when the kernel is abelian, rotational composition discrepancies live in
\emph{group} cohomology $H^2$ (comparing products of operations rather than
linear sums).

Let $E$ be the group of all permutations commuting with $T$ that advance every
state by the same number of stations. Since each station is nonempty, the
station shift modulo $n$ defines a surjective group homomorphism
$\pi:E\to\mathbb{Z}/n\mathbb{Z}$ (with $\pi(T)=1$). Its kernel $K$ consists of
station-preserving permutations commuting with $T$---by the proof of
Proposition~\ref{prop:10.5}, applying one label permutation commuting with $p$
at every station. This assembles backstage mask operations $K$ and public
station shifts $\mathbb{Z}/n\mathbb{Z}$ into a \textbf{group extension}:
\[
1\longrightarrow K\longrightarrow E
\xrightarrow{\ \pi\ }\mathbb{Z}/n\mathbb{Z}\longrightarrow 1.
\]
Assigning a backstage lift to each public rotation while preserving composition
is a \textbf{splitting} of this extension, uniquely determined by the image $S$
of $1$.

Tentatively choose $s_i=T^i$ for $0\le i<n$. The discrepancy between $s_i s_j$
and $s_{(i+j)\bmod n}$ is the identity if $i+j<n$, and $p$ if $i+j\ge n$. When
$K$ is abelian, conjugation $s_i u s_i^{-1}$ is independent of the lifts and
equals $u$ (trivial action since $T$ commutes with $K$), so the discrepancy
defines a class in the second cohomology group
$H^2(\mathbb{Z}/n\mathbb{Z},K)$~\cite[\S2]{Conrad}. Specifically,
$c(i,j)=s_i s_j s_{i+j}^{-1}$ (indices modulo $n$) satisfies the
\textbf{2-cocycle condition}
\[
c(i,j)c(i+j,k)=c(j,k)c(i,j+k)
\]
from associativity of $(i+j)+k=i+(j+k)$. Replacing $s_i$ by $u_i s_i$
($u_i\in K$) multiplies $c(i,j)$ by $u_i u_j u_{i+j}^{-1}$; the cohomology class
vanishes if and only if all discrepancies can be removed simultaneously, i.e.\ a
splitting exists. When $K$ is nonabelian, we decide directly via
Proposition~\ref{prop:10.5}.

\section{Adding structure and resolving obstructions --- costume counts that cancel a mask swap}\label{sec:10.6}

Apply Proposition~\ref{prop:10.5} to see when adding structure resolves the
obstruction. For $2$ stations, $1$ costume, and red/blue masks, $p$ swaps the
two colors; both permutations on two labels square to the identity, so no square
root exists ($c(1,1)=p$ cannot be removed while keeping $s_0=1$).

Now add a second costume ($A$ and $B$) and allow swapping across costumes.
Applying the 4-cycle
\[
\text{Red A}\to\text{Red B}\to\text{Blue A}\to\text{Blue B}\to\text{Red A}
\]
twice swaps red and blue in both costumes, so taking $r$ to be this 4-cycle
works. Re-imposing costume preservation reverts to the unsolvable 2-label
problem on each costume: enlarging the permitted operations resolved the
obstruction.

\begin{corollary}[Costumes repeating the same swap]\label{cor:10.6}
With $m$ costumes where one full turn swaps red and blue in every costume, and
all label permutations are permitted, write $n=2^a b$ with $b$ odd. A
composition-preserving show exists if and only if $2^a\mid m$.
\end{corollary}

\begin{proof}
We prove this case of the general permutation-root
criterion~\cite[Theorem~3]{Leanos11} directly. Raising an $l$-cycle to the
$n$-th power splits it into $g=\gcd(l,n)$ cycles of length $l/g$. For all
resulting cycles to be transpositions (length $2$), we need $l=2g$, so
$\gcd(2g,n)=g$, forcing $n/g$ to be odd and hence $2^a\mid g$. Summing the
transpositions produced by all cycles gives $2^a\mid m$.

Conversely, partition the $m$ costumes into groups of $2^a$, list all reds then
all blues in the same costume order to form a $2^{a+1}$-cycle per group;
advancing by $n$ steps moves halfway around each cycle, swapping red and blue in
every costume, and Proposition~\ref{prop:10.5} applies.
\end{proof}

For $2$ stations, costume counts $1,2,3,4$ give no, yes, no, yes; for $4$
stations, $2$ costumes fail while $4$ succeed. Solvability is non-monotone in
$m$ because each added costume also adds a swap to $p$.

Extending to $7$ full-turn permutations across $n=2,\ldots,8$ stations ($49$
conditions), ArchSig lifted every individual rotation in all $49$ cases, finding
a composition-preserving splitting in $28$ cases and none in $21$; Python
enumeration of $n$-th roots over up to $8$ labels matched all $49$ verdicts
(Sources, item~[1]). In nonabelian-kernel cases, infeasibility means no
permitted permutation cancels the composition discrepancy.

\section{What should have been recorded --- twin swaps and boundary parity}\label{sec:10.7}

Returning to the twins without changing the $90^\circ$ angle rule, suppose we
want to know afterward whether they swapped. Must we save every dial reading?
We first see that knowing the sign-flipping edge on the 4-vertex cycle reduces
the record to $1$ bit, then generalize to $e-v+1$ bits on any connected graph
($v$ vertices, $e$ edges) when edge signs are specified afterward.

\begin{figure}[tbp]
\centering
\input{figures/06-twins}
\caption{Two walks with identical visit counts and the sign-flipping edge. Sign
reversal occurs only on edge $AD$: crossing $AD$ an odd number of times swaps
the twins, while crossing it an even number of times returns them.}
\label{fig:10.3}
\end{figure}
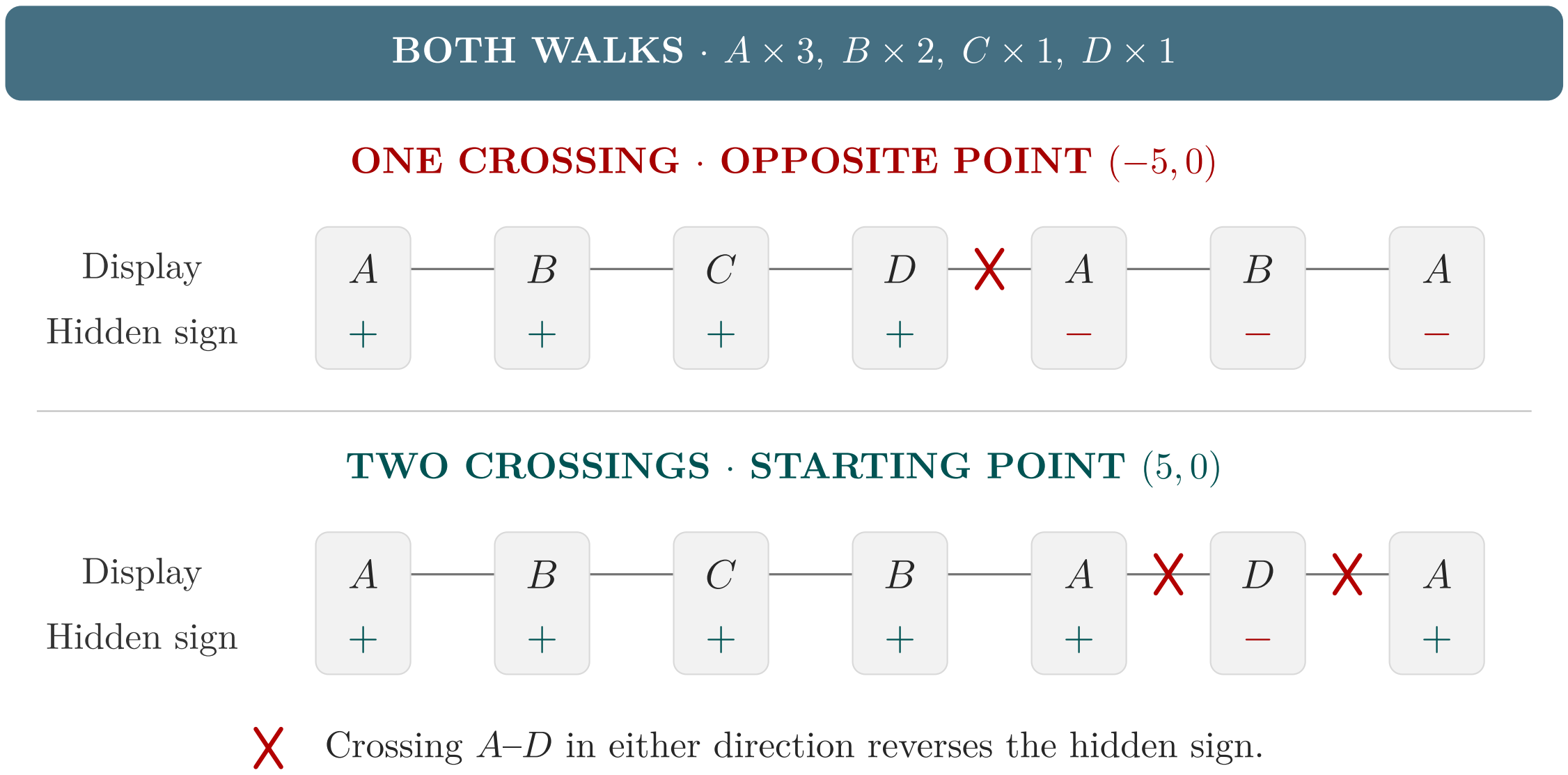

Suppose the dial moves $6$ steps from $A$ back to $A$, and we know only how
many times each display was visited. Both 7-frame walks in Figure~\ref{fig:10.3}
visit $A$ three times, $B$ twice, and $C,D$ once each.

\begin{xltabular}{\linewidth}{@{}p{0.26\linewidth}rL@{}}
\toprule
Front-dial walk & Crossings of edge $AD$ & Endpoint starting from $(5,0)$ \\
\midrule
\endhead
$ABCDABA$ & 1 & $(-5,0)$ \\
$ABCBADA$ & 2 & $(5,0)$ \\
\bottomrule
\end{xltabular}

Recording how transitions move between candidates instead of where the dial sits
exposes the difference.

\begin{proposition}[Determining the endpoint from a movement record]\label{prop:10.7}
On a finite undirected graph, assign two candidates $\pm z_i$ to each vertex $i$
and an edge sign $e_{ij}=e_{ji}\in\{1,-1\}$ so crossing $ij$ sends sign
$\sigma$ to $\sigma e_{ij}$. Whether a closed walk swaps candidates depends only
on the parity of total crossings of edges with $e_{ij}=-1$, independently of the
choice of representatives $z_i$.
\end{proposition}

\begin{proof}
Multiplying signs along the walk gives the product of $e_{ij}$ over traversed
edges. Replacing $z_i$ by $a_i z_i$ ($a_i=\pm 1$) replaces $e_{ij}$ by
$a_i e_{ij} a_j$; on a closed walk, every arrival and departure factor $a_i$
cancels in pairs.
\end{proof}

With the representatives of \S\ref{sec:10.4}, only edge $AD$ is negative, so
one bit initialized to $0$ and flipped upon every crossing of $AD$ decides any
closed walk of any length, whereas $0$ extra bits beyond visit counts fail by
the two walks above.

This connects directly to the bell cube of Chapter~\ref{chap:9}: labeling
negative edges $1$ and positive edges $0$, changing vertex representatives is
identical to flipping vertex colors. By Proposition~\ref{prop:9.1}, all edges
can be made positive if and only if every cycle has evenly many negative edges;
here the 4-cycle has an odd count, so the negative edge can be moved but never
eliminated.

At length $6$, returning to $A$ requires $1,3,$ or $5$ forward steps, giving
$6+20+6=32$ walks. Tracing all $8$ backstage states in Python showed that visit
counts split verdicts in $4$ of $12$ groups, while the $1$-bit crossing parity
agreed on both groups; ArchSig verified both sufficiency queries (Sources,
item~[1]). Walks longer than $6$ follow from Proposition~\ref{prop:10.7}.

\subsection*{Why the same $-1$ full-turn sign yields opposite conclusions for audio sources and twins}

In the audio ring, making the full-turn coefficient $-1$ allowed satisfying
every order; for the twins, $-1$ prevented returning to the starting state. Why?
When one full turn acts as $u\mapsto Pu+b$ with $P$ invertible, returning
requires $(1-P)u=b$. For the audio ring over $\mathbb{Q}$, $P=-1$ makes
$1-P=2$ invertible. For the twins, $b=0$ and the starting state is restricted
to $\{1,-1\}$, excluding the unique fixed point $0$. Knowing the sign product
without remembering which starting values are permitted cannot decide
returnability.

\subsection*{Minimum record bits when edge signs are specified afterward}

Now suppose we deploy one recording device on a connected finite simple
undirected graph (fixed base vertex, arbitrary closed walks allowing repeated
vertices and edges), record a walk first, and afterward must answer whether a
swap occurred for \emph{any} edge-sign assignment. Does one bit still suffice?

\begin{theorem}[Observations when the sign assignment is specified afterward]\label{thm:10.8}
On a connected finite simple undirected graph with $v$ vertices and $e$ edges,
the minimum fixed-length record required for this decision is $e-v+1$ bits. This
record can be updated online while reading a closed walk, and for any
subsequently specified sign assignment, the record of a concatenation of two
closed walks determines the combined answer.
\end{theorem}

\begin{proof}
Fix a spanning tree rooted at the base vertex. Re-choosing vertex
representatives from the root makes every tree edge positive without changing
closed-walk swaps (Proposition~\ref{prop:10.7}). Storing the crossing parity of
each of the $e-(v-1)=e-v+1$ non-tree edges lets us answer for any sign
assignment by summing the bits of edges that become negative after gauge-fixing
the tree; concatenating walks simply XORs the bit vectors.

Conversely, for each non-tree edge, walking from the root along the tree to one
endpoint, crossing that edge, and returning along the tree sets only that edge's
bit to $1$. Concatenating such walks realizes all $2^{e-v+1}$ bit vectors. For
any two distinct vectors, assigning $-1$ solely to one non-tree edge where they
differ yields opposite swap verdicts, forcing every encoding to distinguish
them.
\end{proof}

In Chapter~\ref{chap:9}'s bell cube, unremovable edge records live in
$\mathbb{F}_2^E/\mathrm{im}\,\partial$, which has dimension $e-v+1$ (since
$\ker\partial$ is 1-dimensional on a connected graph), with non-tree edges
providing coordinates. On the cube ($v=8, e=12$), the five fundamental cycles
of the five non-tree edges check realizability of a bell record, and
symmetrically five bits record a walk for arbitrary future sign assignments
(dropping to $1$ bit if signs are fixed in advance, or $0$ bits if all cycles
are known positive). \textbf{Checking a configuration against fixed cycles and
recording a walk for future configurations use the exact same five coordinates.}

\section{What should have been recorded in Geth}\label{sec:10.8}

In withdrawal migration, two histories can arrive at the same final version
while differing in what happened along the way. Suppose final balances are
saved, and for a target recipient we know the post-transaction balance $B$ and
positive total withdrawal $D>0$. How much of the change history can be answered
afterward?

\emph{Does the current version need repair?} In the whole-list 3-site model of
Chapter~\ref{chap:3}, comparing both final balances against $B+D$ suffices; if
both match, neither C nor GV needs repair. Allowing itemwise faults introduces
cross-item cancellation, which Chapter~\ref{chap:6} eliminated by choosing
amounts.

\emph{Which design scheme to report to the shared-function owner?} Restricted to
valid versions, reading the generation entry balance $x$ just before the shared
function suffices: $x=B$ is C, $x=B+D$ is GV ($1$ bit; if $D=0$ they coincide).

\emph{On which path did a double credit ever occur during migration?} No
inspection of the final version can tell. Comparing two single-step histories
from Chapter~\ref{chap:5} with $D>0$ (credit counts written as
$(\text{gen},\text{replay})$):

\begin{xltabular}{\linewidth}{@{}p{0.28\linewidth}p{0.20\linewidth}p{0.20\linewidth}L@{}}
\toprule
History & 1st intermediate & 2nd intermediate & Path with double credit \\
\midrule
\endhead
C $\to$ CG $\to$ G $\to$ GV & $(2,1)$ & $(1,0)$ & Generation \\
C $\to$ CV $\to$ V $\to$ GV & $(1,2)$ & $(0,1)$ & Replay \\
\bottomrule
\end{xltabular}

Both share start and end versions (and their entry balances), and even the
sequence of violating path counts is $(0,1,1,0)$ in both. For ``did generation
ever double-credit?'', one bit updated by logical OR whenever generation
increment equals $2D$ suffices (assuming every version is observed with no other
balance changes; these two histories are synthetic examples from the 3-site
model, not measured real commit histories).

For the twins, crossing an edge twice canceled the swap (XOR, where every bit is
its own inverse). A double credit occurring twice does not erase the fact that
it occurred (OR, where $1\lor 1=1$ has no inverse): even C $\to$ CG $\to$ C
leaves a mark. \textbf{Both what to observe and which operation combines
successive events are dictated by the question to be answered.}

\subsection*{What if the queried item and path are also specified afterward?}

As in Theorem~\ref{thm:10.8}, suppose the item and path to query are specified
afterward. We separate two costs: how many bits must be retained after
inspecting all versions, and how large the withdrawal amounts must be at each
version to build that record.

Use the $n$ independent items of Chapter~\ref{chap:6} (no rounding or overflow).
Start from all-C, flipping at most one switch across the entire list per step
(including $0$ flips), allowing intermediate invalid versions, and testing every
version with the same withdrawal list. Item $i$ double-credits on generation
when $c_i=g_i=1$, and on replay when $c_i=v_i=1$ (possibly both).

The migration model of \S\ref{sec:9.7} and the history model here differ in
intermediate-version rules and what width $w$ constrains:

\begin{xltabular}{\linewidth}{@{}p{0.18\linewidth}p{0.17\linewidth}p{0.25\linewidth}p{0.18\linewidth}L@{}}
\toprule
Model & Unit & Permitted states / steps & Observation & Decision \\
\midrule
\endhead
\S\ref{sec:9.7} (valid migration) & $n$ items (C or GV) & Flip $\le w$ switches/step, \textbf{valid at every step} & Pre-migration gen.\ entry increment (once) & Reachability and flip sequence to target \\
\addlinespace[3pt]
\S\ref{sec:10.8} (fault-allowing history) & $n$ items (all $8$ configs) & Start all-C, \textbf{faults allowed}; step width $\le w$ between observed versions & Sequence of final increment pairs across observed versions & Whether a double credit occurred at specified item \& path \\
\bottomrule
\end{xltabular}

\begin{theorem}[Record size and test amounts for inspecting histories]\label{thm:10.9}
Over histories of arbitrary length, we wish to answer from a final saved record
whether a double credit ever occurred at an item and path specified afterward.
\begin{enumerate}
\item When every version's configuration is readable, the minimum fixed-length
  retained record is $2n$ bits. Knowing the final version separately does not
  lower this bound.
\item Suppose only the final increment pair $(\Delta_G,\Delta_V)$ is observed
  at each version, using the same positive integer amounts $a_1,\ldots,a_n$
  throughout with no other balance changes to the account. These readings answer
  all queries if and only if $a_1,\ldots,a_n$ are pairwise distinct, giving a
  minimum single-block total of $n(n+1)/2$ Gwei.
\end{enumerate}
\end{theorem}

\begin{proof}
For~(1), maintaining one OR-updated bit per (item, path) pair achieves $2n$
bits. For the lower bound, start at all-C and return to all-C: for each item
$i$, toggling G on then off triggers only generation double-credit, and toggling
V on then off triggers only replay double-credit. Choosing independently for
each of the $2n$ pairs whether to perform the 2-step excursion or stay idle
produces $2^{2n}$ histories of equal length with identical start and end
versions and distinct answers, forcing $2n$ bits.

For~(2), take consecutive differences of increment pairs. Changing one switch on
item $i$ produces
\[
\begin{array}{cccc}
 & C & G & V\\
+ & (a_i,a_i) & (a_i,0) & (0,a_i)\\
- & (-a_i,-a_i) & (-a_i,0) & (0,-a_i).
\end{array}
\]
Which entry vanishes identifies the site ($C,G,V$), the sign identifies add
versus remove, and the magnitude uniquely identifies $i$ (zero difference means
no change). Since the start version is known, induction recovers every
configuration and builds the record of~(1). Conversely, if $a_i=a_j$ ($i\ne j$),
toggling G on then off on item $i$ versus item $j$ gives identical increment
pairs at every step yet opposite answers when querying item $i$. Taking
$1,2,\ldots,n$ minimizes the total to $n(n+1)/2$ Gwei.
\end{proof}

Part~(1) minimizes the final retained log size, not the working memory during
online decoding in~(2) (which also tracks the previous reading or current
configuration). Skipping even one intermediate version can hide a G-on/G-off
excursion completely.

\subsection*{How the required total changes when versions are skipped}

With amounts $1,2$ Gwei and increment pair $(2,2)$, Chapter~\ref{chap:6} could
not separate credit counts $(0,1)$ from $(2,0)$; knowing the previous version
was all-C with width $1$ gives difference $(-1,-1)$, uniquely identifying
removal of C on item~1. Bounding the step width strengthened sum-only
observations.

Now allow multiple switches to change between adjacent observed versions, asking
whether a double credit occurred in \emph{some observed version} (an unobserved
version can never be guaranteed recoverable).

With no width limit, the minimum total returns to $(3^n-1)/2$ Gwei. Upper bound:
ternary amounts (Chapter~\ref{chap:6}). Lower bound: consider 2-step histories
from all-C to an arbitrary intermediate version and back to all-C, keeping
replay count $1$ on every item while setting generation count freely to
$0,1,2$ via V, C, or CG. If two distinct ternary vectors give the same weighted
sum, either their $2$-positions already differ (splitting double-credit
queries), or they share $2$-positions and differ between $0$ and $1$, in which
case replacing every entry $x_i$ by $2-x_i$ preserves sum equality while making
their $2$-positions differ. Thus all $3^n$ ternary vectors must be separated,
forcing $2T+1\ge 3^n$.

\subsection*{What is required when up to two sites can change per step?}

At width $1$, distinct amounts sufficed. At width $2$, with amounts $1,2,3$
Gwei, adding G on items $1$ and $2$ produces the same increment difference
$(3,0)$ as adding G on item $3$ alone.

\begin{theorem}[Relation between change width and amounts]\label{thm:10.10}
In Theorem~\ref{thm:10.9}(2), let the maximum number of switch flips per step be
a positive integer $w$, allowing intermediate faults and starting from all-C.
The sequence of increment pairs decides for all histories whether a double
credit ever occurred at any subsequently specified item and path if and only if
there is no nonzero integer vector $b$ satisfying
\[
\sum_{i=1}^n a_i b_i = 0,\qquad
|b_i|\le 2,\qquad
\sum_{i=1}^n |b_i|\le 2w.
\]
\end{theorem}

\begin{proof}
\emph{Sufficiency.} Take the first step where two histories with identical
increment-pair sequences differ in per-item credit counts on some path, and let
$b\ne 0$ be their difference vector on that path. Equal readings give
$\sum a_i b_i=0$; credit counts in $\{0,1,2\}$ give $|b_i|\le 2$; since both
histories matched at the previous step and each flip changes one item's count on
the path by at most $1$, $\sum |b_i|\le 2w$, contradicting the hypothesis. Thus
all credit-count sequences agree, determining every double credit (count $2$)
even if configurations themselves are not recovered.

\emph{Necessity.} For $w=1$, positive amounts admit such a $b$ iff two amounts
are equal (Theorem~\ref{thm:10.9}). Assume $w\ge 2$ and let $b\ne 0$ satisfy the
relations. First, item by item, run either C $\to$ G $\to$ C or C $\to$ G $\to$
GV (each step uses $\le 2$ flips, both giving count pairs
$(1,1)\to(1,0)\to(1,1)$ with no double credit), preparing each item in each
history to be C or GV as desired while keeping readings identical.

Now write the final step's generation-count changes from $1$ as
$\alpha_i,\beta_i\in\{-1,0,1\}$ (adding G to C gives $+1$; removing G from GV
gives $-1$; replay stays $1$), chosen so $\alpha_i-\beta_i=b_i$:
\begin{itemize}
\item At the $k$ positions with $|b_i|=2$, move in opposite directions in the
  two histories ($k$ flips each).
\item At positions with $|b_i|=1$, split them between the two histories so that
  each position moves in only one history (at most $w-k$ assigned to the first
  via $(\alpha_i,\beta_i)=(b_i,0)$ and the remaining at most $w-k$ to the
  second via $(0,-b_i)$); since there are at most $2(w-k)$ such positions, each
  history receives at most $w-k$ flips. Leave all other items unchanged.
\end{itemize}
If no $+1$ occurs, negate $b,\alpha,\beta$ beforehand. Since
$\sum a_i(\alpha_i-\beta_i)=0$, the final readings match, while any position
with $+1$ double-credits in exactly one history.
\end{proof}

For $w\ge n$, the last inequality is automatic and the condition coincides with
separating all ternary vectors. For $n=3$, we tested all unordered sets of
distinct positive integer amounts up to the minimum total (Sources, item~[8]):

\begin{xltabular}{\linewidth}{@{}rrLr@{}}
\toprule
Change width $w$ & Sets tested & Unique valid set (Gwei) & Min.\ total (Gwei) \\
\midrule
\endhead
1 & 1 & 1, 2, 3 & 6 \\
2 & 23 & 1, 3, 8 & 12 \\
3 & 31 & 1, 3, 9 & 13 \\
\bottomrule
\end{xltabular}

For $1,3,8$ Gwei, $2\cdot 1+2\cdot 3-8=0$ has $\ell_1$-norm $5$, appearing only
at $w=3$. Independently in Python, we ran a product-graph search over pairs of
histories on all $8^3=512$ configurations tracking both current configurations
and double-credit sets; all $55$ cases matched the algebraic criterion.

\subsection*{Capping change width at 2 avoids exponential growth}

\begin{corollary}[Growth of the minimum total at width 2]\label{cor:10.11}
Without upper bounds on item count or integer size, the minimum single-block
total at width $2$ is $\Theta(n^3)$ (bounded above and below by positive
constant multiples of $n^3$).
\end{corollary}

\begin{proof}
\emph{Lower bound.} Sort amounts ascending. All unordered 2-element sums (with
repetition) among the first $j$ items must be distinct (a Sidon condition), else
their difference violates Theorem~\ref{thm:10.10}. Since these $j(j+1)/2$
positive integers are at most $2a_j$, we have $a_j\ge j(j+1)/4$, summing to at
least $n(n+1)(n+2)/12$.

\emph{Upper bound.} The Sidon condition alone is insufficient: $1,4,6$ has
distinct 2-sums yet $1+1+4=6$. We must also exclude $a_i=a_j+a_k$ and
$a_i=a_j+a_k+a_\ell$ (with indices not necessarily distinct). For $n\ge 2$, choose a prime $p$ with $n<p\le 2n$
(Bertrand's postulate~\cite{Ramanujan19}), and let $r_i$ be the least
nonnegative remainder of $i^2\bmod p$ for $i=0,\ldots,n-1$. Adapting the
Erd\H{o}s--Tur\'an Sidon construction $2pi+r_i$~\cite[\S3.5]{OBryant04} (there
given for $1\le i<p$) to include $i=0$ and setting
\[
a_{i+1}=3(2p\cdot i+r_i)+1
\]
gives $a_{i+1}\equiv 1\pmod 3$, immediately excluding 1-vs-2 and 1-vs-3 sums.
If two 2-sums agree, subtracting $2$ and dividing by $3$ equates two sums of
$2pi+r_i$; since $r_i+r_j<2p$, quotient and remainder modulo $2p$ equate both
$i+j$ and $r_i+r_j$, hence $i+j$ and $i^2+j^2\pmod p$. As $p$ is odd, $ij\pmod p$
also matches, so the quadratic roots $\{i,j\}$ coincide modulo $p$ and hence as
integers since $0\le i,j<p$.

Since all $a_i$ are distinct and positive, no nontrivial relation of $\ell_1$-norm
$\le 4$ exists. Each $a_i\le 6pn$, giving total at most $12n^3$. For $n=1$, $1$
Gwei suffices.
\end{proof}

For $n=16$, $p=17$ gives a width-2 total of $12{,}661$ Gwei (one sufficient
design, compared with minimum $136$ Gwei at width $1$ and $21{,}523{,}360$ Gwei
unrestricted---all per-version test totals, not cumulative history cost or
runtime).

\subsection*{Reading differences from the saved measurements of Chapter~\ref{chap:7}}

Re-indexing the Chapter~\ref{chap:7} measurements across all $64$ two-item
configurations for amounts $(1,1),(1,2),(1,3),(1,6),(1,7)$ Gwei (Sources,
item~[5]): first, fixing a known current configuration and allowing $0$ or $1$
switch flip yields $64\cdot 7=448$ transitions grouped by (current config,
increment-pair difference); second, unrestricted transitions group next versions
by increment pair alone. In both, the answer is the set of double-crediting
(item, path) pairs in the next version:

{\small\begin{xltabular}{\linewidth}{@{}Lrrrrr@{}}
\toprule
2nd item (Gwei) & Width $\le 1$ groups & Multi next-cfg & Split verdicts & Unrest.\ pairs & Split verdicts \\
\midrule
\endhead
1 & 352 & 96 & 78 & 19 & 10 \\
2 & 448 & 0 & 0 & 37 & 12 \\
3 & 448 & 0 & 0 & 49 & 0 \\
6 & 448 & 0 & 0 & 49 & 0 \\
7 & 448 & 0 & 0 & 49 & 0 \\
\bottomrule
\end{xltabular}}

At $1,2$ Gwei, unrestricted transitions split in $12/37$ readings, whereas
width $1$ recovers even the next configuration uniquely. At $1,1$ Gwei, not all
$96$ multi-configuration groups split verdicts---the same separation of recovery
and decision seen in \S\ref{sec:8.1}. (The $448$ transitions are assembled from
the per-configuration table, checking one step of Theorem~\ref{thm:10.9};
arbitrary length follows from the inductive proof.)

\subsection*{Running three versions sequentially on the same input}

Next we executed synthetic three-version sequences (before, middle, after)
directly in the test Geth implementation, generating and replaying one block per
version from the same parent state (not carrying balances across versions), and
querying the set of (item, path) pairs double-crediting in any of the three
versions (Sources, item~[9]).

For $16$ items starting and ending at all-C: width~$1$ used all $48$ single-flip
round trips plus $1$ no-change history ($49$ total); width~$2$ used adding G on
items $1,2$ versus adding G on item $3$ plus no-change ($3$ total). For $2$
items, both histories started at all-C, removed all credits in the middle, and
ended at either (item~1 G, item~2 V) or (item~1 CV, item~2 none), with only the
latter double-crediting on item~1 replay:

\begin{xltabular}{\linewidth}{@{}rrLrrr@{}}
\toprule
Items & Width & Amounts (Gwei) & Histories & Distinct 3-version obs.\ seqs & Split verdicts \\
\midrule
\endhead
16 & 1 & $1$--$16$, total $136$ & 49 & 49 & 0 \\
16 & 1 & 2nd also $1$, total $135$ & 49 & 46 & 2 \\
16 & 2 & $1$--$16$, total $136$ & 3 & 2 & 1 \\
16 & 2 & Ternary, total $21{,}523{,}360$ & 3 & 3 & 0 \\
2 & 2 & 1, 2 & 2 & 1 & 1 \\
2 & 2 & 1, 3 & 2 & 2 & 0 \\
\bottomrule
\end{xltabular}

In row~1, decoding via Theorem~\ref{thm:10.9} recovered every configuration
across all $98$ steps ($49\times 2$). In row~2, removing C caused no double
credit, so splits occurred only on G-addition and V-addition (one each). In the
2-item rows, $1,2$ Gwei ended at $(1,2)$ in both histories, whereas $1,3$ Gwei
separated them into $(1,3)$ and $(1,2)$.

In ArchSig we checked across all six conditions whether the OR of double credits
was determined by all three increment pairs versus by the final increment pair
alone: all $12$ verdicts matched Python (final pair alone split in all four
16-item conditions). A split finite sample refutes sufficiency; non-splitting
samples do not prove arbitrary-length sufficiency, which rests on
Theorem~\ref{thm:10.10}.

\subsection*{Conditions for discarding history and updating a record online}

Finally, when may we merge two histories mid-way and update a compact record
using only the next observation? For one withdrawal item, compare
C $\to$ CG $\to$ C and C $\to$ CV $\to$ C: both are now at C and both have
double-credit path count $1$. Appending the same continuation C $\to$ CG $\to$ C
separates their counts into $1$ and $2$:

\begin{xltabular}{\linewidth}{@{}p{0.26\linewidth}rp{0.28\linewidth}r@{}}
\toprule
Past history & Paths so far & Paths after C $\to$ CG $\to$ C & Final count \\
\midrule
\endhead
C $\to$ CG $\to$ C & 1 & Generation & 1 \\
C $\to$ CV $\to$ C & 1 & Generation and replay & 2 \\
\bottomrule
\end{xltabular}

Even if only the final count is desired, online updating must remember
\emph{which} path double-credited. Generally, comparing histories ending at the
same current state, two histories can share a carried-over record if and only if
they yield the same answers on every common continuation---the Myhill--Nerode
right-congruence argument~\cite{Kozen} adapted to track current state and
multiple post-hoc queries.

Applying this to $n$ items shows that even if the sole final query is ``how many
(item, path) pairs ever double-credited?'', \textbf{even when the current
configuration is known, online updating still requires at least $2n$ bits of
auxiliary history state:} for any
two distinct subsets produced at all-C as in Theorem~\ref{thm:10.9}, picking a
pair in one subset but not the other and running excursions on all remaining
$2n-1$ pairs separates the final counts into $2n$ and $2n-1$. Once execution is
known to have ended, only the final count ($2n+1$ values) needs to be stored.

\section{Summary of Part III}\label{sec:10.9}

\emph{What equivalences allow decisions to carry over?} Deciding without full
recovery requires the answer to stay constant across each observation fiber. In
Chapter~\ref{chap:8}, triple-hit presence was decided even with two beat types
remaining up to rotation and reflection; in Chapter~\ref{chap:10}, the same
condition applied to histories. In withdrawals, inferring edits from anomaly
counts relied on fixed test weights and on nonzero integer differences never
vanishing when doubled; one clock isolated 2-torsion, and two clocks isolated
adaptive weight selection.

\emph{What must be saved to move from repair to the next question?} Beyond one
solution, one saves the operations moving between solutions and the quantities
they preserve. In Chapter~\ref{chap:9}, differences of bell repairs yielded
silent migrations, and shared linear forms revealed what to compare when audio
orders change. In Chapter~\ref{chap:10}, retaining the space of first-order
cancelable errors decided whether higher-order errors could be canceled. Saving
only a yes/no feasibility bit discards all of this.

\begin{xltabular}{\linewidth}{@{}p{0.18\linewidth}p{0.24\linewidth}p{0.26\linewidth}L@{}}
\caption{Conditions linking questions across subjects.}\label{tab:10.1}\\
\toprule
Subject & Initial information & Next question asked & Conditions governing the outcome \\
\midrule
\endfirsthead
\toprule
Subject & Initial information & Next question asked & Conditions governing the outcome \\
\midrule
\endhead
Withdrawals and clocks & Weighted sums of item responses & Whether count gives positions and repair directions & Full ternary states, fixed weights, 2-torsion differences \\
\addlinespace[3pt]
Rhythms and cards & Candidates sharing aggregates or answers & Whether property or minimum edit is determined & Quotienting at recovery, upper bound on errors \\
\addlinespace[3pt]
Red-blue box & Short operation-trace records & Whether an untested sequence violates requirements & Linearity, dimension bound, basis-fixing records \\
\addlinespace[3pt]
Cube and withdrawals & Two requirement-satisfying schemes & Whether migration can stay valid at every step & Simultaneous change width and per-step constraints \\
\addlinespace[3pt]
Flags and audio ring & Responses selectable by each team & Whether globally consistent choices exist & Each side's information, linear forms fixed by both sides \\
\addlinespace[3pt]
Rods and multipliers & First-order response & Whether a finite change is realizable & Higher-order residuals, permitted coefficient domain \\
\addlinespace[3pt]
Twins and masks & Local lifts of moves & Whether one turn returns, or composition holds & Step restrictions, permitted label permutations \\
\addlinespace[3pt]
Twins and histories & Step or version observations & What record must be kept for histories & Parity of swaps versus presence of violations \\
\bottomrule
\end{xltabular}

\emph{What holds independently of the subject?} Observational sufficiency and
common choices need only sets and maps. Linear repair and deformation need a
permitted correction space and its map to residual changes. Composition-preserving
choices need operations and their relations. Separating realizations,
observations, and permitted changes in SHIGURE clarifies exactly which structure
each new question demands.

\emph{How withdrawal tests can be redesigned.} When one observation is
insufficient, three levers exist: adding observation points, choosing inputs,
and exploiting relations between adjacent versions. Chapter~\ref{chap:6} chose
amounts for any single unknown version; Proposition~\ref{prop:6.7} added the
entry balance to recover full configurations at far lower total;
Chapter~\ref{chap:9} showed that even on valid versions, prescribing migration
requires changing the observation point; Chapter~\ref{chap:10} showed that
without entry balances, final balances alone recover all changes at width~$1$,
while at width~$\ge 2$, amounts satisfying Theorem~\ref{thm:10.10} decide
double-credit histories without recovering individual switches.

\begin{xltabular}{\linewidth}{@{}p{0.34\linewidth}Lr@{}}
\toprule
Question on 16 items to one account & Observation point and version assumptions & Min.\ total / block (Gwei) \\
\midrule
\endhead
Signed minimum edit on any version & Both final balances, single version & 21,523,360 \\
Full configuration and edit on any version & Both final balances + gen.\ entry, single version & 65,535 \\
Flip sequence from valid version to target & Gen.\ shared-function entry, width 3 allowed & 65,535 \\
Any double-crediting (item, path) & Both final balances, all-C start, width 1 & 136 \\
Any double-crediting (item, path), any width & Both final balances, all-C start, unrestricted width & 21,523,360 \\
\bottomrule
\end{xltabular}

Which lever works is governed by three geometric conditions: whether two
realizations can share an observation, whether the same edit applies to both,
and whether common continuations preserve answer equality. Single-shot decisions
need agreement on the fiber; online history summarization across evolving
versions requires that agreement to survive every continuation. That is why
the family of realizations built during initial design and diagnosis should be
kept together with its changes and their composition.

The cross-domain calculations are models constructed to pinpoint the conditions
and boundaries linking questions; ArchSig solutions under given Laws, auxiliary
strategy comparisons, and paper proofs for arbitrary length have been kept
strictly distinct. The Geth measurements in Chapter~\ref{chap:7} do not by
themselves establish performance or reuse rates on other software. Yet when
bringing the same framework to another system, the first step is already fixed:
examine how the same observation partitions the differences that can actually
occur versus the differences needed for the next decision.

\subsection*{Sources and reproduction materials}

\begin{itemize}
\item[{[1]}] Linkage, twins, and carousel calculations (\texttt{applications/\allowbreak{}replay/\allowbreak{}motion.py}), all $32$ walks (\texttt{applications/\allowbreak{}data/\allowbreak{}paths.csv}), $49$ composition/permutation conditions (\texttt{applications/\allowbreak{}data/\allowbreak{}carousel.csv}), and reproduction instructions (\texttt{applications/\allowbreak{}replay/\allowbreak{}README.md}). Withdrawal comparisons use the placements and coefficients of Chapters~\ref{chap:3}, \ref{chap:4}, and~\ref{chap:5}.
\item[{[2]}] Hatcher~\cite[Proposition~1.30 and following path lifting]{Hatcher02}, used for continuous angle selection.
\item[{[3]}] Conrad~\cite[\S2]{Conrad} (abelian-kernel extensions and second cohomology); Lea\~nos, Moreno, and Rivera-Mart\'inez~\cite[Theorem~3]{Leanos11} (existence of $m$-th roots of permutations).
\item[{[4]}] The Stacks Project~\cite[Tags 00NQ, 09CC, 02JN]{Stacks} (regular local rings and regular sequences, Koszul complex criterion, dimension drop by regular sequences), used in Proposition~\ref{prop:10.4}.
\item[{[5]}] Verification of higher-order corrections, cycles, itemwise changes, and double-credit histories (\texttt{applications/\allowbreak{}replay/\allowbreak{}bridges.py}); joining saved increment pairs (\texttt{geth/\allowbreak{}positions/\allowbreak{}data/\allowbreak{}observed.csv}) and configuration table (\texttt{geth/\allowbreak{}positions/\allowbreak{}data/\allowbreak{}outcomes.csv}) by ID to re-aggregate the five two-item conditions. Test amounts follow paper bounds and constructions on the Chapter~\ref{chap:6} model.
\item[{[6]}] Kozen~\cite{Kozen} (Myhill--Nerode theorem and right-invariant equivalence relations in the introduction), used for online history lower bounds.
\item[{[7]}] Ramanujan~\cite{Ramanujan19} (proof of Bertrand's postulate), used to pick the prime $p$ in Corollary~\ref{cor:10.11}.
\item[{[8]}] Exhaustive 3-item search (\texttt{applications/\allowbreak{}replay/\allowbreak{}history.py}) and output (\texttt{applications/\allowbreak{}data/\allowbreak{}history.csv}); run \texttt{python3 -B applications/\allowbreak{}replay/\allowbreak{}history.py | diff -u applications/\allowbreak{}data/\allowbreak{}history.csv -} from the paper directory (Python~3.11+ standard library, optimization disabled; per-item digits sum $1,2,4$ for C, G, V). Amount relations and counterexample histories were searched independently, so they need not represent the same collision.
\item[{[9]}] Three-version execution steps (\texttt{geth/\allowbreak{}probes/\allowbreak{}README.md}), increment pairs and switches (\texttt{geth/\allowbreak{}probes/\allowbreak{}data/\allowbreak{}history.csv}), ArchSig input generation (\texttt{geth/fibers/run.py}), and per-disclosure verdicts (\texttt{geth/\allowbreak{}fibers/\allowbreak{}data/\allowbreak{}history.csv}), fixing history length at three versions while varying amounts or disclosed versions.
\item[{[10]}] O'Bryant~\cite[\S3.5]{OBryant04}, referenced for the Erd\H{o}s--Tur\'an quadratic-residue Sidon construction ($1\le i<p$).
\end{itemize}

%% file: figures/10-hinge.tex
% A vertical motion and an exact solution.
% Redrawn in TikZ from ../../figures/10-hinge.svg.
\begin{tikzpicture}[
    x=1mm, y=1mm,
    guide/.style={dashed, semithick, draw=black!45},
    pin/.style={circle, fill=white, draw=cyan!35!black, line width=1pt, minimum size=2.8mm, inner sep=0pt},
    jointa/.style={circle, fill=red!65!black, minimum size=3.2mm, inner sep=0pt},
    jointb/.style={circle, fill=teal!65!black, minimum size=3.2mm, inner sep=0pt},
    lbl/.style={font=\small\bfseries, text=black!85},
    body/.style={font=\small, text=black!85}
  ]
  % Top banner
  \fill[rounded corners=1.5mm, fill=cyan!40!black] (0,42) rectangle (148,50);
  \node[font=\small\bfseries, text=white] at (37,46)  {FIXED ANCHORS};
  \node[font=\small\bfseries, text=white] at (111,46) {MOVABLE RIGHT ANCHOR};
  \draw[white!70!cyan] (74,43.5) -- (74,48.5);
  \draw[black!25]      (74,2)    -- (74,39);

  % Left: Fixed anchors (1 unit = 25mm, origin at x=37, y=16)
  \draw[guide] (12,16) -- (62,16);
  \draw[guide] (37,16) -- (37,29);
  \draw[line width=1.6pt, line join=round, draw=red!65!black] (12,16) -- (37,29) -- (62,16);
  \node[pin]    at (12,16) {};
  \node[pin]    at (62,16) {};
  \node[jointa] at (37,29) {};

  \node[lbl]  at (37,33.5) {$(0, t)$};
  \node[body] at (40.5,21.5) {$t$};
  \node[body] at (12,11)   {$-1$};
  \node[body] at (62,11)   {$1$};
  \node[body] at (37,4)    {Each squared length is $1 + t^2$.};

  % Right: Movable right anchor (1 unit = 25mm, origin at x=111, y=16)
  \draw[guide] (86,16)  -- (136,16);
  \draw[guide] (106,16) -- (106,31);
  \draw[line width=1.6pt, line join=round, draw=teal!65!black] (86,16) -- (106,31) -- (126,16);
  \draw[-{Stealth[length=4pt]}, thick, draw=teal!65!black] (136,16) -- (128,16);
  \node[pin]    at (86,16)  {};
  \node[pin]    at (126,16) {};
  \node[jointb] at (106,31) {};

  \node[lbl]  at (106,35.5) {$(-1/5,\, 3/5)$};
  \node[body] at (111,21.5) {$3/5$};
  \node[body] at (86,11)    {$-1$};
  \node[body] at (126,11)   {$3/5$};
  \node[body] at (136,11)   {$1$};
  \node[body] at (111,4)    {Each squared length is $(4/5)^2 + (3/5)^2 = 1$.};
\end{tikzpicture}

%% file: figures/10-lift.tex
% One turn on the display, half a turn behind the stage.
% Redrawn in TikZ from ../../figures/10-lift.svg.
\begin{tikzpicture}[
    x=1mm, y=1mm,
    orbit/.style={semithick, draw=black!35},
    centerdot/.style={circle, fill=black!50, minimum size=1.2mm, inner sep=0pt},
    hand/.style={-{Stealth[length=4.5pt, width=3.5pt]}, line width=1.3pt, draw=cyan!40!black},
    twin1/.style={circle, fill=red!65!black, minimum size=4.6mm, inner sep=0pt, font=\small\bfseries, text=white},
    twin2/.style={circle, fill=teal!65!black, minimum size=4.6mm, inner sep=0pt, font=\small\bfseries, text=white},
    lbl/.style={font=\small, text=black!85}
  ]
  % Top banner
  \fill[rounded corners=1.5mm, fill=cyan!40!black] (0,42) rectangle (148,49);
  \foreach \x/\l in {34/A,59/B,84/C,109/D,134/A} {
    \node[font=\small\bfseries, text=white] at (\x,45.5) {$ \l $};
  }

  % Row 1: Display
  \node[lbl] at (11,31) {Display};
  \foreach \x/\ang in {34/0, 59/106.2602, 84/180, 109/286.2602, 134/0} {
    \draw[orbit] (\x,31) circle (7.5);
    \node[centerdot] at (\x,31) {};
    \draw[hand] (\x,31) -- ++(\ang:7.4);
  }

  % Divider
  \draw[black!25] (2,20.5) -- (146,20.5);

  % Row 2: Twins
  \node[lbl] at (11,10) {Twins};
  \foreach \x/\ang in {34/0, 59/53.1301, 84/90, 109/143.1301, 134/180} {
    \draw[orbit] (\x,10) circle (7.5);
    \node[centerdot] at (\x,10) {};
    \node[twin1] at ({\x + 7.5*cos(\ang)}, {10 + 7.5*sin(\ang)}) {1};
    \node[twin2] at ({\x + 7.5*cos(\ang+180)}, {10 + 7.5*sin(\ang+180)}) {2};
  }
\end{tikzpicture}

%% file: figures/06-twins.tex
% Same visit counts, different endpoints.
% Redrawn in TikZ from ../../figures/06-twins.svg.
\begin{tikzpicture}[
    x=1mm, y=1mm,
    frame/.style={rounded corners=1.2mm, fill=black!5, draw=black!15},
    track/.style={semithick, draw=black!55},
    ltr/.style={font=\normalsize\bfseries, text=black!85},
    possign/.style={font=\normalsize\bfseries, text=teal!65!black},
    neg/.style={font=\normalsize\bfseries, text=red!65!black},
    lbl/.style={font=\small, text=black!80},
    head/.style={font=\small\bfseries},
    xmark/.style={line width=1.2pt, line cap=round, draw=red!70!black}
  ]
  % Top banner
  \fill[rounded corners=1.5mm, fill=cyan!40!black] (0,64) rectangle (148,73);
  \node[font=\small\bfseries, text=white] at (74,68.5)
    {BOTH WALKS $\cdot$ $A \times 3,\; B \times 2,\; C \times 1,\; D \times 1$};

  % --- Track 1: One crossing ---
  \node[head, text=red!65!black] at (74,58)
    {ONE CROSSING $\cdot$ OPPOSITE POINT $(-5, 0)$};

  \draw[track] (34,48) -- (136,48);
  \foreach \x in {34,51,68,85,102,119,136} {
    \draw[frame] (\x-4.5,38.5) rectangle (\x+4.5,52);
  }
  \node[lbl] at (13,48)   {Display};
  \node[lbl] at (13,41.8) {Hidden sign};

  \foreach \x/\l in {34/A,51/B,68/C,85/D,102/A,119/B,136/A} {
    \node[ltr] at (\x,48) {$\l$};
  }
  \foreach \x in {34,51,68,85} {
    \node[possign] at (\x,41.8) {$+$};
  }
  \foreach \x in {102,119,136} {
    \node[neg] at (\x,41.8) {$-$};
  }
  % Crossing mark between D (85) and A (102)
  \draw[xmark] (92.3,49.8) -- (94.7,46.2) (94.7,49.8) -- (92.3,46.2);

  % Divider
  \draw[black!25] (3,34.5) -- (145,34.5);

  % --- Track 2: Two crossings ---
  \node[head, text=teal!65!black] at (74,29)
    {TWO CROSSINGS $\cdot$ STARTING POINT $(5, 0)$};

  \draw[track] (34,19) -- (136,19);
  \foreach \x in {34,51,68,85,102,119,136} {
    \draw[frame] (\x-4.5,9.5) rectangle (\x+4.5,23);
  }
  \node[lbl] at (13,19)   {Display};
  \node[lbl] at (13,12.8) {Hidden sign};

  \foreach \x/\l in {34/A,51/B,68/C,85/B,102/A,119/D,136/A} {
    \node[ltr] at (\x,19) {$\l$};
  }
  \foreach \x in {34,51,68,85,102,136} {
    \node[possign] at (\x,12.8) {$+$};
  }
  \node[neg] at (119,12.8) {$-$};

  % Crossing marks between A (102)--D (119) and D (119)--A (136)
  \draw[xmark] (109.3,20.8) -- (111.7,17.2) (111.7,20.8) -- (109.3,17.2);
  \draw[xmark] (126.3,20.8) -- (128.7,17.2) (128.7,20.8) -- (126.3,17.2);

  % Legend
  \draw[xmark] (23.8,4.3) -- (26.2,0.7) (26.2,4.3) -- (23.8,0.7);
  \node[font=\small, text=black!85, anchor=west] at (29,2.5)
    {Crossing $A$--$D$ in either direction reverses the hidden sign.};
\end{tikzpicture}

%% file: 11-related-work.tex
\chapter*{Related Work}
\addcontentsline{toc}{chapter}{Related Work}

Under the SHIGURE framework, which introduces schemes and stacks into Algebraic Architecture Theory (AAT), this paper connects diagnosis, repair, task division, composition, migration, and test design accompanying a specification change on a single geometry.
Among the preceding works \emph{Rising Sea}~\cite{RisingSea} and \emph{SAGA}~\cite{SAGA}, the former established the foundational theory for comparing designs by specifying observations and operations to be preserved, while the latter formulated the condition for part-by-part repairs to be globally compatible as cohomology.
The distinctive feature of the present paper is that it connects these theories to an implementation (ArchSig~\cite{ArchSig060}) and a single open-source software case study (EIP-4895~\cite{EIP4895} in Geth~\cite{GethPre,GethIntro}), and simultaneously broadens the subject matter to other domains in order to isolate the hypotheses that sustain the links among questions.

Below we organize the correspondence with prior work according to the main questions treated in Parts~I--III.
Throughout, we distinguish known mathematical results, applications to specific subjects, and the propositions and empirical findings newly established in this paper.

\section{Observational diagnosability and sufficiency of decisions}\label{sec:R.1}

The criterion of whether a desired answer remains constant on a pair of realizations returning the same observed value (an observation fiber) corresponds directly to prior work in diagnosis and decision making.

\paragraph{Diagnosability and preconditions for repair.}
Pucel et al.~\cite[Definitions~4 and~5, \S4, \S5.3]{Pucel08} formulated diagnosability as the condition that the truth value of a target property does not split across states yielding the same observation (equivalently, that the set of states satisfying the property is a union of observational equivalence classes).
They further distinguished identifying the fault type from knowing whether the precondition of a specific repair is satisfied.
Proposition~\ref{prop:1.14} of this paper (constancy of an answer on observation fibers) coincides with this criterion when the question is Boolean.

\paragraph{Common decisions across multiple candidates.}
When multiple repair candidates exist, one must distinguish the existence of a solution for each candidate from the ability to select a single operation common to all candidates from the observation alone.
Javdani et al.~\cite[eq.~(2)]{Javdani14} defined decision regions as sets of hypotheses for which the same decision is valid, allowing regions to overlap, and formulated the condition that all hypotheses remaining after an observation fall into a single region.
Proposition~\ref{prop:1.15} of this paper (the condition for selecting a common repair) corresponds to this structure.
In Chapter~\ref{chap:6}, because the single-item signed minimal edit under the specified cost is uniquely determined (Proposition~\ref{prop:6.1}), the common-selection problem reduces to determining a single value on each observation fiber.

\paragraph{Parameter identifiability in algebraic models.}
The question of when a specific function of parameters is identifiable from observations even if the original parameters cannot be uniquely recovered is also studied in algebraic geometry.
Bates et al.~\cite[Definition~9]{Bates19} defined globally identifiable functions by factorization through the coefficients of input--output equations (the existence of a map recovering the target function from those coefficients).
By contrast, Theorem~\ref{thm:6.2} in Chapter~\ref{chap:6} gives a worst-case necessary and sufficient condition holding without exception over all finitely many fault configurations, rather than asserting generic identifiability or factorization as a regular map.

\section{Change scopes for repair and model repair}\label{sec:R.2}

In the withdrawal processing with omitted additions, there are two ways to restore compliance: modifying the shared function~$C$ in one place, or modifying both the generation path~$G$ and the replay path~$V$ once each.
Retaining not only the minimum number of edit locations, but also the structure of which locations render repair impossible when fixed, is the central point of Ariadne in Chapter~\ref{chap:4}.

\paragraph{Minimal hitting sets and minimal correction sets.}
Reiter~\cite[Theorem~4.4]{Reiter87} characterized diagnoses as minimal hitting sets intersecting every conflict set (every set of components that cannot simultaneously be assumed normal given the system description and observation).
Theorem~\ref{thm:4.7} of this paper establishes a duality in which sets of locations whose simultaneous fixing makes repair impossible correspond one-to-one with inclusion-minimal scopes whose relaxation permits repair.
Here the selected locations are not identifications of faulty components, but variables permitted to change in order to satisfy the requirements.
Similarly, the minimal correction sets of Narodytska et al.~\cite[Definition~1]{Narodytska18} treat minimal sets of clauses (constraints) whose removal restores satisfiability.
In this paper, we find the scope of constraints fixing each switch to its current value that must be relaxed, and re-verify concrete solutions while keeping all requirement-side constraints intact.

\paragraph{Model repair and architectural reconfiguration.}
Marchezan et al.~\cite[\S4.6, Algorithm~2]{Marchezan23} traverse the evaluation tree of consistency rules and generate repair trees from operations implicated in the inconsistency.
In Chapter~\ref{chap:6} of this paper, while keeping the internal addition positions of the implementation hidden, we invert the observed values to obtain an edit common to all consistent candidates.
Regarding architectural change and propagation, Wermelinger and Fiadeiro~\cite[Proposition~6]{Wermelinger02} gave conditions under which reconfiguration by graph transformation preserves architectural style, and Kretschmer et al.~\cite[\S4]{Kretschmer21} searched for repair sequences that resolve downstream inconsistencies while respecting a developer's initial change.
In Chapter~\ref{chap:5}, we additionally compare on the same family of realizations the quantities that must be shared across assignees, violations arising when two individually valid changes are combined (merged), and the difference in input format between the pre-change and introduced versions.

\section{Carryover of information, requirement changes, and re-verification}\label{sec:R.3}

How far computational results obtained for one question can be reused for the next connects with knowledge compilation, multiparametric programming, and regression test selection.

\paragraph{Pre-compilation and table lookup.}
Huang and Darwiche~\cite{Huang05} compared the computational costs of compiling system models in advance to accelerate post-observation diagnosis.
Chapter~\ref{chap:6} likewise uses a lookup table from pairs of addition counts to minimal edits without re-solving per position.
This table lookup holds globally because the constraints at different positions are independent and the cost is additive.

\paragraph{Requirement changes and parameter regions.}
Borrelli et al.~\cite[\S2]{Borrelli03} distinguished feasible parameter regions, optimal values, and optimal solutions in multiparametric linear programming.
In the second half of Chapter~\ref{chap:4} (Sections~\ref{sec:4.5}--\ref{sec:4.7}) and Section~\ref{sec:7.3}, we showed that carrying over prior feasibility verdicts directly under changes in requirement direction fails in 70 of 336 trials, whereas saving the image of directions each candidate can move reproduces feasibility for arbitrary requirement directions and permitted scopes (Proposition~\ref{prop:4.9}).

\paragraph{Regression test selection.}
Rothermel and Harrold~\cite[\S1]{Rothermel97} studied safe regression test selection that, under stated assumptions, does not omit any existing test capable of revealing a fault introduced by a change.
The partial re-verification in Section~\ref{sec:7.5} shares this idea in carrying over verdicts outside the impact scope.
On the other hand, packing multiple items into a single block in Chapter~\ref{chap:6} is not selection from an existing test suite but design of the test input itself; Chapter~\ref{chap:7} evaluates the two effects separately.

\section{Test design for repair and identification of weighted sums}\label{sec:R.4}

In Chapter~\ref{chap:6}, we derived lower bounds and constructions for the withdrawal amounts required in a single block for each question: anomaly detection, anomaly count, anomaly positions, and minimal edits.

\paragraph{Fault discrimination and input design.}
Breese and Heckerman~\cite[\S1]{Breese96} formulated the ordering of tests and repairs to minimize expected repair cost, and Nica et al.~\cite[Definition~6]{Nica10} narrowed fault candidates using inputs that produce different outputs across variants.
Mechtaev et al.~\cite[Definition~1.1]{Mechtaev18} grouped patch candidates with identical test outcomes into equivalence classes to avoid redundant checks.
In contrast, this paper reverses the direction and designs in advance an input guaranteed to distinguish every pair of configurations requiring different minimal edits.

\paragraph{Comparison with test-suite reduction and adaptive selection.}
Vid\'acs et al.~\cite[\S I]{Vidacs14} separated detection and localization when evaluating the reduction of an existing test suite, whereas this paper designs the input amounts of a single test, and the positions to be identified are indices in the withdrawal list rather than lines of code.
Furthermore, Golovin et al.~\cite[\S3]{Golovin10} studied adaptive test selection under a prior distribution to determine equivalence classes of hypotheses.
By contrast, Chapter~\ref{chap:6} minimizes the total amount of a single worst-case test that answers correctly on every configuration, while Section~\ref{sec:8.4} investigates the separation in power between non-adaptive (fixed in advance) and adaptive tests.

\paragraph{Injectivity of weighted sums and balance problems.}
The problem of making a weighted sum injective as coefficients vary over a fixed range corresponds to detecting sets in Lindstr\"om~\cite[eq.~(1.1)]{Lindstrom65}.
The binary lower bound in Chapter~\ref{chap:6} corresponds to dissociated sets, whose subset sums are all distinct (Lev and Yuster~\cite[\S1]{Lev11}), and the ternary weights correspond to Bachet's problem of placing weights on both pans of a balance (O'Shea~\cite[Proposition~1 and the discussion immediately following]{OShea10}).
ApSimon's mints problem (Khovanova~\cite[pp.~1--2]{Khovanova14}) treats multiple weighings and weight cost simultaneously, whereas in our setting generation and replay use the same sequence of amounts and the addition counts of the two paths are coupled through the shared function.

\paragraph{Reduction from count determination to injectivity.}
The proof technique in Chapter~\ref{chap:6} (Theorem~\ref{thm:6.2}), showing that any amount sequence that always determines the anomaly count must already identify the full count vector (and hence determine the minimal edit), is close in spirit to Appuswamy et al.~\cite[Theorem~III.6(a); preprint Theorem~4.8, eq.~(18)]{Appuswamy13}, who construct from a collision of inputs yielding the same observation another collision on which the target function value disagrees.
Here, however, we use independent ternary switches ($0, 1, 2$) over the integers combined with halving even differences to establish the equivalence between count determination and edit determination.

\section{Cross-domain models and mathematical tools in Part~III}\label{sec:R.5}

In Part~III (Chapters~\ref{chap:8}--\ref{chap:10}), to examine under which assumptions the relations discovered in Part~II persist and where they break down, we drew on known settings and theorems from music theory, group testing, linear realization, nonlocal games, commutative algebra, algebraic topology, and automata theory.
The derivations in these chapters do not claim novelty for these general mathematical theories; their purpose is to locate the boundary of each condition within the common SHIGURE framework.

\paragraph{Rhythm correlations and reconstruction (Section~\ref{sec:8.1}).}
Regarding the phenomenon in which two rhythms share the same counts of onset pairs at every distance (two-point correlation) yet cannot be reconstructed (Z-related sets), Mandereau et al.~\cite[preprint proof of Theorem~2.10, Definition~3.5]{Mandereau11} analyzed two 8-step rhythms differing in the presence of three consecutive beats together with higher-order correlations, and Jedrzejewski and Johnson~\cite[p.~5]{Jedrzejewski13} gave three distinct 16-step, 6-onset types modulo rotation and reflection.
We use these examples to contrast the boundary where a specific verdict (presence of a triple-hit) is determined even without reconstructing the underlying type against minimal edits in Geth.

\paragraph{Adaptive testing and reconstruction of linear models (Sections~\ref{sec:8.4}--\ref{sec:8.5}).}
Selecting the next input based on intermediate observations corresponds to adaptive strategies in group testing (Aldridge et al.~\cite[\S1.5]{Aldridge19}).
In Section~\ref{sec:8.4}, for modular observations of two clocks, we demonstrated via ArchSig verdicts and exhaustive Python strategy search a separation where count determination is impossible non-adaptively but becomes possible adaptively ($7\text{ ticks} \to 3\text{ ticks}$).
The setting of Section~\ref{sec:8.5}, reconstructing a linear model from a log of operation sequences, corresponds to rank-preserving basis selection for Hankel matrices (Quattoni et al.~\cite[p.~1478]{Quattoni17}).
In our setting, assuming a dimension bound, we construct a rational linear model and search for counterexamples on unobserved sequence lengths.

\paragraph{Distributed agreement and shared relations in commutative algebra (Sections~\ref{sec:9.4} and~\ref{sec:9.6}).}
The flaggers setting of Section~\ref{sec:9.4}, in which each participant knows only their own input and must match answers at the intersection, corresponds to a deterministic variant of the Mermin--Peres magic square in nonlocal games (Cleve et al.~\cite[\S3.3]{Cleve04}).
We extend this to a $5 \times 5$ board and give a necessary and sufficient condition (Proposition~\ref{prop:9.4}) for a 1-bit signal to one side to surpass the fixed-script bound ($24/25$).
In Section~\ref{sec:9.6}, extracting relations shared between two sets of constraints uses the long exact sequence of $\mathrm{Tor}$ arising from a short exact sequence in homological algebra (The Stacks Project~\cite[Tag 00LY, Lemma~10.75.2]{Stacks}).

\paragraph{Higher-order deformations, coverings, group extensions, and minimal history state (Chapter~\ref{chap:10}).}
In Chapter~\ref{chap:10}, we drew on known results from four areas according to the nature of each question:
\begin{itemize}
\item \textbf{Extension of higher-order deformations (Section~\ref{sec:10.2}):}
  For conditions on regular sequences and the extension of first-order deformations (Proposition~\ref{prop:10.4}), we referred to minimal generating sets of the maximal ideal of a regular local ring, the first homology of the Koszul complex, and the relation between codimension and regular sequences (The Stacks Project~\cite[Tag 00NQ Lemma~10.106.3; Tag 09CC Lemma~15.31.7; Tag 02JN Lemma~10.104.2]{Stacks}).
\item \textbf{Covering spaces and monodromy (Section~\ref{sec:10.4}):}
  In the twin-stage model, we used path lifting for covering spaces (Hatcher~\cite[Proposition~1.30]{Hatcher02}) to contrast continuous monodromy with sign computation along finite paths.
\item \textbf{Group extensions and roots of permutations (Sections~\ref{sec:10.5}--\ref{sec:10.6}):}
  In the masked carousel, we referred to group extensions with abelian kernel and the obstruction to a section given by a $2$-cocycle (Conrad~\cite[\S2]{Conrad}) and to the existence criterion for $m$th roots of permutations (Lea\~nos et al.~\cite[Theorem~3]{Leanos11}), proving the transposition case directly and applying it to staging feasibility.
\item \textbf{Minimal history memory and prime selection (Section~\ref{sec:10.8}):}
  To determine the minimal memory needed to update a change history incrementally, we applied right-invariant equivalence relations from the Myhill--Nerode theorem (Kozen~\cite[\S1]{Kozen}) to retaining the current position and answering multiple questions; for the prime selection in Corollary~\ref{cor:10.11}, we used Bertrand's postulate that for every integer $n \ge 2$ there exists a prime $p$ with $n < p \le 2n$ (Ramanujan~\cite{Ramanujan19}).
\end{itemize}

\section*{Summary}

Most prior work has treated diagnosability, model repair, regression test selection, adaptive testing, and individual mathematical obstructions within separate frameworks.
The contribution of this paper is to pull these questions back to a single geometric question---how subsequent decisions and permitted operations behave on the family of realizations returning the same observation---and to trace both the conditions under which one stage's judgment carries over to the next and the counterexamples where it breaks, across both a real software case study and cross-domain models.
Complete bibliographic details for all cited works appear in the References.

%% file: 12-conclusions-and-further-directions.tex
\chapter*{Conclusions and Further Directions}
\addcontentsline{toc}{chapter}{Conclusions and Further Directions}

\textbf{What connects the stages of software development is not the individual ``answer'' produced by an earlier stage, but the ``geometric structure'' that supported that answer.}
Using \textbf{SHIGURE}, which brings schemes and stacks into Algebraic Architecture Theory (AAT), this paper carried questions from design to evolution across the ``space of realizations permitted by Laws'' rather than confining them to the single point of the current code.

Following nine questions end to end on withdrawal processing (EIP-4895~\cite{EIP4895}) in the Ethereum client Geth~\cite{GethPre,GethIntro}, and then broadening the subject to rhythms, clocks, cubes, sound sources, linkages, and a circular stage, clarified the reach of this viewpoint.
The set of candidates carved out by observations and the reachable set opened by permitted operations can be compared on the same space.
As a result, the four stages of the development cycle introduced at the outset---exploring design candidates (01), selecting test conditions that distinguish faults (02), verifying Laws against implementation observations and repairing violations (03), and checking the impact of specification changes with feedback to the next design and test cycle (04)---can circulate on a common family of Laws and one geometry.

\section*{Principal contributions}

\subsection*{Geometric structure, not answers, connects the development cycle}

The range over which an earlier stage's ``answer'' itself can be carried over to the next stage is narrow: in the post-hoc tally excluding verification-only artifacts, only 1 of 3,870 computational results from one stage could be reused directly in another, and reusing prior feasibility verdicts directly failed in 70 of 336 trials.
By contrast, saving the \textbf{geometric structure} that backed those judgments---certificates of impossibility showing which fixed locations prevent repair (Theorem~\ref{thm:4.7}), records of the directions each editable location can move the requirements (images of movable directions, Proposition~\ref{prop:4.9}), and local solving tables (Chapter~\ref{chap:6})---reproduced verdicts across changes in permitted scope and requirement direction under the stated assumptions (Sections~\ref{sec:7.2}--\ref{sec:7.3}).
Moreover, on the Geth test implementations, ArchSig's predictions agreed with empirically measured verdicts on all 112 whole-list diagnoses, and under per-item fault injection the number of cases matching the introduced version's output rose from 54/544 before repair to 544/544 after repair.
In two cases where Go source code was edited directly, post-repair outputs likewise matched the introduced version (Sections~\ref{sec:7.2} and~\ref{sec:7.4}).

\subsection*{Reversing the observation--repair relation yields test design}

Tracing backward the condition that a common repair survives across all candidates consistent with the same observed value (Proposition~\ref{prop:1.15}) determines from theory which test inputs and observations suffice to direct repair.
In the Geth withdrawal model, when the final balance increments of both paths are read once each, we proved that the amount sequences that always identify the anomaly count coincide with those that specify the minimum-cost signed edit, and that the minimum total amount for $n$ items is $(3^n - 1)/2$ Gwei (Theorem~\ref{thm:6.2}).
Aggregated testing (packing 16 items into a single block) substantially shortened Geth test execution time ($7.56\times$ speedup on the first run).
Meanwhile, the benefit of impact-based partial re-verification depends on the propagation scope of a change, and ``local elimination''---re-solving only the changed part---preserved identical verdicts while reducing re-solved rows from 128 to 2 (64 parts), yet took longer in total wall-clock time than solving the full system in one pass (Section~\ref{sec:7.5}, Tables~\ref{tab:7.3}--\ref{tab:7.5}).

\subsection*{Changing the subject reveals the hidden assumptions of the original software}

The criterion itself---whether a common answer survives across all candidates returning the same observed value---applies unchanged to rhythms, clocks, and software alike (Propositions~\ref{prop:1.14} and~\ref{prop:1.15}).
However, the coincidence between count determination and minimal edits in Geth rested on assumptions specific to the withdrawal model.
Switching subjects in Part~III and removing those assumptions one by one revealed, in succession: the separation between anomaly detection and state reconstruction, the advantage of adaptive tests over fixed tests, the difference in simultaneous edit width between repair and staged migration, shared relations across assignees ($\mathrm{Tor}_1$), second-order and global deformation obstructions, and the separation of history-testing total amounts by edit width (Chapters~\ref{chap:8}--\ref{chap:10}).
Bringing those questions back to Geth then yielded new results: selecting a second-round adaptive test (Section~\ref{sec:8.6}), migration conditions between valid versions (Corollary~\ref{cor:9.9}), and the minimum test total amount for distinguishing change histories together with the minimum memory for incremental updates (Section~\ref{sec:10.8}).
Changing the subject thus served as an instrument for isolating the structure of the original software.

\section*{Future directions}

To push the framework opened by this paper further, we identify three lines of work across theory, engine, and practice:

\begin{itemize}
\item \textbf{Extension and formalization toward derived algebraic geometry and higher topos theory (HTT).}
  The first Tor ($\mathrm{Tor}_1$) emerging from overlapping constraints across assignees in Chapter~\ref{chap:9} and the second-order and global obstructions treated in Chapter~\ref{chap:10} point to structure beyond ordinary schemes and stacks.
  Bringing \textbf{derived algebraic geometry} and \textbf{higher topos theory (HTT)} into SHIGURE offers a path to unify derived intersections for shared relations from overlapping constraints, cotangent complexes capturing second-order and higher obstructions to specification change, and higher gluing (descent) for multi-level consistency of partial designs within one framework.
  In parallel, alongside the 6 Lean files (40 declarations; Appendix~\ref{app:A}) machine-verified for this paper, we will pursue independent formalization of the theorems derived on paper in Part~III and their candidate generalizations.
\item \textbf{Automation and acceleration of ArchSig.}
  Among the experiments in this paper, only the local-elimination comparison in Section~\ref{sec:7.5} used an instrumented build; all 12 examples in Part~III were solved with the released ArchSig~v0.6.0~\cite{ArchSig060} without modification.
  Nevertheless, narrowing candidates after an initial observation, comparing strategies, and selecting minimum-edit plans were handled by auxiliary scripts.
  Integrating these capabilities into ArchSig itself and improving the computational cost of local elimination as well as the limits of large-scale integer search are immediate engineering goals (Appendix~\ref{app:B}).
  Furthermore, because ArchSig computes within the given Atom definitions, Laws, and ArchMap, verifying that the observation record faithfully captures the actual code (supplemented here by independent cross-checks against fixed commits and upstream tests) calls for integration with automated extraction and execution tracing.
\item \textbf{Empirical evaluation on diverse software and practical development workflows.}
  The real-code evaluation in this paper is limited to a single open-source project (Geth), a single specification change (EIP-4895), and fault injection referenced to a known introduced version.
  Expanding to other open-source systems, other kinds of specification changes, and unknown real-world bugs---alongside empirical evaluation of the human--AI--ArchSig development workflow sketched in the Introduction, including model maintenance cost and productivity---remains future work.
\end{itemize}

\section*{Open horizons --- beyond the Rising Sea}

The preceding paper \emph{Rising Sea}~\cite{RisingSea} erected as pure mathematics a framework for comparing designs by specifying what to observe and which operations to preserve.
The present paper made that geometry computable on the SHIGURE engine and ArchSig, and tested both the unifying principle and its boundary conditions across a real software specification change and cross-domain models.

In an era when humans and AI agents can iterate rapidly through implementation, test execution, and observation recording, what matters even more than the speed of producing code is a backbone that preserves design intent and constraints without loss across stages.
The SHIGURE framework---sharing the properties to preserve as a family of Laws, and circulating design search, test selection, verification and repair, and specification-change impact analysis on one geometry---offers one way to supply that backbone in a mathematical and computable form.

In another software system, under another specification change, and inside day-to-day development cycles, how far do existing observations and Laws support the next decision, and where does new modeling become necessary?
The geometry presented in this paper is a starting point for posing that question not by intuition or rule of thumb, but as a computable structure.

%% file: appendix-a-lean-correspondence.tex
\chapter{Correspondence with the Lean Formalization and Verification Procedure}\label{app:A}

\section{How to read the correspondence tables}\label{sec:A.1}

Each proposition in the main text comprises two parts: the step of formulating a modeling problem as a mathematical object (such as a linear map), and the mathematical property that holds on the formulated object.
To make clear what is machine-verified in Lean, the tables below separate the data supplied as hypotheses on the Lean side, the conclusions proved by Lean, and the parts carried by the proofs in the text.
For claims not listed in the tables, see the proofs in the main text.
Execution of the ArchSig, Geth, and cross-domain computations and reproduction of numerical results are covered in Appendix~\ref{app:B}.

\section{Correspondence with the existing theory}\label{sec:A.2}

Declarations and hypotheses were checked against the \href{https://github.com/iroha1203/AlgebraicArchitectureTheoryV2/tree/e1b1e8d55caaef4feb706c9b1110d993062c3ea7}{reference commit \texttt{e1b1e8d55caa}}.
We did not rebuild the entire existing theory here.
Because Lean files often place shared hypotheses (variables and typeclass constraints) in \texttt{variable} declarations earlier in the file rather than directly on each theorem, readers should inspect both the declaration arguments and the surrounding \texttt{variable} declarations at each linked file.

\begin{xltabular}{\linewidth}{@{}>{\raggedright\arraybackslash}p{0.19\linewidth}LL@{}}
\toprule
Text & Declaration & Matching content and additional conditions \\
\midrule
\endhead
Definitions~\ref{def:1.1}--\ref{def:1.3} & \href{https://github.com/iroha1203/AlgebraicArchitectureTheoryV2/blob/e1b1e8d55caaef4feb706c9b1110d993062c3ea7/Formal/SHIGURE/Part1/Laws.lean}{\texttt{Law.\allowbreak{}input\allowbreak{}Set}}, \href{https://github.com/iroha1203/AlgebraicArchitectureTheoryV2/blob/e1b1e8d55caaef4feb706c9b1110d993062c3ea7/Formal/SHIGURE/Part1/Laws.lean}{\texttt{Law.\allowbreak{}Holds}}, \href{https://github.com/iroha1203/AlgebraicArchitectureTheoryV2/blob/e1b1e8d55caaef4feb706c9b1110d993062c3ea7/Formal/SHIGURE/Part1/RingEquations.lean}{\texttt{Ordered\allowbreak{}Equation.\allowbreak{}holds\_\allowbreak{}iff\_\allowbreak{}joint\allowbreak{}Inputs\_\allowbreak{}and\_\allowbreak{}residual\_\allowbreak{}zero}} & Inputs and satisfaction of positive formulas. For ring-valued equations, both sides are also required to be evaluable. \\
\addlinespace[3pt]
Propositions~\ref{prop:1.4} and~\ref{prop:1.5} & \href{https://github.com/iroha1203/AlgebraicArchitectureTheoryV2/blob/e1b1e8d55caaef4feb706c9b1110d993062c3ea7/Formal/SHIGURE/Part1/StructureMaps.lean}{\texttt{Structure\allowbreak{}Map.\allowbreak{}holds\_\allowbreak{}map}}, \href{https://github.com/iroha1203/AlgebraicArchitectureTheoryV2/blob/e1b1e8d55caaef4feb706c9b1110d993062c3ea7/Formal/SHIGURE/Part1/ContextGluing.lean}{\texttt{Declaration\allowbreak{}Cover.\allowbreak{}exists\allowbreak{}Unique\_\allowbreak{}glue}} & Forward preservation, and unique gluing on declaration covers with strict agreement on overlaps. \\
\addlinespace[3pt]
Proposition~\ref{prop:1.8} & \href{https://github.com/iroha1203/AlgebraicArchitectureTheoryV2/blob/e1b1e8d55caaef4feb706c9b1110d993062c3ea7/Formal/SHIGURE/Part2/Quantities/Representation.lean}{\texttt{Presentation.\allowbreak{}model\allowbreak{}Affine\allowbreak{}Point\allowbreak{}Equiv}} & Quantity models and affine points for a fixed presentation. The expansion over dual numbers is carried by the proof in the text. \\
\addlinespace[3pt]
Propositions~\ref{prop:1.10} and~\ref{prop:1.12} & \href{https://github.com/iroha1203/AlgebraicArchitectureTheoryV2/blob/e1b1e8d55caaef4feb706c9b1110d993062c3ea7/Formal/SHIGURE/Part2/Quotient/RealizationQuotientEquivalence.lean}{\texttt{realization\allowbreak{}Quotient\allowbreak{}Equivalence}}, \href{https://github.com/iroha1203/AlgebraicArchitectureTheoryV2/blob/e1b1e8d55caaef4feb706c9b1110d993062c3ea7/Formal/SHIGURE/Part2/Quotient/RealizationAlgebraicStack.lean}{\texttt{realization\_\allowbreak{}is\allowbreak{}Algebraic\allowbreak{}Stack}} & Quotient presentation and algebraicity for realizations of fixed rank. Constructing a presentation from an open subset in Proposition~\ref{prop:1.10} is carried by the proof in the text. \\
\addlinespace[3pt]
Proposition~\ref{prop:1.13} & \href{https://github.com/iroha1203/AlgebraicArchitectureTheoryV2/blob/e1b1e8d55caaef4feb706c9b1110d993062c3ea7/Formal/SHIGURE/Part2/StackQuantities/RelativeGeometry.lean}{\texttt{Stack\allowbreak{}Quantity\allowbreak{}Problem.\allowbreak{}fixed\allowbreak{}Structure\allowbreak{}Fiber}} & Fiber comparison given a compatible problem and atlas. Construction of the presentation and descent are carried by the proof in the text. \\
\addlinespace[3pt]
Propositions~\ref{prop:1.14} and~\ref{prop:1.15} & \href{https://github.com/iroha1203/AlgebraicArchitectureTheoryV2/blob/e1b1e8d55caaef4feb706c9b1110d993062c3ea7/research/lean/ResearchLean/AG/RepairObservationDuality/FiberSufficiency.lean}{\texttt{decision\_\allowbreak{}sufficient\_\allowbreak{}iff}}, \href{https://github.com/iroha1203/AlgebraicArchitectureTheoryV2/blob/e1b1e8d55caaef4feb706c9b1110d993062c3ea7/research/lean/ResearchLean/AG/RepairObservationDuality/FiberSufficiency.lean}{\texttt{numerical\_\allowbreak{}sufficient\_\allowbreak{}iff}} & Solvability and correction values for a fixed correction equation. Common selection on general sets is carried by the proof in the text. \\
\addlinespace[3pt]
Theorem~\ref{thm:4.4} & \href{https://github.com/iroha1203/AlgebraicArchitectureTheoryV2/blob/e1b1e8d55caaef4feb706c9b1110d993062c3ea7/research/lean/ResearchLean/AG/RelativeRepairComposition/RelativeComplex.lean}{\texttt{repair\_\allowbreak{}nonempty\_\allowbreak{}iff\_\allowbreak{}obstruction\_\allowbreak{}zero}}, \href{https://github.com/iroha1203/AlgebraicArchitectureTheoryV2/blob/e1b1e8d55caaef4feb706c9b1110d993062c3ea7/research/lean/ResearchLean/AG/RelativeRepairComposition/RelativeComplex.lean}{\texttt{h0\allowbreak{}Equiv}}, \href{https://github.com/iroha1203/AlgebraicArchitectureTheoryV2/blob/e1b1e8d55caaef4feb706c9b1110d993062c3ea7/research/lean/ResearchLean/AG/RelativeRepairComposition/SupportedClassification.lean}{\texttt{repair\allowbreak{}Orbit\allowbreak{}Add\allowbreak{}Torsor}}, \href{https://github.com/iroha1203/AlgebraicArchitectureTheoryV2/blob/e1b1e8d55caaef4feb706c9b1110d993062c3ea7/research/lean/ResearchLean/AG/RelativeRepairComposition/SupportedClassification.lean}{\texttt{aut\allowbreak{}H0\allowbreak{}Equiv}} & Supplies compatibility of faces and relations. Treating orbits of solutions within the permitted scope as a torsor assumes the existence of a solution. \\
\addlinespace[3pt]
Theorem~\ref{thm:4.7} & \href{https://github.com/iroha1203/AlgebraicArchitectureTheoryV2/blob/e1b1e8d55caaef4feb706c9b1110d993062c3ea7/research/lean/ResearchLean/AG/RelativeRepairComposition/OriginalRangeClassification.lean}{\texttt{repair\_\allowbreak{}nonempty\_\allowbreak{}iff\_\allowbreak{}hits}} & Existence of a repair on the original change scope and the condition of hitting the support of every impossibility certificate. \\
\bottomrule
\end{xltabular}

\section{Parts verified specifically for this paper}\label{sec:A.3}

The six Lean files created for this paper are archived under \texttt{related-work/} in the companion Zenodo reproduction deposit (\href{https://doi.org/10.5281/zenodo.25205222}{DOI:~10.5281/zenodo.25205222}, mirrored at \texttt{outreach/\allowbreak{}paper/\allowbreak{}shigure/\allowbreak{}related-work/} in the \href{https://github.com/iroha1203/AlgebraicArchitectureTheoryV2}{AlgebraicArchitectureTheoryV2 repository}).
The namespace of each file is \texttt{ArchSigPaper} followed by the file name, except that \texttt{Amounts.lean} places its declarations directly under \texttt{ArchSigPaper}.
Whenever theorems spanning multiple rows of the table are chained together, the text verifies that the conclusion of the preceding step satisfies the hypotheses of the next.

\begin{xltabular}{\linewidth}{@{}>{\raggedright\arraybackslash}p{0.19\linewidth}LL@{}}
\toprule
Text & File and declarations & Hypotheses and conclusions \\
\midrule
\endhead
Theorem~\ref{thm:4.4} & \texttt{Measurements.lean}: \texttt{repair\_\allowbreak{}exists\_\allowbreak{}iff}, \texttt{repair\allowbreak{}Class\_\allowbreak{}surjective}, \texttt{repair\allowbreak{}Class\_\allowbreak{}eq\_\allowbreak{}iff}, \texttt{translate\_\allowbreak{}repair}, \texttt{stabilizer} & Fixes the scope and assumes linear maps whose composition is zero. Proves existence via the cokernel, surjectivity onto the quotient and equivalence criterion given a base solution, preservation of solutions under re-identification, and the stabilizer group. Constructing the maps from paths and the groupoid description are carried by the proof in the text. \\
\addlinespace[3pt]
Theorem~\ref{thm:4.7}, Proposition~\ref{prop:4.9} & \texttt{Images.lean}: \texttt{mem\_\allowbreak{}iff\_\allowbreak{}correction}, \texttt{mem\_\allowbreak{}iff\_\allowbreak{}transversal}, \texttt{minimal\_\allowbreak{}iff\_\allowbreak{}feasible}, \texttt{all\_\allowbreak{}feasible\_\allowbreak{}iff\_\allowbreak{}ranges} & Starts from a finite permitted scope (\texttt{M : Finset E}) and the post-elimination linear maps of the candidates. Compares membership in the image, corrections, and the dual transversal condition; shows equivalence of matching minimal-scope families and matching feasibility across all scopes for two requirements, and relates all-requirement feasibility to individual images. \\
\addlinespace[3pt]
Counterexamples to stronger claims following Proposition~\ref{prop:4.9} & Same file (\texttt{Images.lean}): \texttt{diagonal}, \texttt{changes\_\allowbreak{}after\_\allowbreak{}rotation}, \texttt{changes\_\allowbreak{}after\_\allowbreak{}scaling} & Three candidates over the rationals: an example where feasibility changes when the requirement is changed, and an example where all feasibility verdicts coincide yet the correction value changes. \\
\addlinespace[3pt]
Theorems~\ref{thm:4.10} and~\ref{thm:4.11} & \texttt{Measurements.lean}: \texttt{decides\_\allowbreak{}iff}, \texttt{fixes\_\allowbreak{}iff}, \texttt{rank\_\allowbreak{}bound}, \texttt{dimension\_\allowbreak{}identity} & For a linear problem shifted so that a solvable point sits at the origin: kernel criteria for deciding and fixing under a fixed observation, rank lower bound, and the finite-dimensional dimension identity before and after restriction. Lower bounds for adaptive queries are carried by the proof in the text. \\
\addlinespace[3pt]
Proposition~\ref{prop:6.1} & \texttt{Amounts.lean}: \texttt{nearest\_\allowbreak{}spec}, \texttt{delta\_\allowbreak{}iff}, \texttt{list\_\allowbreak{}nearest} & Three independent binary switches with equal flip cost: nearest (minimum-cost) valid configuration, pair of counts versus signed edit, and extension to lists. \\
\addlinespace[3pt]
Theorem~\ref{thm:6.2} & Same file (\texttt{Amounts.lean}): \texttt{detects\_\allowbreak{}iff}, \texttt{decides\allowbreak{}Count\_\allowbreak{}iff}, \texttt{detection\_\allowbreak{}bound}, \texttt{count\_\allowbreak{}bound}, \texttt{binary}, \texttt{ternary}, \texttt{detects\_\allowbreak{}pair}, \texttt{count\_\allowbreak{}pair}, \texttt{count\_\allowbreak{}iff\_\allowbreak{}paths}, \texttt{count\_\allowbreak{}iff\_\allowbreak{}edits} & Nonnegative integer amounts and a single additive observation: detection, count determination, and injectivity; lower bounds on total amount and attainment; transfer to two paths and comparison between count determination and edit determination. \\
\addlinespace[3pt]
Lemma~\ref{lem:6.3} & \texttt{UniqueWeights.lean}: \texttt{unique\_\allowbreak{}weights} & Assumes base at least $2$, injectivity on all digit sequences, and equality in the capacity bound; proves uniqueness of the weights up to permutation. \\
\addlinespace[3pt]
Corollary~\ref{cor:6.4}, Theorem~\ref{thm:6.5}, Proposition~\ref{prop:6.6} & \texttt{Blocks.lean}: \texttt{seven}, \texttt{capacity}, \texttt{exclusive}, \texttt{shared\_\allowbreak{}three} & Base-7 lower bound and multi-round capacity upper bound assuming injectivity on all digit sequences; for ternary digits, equality forces each column to be positive in exactly one row; injectivity of the concrete example distinguishing three items in two rounds. Reduction from configurations to digit sequences, the converse direction of equality, and optimality are carried by the proof in the text. \\
\addlinespace[3pt]
Theorem~\ref{thm:8.2} & \texttt{GroupReadout.lean}: \texttt{count\_\allowbreak{}iff\_\allowbreak{}sites}, \texttt{count\_\allowbreak{}iff\_\allowbreak{}even\allowbreak{}Relations}, \texttt{fiber\_\allowbreak{}injective}, \texttt{injective\_\allowbreak{}of\_\allowbreak{}no\allowbreak{}Two\allowbreak{}Torsion}, \texttt{torsion\_\allowbreak{}bound}, \texttt{binary\_\allowbreak{}bound} & Fixed additive observation valued in an abelian group on all ternary sequences: equivalence of count, sites, and even relations; injection from a readout fiber into the $2$-torsion subgroup and cardinality bound. The equality classification in Theorem~\ref{thm:8.5} is carried by the proof in the text. \\
\bottomrule
\end{xltabular}

\section{Repeating the verification}\label{sec:A.4}

On December~13, 2026, we verified the six files using the repository's Lean~4.28.0 (\texttt{lean-toolchain}) and pinned dependencies (\texttt{lake-manifest.json}).
In an environment with the dependencies already built, execute the following commands one line at a time from the repository root, confirming that each command exits cleanly before proceeding to the next:

{\small\begin{verbatim}
lake env lean outreach/paper/shigure/related-work/Amounts.lean
lake env lean outreach/paper/shigure/related-work/Images.lean
lake env lean outreach/paper/shigure/related-work/Measurements.lean
lake env lean outreach/paper/shigure/related-work/UniqueWeights.lean
lake env lean outreach/paper/shigure/related-work/Blocks.lean
lake env lean outreach/paper/shigure/related-work/GroupReadout.lean
\end{verbatim}}

All six files passed verification.
The axiom dependencies of all 40 declarations checked by \texttt{\#print axioms} at the end of each file lie within Lean's standard axioms (\texttt{propext}, \texttt{Classical.choice}, \texttt{Quot.sound}), with no unproven assumptions (\texttt{sorry}) and no custom axioms.
These declarations do not cover the ArchSig implementation, the correctness of observation records, or the translation to Geth.

The SHA-256 digests at verification time are listed below and can be compared from the paper directory via \texttt{shasum -a 256 related-work/\allowbreak{}*.lean}:

\begin{xltabular}{\linewidth}{@{}p{0.62\linewidth}L@{}}
\toprule
SHA-256 digest & File \\
\midrule
\endhead
\small\texttt{68df03c271ea7994de5526efef903697\allowbreak{}ac9190db6a389eceb7a8b0f04a340166} & \small\texttt{related-work/Amounts.lean} \\
\small\texttt{b0c6545dff570bf789ef13c00b64d04a\allowbreak{}0192e8f20b0db7472d25ad964fc81322} & \small\texttt{related-work/Blocks.lean} \\
\small\texttt{250c7233f10db844c095b9f775a89dbb\allowbreak{}5903b5f567dcf302b9ba02573247433e} & \small\texttt{related-work/GroupReadout.lean} \\
\small\texttt{16ae26264537fadd79349bc4d21e512b\allowbreak{}574bcd019c527eb818b2059056f136bf} & \small\texttt{related-work/Images.lean} \\
\small\texttt{0932c49b028489eaa6c915f294ee18bc\allowbreak{}8ebbb2ab3c936d2c7933db3b0a12a330} & \small\texttt{related-work/Measurements.lean} \\
\small\texttt{c0e40a35cd4e989735a73a484bf56736\allowbreak{}3ac7434c63f92df0434f0a3ef578a1c0} & \small\texttt{related-work/UniqueWeights.lean} \\
\bottomrule
\end{xltabular}

%% file: appendix-b-reproduction.tex
\chapter{Experimental Reproduction Procedures (ArchSig, Geth, and Cross-Domain Models)}\label{app:B}

This appendix collects the inputs, pinned revisions, commands, and cross-check keys needed to reproduce all computational experiments and real-code evaluations in Parts~I--III.
The Lean formalization and verification procedure are given in Appendix~\ref{app:A}, and additional computational examples outside the main text appear in Appendix~\ref{app:C}.
All reproduction assets (CSV data, ArchSig inputs, Geth verification harnesses, Python scripts, audio files, and auxiliary Lean files) are archived in the companion Zenodo deposit for this paper (\href{https://doi.org/10.5281/zenodo.25205222}{DOI:~10.5281/zenodo.25205222}) and mirrored in the \href{https://github.com/iroha1203/AlgebraicArchitectureTheoryV2}{AlgebraicArchitectureTheoryV2 repository} under \texttt{outreach/\allowbreak{}paper/\allowbreak{}shigure/}.
Relative paths cited below and in the chapter-end ``Sources and Reproduction Materials'' subsections refer to paths inside that reproduction archive (no relative file links are embedded in the PDF, so all references remain valid on both arXiv and Zenodo).

\section{ArchSig computations and reproduction}\label{sec:B.1}

Even on the same withdrawal example, predicting balances from a configuration and choosing an edit from observed balances permit different values as input.
Below we document what information was supplied to ArchSig in each experiment and how the responses were independently verified.

\subsection*{Where each answer was obtained}

Build \href{https://github.com/iroha1203/AlgebraicArchitectureTheoryV2/tree/cdd60d6e4ea338f4f752fc9295c9bf0b7f64e8ee/tools/archsig}{released ArchSig~v0.6.0} from the pinned source following \texttt{geth/\allowbreak{}reproduce.md}.
Each referenced directory or script contains the input generators, commands, and recorded outputs; follow the instructions there for per-run arguments and temporary directories.

\begin{xltabular}{\linewidth}{@{}>{\raggedright\arraybackslash}p{0.18\linewidth}LL@{}}
\toprule
Text & Input supplied to ArchSig & CLI output and independent check \\
\midrule
\endhead
Sections~\ref{sec:2.3}--\ref{sec:2.6}, \ref{sec:7.2} & Three coefficients, withdrawal amounts, post-transaction and entry balances (\texttt{geth/\allowbreak{}reproduce.md}) & Compares \texttt{verify} violations against measured final balances. Reconstructs feasibility for all 64 permitted scopes from the eight impossibility certificates of \texttt{solve --optimize scope} (\texttt{geth/\allowbreak{}check\_\allowbreak{}scopes.py}) and compares against binary enumeration. \\
\addlinespace[3pt]
Sections~\ref{sec:4.5}--\ref{sec:4.7}, \ref{sec:7.2}--\ref{sec:7.3} & Two requirement directions, permitted scopes, and candidate observations (\texttt{geth/\allowbreak{}directions/\allowbreak{}README.md}) & Checks \texttt{solve --future-req} and rank, \texttt{--optimize scope,cost} and decomposition of degrees of freedom, and \texttt{plan-obs --check-fibers} with the partition of the four requirement vectors (right-hand sides). \\
\addlinespace[3pt]
Sections~\ref{sec:5.1}--\ref{sec:5.3}, \ref{sec:7.3} & Per-assignee candidates, edits, and migration rules (\texttt{geth/\allowbreak{}composition/\allowbreak{}README.md}) & Compares \texttt{compose} publication conditions, assembly, composition, and migration against enumeration; separates experiments where each assignee varies published values from those where one verifier checks all reports. \\
\addlinespace[3pt]
Sections~\ref{sec:5.4}, \ref{sec:7.5} & Pre-change lockfile (snapshot of dependencies and constraints) and post-change files (\texttt{geth/\allowbreak{}impact/\allowbreak{}README.md}) & Compares partial re-verification guided by \texttt{diff --impact} against full \texttt{verify}; Python combines the verdicts. \\
\addlinespace[3pt]
Sections~\ref{sec:6.5}, \ref{sec:7.4} & Digits recovered from increments (\texttt{geth/\allowbreak{}positions/\allowbreak{}README.md}) & Cross-checks \texttt{solve} candidates against all 27 edits, selects the minimal plan, and re-verifies; the original configuration is withheld from prediction. \\
\addlinespace[3pt]
Section~\ref{sec:7.5} & Local elimination vs.\ global elimination on the same rational linear system (\texttt{geth/\allowbreak{}elimination/\allowbreak{}README.md}) & Global elimination used an instrumented modification. Cross-checks the local side against the unmodified build and substitutes both solutions back into the original equations. \\
\addlinespace[3pt]
Part~III & Twelve cross-domain examples (\texttt{applications/\allowbreak{}replay/\allowbreak{}README.md}) and withdrawal applications (\texttt{geth/\allowbreak{}fibers/\allowbreak{}README.md}) & Compares follow-up test selection, configuration and history identification, trace reconstruction, integer obstructions, and first Tor against finite enumeration, direct substitution, and alternative Geth inputs. \\
\bottomrule
\end{xltabular}

\subsection*{How the same value was written (numeric notation and cost fields)}

In ArchSig~v0.6.0, integer notation (such as \texttt{7}) and unit-denominator rational notation (such as \texttt{7/1}) yield different cost-field tallies for the same numerical value; accordingly, Section~\ref{sec:2.5} compared pre- and post-edit values directly rather than relying on the cost field.
The table below compares both notations on the addition-omitted configuration (see \texttt{geth/\allowbreak{}reproduce.md} for the two-input procedure and \texttt{geth/\allowbreak{}directions/\allowbreak{}README.md} for the recomputed responses).

\begin{center}
\begin{tabular}{@{}llrr@{}}
\toprule
Repair plan & Locations with changed coefficient & Cost (integer notation) & Cost (rational notation) \\
\midrule
$C$ & $C$ & 3 & 1 \\
$GV$ & $G$, $V$ & 3 & 2 \\
\bottomrule
\end{tabular}
\end{center}

The minimal scopes of the certificates and the coefficients of each solution were identical; under integer notation, even unchanged coefficients entered \texttt{changed\_scope}.
We verified the same discrepancy by building from both the released v0.6.0 source (\texttt{geth/\allowbreak{}results.md}) and the reference commit from Appendix~\ref{app:A}.
Merely declaring a rational value domain does not eliminate this notational effect.

\subsection*{Reading undecided results and counterexamples}

In Section~\ref{sec:6.5}, we used a three-valued enumeration type for add, keep, and remove.
During cost optimization, the \href{https://github.com/iroha1203/AlgebraicArchitectureTheoryV2/blob/cdd60d6e4ea338f4f752fc9295c9bf0b7f64e8ee/tools/archsig/crates/compiler/src/solve/optimize_lower.rs}{routine reading pre-edit values} (\texttt{optimize\_\allowbreak{}lower.rs}) does not treat enumeration types as numeric, so the three fields initialized to keep were reported as unobserved (\texttt{geth/\allowbreak{}positions/\allowbreak{}data/\allowbreak{}optimization.json}).
Next, we encoded the edits as integers constrained to $[-1, 1]$; in all seven cases ArchSig's constraint solver did not support integer inequalities (reported as out of scope; \texttt{geth/\allowbreak{}directions/\allowbreak{}int.law}) and returned no solution.
Neither outcome can be read as nonexistence of an edit; minimality of the seven plans in the text rests on Proposition~\ref{prop:6.1} and exhaustive enumeration (\texttt{geth/\allowbreak{}positions/\allowbreak{}predict.py}).

In Section~\ref{sec:8.6}, passing all 81 candidates obtained by varying four ternary digits freely exceeded the solver's computation limit and returned undecided.
We therefore narrowed to the candidates consistent with the first-round reading before comparing second-round tests.
The adaptive-observation log (\texttt{geth/\allowbreak{}fibers/\allowbreak{}README.md}) separates the global verdict (whether one common solution exists) from the decision-tree check (whether a solution can be selected using the readings); refutation of the former and satisfaction of the latter coexist consistently.

\section{Reproducing the Geth experiments}\label{sec:B.2}

\subsection*{Which versions were used and what was changed}

The \href{https://github.com/ethereum/go-ethereum/commit/2b57a27d9e2865d3a82ab8f57eb1d80e23e1cd3c}{pre-EIP-4895 version}~\cite{GethPre} cannot accept a withdrawal list as an argument.
The \href{https://github.com/ethereum/go-ethereum/commit/2a2b0419fb966c54fb86b17bbccea743a45b4d2a}{introduced version}~\cite{GethIntro} adds withdrawal amounts in the shared function.
The addition-omitted baseline---obtained by removing only the addition loop from the introduced version---serves as the starting point for configuration repairs and branch merges; these synthetic variants are distinct from historical upstream bugs.

\begin{enumerate}
\item Obtain both revisions and verify their parent commits following \texttt{geth/\allowbreak{}reproduce.md}.
  Experiments run on a local test chain; the Geth test node requires an ephemeral port.
\item In \texttt{geth/\allowbreak{}variants.py}, toggle the presence of the introduced version's addition loop independently at the shared function~$C$, generation path~$G$, and replay path~$V$.
  The input hashes (\texttt{geth/\allowbreak{}results/\allowbreak{}inputs.json}) and two-account balance table (\texttt{geth/\allowbreak{}results/\allowbreak{}balances.csv}) form the baseline for the first comparison.
\item Following \texttt{geth/\allowbreak{}transitions/\allowbreak{}README.md}, obtain multipliers, independent branch diffs, two-parent merges, block serialization and replay, and upstream test results.
  The same procedure imports withdrawal-list generation and expected balances from the \href{https://github.com/ethereum/hive/blob/e2595c839552ef340940f82de36096e6f36225f9/simulators/ethereum/engine/suites/withdrawals/tests.go}{Ethereum Hive withdrawals simulator}~\cite{Hive} and cross-checks in-process JSON-RPC against direct calls.
\item Per-item toggling (\texttt{geth/\allowbreak{}positions/\allowbreak{}README.md}) is a separate test modification: all 64 configurations for 2 items, and 8 uniform configurations plus 64 fixed samples for 16 items.
  The entry, follow-up, migration, and history measurements (\texttt{geth/\allowbreak{}probes/\allowbreak{}README.md}) preserve this distinction; a history is the order in which versions are inspected from the same parent state, not the progression of a live production chain.
\item In the transaction-and-withdrawal sequences (\texttt{geth/\allowbreak{}fibers/\allowbreak{}README.md}), sequences of length up to 3 used for estimation are separated from length-4 sequences used for testing, with initial balance and configuration aligned at the start of each sequence.
\end{enumerate}

\subsection*{Reconstructing a row in the tables}

\begin{xltabular}{\linewidth}{@{}>{\raggedright\arraybackslash}p{0.19\linewidth}LL@{}}
\toprule
Location & Linking key across records & Unit of comparison \\
\midrule
\endhead
Section~\ref{sec:7.2} & Configuration, input, recipient (\texttt{geth/\allowbreak{}results/\allowbreak{}balances.csv}) & 112 cases across both paths; four interval residuals per case. \\
\addlinespace[3pt]
Section~\ref{sec:7.3} & Producer and consumer identifiers, response hash (\texttt{geth/\allowbreak{}reuse/\allowbreak{}README.md}) & Deduplicated at the consumer; follow-up experiments are excluded from this ratio. \\
\addlinespace[3pt]
Section~\ref{sec:7.3} (requirement changes) & Origin, amount, change rate, and scope of the linear computation (\texttt{geth/\allowbreak{}directions/\allowbreak{}comparisons.csv}) vs.\ target multiplier of binary reachability (\texttt{geth/\allowbreak{}transitions/\allowbreak{}data/\allowbreak{}reach.csv}) & Target multiplier equals $1$ plus the change rate; only rows with matching conditions are compared. \\
\addlinespace[3pt]
Section~\ref{sec:7.4} & Configuration identifier (\texttt{geth/\allowbreak{}positions/\allowbreak{}data/\allowbreak{}outcomes.csv}) and confirmation input & 136 configurations $\times$ 4 inputs, including 6 configurations requiring no edit. \\
\addlinespace[3pt]
Section~\ref{sec:7.5} & Change, target, and rule of the impact scope (\texttt{geth/\allowbreak{}impact/\allowbreak{}README.md}) & 14 verdicts per path per condition (28 across both paths, 224 over eight conditions); measured final balances are used for cross-checking only. \\
\addlinespace[3pt]
Sections~\ref{sec:8.6}, \ref{sec:9.7}, \ref{sec:10.8} & Configuration, flip width, history, and version (\texttt{geth/\allowbreak{}probes/\allowbreak{}README.md}) and observation condition (\texttt{geth/\allowbreak{}fibers/\allowbreak{}README.md}) & Counts pairs retaining different answers under the same reading; separates three-version experiments from arbitrary-length proofs. \\
\bottomrule
\end{xltabular}

Two caveats apply when reconstructing these tables:
\begin{itemize}
\item \textbf{Reproducibility of timing and memory:} Wall-clock runtimes fluctuate even on the same machine.
  Verify verdicts, re-extracted items, inputs, and outputs first, and aggregate wall-clock time and maximum resident set size (max RSS) per measurement run.
\item \textbf{Pre-validation rejection vs.\ zero increment:} Balance differences are undefined when a block is rejected before validation, which must be distinguished from a recorded increment of $0$ on a zero-withdrawal execution.
\end{itemize}

In the reuse tally of Section~\ref{sec:7.3}, the 26,719 stored individual records include Q1's two rules, which have no preceding question and are therefore excluded from the denominator.
Joining the 11,361 producer--consumer reuse links and 5,437 trial responses against the individual records reproduces every column broken down by consumer and producer (Figure~\ref{fig:7.1} and the summary table).
Before deduplicating identical inputs, the raw result-reuse rate is $757 / 5{,}437$ ($13.92\%$).

\section{Reproducing the cross-domain computational experiments (Part~III)}\label{sec:B.3}

All 12 computational examples and the rhythm follow-up in Part~III (Chapters~\ref{chap:8}--\ref{chap:10}) are reproducible using \href{https://github.com/iroha1203/AlgebraicArchitectureTheoryV2/releases/tag/v0.6.0}{ArchSig~v0.6.0}~\cite{ArchSig060} and independent Python verification scripts.
Each example is an idealized model and does not involve physical apparatus measurements or Lean formalization of general theorems (except Theorem~\ref{thm:8.2} in Chapter~\ref{chap:8}).

\begin{xltabular}{\linewidth}{@{}>{\raggedright\arraybackslash}p{0.18\linewidth}>{\raggedright\arraybackslash}p{0.22\linewidth}LL@{}}
\toprule
Chapter / Section & Subject & Input generation and check scripts & Expected outputs and data excerpts \\
\midrule
\endhead
Chapter~\ref{chap:8} (Section~\ref{sec:8.1}) & Rhythms (8-step and 16-step) & \texttt{related-work/\allowbreak{}rhythm.py}, \texttt{compare\_\allowbreak{}fibers.py} & \texttt{related-work/\allowbreak{}rhythm.csv} \\
\addlinespace[3pt]
Chapter~\ref{chap:8} (Sections~\ref{sec:8.2}--\ref{sec:8.5}) & Five cards, single clock, two clocks, red--blue box & \texttt{applications/\allowbreak{}replay/\allowbreak{}observations.py}, \texttt{bridges.py}, \texttt{designs.py} & \texttt{applications/\allowbreak{}data/\allowbreak{}results.csv}, \texttt{clock.csv} \\
\addlinespace[3pt]
Chapter~\ref{chap:9} (Sections~\ref{sec:9.1}--\ref{sec:9.6}) & Three shadows, Bell cube, two flaggers, ring of sound sources, silence constraints & \texttt{applications/\allowbreak{}replay/\allowbreak{}repairs.py}, \texttt{audio.py}, \texttt{bridges.py}, \texttt{designs.py} & \texttt{applications/\allowbreak{}data/\allowbreak{}results.csv}, \texttt{mixers.csv}, \texttt{demo4.wav} \\
\addlinespace[3pt]
Chapter~\ref{chap:10} (Sections~\ref{sec:10.1}--\ref{sec:10.8}) & Two rods, twin stage, masked carousel, 3-item history search & \texttt{applications/\allowbreak{}replay/\allowbreak{}motion.py}, \texttt{bridges.py}, \texttt{history.py} & \texttt{applications/\allowbreak{}data/\allowbreak{}results.csv}, \texttt{paths.csv}, \texttt{carousel.csv}, \texttt{history.csv} \\
\bottomrule
\end{xltabular}

Batch reproduction steps and the full command list are collected in \texttt{applications/\allowbreak{}replay/\allowbreak{}README.md}, and design notes for the 12 examples together with their correspondence to withdrawal processing appear in \texttt{applications/\allowbreak{}experiments.md}.

%% file: appendix-c-additional-examples.tex
\chapter{Additional Computational Examples (Magic, Music, and Exploratory Models)}\label{app:C}

This appendix records standalone applied and exploratory examples not included in Part~III (Chapters~\ref{chap:8}--\ref{chap:10}).
Each is a small model solved with the SHIGURE engine (ArchSig~v0.6.0~\cite{ArchSig060}) to test how the solution to one question behaves when reused for another; none of these examples are included in the Geth empirical tallies of Chapter~\ref{chap:7} or the Lean formalization of Appendix~\ref{app:A}.
Relative repository paths below are rooted at \texttt{outreach/\allowbreak{}paper/\allowbreak{}shigure/}.

\section{The indelible suit ($5 \times 5$ light panel)}\label{sec:C.1}

A spectator chooses one of the four suits ($\spadesuit$, $\heartsuit$, $\clubsuit$, $\diamondsuit$).
Seeing the chosen suit and the initial board, the magician directly flips a single lamp and hands the panel to the spectator.
The spectator may press any buttons any number of times.
Looking only at the final board, the magician names the chosen suit.

The board is $5 \times 5$, with each lamp encoded as $0$ (off) or $1$ (on); pressing a button toggles itself and its orthogonal neighbors (addition over the binary field $\mathbb{F}_2$, i.e., XOR).
Writing $x$ for the board column vector, $p$ for the parity vector of button presses, and $M$ for the matrix whose columns record the effect of each button, the resulting board is $x + Mp$.
Supplying the all-off-to-all-off repair condition $Mp = 0$ to ArchSig's \texttt{solve} via \texttt{applications/\allowbreak{}panel/\allowbreak{}panel.atoms}, \texttt{panel.law}, and \texttt{panel.archmap} returns four solutions: the zero vector, patterns $A$ and $B$ shown below, and their sum $A + B$ (the rightmost grid shows the XOR change added to the readout value when a single lamp is flipped, with weight $1$ assigned to $A$ and weight $2$ to $B$ as explained below).

\begin{center}
\begin{tabular}{@{}c@{\hspace{2.5em}}c@{\hspace{2.5em}}c@{}}
Pattern $A$ & Pattern $B$ & Single-lamp flip XOR weight \\
\addlinespace[4pt]
$\begin{array}{@{}ccccc@{}}
\bullet & \cdot & \bullet & \cdot & \bullet \\
\bullet & \cdot & \bullet & \cdot & \bullet \\
\cdot   & \cdot & \cdot   & \cdot & \cdot   \\
\bullet & \cdot & \bullet & \cdot & \bullet \\
\bullet & \cdot & \bullet & \cdot & \bullet
\end{array}$
&
$\begin{array}{@{}ccccc@{}}
\bullet & \bullet & \cdot & \bullet & \bullet \\
\cdot   & \cdot   & \cdot & \cdot   & \cdot   \\
\bullet & \bullet & \cdot & \bullet & \bullet \\
\cdot   & \cdot   & \cdot & \cdot   & \cdot   \\
\bullet & \bullet & \cdot & \bullet & \bullet
\end{array}$
&
$\begin{array}{@{}ccccc@{}}
3 & 2 & 1 & 2 & 3 \\
1 & 0 & 1 & 0 & 1 \\
2 & 2 & 0 & 2 & 2 \\
1 & 0 & 1 & 0 & 1 \\
3 & 2 & 1 & 2 & 3
\end{array}$
\end{tabular}
\end{center}

Because button~$i$ toggles lamp~$j$ if and only if button~$j$ toggles lamp~$i$, the action matrix is symmetric ($M^T = M$).
Letting $a, b$ be the column vectors of $A$ and $B$, the condition $Ma = 0$ implies that for every button-press vector~$p$,
\[
a^T(x + Mp) = a^T x + (M^T a)^T p = a^T x
\]
(and similarly for $b$).
In other words, \textbf{repair solutions preserving the all-off board (button-press patterns) transfer via symmetry of the action to readout positions invariant under normal operations}.
Assigning weight~$1$ to the parity on~$A$ and weight~$2$ to the parity on~$B$ encodes the four suits.
Since the kernel of~$M$ (the degrees of freedom preserving all-off) has dimension~$2$ and the image of~$M$ (the boards reachable by normal button presses) has dimension~$23$, pairs of boards yielding the same readout coincide exactly with pairs reachable from one another by normal operations, so the readout exhausts all information that can be preserved.

\section{Drums played by rests (supplement to the 8-step rhythm)}\label{sec:C.2}

We supplement the triple-hit verdict for rhythms in Section~\ref{sec:8.1} as an ArchSig computational example.
Starting from the 8-step cyclic rhythm \texttt{11100100}, consider removing three consecutive beats while preserving the two-point correlation $C(d) = \sum_i x_i x_{i+d}$ at every distance~$d$.
Because the original rhythm has $4$ onsets---exactly half of the $8$ steps---its complement \texttt{00011011} (swapping onsets and rests) has the same two-point correlation and contains no three consecutive beats.
Exhaustive search over all 256 binary patterns shows that the solutions are precisely its $8$ cyclic shifts.

Adding as an observation the count of triple coincidences at positions $(i, i+1, i+d)$, we find that $d = 4$ gives count~$1$ for both the original rhythm and all $8$ solutions (no separation), whereas $d = 3$ gives $0$ for the original rhythm and $1$ for all $8$ solutions, completely separating the presence of three consecutive beats.
On the 16-pattern set sharing the same two-point correlation, observing $d = 3$ determines the presence of a triple-hit with $0$ splits, while $8$ patterns remain in each fiber so the original onset pattern still cannot be reconstructed (\texttt{compare\_\allowbreak{}fibers.py}).

\section{Two repairs for the same pitch drift (chords and tuning)}\label{sec:C.3}

Take major triads with frequency ratio $4:5:6$ and minor triads with ratio $10:12:15$, and require shared notes across the six chords C, Dm, Em, F, G, and Am to agree in pitch modulo octaves.
We compare two repairs for the same pitch drift of $80/81$ (the syntonic comma), varying what is held fixed and what is allowed to change:

\begin{itemize}
\item \textbf{The C that cannot return (repairing by extending the progression).}
  Preserving adjacent shared notes along $\mathrm{C} \to \mathrm{F} \to \mathrm{Dm} \to \mathrm{G} \to \mathrm{C}$ lands on a final C pitched at $80/81$ of the initial C.
  Keeping the first half fixed, we searched continuations returning to the original C within 5 transitions under the rules that adjacent chords must be distinct and share a common tone, and that no chord may immediately return to the chord two steps earlier (including across the loop seam).
  Among 19 candidates, only \textbf{$\mathrm{Em} \to \mathrm{G} \to \mathrm{Dm} \to \mathrm{Am} \to \mathrm{C}$} contributes the reciprocal factor $81/80$ and restores the original pitch.
  Dropping only the two-step no-return rule and re-enumerating yields 7 pitch-restoring continuations out of 133, including the reverse progression $\mathrm{G} \to \mathrm{Dm} \to \mathrm{F} \to \mathrm{C}$.
\item \textbf{Breathing at D (repairing by relaxing one chord pair).}
  Assign a single root pitch to each chord, require shared-tone agreement across all chord pairs available on the instrument, and allow relaxing a single pair.
  With the four chords C, Am, Dm, and G, relaxing any of the four pairs suffices; adding both F and Em to the instrument closes alternate constraint loops (such as C--F--Am), leaving only the single option of shifting the pitch of D between Dm and G.
  Chords never played in the piece thus narrow the tuning choices of the instrument as a whole.
\end{itemize}

\section{Exploratory examples (self-portraits and movie staircases)}\label{sec:C.4}

We record two exploratory examples not used in the main argument; standalone reproduction input bundles are not included for these two items.

\begin{itemize}
\item \textbf{Self-portraits.}
  In the template ``Snow paints~$\square$. Moon paints~$\square$. Flower paints~$\square$.'', consider all 27 assignments in which each of Snow, Moon, and Flower paints one of the three.
  Recording only adjacent word pairs ensuring that all three are painted once leaves 6 solutions; forbidding self-portraits reduces this to 2 solutions; adding the fragment ``Snow ... Moon'' from ``Snow paints Moon'' pins down a unique solution (finite solving cross-checked against all 27 candidates).
\item \textbf{Movie staircases.}
  Given a script in which every cut along two loops $A \to B \to C \to A$ and $A \to B \to D \to A$ climbs by 1 floor, repair the elevation changes so that every location has a consistent height.
  When elevation changes may vary over the rationals, Ariadne produces 5 inclusion-minimal change scopes, including the single shared cut.
  If $D \to A$ instead climbs by 2 floors, the two loops demand conflicting values on the shared cut, raising the minimum to 2 cuts with 8 inclusion-minimal scopes.
\end{itemize}

\section{Scope of verification and reproduction}\label{sec:C.5}

Detailed notes for Sections~\ref{sec:C.1}--\ref{sec:C.3} together with remarks on the WebAssembly prototype appear in \texttt{applications/\allowbreak{}README.md}, and the original notes for Section~\ref{sec:C.4} appear in \texttt{applications/\allowbreak{}experiments.md}.
Sections~\ref{sec:C.1}--\ref{sec:C.3} can be verified in \texttt{outreach/\allowbreak{}paper/\allowbreak{}shigure/\allowbreak{}applications/} using Python~3.10 or later and \texttt{check.py}; passing \texttt{--archsig} with ArchSig~v0.6.0 re-solves and cross-checks the four solutions of the $5 \times 5$ light panel.

%% file: appendix-d-ai-disclosure.tex
\chapter{Disclosure of AI Use}\label{app:D}

This research was conceived and led by the author, who formulated the questions, directed the theory and experiments, verified the final manuscript, and bears full responsibility for its contents.
No AI system is listed as an author.

Large language models (including OpenAI Codex and Google Gemini) were used as research and writing assistants during manuscript drafting, translation, independent review of proofs and exposition, and development of experimental scripts and Lean formalizations.
All mathematical claims, Lean declarations, code, and experimental outputs are verified as documented in Appendices~\ref{app:A} and~\ref{app:B}.
Detailed tool-use logs are maintained in the companion repository at \texttt{outreach/\allowbreak{}paper/\allowbreak{}shigure/\allowbreak{}ai-use.md}.